\documentclass[11pt]{article}

\usepackage{mathtools}
\usepackage{amssymb}
\usepackage{stmaryrd}
\SetSymbolFont{stmry}{bold}{U}{stmry}{m}{n}
\usepackage[mathscr]{euscript}
\usepackage{dsfont}
\usepackage{slashed}
\usepackage{fullpage}
\usepackage{currvita}
\usepackage{tocloft}
\usepackage{xcolor}
\usepackage[numbers,sort,compress]{natbib}
\usepackage{comment}
\usepackage{array}
\usepackage{enumitem}
\usepackage[normalem]{ulem}
\usepackage{footmisc}
\usepackage[colorlinks=true,linkcolor=blue,citecolor=magenta,linktocpage=true]{hyperref}
\usepackage{titlesec}
\titleformat*{\section}{\normalsize\bfseries}
\titleformat*{\subsection}{\normalsize\bfseries}
\titleformat*{\subsubsection}{\normalsize\bfseries}
\makeatletter
\renewcommand{\@dotsep}{1000}
\def\be#1\ee{\begin{align}#1\end{align}}
\def\bsub#1\esub{\begin{subequations}#1\end{subequations}}
\def\nn{\nonumber}
\def\q{\qquad}

\def\de{\mathrm{d}}

\newcommand{\cB}{{\cal B}}
\newcommand{\cC}{{\cal C}}
\newcommand{\cD}{{\cal D}}

\newcommand{\cH}{{\cal H}}

\newcommand{\cK}{{\cal K}}

\newcommand{\cM}{{\cal M}}
\newcommand{\cN}{{\cal N}}
\newcommand{\cO}{{\cal O}}

\newcommand{\cT}{{\cal T}}

\newcommand{\cW}{{\cal W}}

\newcommand{\scri}{\mathscr{cI}}

\numberwithin{equation}{section}
\begin{document}

\title{\Large{\textbf{\sffamily Bondi-like aspects in cosmology}}}
\author{\sffamily Andrea Campoleoni$^1$\footnote{Senior research associate of the Fonds de la Recherche Scientifique -- FNRS, Belgium.} , Arnaud Delfante$^{2}$, Nicolas Maindiaux$^1$\footnote{Research fellow of the Fonds de la Recherche Scientifique -- FNRS, Belgium.}}
\date{}
\date{\small{
\textit{
$^1$Service de Physique de l’Univers, Champs et Gravitation,\\ Université de Mons -- UMONS, 20 place du Parc, 7000 Mons, Belgium\\[8pt]
$^2$Department of Physics, College of Sciences, and Research Institute of Basic Science,\\
Kyung Hee University, Seoul 02447, Korea}\\[8pt]
\href{mailto:andrea.campoleoni@umons.ac.be}{andrea.campoleoni@umons.ac.be}, 
\href{mailto:delfante@khu.ac.kr}{delfante@khu.ac.kr},
\href{mailto:nicolas.maindiaux@umons.ac.be}{nicolas.maindiaux@umons.ac.be}
}}

\maketitle

\begin{abstract}
We revisit the characterisation of asymptotically FLRW spacetimes supporting BMS-like symmetries at null infinity, whose backgrounds are conformal to Minkowski spacetime. Analysing Einstein's equations in an analogue of the Bondi gauge, in arbitrary spacetime dimension and in the presence of generic matter fluctuations, we show that an expansion in powers of the radial coordinate generically captures neither gravitational radiation reaching null infinity nor the counterparts of the Bondi aspects of asymptotically flat spacetimes: both require supplementing it with an expansion in powers of the conformal factor. We then show that, in the absence of gravitational radiation, the resulting Bondi-like aspects allow one to define asymptotic charges generating the BMS-like symmetries. We illustrate these features in three and four spacetime dimensions with a number of examples, including a minimally coupled massless scalar field and perfect fluids.
\end{abstract}

\thispagestyle{empty}
\newpage
\setcounter{page}{1}

\tableofcontents
\bigskip
\hrule

\newpage

%%%%%%%%%%%%%%%%%%%%%%%%%%%%%%%%%%%%%%%%%%%%%%%%%%%%%%%%%%%%%%%%%%%%
%%%%%%%%%%%%%%%%%%%%%%%%%%%%%%%%%%%%%%%%%%%%%%%%%%%%%%%%%%%%%%%%%%%%

\section{Introduction}\label{sec:intro}

In four-dimensional asymptotically flat spacetimes, boundary conditions allowing for gravitational radiation reaching null infinity also imply that the asymptotic symmetries contain the infinite-dimensional Bondi--Metzner--Sachs (BMS) group \cite{Bondi:1962px, Sachs:1962wk, Sachs:1962zza}. The latter can be viewed as an enhancement of the Poincar\'e group by angle-dependent asymptotic translations, called supertranslations, which are generically not isometries of the Minkowski background. Extensions involving superrotations have also been proposed \cite{Barnich:2009se, Barnich:2010eb, Campiglia:2014yka, Campiglia:2015yka}.
When the dimension of spacetime is bigger than four, one can still identify boundary conditions allowing for BMS symmetries or their extensions \cite{Kapec:2015vwa, Aggarwal:2018ilg, Colferai:2020rte, Campoleoni:2020ejn, Capone:2023roc}, but these are no longer tied to radiation. Stronger boundary conditions accommodating gravitational radiation without BMS symmetries also exist \cite{Hollands:2003ie, Tanabe:2011es, Hollands:2016oma}. On the other hand, more recently it has been argued that the relations between asymptotic symmetries, memory effects and soft theorems first identified in four dimensions (see \cite{Strominger:2017zoo} for a review) persist when the dimension of spacetime is bigger than four, although in modified forms \cite{Kapec:2015vwa, Mao:2017wvx, Pate:2017fgt}.

This example shows that BMS symmetries may play a useful organising role for various infrared effects in gravity even in setups in which their link with radiation is less direct than in four-dimensional asymptotically flat spacetimes. It is therefore natural to look for boundary conditions supporting infinite-dimensional asymptotic symmetries also in contexts that do not admit a Minkowski background. This has been done, for instance, for asymptotically (anti-)de~Sitter spacetimes \cite{Anninos:2010zf, Compere:2019bua, Poole:2025cmv}.
In cosmology, there exists a class of backgrounds that are even closer to Minkowski spacetime from the viewpoint of their asymptotic structure: spatially flat Friedmann--Lema\^itre--Robertson--Walker (FLRW) spacetimes in decelerated expansion admit a future null infinity and are conformally related to Minkowski spacetime, with the scale factor playing the role of conformal factor \cite{Kehagias:2016zry}.
Building on these features, they have been used to define asymptotically FLRW spacetimes admitting a one-parameter family of BMS-like symmetries \cite{Bonga:2020fhx} (see also \cite{Kehagias:2016zry} for earlier work), in which supertranslations carry a conformal weight that depends on the parameter $w$ in the equation of state $p = w \rho$ of the background matter. 
The characterisation of these spacetimes was also developed independently in an analogue of the Bondi gauge of asymptotically flat spacetimes \cite{Enriquez-Rojo:2020miw}. The latter framework was then used to identify extensions of the BMS-like symmetries and to propose surface charges generating them \cite{Enriquez-Rojo:2021blc, Enriquez-Rojo:2022onp, EnriquezRojo:2022swn}.
It has also been extended to cosmological toy models in three spacetime dimensions \cite{Campoleoni:2026abr}. These works parallel earlier studies of asymptotically (anti-)de~Sitter spacetimes in the Bondi gauge \cite{Barnich:2012aw, Poole:2018koa, Compere:2019bua}.

In previous works on four-dimensional asymptotically FLRW spacetimes, however, the focus has been on identifying boundary conditions allowing for supertranslations, without developing a complete analysis of the space of solutions of Einstein's equations.\footnote{The question of how to describe gravitational radiation in asymptotically FLRW spacetimes was nonetheless raised in the early days of the study of asymptotically flat spacetimes; see the discussion following Bergmann's presentation in \cite{Infeld:1964vmz} and its account in \cite{Ashtekar:2013dza}.} In particular, the analyses of the asymptotic solution space have relied on an expansion of the components of a suitably rescaled metric and energy-momentum tensor in powers of a radial coordinate $r$, in analogy with asymptotically flat spacetimes, where such an expansion captures all physically relevant data (modulo $\ln r$ terms \cite{osti_5768010, Chrusciel:1993hx, Valiente-Kroon:2002xys, Friedrich:2017cjg, Geiller:2024ryw}). 
Here we show instead that, for generic values of $w$, capturing both gravitational radiation reaching null infinity and the analogues of the Bondi mass and angular-momentum aspects requires supplementing the expansion in powers of $r$ with an expansion in powers of the scale factor, as anticipated by the three-dimensional analysis of \cite{Campoleoni:2026abr}. For special values of $w$, which include matter- and radiation-dominated cosmologies in four dimensions, the two expansions overlap, but the presence of the scale factor shifts the physical data to subleading orders in the radial expansion. This is reminiscent of what happens in asymptotically flat spacetimes of dimension $D > 4$, where BMS symmetries require fall-offs of relative order $r^{-1}$ with respect to the Minkowski background in retarded Bondi coordinates, while radiation and the Bondi aspects appear at relative orders $r^{\frac{2-D}{2}}$ and $r^{3-D}$, respectively. In our cosmological setup, BMS-like symmetries require the same fall-offs with respect to the FLRW background, while radiation and the Bondi aspects appear at relative orders $(ra)^{\frac{2-D}{2}}$ and $r\,(ra)^{2-D}$, where $a$ denotes the scale/conformal factor. In four dimensions, all these orders coincide in asymptotically flat spacetimes, while they are already separated by powers of the scale factor in asymptotically FLRW spacetimes.

We derive these features by analysing Einstein's equations in a gauge and with an integration scheme analogous to those of the Bondi--Sachs formalism for asymptotically flat spacetimes \cite{Bondi:1962px, Sachs:1962wk, Madler:2016xju}. In full analogy with this approach, we identify the radiative data with the coefficient in the radial expansion of the angular metric whose retarded-time derivative is left unconstrained by Einstein's equations. The mass and angular-momentum aspects are instead identified with integration functions of the so-called hypersurface equations, which fix the radial dependence of the remaining metric functions on each hypersurface of constant retarded time $u$. We further support the identification of the Bondi-like aspects by showing that these integration functions appear precisely at the order in the radial expansion that gives a finite contribution to the asymptotic charges associated with BMS-like symmetries, once these are computed ab initio, following, e.g., \cite{Lee:1990nz, Wald:1993nt, Iyer:1994ys, Wald:1999wa, Barnich:2001jy, Barnich:2011mi}.

The presence of a non-vanishing background energy-momentum tensor at null infinity, however, brings about several subtleties. As in \cite{Enriquez-Rojo:2020miw, Enriquez-Rojo:2021blc, Enriquez-Rojo:2022onp}, we mostly work with a generic energy-momentum tensor subject to prescribed fall-offs at null infinity, without specifying an equation of state or constitutive relations for the matter fluctuations. Unlike in these works, however, we implement its conservation law fully and explicitly from the start, rather than deriving its first implications by imposing all the Einstein equations at the leading orders in a radial expansion, as in \cite{Enriquez-Rojo:2022onp}. Our approach makes manifest the distinction between the components of the energy-momentum tensor that can be specified freely and those that are fixed by the conservation law. Since this condition also involves the metric, different combinations of the components of the energy-momentum tensor and of the metric functions can be taken as independent data on a hypersurface of constant $u$. We choose the combination that makes the mass aspect an integration function of the hypersurface equations, and we comment on how other options would affect our integration scheme.

Even with this choice, the conservation of the energy-momentum tensor induces matter fluctuations proportional to the mass aspect at the same relative order near null infinity. This is in sharp contrast with the asymptotically flat case, where the Bondi aspects generated by an isolated source are encoded asymptotically solely in the metric. In a cosmological context, on the other hand, related observations were recently made in \cite{Compere:2026xoe, Compere:2026xwy}, where a linearised analysis has shown that perturbations of the energy-momentum tensor cannot be compactly supported, because the gravitational field of a source also perturbs the cosmic fluid outside it. It would be interesting to compare the two approaches more closely and, more generally, to contrast our findings with the extensive literature on cosmological perturbation theory (see, e.g., \cite{Kodama:1984ziu, Mukhanov:1990me, Malik:2008im} for reviews).

Working with a generic energy-momentum tensor suffices to isolate several features that do not depend on the matter model, like those that we discussed above. The price to pay is that such an energy-momentum tensor has no dynamics of its own: its free components are arbitrary functions of the coordinates.
While we defer a systematic analysis of specific matter models to future work, we take a first step towards more realistic models by discussing perfect-fluid perturbations and examining the impact of an equation of state on them. We also review the relatively simple yet illuminating example of a minimally coupled massless scalar field in three spacetime dimensions treated in \cite{Campoleoni:2026abr}, emphasising the lessons it brings to our general analysis. 
Since we explore applications in both three and four spacetime dimensions, we set up the integration scheme for Einstein's equations directly in arbitrary spacetime dimension, so as to treat both cases at once. For simplicity, the asymptotic charges and their flux-balance laws are instead computed only in three and four spacetime dimensions and in a non-radiative setup. In this context, we even distinguish the fluctuations that are induced by asymptotic symmetries (the soft modes in the language of, e.g., \cite{Donnay:2021wrk}) from those that cannot be switched on by these transformations (the hard modes). 

The paper is organised as follows. In Section~\ref{sec:FLRW} we recall the key features of spatially flat decelerating FLRW backgrounds, we characterise the admissible metric and matter fluctuations, and we compute the residual diffeomorphisms preserving this class of configurations, thus generalising the BMS-like symmetries of \cite{Bonga:2020fhx} to any spacetime dimension. In Section~\ref{sec:Bondi_hierarchy} we set up our integration scheme for Einstein's equations, again in arbitrary dimension, and we identify where gravitational radiation and the Bondi-like aspects appear within the asymptotic data. Along the way, we analyse the consequences of the conservation of the energy-momentum tensor. In Section~\ref{sec:solution_space} we restrict to the sector without gravitational radiation and work out the solution space in three and four spacetime dimensions, up to the orders at which the Bondi-like aspects appear, and we display their flux-balance laws. We also discuss how the residual symmetries act on the asymptotic data, thus separating soft and hard modes, and we detail the examples of a massless scalar and of a perfect fluid in three dimensions.
In Section~\ref{sec:charges} we study the asymptotic charges associated with the residual symmetries in three and four dimensions. Since we do not specify the matter Lagrangian, we compute explicitly only the contribution of the Einstein--Hilbert action to the charges, whose finite part is entirely determined by the Bondi-like aspects. Still, we show that, when evaluated on residual symmetries, the matter contribution to the charge algebra splits into a universal term and a model-dependent cocycle. We then prove that, with a modified bracket retaining only the former, the charges represent the algebra of residual symmetries, thus supporting their interpretation as genuine asymptotic symmetries. This bracket also encodes the flux driving the retarded-time evolution of the charges and, for a massless scalar field, captures the whole matter contribution. Section~\ref{sec:outlook} presents further research directions opened by our findings, while technical details are collected in a number of appendices.

%%%%%%%%%%%%%%%%%%%%%%%%%%%%%%%%%%%%%%%%%%%%%%%%%%%%%%%%%%%%%%%%%%%%
%%%%%%%%%%%%%%%%%%%%%%%%%%%%%%%%%%%%%%%%%%%%%%%%%%%%%%%%%%%%%%%%%%%%

\section{Background, fall-offs and residual symmetries} \label{sec:FLRW}

In this section, we first recall the key features of the spatially flat, decelerating FLRW solutions that play the role of cosmological backgrounds in our setup. We then specify the gauge-fixing conditions on the metric and the fall-off conditions at null infinity that we use to characterise the admissible fluctuations. As in \cite{Kehagias:2016zry, Bonga:2020fhx, Enriquez-Rojo:2020miw, Enriquez-Rojo:2021blc, Enriquez-Rojo:2022onp, EnriquezRojo:2022swn, Campoleoni:2026abr}, these fall-offs are chosen so as to accommodate a prescribed set of asymptotic symmetries; to clarify this point, we also determine the residual diffeomorphisms that preserve our boundary conditions at infinity. We keep the spacetime dimension $D > 2$ as a free parameter throughout. 

%%%%%%%%%%%%%%%%%%%%%%%%%%%%%%%%%%%%%%%%%%%%%%%%%%%%%%%%%%%%%%%%%%%
\subsection{Spatially flat FLRW spacetimes}

A homogeneous and isotropic spacetime with flat spatial slices can be described by the metric
\be \label{FLRW_cosmic-time}
\de s^2 = - \de t^2 + a^2(t)\, \delta_{ij}\, \de X^i \de X^j \, ,
\ee
with $i,j \in \{1,\ldots, D-1\}$.
Requiring the energy-momentum tensor to share the symmetries of this metric forces it to take the perfect-fluid form
\be \label{Tmunu_fluid}
T_{\mu\nu} = (\rho+p)\, u_\mu u_\nu + p\,g_{\mu\nu} \, ,
\ee
where $g_{\mu\nu}$ is the spacetime metric and $u^\mu$ is the velocity field of the fluid, normalised as $u^\mu u_\mu = -1$. In the coordinates \eqref{FLRW_cosmic-time}, $\mathbf{u} = \partial_t$.
The Friedmann and continuity equations read
\begin{subequations}
\begin{align}
& \left(\frac{\dot{a}}{a}\right)^2 = \frac{16\pi G}{(D-1)(D-2)}\, \rho \, , \\[5pt]
& a\,\dot{\rho} + (D-1) (\rho + p)\, \dot{a} = 0 \, ,
\end{align}
\end{subequations}
where a dot denotes a derivative with respect to $t$.
Imposing the equation of state
\be \label{eq_state}
p = w \rho
\ee
with $w$ constant and setting the origin of time at the singularity, these equations integrate to
\be \label{solution_Friedmann}
\rho = \rho_0\, a^{-(D-1)(1+w)} \, , \qquad
a(t) = a_0\, t^{\frac{2}{(D-1)(1+w)}}
\ee
for any $w \neq -1$. The case $w = -1$ corresponds to de Sitter space and requires a separate treatment, while the case of Minkowski space is recovered formally in the limit $w \to \infty$.
Once the coordinates are fixed, $a_0$ is determined in terms of $\rho_0$ by the Friedmann equation, but its value can be modified by rescaling the spatial coordinates. We shall use this freedom in the following.

From now on we restrict the analysis to matter satisfying the null energy condition, $\rho + p \geq 0$, and we exclude the de Sitter case, so that $w > -1$. The exponent in \eqref{solution_Friedmann} is then positive, and we focus on expanding cosmologies ($\dot{a} > 0$) by taking the time coordinate to be positive, $t > 0$. One can also introduce the deceleration parameter, which for the solution \eqref{solution_Friedmann} reads
\be
q := - \frac{a \ddot{a}}{\dot{a}^2} = \frac{(D-1)(1+w)}{2} - 1 = \frac{(D-3)+(D-1)w}{2} 
\quad \Rightarrow \quad
a(t) = a_0\, t^{\frac{1}{1+q}} \, .
\ee
Positive values of $q$, corresponding to $w > - \frac{D-3}{D-1}$, identify solutions with a decelerated expansion.
Introducing the conformal time via $\de \tau = \de t / a(t)$, the metric is manifestly conformally flat:
\be \label{FLRW_conformal}
\de s^2 = a^2(\tau) \left( - \de \tau^2 + \delta_{ij}\, \de X^i \de X^j \right) .
\ee
In analogy with our convention for the cosmic time $t$, we fix the integration constant in the definition of $\tau$ so that the latter is a pure power of $t$:
\be
\tau = \frac{1+q}{q\, a_0}\; t^{\frac{q}{1+q}} \quad \textrm{for} \ q \neq 0 \, .
\ee
For decelerating solutions ($q > 0$) the exponent $\frac{q}{1+q}$ is positive: the singularity sits at $\tau = 0$, while $\tau \to +\infty$ as $t \to \infty$.
For accelerating solutions ($-1 < q < 0$) both the exponent and the prefactor are instead negative: the singularity is pushed to $\tau \to -\infty$, while the infinite future $t \to \infty$ is reached at a finite value of the conformal time, $\tau \to 0^-$.
Hence $\tau > 0$ for decelerating solutions and~$\tau < 0$ for accelerating ones.

The Minkowski metric within parentheses in \eqref{FLRW_conformal} can be parametrised in retarded Bondi coordinates by introducing polar coordinates on each spatial slice as well as the retarded conformal time
\be
u = \tau - r \, , \quad \textrm{with}\ r^2 = \delta_{ij} X^i X^j \, .
\ee
The background metric \eqref{FLRW_conformal} can therefore be rewritten as
\be \label{FLRW_Bondi}
\de s^2 = a^2(u,r) \left( - \de u^2 - 2\, \de u\, \de r + r^2 q_{AB}\, \de x^A \de x^B \right) ,
\ee
where $x^A$ and $q_{AB}$ denote, respectively, the angular coordinates and the round metric on the $(D-2)$-dimensional celestial sphere, so that $A,B \in \{1,\ldots, D-2\}$. Moreover,
\be
a(u,r) = |u+r|^k \, , \qquad k := \frac{1}{q} = \frac{2}{(D-3)+(D-1)w} \, .
\ee
In defining the conformal factor, we have appropriately rescaled the coordinates so as to absorb the integration constant (this convenient choice corresponds to setting $a_0 = |k+1|^\frac{k}{k+1}$ in \eqref{solution_Friedmann}). For~$q \neq 0$, the null energy condition $w > -1$ is equivalent to $k > 0$ for the decelerating case or to~$k < -1$ for the accelerating case. In both cases $r > 0$, and the coordinates have to satisfy~$u+r > 0$ when $k > 0$ and $u+r < 0$ when $k < -1$ (consistently with the ranges of $\tau$ discussed above). Imposing~$8\pi G = 1$, in these coordinates the non-vanishing components of the energy-momentum tensor are
\begin{subequations} \label{FLRW_T}
\begin{align}
\bar{T}_{uu} & = \bar{T}_{ur} = \frac{(D-1)(D-2)k^2}{2(u+r)^2} \, , \\[5pt]
\bar{T}_{rr} & = \frac{(D-2)k(k+1)}{(u+r)^2} \, , \\[5pt]
\bar{T}_{AB} & = \frac{(D-2)k[2-(D-3)k]\,r^2}{2(u+r)^2}\, q_{AB} \, .
\end{align}
\end{subequations}

\begin{figure}[ht!]
\centering
\includegraphics[width=7cm]{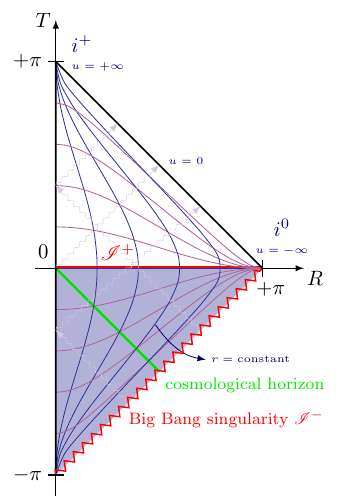}\q\includegraphics[width=7cm]{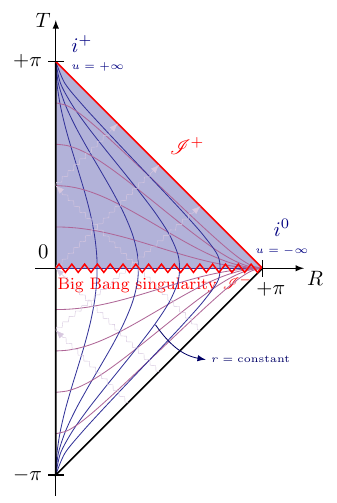}
\caption{Penrose diagrams of spatially flat accelerating (left) and decelerating (right) FLRW spacetimes, in shaded purple. Adapted from \cite{neutelings2024}.}
\label{Penrose_diagram}
\end{figure}

In the following we shall actually focus only on expanding decelerating solutions, that is on the case $k > 0$ or, equivalently, $w > -\frac{D-3}{D-1}$. We make this choice because this is the only case in which expanding solutions admit a future null infinity (aside from the special case $q = 0$ that is not captured by the previous formulae).\footnote{When $q = 0$, i.e.\ $w = -\frac{D-3}{D-1}$, one has $a(t) = a_0\, t$, the conformal time ranges over the whole real line and $a(\tau) = e^{\tau}$ (with $a_0 = 1$). The corresponding conformal diagram is the full diamond $-\pi < T < \pi$, $0 < R < \pi - |T|$: the spacetime still admits a null $\scri^+$, while the Big Bang singularity lies on the past null boundary. We shall not consider this case in the following, since the exponential growth of the conformal factor at large $r$ requires a different treatment of the asymptotic analysis.} This can be seen by constructing the conformal diagrams of accelerating and decelerating spacetimes presented in Figure~\ref{Penrose_diagram} (the corresponding structures for contracting solutions follow by time reversal).
In any spacetime dimension, their construction follows the same lines as in four dimensions \cite{Kehagias:2016zry, Harada:2018ikn}: one introduces the compact coordinates $(T,R)$, related to the conformal time $\tau$ and to the radial coordinate $r$ by
\be
\tau - r = \tan\frac{T-R}{2} \, , \qquad
\tau + r = \tan\frac{T+R}{2} \, ,
\ee
which put the metric \eqref{FLRW_conformal} in the form\footnote{Note that the prefactor in \eqref{conformal_metric} diverges at $\scri^+$ as $\left(\cos\frac{T+R}{2}\right)^{-2(k+1)}$: the conformal factor vanishing at $\scri^+$ in the Penrose construction therefore has vanishing gradient there when $k > 0$. While this does not affect the causal structure discussed here, the standard definition of conformal completion has to be adapted; see \cite{Bonga:2020fhx} for details.}
\be \label{conformal_metric}
\de s^2 = \frac{|\sin T|^{2k}}{\left( 2 \cos \frac{T+R}{2} \cos \frac{T-R}{2} \right)^{2(k+1)}} \left( - \de T^2 + \de R^2 + \sin^2\! R\, q_{AB}\, \de x^A \de x^B \right) .
\ee
The compact coordinates take values in the ranges
\begin{align*}
- \pi < T < 0 \ & \textrm{and} \ 0 < R < \pi + T \ \textrm{when} \ k < -1 \, , \\
0 < T < \pi \ & \textrm{and} \ 0 < R < \pi - T \ \textrm{when} \ k > 0 \, ,
\end{align*}
so that only the decelerating case ($k > 0$) admits a null future boundary $\scri^+$ (at $R = \pi - T$), while in the accelerating case ($k < -1$) the future boundary, located at $T = 0$, is spacelike.

%%%%%%%%%%%%%%%%%%%%%%%%%%%%%%%%%%%%%%%%%%%%%%%%%%%%%%%%%%%%%%%%%%%
\subsection{Bondi gauge and fall-offs}

As is manifest in eqs.~\eqref{FLRW_conformal} and \eqref{FLRW_Bondi}, the cosmological backgrounds introduced above are conformally related to Minkowski spacetime. This suggests describing their admissible fluctuations in a gauge analogous to those used for asymptotically flat spacetimes \cite{Bondi:1962px, Sachs:1962wk, Madler:2016xju}. Following the characterisation of asymptotically FLRW spacetimes in \cite{Kehagias:2016zry, Bonga:2020fhx, Enriquez-Rojo:2020miw, Enriquez-Rojo:2021blc, Enriquez-Rojo:2022onp, EnriquezRojo:2022swn, Campoleoni:2026abr}, we consider fluctuations around a decelerating background and impose the gauge-fixing conditions
\begin{equation}\label{Bondi gauge}
g_{rr}=0 \,,
\quad g_{rA}=0 \,,
\quad \det g_{AB}=(ar)^{2(D-2)}\,\det q_{AB} \,, \quad
\text{with} \ a=(u+r)^k,
\quad k>0 \,.
\end{equation}
Here $q_{AB}$ is the unit round metric on the $(D-2)$-dimensional celestial sphere introduced in \eqref{FLRW_Bondi}, and we restrict the coordinates to the region $u+r>0$ on which the FLRW background is defined. The rescaled metric $a^{-2}g_{\mu\nu}$ therefore satisfies the usual Bondi--Sachs gauge conditions. In particular, $r$ is its areal radius, historically referred to as the luminosity distance in the Bondi construction~\cite{Bondi:1962px}. The areal radius of the physical metric is instead $\mathsf{R}=ar$: a cut at fixed $(u,r)$ has volume $\mathsf{R}^{D-2}\Omega_{D-2}$, where $\Omega_{D-2}$ denotes the volume of the unit sphere with metric $q_{AB}$.

We now wish to identify fall-offs admitting a suitable generalisation of the BMS residual symmetries of asymptotically flat spacetimes. To this end, we first classify the linearised diffeomorphisms around the FLRW background that preserve the gauge conditions \eqref{Bondi gauge}, and then select fall-offs admitting an analogue of supertranslations. In the next subsection, we verify that the same fall-offs admit a symmetry generated by an arbitrary function on the celestial sphere also in the full non-linear theory.

Denoting the background metric \eqref{FLRW_Bondi} by $\bar g_{\mu\nu}$ and the Lie derivative by $\mathscr{L}$, the linearised diffeomorphisms preserving the gauge-fixing conditions \eqref{Bondi gauge}, i.e., satisfying
\be
\mathscr L_\xi\bar g_{rr}=0 \,,
\qquad \mathscr L_\xi\bar g_{rA}=0 \,,
\qquad \bar g^{AB}\mathscr L_\xi\bar g_{AB}=0 \, ,
\ee
are generated by
\begin{subequations}\label{linear residual vectors}
\begin{align}
\xi^u &= f \,, \\[3pt]
\xi^A &= Y^A-\frac1r\,\cD^A f \,, \\
\xi^r &= -\frac{1}{(D-2)(1+r\alpha)}
\left[
r\,\cD_AY^A
- \Delta f
+ (D-2)\, r\alpha f
\right] ,
\end{align}
\end{subequations}
where $f$ and $Y^A$ are arbitrary functions of retarded time and the angular coordinates, $\cD_A$ is the Levi-Civita covariant derivative of $q_{AB}$, angular indices are raised and lowered with $q_{AB}$, and~$\Delta=\cD_A \cD^A$. We have also introduced
\be \label{alpha}
\alpha:=a^{-1}\partial_ra
=\partial_r\ln a
=\partial_u\ln a
=\frac{k}{u+r} \,.
\ee

The variations of the remaining metric components with at least one $u$ index have the large-$r$ behaviour
\begin{subequations}\label{dg_lin_D}
\begin{align}
a^{-2}\mathscr L_\xi\bar g_{uA}
&=r^2\partial_uY_A
-r\left(
\cD_A\partial_uf
-\frac{1}{(1+k)(D-2)}\,\cD_A\cD_BY^B
\right)
+\cO(1) \,, \label{dg_uA_lin} \\[5pt]
a^{-2}\mathscr L_\xi\bar g_{ur}
&=-\partial_uf
+\frac{1+2k}{(1+k)(D-2)}\,\cD_AY^A
+\cO(r^{-1}) \,, \label{dg_ur_lin} \\[5pt]
a^{-2}\mathscr L_\xi\bar g_{uu}
&=\frac{2\,r}{(1+k)(D-2)}\,\partial_u\cD_AY^A
+\cO(1) \,, \label{dg_uu_lin}
\end{align}
\end{subequations}
while the angular variation is given exactly by
\begin{equation}\label{dg_AB_lin}
\begin{split}
a^{-2}\mathscr L_\xi\bar g_{AB}
={}&r^2\left(
\mathscr L_Yq_{AB}
-\frac{2}{D-2}\,q_{AB}\cD_CY^C
\right) - 2\,r\left(
\cD_A\cD_Bf
-\frac{1}{D-2}\,q_{AB}\Delta f
\right),
\end{split}
\end{equation}
where both angular tensors on the right-hand side are trace-free, as required by the linearised determinant condition.
These variations motivate the fall-offs
\begin{equation}\label{fall-offs}
a^{-2}g_{uu}=\cO(1),
\qquad a^{-2}g_{ur}=-1+\cO(r^{-1}),
\qquad a^{-2}g_{uA}=\cO(r),
\end{equation}
that remove any arbitrary dependence on $u$ while preserving two arbitrary functions of the angular coordinates:
\begin{equation}\label{linear residual parameters}
Y^A=Y^A(\mathbf{x}),
\qquad
f=T(\mathbf{x})+\frac{(1+2k)u}{(1+k)(D-2)}\,\cD_AY^A.
\end{equation}
At this stage, $T$ and $Y^A$ are still an arbitrary scalar function and an arbitrary vector field on the celestial sphere. Note already that for $k>0$ the different coefficients multiplying $\cD_AY^A$ in the $\cO(r)$ term of \eqref{dg_uA_lin} and the $\cO(1)$ term of \eqref{dg_ur_lin} require a weaker bound on $g_{uA}$ than in the usual four-dimensional asymptotically flat setting if angular generators with non-constant divergence are to be retained. As we shall see when discussing \eqref{boost obstruction} below, imposing the standard fall-off $a^{-2} g_{uA} = \cO(1)$ would retain only asymptotic rotations and set the boosts to zero. Supertranslations are unaffected by this choice.

We stress that asking for residual supertranslations does not uniquely determine these boundary conditions. At the linearised level, arbitrary supertranslations also survive by imposing the alternative fall-offs
\begin{equation}\label{fall-offs_extra}
a^{-2}g_{uu} = \cO(1) \,,
\qquad a^{-2}g_{ur}=\cO(1) \,,
\qquad a^{-2}g_{uA}=\cO(1) \,.
\end{equation}
In \eqref{fall-offs}, we have additionally chosen the usual Bondi--Sachs asymptotic normalisation, by imposing that fluctuations in $g_{ur}$ be subleading with respect to the background, as in \cite{Kehagias:2016zry, Bonga:2020fhx, Enriquez-Rojo:2020miw, Enriquez-Rojo:2021blc, Enriquez-Rojo:2022onp, EnriquezRojo:2022swn, Campoleoni:2026abr}. In the following, we focus on the fall-offs \eqref{fall-offs} and we defer an analysis of this alternative to future work.
For related relaxations of the asymptotic normalisation of
$g_{ur}$ in Bondi-like gauges in three and four spacetime
dimensions, we refer to
\cite{Compere:2019bua, Geiller:2021vpg, Geiller:2022vto, Campoleoni:2022wmf, Campoleoni:2023fug, Delfante:2025lxn, Hartong:2025jpp, DArcy:2026hgl, Delfante:2026ads, Hartong:2026rbr, Delfante:2026qxe}.

Equation~\eqref{dg_AB_lin} then shows that, for $D>3$, allowing the leading angular metric at order $a^2r^2$ to fluctuate while still preserving the determinant condition \eqref{Bondi gauge} would admit arbitrary angular vector fields $Y^A$. These would provide a cosmological analogue of the generalised superrotations introduced for asymptotically flat spacetimes by Campiglia and Laddha \cite{Campiglia:2014yka, Campiglia:2015yka}, and subsequently studied in the cosmological setting in \cite{Enriquez-Rojo:2021blc, Enriquez-Rojo:2022onp, EnriquezRojo:2022swn, Campoleoni:2026abr}. Here, we instead fix the leading term of the rescaled angular metric to be the unit round sphere by imposing the fall-offs
\begin{equation}\label{angular fall-off}
a^{-2}g_{AB}=r^2q_{AB}+\cO(r) \,,
\qquad\text{for}\ D>3 \, .
\end{equation} 
Eliminating the $\cO(r^2)$ variation in \eqref{dg_AB_lin} requires
\be\label{Y Conf Kill general}
\mathscr L_Yq_{AB}
-\frac{2}{D-2}\,q_{AB}\cD_CY^C=0 \,,
\ee
while the function $T(\mathbf{x})$ remains arbitrary and generates supertranslations. 
The globally smooth solutions of \eqref{Y Conf Kill general} generate the Lorentz algebra $\mathfrak{so}(1,D-1)$.\footnote{In $D=4$, local solutions of \eqref{Y Conf Kill general} also yield holomorphic and anti-holomorphic superrotations, as in \cite{Barnich:2009se,Barnich:2010eb}.}

These angular transformations preserve the fall-offs \eqref{fall-offs} and \eqref{angular fall-off}, but in general they are not exact isometries of the FLRW background. For example, substituting \eqref{linear residual parameters} into \eqref{dg_uA_lin} gives
\be\label{boost obstruction}
a^{-2}\mathscr L_\xi\bar g_{uA}
=-\frac{2k\,r}{(1+k)(D-2)}\,\cD_A\cD_BY^B
+\cO(1) \,.
\ee
For $k>0$, an exact Killing vector must therefore have constant $\cD_AY^A$. For globally smooth $Y^A$, the integral of this divergence over the sphere vanishes, so the constant must be zero. The angular vector $Y^A$ therefore satisfies the stronger condition $\mathscr L_Yq_{AB}=0$ and generates only spatial rotations; the boost generators are therefore excluded from the isometries of the background, differently from the case of Minkowski space corresponding to $k = 0$.

When $D=3$, both trace-free angular tensors in \eqref{dg_AB_lin} vanish identically. Moreover, the determinant condition in \eqref{Bondi gauge} fixes
\begin{equation}\label{angular fall-off 3D}
g_{\phi\phi}= a^2r^2, \qquad \text{for}\ D = 3 \, .
\end{equation}
The angular variation \eqref{dg_AB_lin} therefore imposes no restriction on $T(\phi)$ or $Y(\phi)$, which remain arbitrary smooth periodic functions. The gauge-fixing conditions \eqref{Bondi gauge} and the fall-offs \eqref{fall-offs} therefore admit both supertranslations and superrotations when $D=3$ \cite{Campoleoni:2026abr}. Exact Killing isometries of the background still require $Y$ to be constant, by the argument following \eqref{boost obstruction}.

For $D>3$, imposing a stronger angular fall-off that also excludes $\cO(r)$ terms in $a^{-2}g_{AB}$ would additionally require
\be\label{translation angular condition}
\cD_A\cD_Bf
-\frac{1}{D-2}\,q_{AB}\Delta f=0 \,.
\ee
For globally smooth conformal Killing vectors $Y^A$, their divergences already satisfy this trace-free differential equation, so \eqref{translation angular condition} restricts $T$ to the $\ell = 0$ and $\ell = 1$ spherical harmonics.
In the absence of the conformal factor, the constant mode would generate a Minkowski time translation. For $k>0$, however, transformations with $Y^A=0$ and $\partial_u f = 0$ give
\be\label{time translation obstruction}
a^{-2}\mathscr L_\xi\bar g_{ur}
=-\frac{2k}{(1+k)(D-2)r}
\bigl(\Delta+D-2\bigr)T
+\cO(r^{-2}) \,.
\ee
This variation is compatible with \eqref{fall-offs}, so constant supertranslations remain asymptotic symmetries. Exact invariance of the background instead requires $(\Delta+D-2)T=0$, eliminating the constant mode and retaining only spatial translations. Both obstructions \eqref{boost obstruction} and \eqref{time translation obstruction} disappear in the Minkowski case with $k = 0$.

Finally, acting with the linearised diffeomorphisms preserving \eqref{Bondi gauge}, \eqref{fall-offs} and \eqref{angular fall-off} (or \eqref{angular fall-off 3D} when $D=3$) on the background energy-momentum tensor \eqref{FLRW_T} gives the fall-offs
\begin{subequations}\label{stress tensor fall-offs}
\begin{align}
T_{uu}&=\cO(r^{-2}) \,,
& T_{ur}&=\cO(r^{-2}) \,,
& T_{uA}&=\cO(r^{-1}) \,,\\[5pt]
T_{rr}&=\frac{(D-2)k(k+1)}{(u+r)^2}+\cO(r^{-3}) \,,
& T_{rA}&=\cO(r^{-1}) \,,
& T_{AB}&=\cO(1) \,.
\end{align}
\end{subequations}
The leading term of $T_{rr}$ is unchanged by these transformations, $\mathscr L_\xi\bar T_{rr}=\cO(r^{-3})$, while for the other non-vanishing components of $\bar{T}_{\mu\nu}$ the residual symmetries bring a contribution of the same order as the background. These fall-offs are compatible with the four-dimensional bounds of \cite{Enriquez-Rojo:2022onp}.

%%%%%%%%%%%%%%%%%%%%%%%%%%%%%%%%%%%%%%%%%%%%%%%%%%%%%%%%%%%%%%%%%%%
\subsection{Residual symmetries}\label{subsec:residual-symmetries}

We now verify that the freedom in the residual symmetries identified by the previous linearised analysis survives for the full metric. Choosing the sign of $g_{ur}$ as in the FLRW background, the metrics satisfying the gauge-fixing conditions \eqref{Bondi gauge} can be cast in the form
\begin{equation}\label{gmunu}
\de s^2=a^2\left[
\frac Vr\,e^{2\beta}\,\de u^2
-2e^{2\beta}\,\de u\,\de r
+r^2\gamma_{AB}
\bigl(\de x^A-U^A\de u\bigr)
\bigl(\de x^B-U^B\de u\bigr)
\right],
\end{equation}
where $\det\gamma=\det q$, and $V$, $\beta$, $U^A$ and $\gamma_{AB}$ depend on $(u,r,\mathbf{x})$. For the reader's convenience, we also recall that
\be \label{a}
a=(u+r)^k \,,
\qquad u+r > 0 \, ,
\qquad k>0 \,.
\ee
The background \eqref{FLRW_Bondi} is recovered for $V=-r$, $\beta=0=U^A$ and $\gamma_{AB}=q_{AB}$. When $D>3$, the fall-offs \eqref{fall-offs} and \eqref{angular fall-off} are equivalent to the $D$-independent conditions
\be\label{fall-offs_2}
V = \cO(r) \,, \qquad
\beta = \cO(r^{-1}) \,, \qquad
U^A = \cO(r^{-1}) \,, \qquad
\gamma_{AB} = q_{AB}+\cO(r^{-1}) \,.
\ee
When $D=3$, the determinant condition instead fixes $\gamma_{\phi\phi}=q_{\phi\phi}=1$ exactly, while the fall-offs on $V$, $\beta$ and $U^\phi$ remain the same. In the following we also assume that $F = \cO(r^\alpha)$ implies $\partial_r F = \cO(r^{\alpha-1})$ for any function of the coordinates $(u,r,\mathbf{x})$, while $\partial_u$ and angular derivatives preserve the radial order. 

Since the angular determinant is a prescribed coordinate function, preservation of the gauge conditions requires
\begin{equation}
\mathscr L_\xi g_{rr}=0 \,,
\qquad \mathscr L_\xi g_{rA}=0 \,,
\qquad g^{AB}\mathscr L_\xi g_{AB}=0 \,.
\end{equation}
The general solution is
\begin{subequations}\label{residual gauge diffeo}
\begin{align}
\xi^u&=f(u,\mathbf{x}) \,, \label{xi^u}\\[2pt]
\xi^A&=Y^A(u,\mathbf{x})
-\cD_Bf\int_r^\infty
\frac{\de\tilde r}{\tilde r^2}
e^{2\beta(u,\tilde r,\mathbf{x})}\gamma^{AB}(u,\tilde r,\mathbf{x}) \,,\label{xi^A}\\
\xi^r&=-\frac{r}{(D-2)(1+r\alpha)}
\left[
\cD_A\xi^A-U^A\cD_Af+(D-2)\alpha f
\right] . \label{xi^r}
\end{align}
\end{subequations}
Here $\cD_A$ is the Levi-Civita covariant derivative of the round metric $q_{AB}$ as in \eqref{linear residual vectors}, and \mbox{$\alpha=\partial_r\ln a$} as defined in \eqref{alpha}. The upper integration limit in \eqref{xi^A} defines $Y^A$ as the angular component at infinity, and the integral converges under the conditions \eqref{fall-offs_2}. Setting $\beta=0$, $U^A=0$ and $\gamma_{AB}=q_{AB}$ reproduces \eqref{linear residual vectors}.

Preserving the fall-offs \eqref{fall-offs_2} then imposes
\begin{equation}\label{residual_parameters}
Y^A=Y^A(\mathbf{x}) \,,
\qquad
f=T(\mathbf{x})+\frac{(1+2k)u}{(1+k)(D-2)}\,\cD_AY^A 
\end{equation}
as in \eqref{linear residual parameters}.
For $D>3$, preservation of the leading round angular metric additionally requires the conformal Killing equation \eqref{Y Conf Kill general}. The non-linear analysis thus leads to the same conditions on $f$ and $Y^A$ as its linearised precursor, and the arbitrary function $T(\mathbf{x})$ survives.

These transformations also preserve the energy-momentum tensor fall-offs \eqref{stress tensor fall-offs}. Indeed, for a general symmetric tensor obeying those bounds, its variation $\delta_\xi T_{\mu\nu}=\mathscr L_{\xi[g]}T_{\mu\nu}$ satisfies
\be\label{stress tensor variation fall-offs}
\delta_\xi T_{uu} = \delta_\xi T_{ur}=\cO(r^{-2})\,, \ \
\delta_\xi T_{uA} = \delta_\xi T_{rA}=\cO(r^{-1})\,, \ \
\delta_\xi T_{AB} =\cO(1)\,, \ \
\delta_\xi T_{rr}=\cO(r^{-3})\,.
\ee
Thus all fall-offs are stable under the full field-dependent residual transformations, not only under their action on the background. Let us stress that these kinematic requirements ensure the compatibility with the residual symmetries of the metric and do not fix a matter model; the field equations and specific matter boundary conditions may impose further restrictions.

We now turn to the algebra generated by the residual symmetries of the space of allowed metrics. Although the bulk vectors \eqref{residual gauge diffeo} depend on the metric, the vector fields they induce at null infinity are field-independent:
\begin{equation}\label{residual diffeo on scri}
\xi_{(T,Y)}\big|_{\scri^+}
=\left(T+\frac{(1+2k)\,u}{(D-2)(1+k)}\, \cD_AY^A\right)\partial_u
+Y^A\partial_A \,,
\end{equation}
where we recall that $k$ is the parameter entering the conformal factor (cf.~\eqref{a}).
Their algebra can therefore be read off from the ordinary Lie bracket of these boundary vectors.\footnote{The algebra of the metric-dependent bulk vectors should instead be computed with the modified bracket \eqref{app:modified bracket} introduced in \cite{Schwimmer:2008yh, Barnich:2010eb}, which accounts for the change of the generators induced by the metric variation.}
One obtains
\begin{equation}\label{boundary residual bracket}
[\xi_{(T_1,Y_1)},\xi_{(T_2,Y_2)}]
=\xi_{(T_{12},Y_{12})} \,,
\end{equation}
with
\begin{equation} \label{residual algebra parameters}
T_{12} =Y_1^A\cD_AT_2
+\frac{1+2k}{(D-2)(1+k)}\,T_1\cD_AY_2^A
-(1\leftrightarrow2) \,, \qquad
Y_{12}^A=Y_1^B\cD_BY_2^A-(1\leftrightarrow2) \,.
\end{equation}
For $D>3$, restricting $Y^A$ to globally smooth solutions of \eqref{Y Conf Kill general} gives the BMS-like algebra
\begin{equation}\label{bmsk algebra 4D}
\mathfrak{bms}_D^k
=\mathfrak{so}(1,D-1)\ltimes T_k(S^{D-2}) \,,
\end{equation}
first identified in four dimensions in \cite{Bonga:2020fhx}. Here $T_k(S^{D-2})$ denotes the Abelian supertranslation module.
Setting $(T_1,Y_1)=(0,Y)$ and $(T_2,Y_2)=(T,0)$, and denoting
the resulting parameter $T_{12}$ by~$\rho_Y T$,
eq.~\eqref{residual algebra parameters} gives the angular action
\begin{equation}\label{supertranslation representation}
\rho_Y T
=Y^A\cD_A T-\frac{w_k}{D-2}\,\cD_A Y^A T \,, \qquad
w_k:=\frac{1+2k}{1+k} \,.
\end{equation}
Following the convention of \cite{Bonga:2020fhx}, the
supertranslation module is therefore parametrised by smooth
functions on the sphere with conformal weight $w_k$.\footnote{Equivalently, under a change of conformal frame $q_{AB}\mapsto\omega^2 q_{AB}$, the supertranslation parameter transforms, in four dimensions, as $T\mapsto\omega^{w_k}T$, with $w_k=1+k/(1+k)$ \cite{Bonga:2020fhx}.}

Different positive values of $k$ lead to non-isomorphic algebras. The reason is that the $k$-dependence changes the Lorentz representation carried by the supertranslation ideal, as first observed in four dimensions in \cite{Bonga:2020fhx}. One way to confirm this is to consider the action of the quadratic $\mathfrak{so}(1,D-1)$ Casimir operator on this module. Denoting by $J_{\mu\nu}$ the generators of the Lorentz algebra and by $\cC_2 = - \frac{1}{2}\, J_{\mu\nu} J^{\mu\nu}$ its quadratic Casimir, one indeed has
\be\label{supertranslation Casimir}
\rho_{\cC_2} T
=w_k\bigl(w_k+D-2\bigr)\,T \,,
\ee
with the same $w_k$ as in \eqref{supertranslation representation}.
Since $w_k$ increases strictly from $1$ towards $2$ as $k$
increases from $0$ to infinity, different positive values of
$k$ give different Casimir eigenvalues and therefore inequivalent
supertranslation modules. 
Any algebra isomorphism must map the supertranslation ideal onto the corresponding ideal, since it is the solvable radical, and therefore induces an automorphism of the Lorentz quotient. The supertranslation ideal being Abelian, the action of this quotient on it is independent of the choice of representatives. The isomorphism thus intertwines the supertranslation modules up to a Lorentz algebra automorphism, which preserves the quadratic Casimir.
The corresponding semidirect-product algebras are therefore
non-isomorphic for distinct positive values of $k$ at fixed $D>3$.\footnote{This argument does not apply to the Weyl--$\mathfrak{bms}^{k}$ extensions considered in \cite{Enriquez-Rojo:2022onp, Campoleoni:2026abr}: their solvable radical also contains independent Weyl generators, whose addition to the Lorentz generators can change their action on supertranslations. For the values of $k$ considered here, these algebras are indeed all isomorphic to the usual Weyl--$\mathfrak{bms}$ algebra of \cite{Freidel:2021fxf}, as can be seen by a simple rescaling of the Weyl generators.}

In three dimensions, as in the linearised analysis, preserving the fall-offs imposes no further restriction on the smooth periodic function $Y(\phi)$. The boundary vectors \eqref{residual diffeo on scri} therefore span the algebra \cite{Campoleoni:2026abr}
\begin{equation}\label{bmsk algebra 3D}
\mathfrak{bms}_3^k
=\operatorname{Vect}(S^1)\ltimes T_k(S^1),
\end{equation}
which includes arbitrary superrotations. The supertranslation action is the $D=3$ specialisation of~\eqref{supertranslation representation}. Different values of $k$ still give non-isomorphic algebras, since \eqref{supertranslation Casimir} gives the same strictly monotone eigenvalue for the global $\mathfrak{so}(1,2)\subset\operatorname{Vect}(S^1)$ acting on the supertranslation ideal.

When $D=4$, allowing local conformal Killing vectors with singularities instead gives the extended superrotations of \cite{Barnich:2009se,Barnich:2010eb}. To admit arbitrary smooth angular vector fields for $D>3$, one must enlarge the boundary data by replacing the fixed leading round metric in \eqref{angular fall-off} by a variable metric~$s_{AB}(\mathbf{x})$ with $\det s=\det q$, as in the generalised BMS construction \cite{Campiglia:2014yka,Campiglia:2015yka} and its cosmological extensions \cite{Enriquez-Rojo:2021blc, Enriquez-Rojo:2022onp}.

%%%%%%%%%%%%%%%%%%%%%%%%%%%%%%%%%%%%%%%%%%%%%%%%%%%%%%%%%%%%%%%%%%%%
%%%%%%%%%%%%%%%%%%%%%%%%%%%%%%%%%%%%%%%%%%%%%%%%%%%%%%%%%%%%%%%%%%%%

\section{Bondi-like hierarchy} \label{sec:Bondi_hierarchy}

In the previous section, we specified fall-offs at null infinity that allow for residual supertranslations. These fall-offs, however, do not fix the details of the asymptotic expansion of the functions that enter the most general metric in our Bondi-like gauge. In this section, we show that for generic values of $k$ an expansion in powers of the radial coordinate $r$ does not suffice to capture either gravitational radiation reaching null infinity or an analogue of the Bondi aspects of asymptotically flat spacetimes. By studying the equations of motion for generic $D \geq 3$, we show that describing these features requires supplementing the expansion in powers of $r$ with a suitable expansion in powers of the conformal factor. A detailed analysis of the solution spaces admitting mass and angular-momentum aspects in three and four spacetime dimensions will then be presented in Section~\ref{sec:solution_space}.

%%%%%%%%%%%%%%%%%%%%%%%%%%%%%%%%%%%%%%%%%%%%%%%%%%%%%%%%%%%%%%%%%%%%
\subsection{Organisation of Einstein's equations} \label{subsec:Einstein}

The Einstein equations for a metric of the form \eqref{gmunu} and an energy-momentum tensor satisfying the fall-off conditions \eqref{stress tensor fall-offs} can be solved in the same sequence as in the asymptotically flat case, following the so-called Bondi hierarchy \cite{Bondi:1962px, Sachs:1962wk, Tamburino:1966zz, Madler:2016xju}, provided that the independent data for the energy-momentum tensor are chosen appropriately. We thus split the Einstein equations into three groups: hypersurface equations, which do not contain $u$-derivatives and determine the radial dependence of the metric functions; evolution equations, which determine the $u$-evolution of the functions parametrising the solution space; and equations that in the asymptotically flat case are trivially satisfied and here follow from the conservation of the energy-momentum tensor. Compared with the asymptotically flat case, we shall encounter two main differences: the conformal factor shifts the radial order at which specific free functions appear, and some of them enter new relations involving the energy-momentum tensor.

To distinguish the various components of Einstein's equations, we introduce the notation
\be
E_{\mu\nu} := R_{\mu\nu} - \frac{1}{2}\,g_{\mu\nu} R - T_{\mu\nu} \, ,
\ee
where we set $8\pi G = 1$ as above. It is also convenient to separate the energy-momentum tensor of the FLRW background, which we denote by $\bar{T}_{\mu\nu}$ as in \eqref{FLRW_T}, from its fluctuations:
\be \label{deltaT}
T_{\mu\nu} = \bar{T}_{\mu\nu} + \Delta T_{\mu\nu} \, .
\ee
In terms of the quantity $\alpha = \partial_r \ln a$ introduced in \eqref{alpha}, the background energy-momentum tensor reads
\be \label{Tbar_alpha}
\begin{split}
& \bar{T}_{uu} = \bar{T}_{ur} = \frac{(D-1)(D-2)}{2}\, \alpha^2 \, , \qquad
\bar{T}_{rr} = - (D-2) \left( \partial_r \alpha - \alpha^2 \right) , \qquad
\bar{T}_{uA} = \bar{T}_{rA} = 0 \, , \\[2pt]
& \bar{T}_{AB} = - \frac{D-2}{2} \Big( 2\, \partial_r \alpha + (D-3)\, \alpha^2 \Big)\, r^2 q_{AB} \, .
\end{split}
\ee
The fall-off conditions \eqref{stress tensor fall-offs} imply
\begin{subequations} \label{deltaT_fall-offs}
\begin{alignat}{7}
\Delta T_{uu} & = \cO(r^{-2}) \, , & \qquad &
\Delta T_{ur} & = \cO(r^{-2}) \, , & \qquad &
\Delta T_{uA} & = \cO(r^{-1}) \, , \\
\Delta T_{rr} & = \cO(r^{-3}) \, , & \qquad &
\Delta T_{rA} & = \cO(r^{-1}) \, , & \qquad &
\Delta T_{AB} & = \cO(1) \, ,
\end{alignat}
\end{subequations}
that is, all fluctuations have the same fall-offs as the background, except $\Delta T_{rr}$, which decays faster.

Since the metric \eqref{gmunu} can be written as $g_{\mu\nu} = a^{2} \hat{g}_{\mu\nu}$, where $\hat{g}_{\mu\nu}$ is a metric in the standard Bondi gauge, its Ricci tensor can be derived from that of $\hat{g}_{\mu\nu}$ via
\be \label{Ricci_conformal}
\begin{split}
R_{\mu\nu} = \hat{R}_{\mu\nu} & - \big[ (D-2)\, \delta^\rho{}_\mu \delta^\sigma{}_\nu + \hat{g}_{\mu\nu} \hat{g}^{\rho\sigma} \big]\, a^{-1} \hat{\nabla}_{\!\rho} \partial_\sigma a \\[2pt]
& + \big[ 2(D-2)\, \delta^\rho{}_\mu \delta^\sigma{}_\nu - (D-3)\, \hat{g}_{\mu\nu} \hat{g}^{\rho\sigma} \big]\, a^{-2} (\partial_\rho a) (\partial_\sigma a) \, ,
\end{split}
\ee
where $\hat{\nabla}$ is the Levi-Civita covariant derivative of $\hat{g}_{\mu\nu}$.
The additional terms in \eqref{Ricci_conformal} do not introduce $u$-derivatives of the functions $\beta$, $V$, $U^A$ and $\gamma_{AB}$ in the components of the Einstein tensor that do not contain them in the asymptotically flat case. As a result, the hypersurface equations are the same as for asymptotically flat spacetimes, i.e., the equations $E_{rr} = 0$, $E_{rA} = 0$ and $E_{ur} = 0$. Similarly, if the conservation of the energy-momentum tensor is imposed separately, the evolution equations are given by the traceless part of $E_{AB} = 0$ and by a single order in the radial expansion of $E_{uu} = 0$ and $E_{uA} = 0$ (see Section~\ref{subsec:Tmunu}).

Let us stress that this ordering of Einstein's equations also relies on the choice of the components of the energy-momentum tensor that are regarded as independent data on a given hypersurface of constant $u$. In Section~\ref{subsec:Tmunu} we shall see that, for a metric of the form \eqref{gmunu}, the conservation of the energy-momentum tensor fixes $T_{uu}$, $T_{uA}$ and the trace of $T_{AB}$ in terms of the other components and the metric, up to some integration functions, while leaving the components $T_{rr}$, $T_{rA}$, $T_{ur}$ and the traceless part of $T_{AB}$ arbitrary, except for a few conditions imposed by the fall-offs.
The latter are the components that enter the hypersurface equations and the traceless part of $E_{AB} = 0$, and they can therefore be regarded as independent data in their analysis, up to some subtleties discussed in the next subsections, which favour trading $T_{ur}$ for the combination of $T_{ur}$, $T_{rr}$ and $T_{rA}$ that enters the last hypersurface equation. For specific matter models, these components are however functions of the matter fields, whose equations of motion can induce additional constraints that may require adapting the hierarchy. We shall discuss this issue in a number of examples, both in the next subsections and in Section~\ref{sec:solution_space}.

To study the Einstein equations, we introduce
\be
h_{AB} := r^2 \gamma_{AB} \, , \qquad h^{AC} h_{CB} = \delta^A{}_B \,,
\ee
and we denote the Levi-Civita covariant derivative of $h_{AB}$ by $\mathscr{D}_A$ and its Ricci tensor by $\mathscr{R}_{AB}$.\footnote{The covariant derivative $\mathscr{D}_A$ used in this section should not be confused with the Levi-Civita covariant derivative of the round metric on the unit sphere $\cD_A$ that is used in most of the other sections.} In this section, angular indices are raised and lowered with $h^{AB}$ and $h_{AB}$, unless otherwise specified. Since $h_{AB}$ and $\gamma_{AB}$ only differ by an angle-independent factor, $\mathscr{D}_A$ is also the Levi-Civita connection of $\gamma_{AB}$, while $r^2 \mathscr{R}$ is the Ricci scalar of $\gamma_{AB}$. Moreover, the determinant condition $\det\gamma = \det q$ implies that the divergence of a vector field, $\mathscr{D}_A W^A = \frac{1}{\sqrt{q}}\, \partial_A \big( \sqrt{q}\, W^A \big)$, commutes with $\partial_r$. Following \cite{Barnich:2010eb}, we also introduce
\be \label{kl}
k_{AB} := \frac{1}{2}\, \partial_r h_{AB} \, , \qquad
l_{AB} := \frac{1}{2}\, \partial_u h_{AB} \, , \qquad
n_A := \frac{1}{2}\, e^{-2\beta} h_{AB}\, \partial_r U^B \, .
\ee
The traces of these objects are fixed by the determinant condition as
\be \label{kl_traces}
k^A{}_A = \frac{1}{2}\, \partial_r \ln \det h = \frac{D-2}{r} \, , \qquad l^A{}_A = \frac{1}{2}\, \partial_u \ln \det h = 0 \, .
\ee
It is also convenient to isolate the traceless parts of $k^A{}_B$ and~$l^A{}_B$ via the decomposition
\be \label{KL}
k^A{}_B = \frac{1}{r}\, \delta^A{}_B + \frac{1}{r^2}\, K^A{}_B \, , \qquad
l^A{}_B = \frac{1}{r}\, L^A{}_B \, , \qquad
K^A{}_A = L^A{}_A = 0 \, .
\ee
Explicitly, $K^A{}_B = \frac{r^2}{2}\, \gamma^{AC} \partial_r \gamma_{CB}$ and $L^A{}_B = \frac{r}{2}\, \gamma^{AC} \partial_u \gamma_{CB}$, where $\gamma^{AB}$ is the inverse of $\gamma_{AB}$. The powers of $r$ in \eqref{KL} are chosen so that both tensors are of order $r^0$ when $\gamma_{AB}$ satisfies the boundary conditions \eqref{fall-offs_2}. More precisely, imposing
\be \label{gamma-expansion}
\gamma_{AB} = q_{AB} + r^{-1} C_{AB} + \cO(r^{-2}) \, ,
\ee
one has
\be \label{KL_leading}
K^A{}_B = - \frac{1}{2}\, C^A{}_B + \cO(r^{-1}) \, , \qquad
L^A{}_B = \frac{1}{2}\, \partial_u C^A{}_B + \cO(r^{-1}) \, ,
\ee
with indices on $C_{AB}$ raised with $q^{AB}$.
By definition, the tensor~$L^A{}_B$ does not enter the hypersurface equations, but it plays a key role in the evolution equations. The components of the Ricci tensor and the divergence of a generic symmetric tensor are expressed in terms of the quantities defined above in Appendix~\ref{app:geometry}. When $D = 3$, the determinant condition fixes $\gamma_{\phi\phi} = 1$ and both $K^A{}_B$ and $L^A{}_B$ vanish identically. In this case, the Einstein equations have been analysed following the same sequence in \cite{Campoleoni:2026abr}.

%%%%%%%%%%%%%%%%%%%%%%%%%%%%%%%%%%%%%%%%%%%%%%%%%%%%%
\subsection{Hypersurface equations} \label{subsec:hypersurface}

% -------
\paragraph{\boldmath Equation $E_{rr} = 0$.} The first hypersurface equation imposes the vanishing of
\be \label{Err}
E_{rr} = R_{rr} - T_{rr}
= 2\,(D-2)\, \partial_r \ln(ra)\, \partial_r \beta
- \frac{1}{r^4}\, K^A{}_B\, K^B{}_A
- (D-2) \left( \partial_r \alpha - \alpha^2 \right) - T_{rr} \, ,
\ee
where we used \eqref{app:Rrr_det} to rewrite $R_{rr}$. The terms in $a$ and $\alpha$ encode the modifications introduced by the conformal factor compared with the asymptotically flat case. Notably, the term proportional to $\left( \partial_r \alpha - \alpha^2 \right)$ precisely cancels the contribution of the background energy-momentum tensor (cf.~\eqref{Tbar_alpha}). The equation $E_{rr} = 0$ thus takes the form
\be \label{hyp_beta}
\partial_r \beta = \frac{K^A{}_B\, K^B{}_A + r^4\, \Delta T_{rr}}{2(D-2)\, r^4\, \partial_r \ln(ra)}
= \frac{u+r}{2(D-2) \big[ (k+1)\, r + u \big]\, r^3} \Big[ K^A{}_B\, K^B{}_A + r^4\, \Delta T_{rr} \Big] \,.
\ee
As in the asymptotically flat case, this equation admits a free integration function $\beta_0(u,\mathbf{x})$ at order $r^0$, which is however not compatible with our fall-off conditions \eqref{fall-offs_2}.\footnote{The integration function $\beta_0$ would instead be compatible with the alternative fall-offs \eqref{fall-offs_extra}.} Overall, the conformal factor here only modifies the coefficient in front of the sources: since by construction $K^A{}_B = \cO(1)$, the gravitational source still contributes to $\beta$ at order $r^{-2}$ as for $a = 1$. By contrast, because of the fall-off $\Delta T_{rr} = \cO(r^{-3})$, matter contributes to $\beta$ already at order $r^{-1}$.

In solving \eqref{hyp_beta} we assumed that the source $\Delta T_{rr}$ depends neither on $\beta$ nor on the functions $U^A$ and $V$ determined by the subsequent hypersurface equations. This is the case when $T_{rr}$ is treated as one of the independent components of the energy-momentum tensor as discussed in Section~\ref{subsec:Einstein}, and, with an appropriate choice of variables, also in the matter models considered below. A dependence on $\gamma_{AB}$ would instead be harmless, as it is for the gravitational source $K^A{}_B K^B{}_A$, since $\gamma_{AB}$ is not determined by the hypersurface equations.

% -------
\paragraph{\boldmath Equation $E_{rA} = 0$.} Using \eqref{app:RrA_det} and $\bar{T}_{rA} = 0$, the second hypersurface equation, $E_{rA} = 0$, can be cast in the form
\be \label{hyp_U}
(ra)^{2-D} \partial_r \Big[ (ra)^{D-2}\, n_A \Big]
= (ra)^{D-2}\, \partial_r \Big[ (ra)^{2-D} \partial_A \beta \Big]
- \frac{1}{r^2}\, \mathscr{D}_B K^B{}_A
+ \Delta T_{rA} \, .
\ee
Compared with the asymptotically flat case, the only effect of the conformal factor is the replacement $r^{D-2} \to (ra)^{D-2}$ in the first two terms. This is a second-order equation for $U^A$, since $n_A \propto h_{AB}\, \partial_r U^B$, and it thus gives rise to two integration functions. Assuming that $\Delta T_{rA}$ depends neither on $U^A$ nor on $V$ in analogy with our discussion of \eqref{hyp_beta}, the first one, $U_0^A(u,\mathbf{x})$, appears at order $r^0$ as for $a = 1$, and it is not compatible with our fall-off conditions \eqref{fall-offs_2}. The second one, which we denote by $\mathcal{N}_A(u,\mathbf{x})$, enters through
\be \label{N_homogeneous}
n_A = (ra)^{2-D} \mathcal{N}_A + \cdots \, ,
\ee
where the dots denote the contributions sourced by $\beta$, $K^A{}_B$ and $\Delta T_{rA}$, which have to be added to the homogeneous solution of \eqref{hyp_U}. Therefore, for $\beta = o(1)$ and $\gamma_{AB} = q_{AB} + o(1)$, the integration function $\mathcal{N}_A$ appears in $U^A$ at order $r^{1-D-(D-2)k}$ rather than at order $r^{1-D}$ as in asymptotically flat spacetimes. The conformal factor also modifies the way in which the sources on the right-hand side of \eqref{hyp_U} contribute to the particular solution.

Combining both effects, for sources admitting an expansion in powers of $r$ and for generic values of the exponent $k$ in the conformal factor \eqref{a}, the general solution of \eqref{hyp_U} contains terms of the form
\be \label{U_expansion}
U^A = \frac{1}{r}\, U^A_{(1)} + \frac{1}{r^2}\, U^A_{(2)} + \cO(r^{-3})
- a^{2-D} \left[ \frac{2\,r^{1-D} q^{AB} \mathcal{N}_B}{(D-2)(k+1) + 1} + \cO(r^{-D}) \right] + \cdots \, ,
\ee
where $U^A_{(1)}$ depends solely on the leading order of $\Delta T_{rA}$, while $U^A_{(2)}$ depends both on matter and on $\cD_B C^{AB}$, which gives the leading contribution of $\mathscr{D}_B K^B{}_A$ via \eqref{KL_leading}. The dots denote terms of the form $a^{(2-D)m} r^{-n}$ with $m \geq 2$, which are generated by the non-linearity of the field equations, as well as possible other branches in $a$ induced by the remaining equations of motion. The structure of the asymptotic expansion required by the full set of Einstein's equations will be summarised at the beginning of Section~\ref{sec:solution_space}.
In the asymptotically flat case, $\mathcal{N}_A$ corresponds to the Bondi angular-momentum aspect, and \eqref{U_expansion} shows that for generic values of $k$ keeping it requires supplementing the expansion of $U^A$ in powers of $r$ with at least a second branch multiplied by $a^{2-D}$. When $(D-2)k$ is an integer, the two expansions mix and powers of $r$ suffice, but the dependence on the conformal factor in \eqref{N_homogeneous} still shifts the radial order at which the angular-momentum aspect appears by a $k$-dependent quantity.\footnote{In some special cases, logarithmic branches can also appear: a source term behaving as $r^{-1-p}$ on the right-hand side of \eqref{hyp_U} contributes to $n_A$ at order $r^{-p}$ with a coefficient proportional to $\big[ (D-2)(k+1) - p \big]^{-1}$. Whenever $(D-2)k$ is an integer, this coefficient diverges for $p = (D-2)(k+1)$, i.e.\ precisely at the order of the homogeneous solution \eqref{N_homogeneous}. The corresponding coefficient in the sources then either has to vanish, or it requires logarithmic terms in $U^A$. For $a = 1$ and $D = 4$ this is the familiar condition leading to $\ln r$ terms, see, e.g., eq. $(4.37)$ in \cite{Barnich:2010eb}. \label{log-U}} We give examples of both situations in Section~\ref{sec:solution_space}, where we provide more details on the particular solution of \eqref{hyp_U} and, more generally, on the full asymptotic space of solutions of Einstein's equations in three and four spacetime dimensions. In Section~\ref{sec:charges} we then support the interpretation of $\mathcal{N}_A$ as the angular-momentum aspect by discussing the boundary charges associated with the asymptotic rotations included in the residual symmetries \eqref{residual gauge diffeo}.

% -------
\paragraph{\boldmath Equation $E_{ur} = 0$.} The last hypersurface equation is $E_{ur} = 0$. As in the asymptotically flat case, the component $R_{ur}$ drops out of $G_{ur} = R_{ur} - \frac{1}{2}\, g_{ur}\, g^{\mu\nu} R_{\mu\nu}$, and one obtains
\be \label{Eur}
E_{ur} = \frac{1}{2}\, e^{2\beta} \big( h^{AB} R_{AB} - S \big) - \frac{V}{2r}\, E_{rr} - U^A E_{rA} \, ,
\ee
with
\be \label{S}
S := e^{-2\beta} \left( 2\, T_{ur} + \frac{V}{r}\, T_{rr} + 2\, U^A T_{rA} \right) .
\ee
When the previous hypersurface equations are satisfied, $E_{ur} = 0$ is thus equivalent to $h^{AB} R_{AB} = S$.
Using \eqref{app:trace_det} and denoting the background value of $S$ as
\be
\bar{S}= 2\, \bar{T}_{ur} - \bar{T}_{rr} = (D-2) \left( \partial_r \alpha+ (D-2) \alpha^2\right) ,
\ee
this equation takes the form
\be \label{hyp_V}
\begin{split}
& (D-2)\, (ra)^{2-D}\, \partial_r \Big[ (ra)^{D-3}\, \partial_r(ra) \Big( 1 + \frac{V}{r} \Big) \Big]
= - (ra)^{-2(D-2)}\, \partial_r \Big[ (ra)^{2(D-2)}\, \mathscr{D}_A U^A \Big] \\[2pt]
& \qquad + 2\, e^{2\beta}\, n_A n^A - e^{2\beta} \Big( \mathscr{R} - 2\, \mathscr{D}_A \mathscr{D}^A \beta - 2\, \mathscr{D}_A \beta\, \mathscr{D}^A \beta \Big) + \frac{(D-2)(D-3)}{r^2}
+ e^{2\beta} S - \bar{S} \, ,
\end{split}
\ee
where
\be \label{deltaS}
e^{2\beta} S - \bar{S} = 2\, \Delta T_{ur} + \Big( 1 + \frac{V}{r} \Big)\, \bar{T}_{rr} + \frac{V}{r}\, \Delta T_{rr} + 2\, U^A \Delta T_{rA} \, .
\ee
Unlike in the previous equations, the background value of the energy-momentum tensor does not cancel completely against the contributions coming from the rescaling of the metric by the conformal factor. Eq.~\eqref{hyp_V} is still a first-order equation for $V$ but, in contrast with the asymptotically flat case, $V$ also enters its right-hand side without derivatives, multiplied by $T_{rr}$.
Specifying the components $T_{rr}$, $T_{rA}$ and $T_{ur}$ independently of the metric therefore no longer suffices to remove $V$ from the source, as it did for $\beta$ and $U^A$ in \eqref{hyp_beta} and \eqref{hyp_U}. On the other hand, the fall-offs \eqref{deltaT_fall-offs} allow for a $\Delta T_{ur}$ of the same order as $\bar{T}_{rr}$, which can cancel the $V$-dependence of the right-hand side of \eqref{hyp_V} if the components of the energy-momentum tensor satisfy suitable metric-dependent relations.
We now show that this cancellation takes place for a minimally coupled massless scalar field and, with a suitable choice of independent variables, also for a perfect fluid. These examples suggest treating $S$, rather than $T_{ur}$, as the independent source of \eqref{hyp_V}, and this choice also applies to a generic energy-momentum tensor written in fluid variables, unless constitutive relations involving $V$ are imposed. 
We then discuss how \eqref{hyp_V} can be treated when the energy-momentum tensor is characterised directly by its components, so that the source does depend on $V$.

% -------
\paragraph{\boldmath Source independent of $V$.} The simplest example of matter model in which the dependence on $V$ drops out of \eqref{deltaS} thanks to the relations existing between the components of $\Delta T_{\mu\nu}$ is a minimally coupled massless scalar field, with energy-momentum tensor
\be \label{T_scalar}
T_{\mu\nu} = \frac{1}{2}\, \partial_\mu \Phi\, \partial_\nu \Phi - \frac{1}{4}\, g_{\mu\nu}\, g^{\rho\sigma} \partial_\rho \Phi\, \partial_\sigma \Phi \, .
\ee
In this case, one obtains
\be \label{Tur_scalar}
2\, T_{ur} = - \frac{V}{r}\, T_{rr} - 2\, U^A T_{rA} + \frac{1}{2}\, e^{2\beta} h^{AB} \partial_A \Phi\, \partial_B \Phi \, ,
\ee
so that the terms in $V$ and $U^A$ cancel in the combination \eqref{S}, which reduces to $S = \frac{1}{2}\, h^{AB} \partial_A \Phi\, \partial_B \Phi$. This involves neither $V$ nor $\partial_u \Phi$, and it is therefore fixed by the values of $\Phi$ on the hypersurface of constant $u$ on which \eqref{hyp_V} is integrated.

A perfect fluid behaves in a similar way, provided that the independent variables are chosen appropriately. A priori, the components of an energy-momentum tensor of the form \eqref{Tmunu_fluid} can depend on $V$, either through the metric multiplying the pressure or through the normalisation of the velocity. The normalisation condition is however linear in $u_u$, and it fixes this component in terms of the others as
\be \label{uu_norm}
u_u = - \frac{V}{2r}\, u_r - U^A u_A + \frac{e^{2\beta}}{2\, u_r} \left( a^2 + h^{AB} u_A u_B \right) .
\ee
One can therefore take as independent variables $\rho$, $p$ and the components $u_r$ and $u_A$ of the velocity, i.e., the pull-back of $u_\mu$ to the hypersurfaces of constant $u$. A matter model also requires an equation of state, which we assume for the moment not to involve the metric, as is the case, e.g., for a barotropic equation of state expressing $p$ as a given function of $\rho$.
Substituting \eqref{uu_norm} in \eqref{Tmunu_fluid} then gives a relation of the same form as \eqref{Tur_scalar},
\be \label{Tur_fluid}
2\, T_{ur} = - \frac{V}{r}\, T_{rr} - 2\, U^A T_{rA} + e^{2\beta} \Big[ (\rho + p)\, h^{AB} u_A u_B + a^2 (\rho - p) \Big] \, ,
\ee
so that the terms in $V$ and $U^A$ cancel again in the combination \eqref{S}:
\be \label{S_fluid}
S = (\rho + p)\, h^{AB} u_A u_B + a^2 (\rho - p) \, .
\ee
As stressed above, the previous hypersurface equations \eqref{hyp_beta} and \eqref{hyp_U} only involve $T_{rr}$ and $T_{rA}$. Since $g_{rr} = g_{rA} = 0$, for a perfect fluid these components read
\be \label{T_fluid_r}
T_{rr} = (\rho + p)\, u_r^2 \, , \qquad T_{rA} = (\rho + p)\, u_r u_A \, .
\ee
With the current choice of independent variables they thus involve none of the metric functions $\beta$, $U^A$ and $V$, in agreement with the assumptions made in solving the hypersurface eqs.~\eqref{hyp_beta} and~\eqref{hyp_U}.\footnote{The statement that the source does not depend on $V$ refers to this specific choice of variables. For instance, in terms of the contravariant components $u^r$ and $u^A$ the normalisation condition involves $g_{uu}$, and $V$ would enter both $S$ and $T_{rr}$, thus also the equation for $\beta$. For the scalar field this issue does not arise, since $\Phi$ is not subject to any constraint and $T_{rr}$, $T_{rA}$ and $S$ only involve its derivatives along the hypersurfaces of constant $u$.}

In both cases, $2\, \Delta T_{ur}$ compensates the other terms in $V$ in \eqref{deltaS}, so that $S$ rather than $T_{ur}$ plays the role of independent datum in the analysis of $E_{ur} = 0$. The right-hand side of \eqref{hyp_V} is then independent of $V$, and the general solution of this equation involves an integration function $\mathcal{M}(u,\mathbf{x})$, entering via the solution of the homogeneous equation
\be \label{V_hom}
1 + \frac{V}{r} = \frac{2(k+1) \mathcal{M}(u,\mathbf{x})}{(ra)^{D-3}\, \partial_r(ra)}
= 2\mathcal{M}(u,\mathbf{x})\, a^{2-D}\, r^{3-D}\, \Big( 1 + \cO(r^{-1}) \Big) \, ,
\ee
where the normalisation is chosen so as to reproduce the Bondi mass aspect of \cite{Barnich:2010eb} for $a = 1$ and $D = 4$. The analysis thus parallels the one that led us to introduce the angular-momentum aspect $\mathcal{N}_A$. The function $\mathcal{M}$ is the natural candidate to generalise the Bondi mass aspect, and it is unconstrained as far as the hypersurface equations are concerned. However, as we shall see in Section~\ref{subsec:Tmunu}, the conservation of the energy-momentum tensor requires that some of the matter variables depend on $\mathcal{M}$. As a result, $\mathcal{M}$ may be restricted when additional conditions, such as an equation of state, are imposed on the matter sector.

For sources admitting an expansion in powers of $r$ and for generic values of $k$, the solution of~\eqref{hyp_V} thus takes the form
\be \label{V_expansion}
V = r \left( V_{(-1)} + \frac{1}{r}\, V_{(0)} + \cO(r^{-2}) \right)
+ a^{2-D} \left[ 2\, \mathcal{M}\, r^{4-D} + \cO(r^{3-D}) \right] + \cdots ,
\ee
where, in analogy with \eqref{U_expansion}, the dots denote terms involving higher powers of $a^{2-D}$ as well as the radiative contributions that we shall discuss in Section~\ref{subsec:evolution} (see also~\eqref{double_expansion}). Contrary to the asymptotically flat case, the leading coefficient $V_{(-1)}$ generically differs from the value $-1$ that it takes on the background, as we shall see in more detail in Section~\ref{sec:solution_space}.
When $(D-2)k$ is an integer the expansion in $r$ mixes with the terms in $a^{2-D}$ as in \eqref{U_expansion}, but the radial order at which $\mathcal{M}$ appears is still modified with respect to the asymptotically flat case.\footnote{The differential operator on the left-hand side of \eqref{hyp_V} maps a term of order $a^{2-D} r^{p}$ in $1 + V/r$ onto a term of order $a^{2-D} r^{p-2}$, with a coefficient proportional to $p + D - 3$, which vanishes for \eqref{V_hom}. A term of order $a^{2-D} r^{1-D}$ on the right-hand side of \eqref{hyp_V} would therefore require logarithmic terms in $V$, as for the corresponding terms in the source of \eqref{hyp_U}, and we demand that it vanishes. This logarithmic contribution trivially vanishes in the flat case, see, e.g., eq. $(4.42)$ in \cite{Barnich:2010eb}.\label{log-V}}

The same lesson applies to a generic energy-momentum tensor, provided that it is expressed in terms of analogous variables. For any unit timelike vector $u^\mu$ one can write
\be \label{T_general}
T_{\mu\nu} = (\rho + p)\, u_\mu u_\nu + p\, g_{\mu\nu} + u_\mu j_\nu + j_\mu u_\nu + \pi_{\mu\nu} \, ,
\ee
where the heat current $j_\mu$ and the tensor of anisotropic stresses $\pi_{\mu\nu}$ satisfy $u^\mu j_\mu = 0$, $u^\mu \pi_{\mu\nu} = 0$ and $g^{\mu\nu} \pi_{\mu\nu} = 0$. As for \eqref{uu_norm}, the transversality conditions are linear in $j_u$ and $\pi_{u\mu}$ and can be solved for these components in terms of the pull-backs $u_i$, $j_i$ and $\pi_{ij}$ to the hypersurfaces of constant $u$ (with $i, j \in \{r, A\}$). These variables are then only subject to the trace condition, in which $V$ does not appear:
\be \label{pi_trace}
h^{AB} \pi_{AB} = \frac{2}{u_r}\, h^{AB} u_A\, \pi_{rB} - \frac{1}{u_r^2} \left( a^2 + h^{AB} u_A u_B \right) \pi_{rr} \, .
\ee
Taking $\rho$, $p$, $u_i$, $j_i$ and $\pi_{ij}$ as independent variables, one has
\begin{subequations} \label{T_pullback}
\begin{align}
T_{rr} & = (\rho + p)\, u_r^2 + 2\, u_r j_r + \pi_{rr} \, , \\[2pt]
T_{rA} & = (\rho + p)\, u_r u_A + u_r j_A + j_r u_A + \pi_{rA} \, , \\[2pt]
T_{AB} & = (\rho + p)\, u_A u_B + a^2 p\, h_{AB} + u_A j_B + j_A u_B + \pi_{AB} \, ,
\end{align}
\end{subequations}
while the source \eqref{S} becomes
\be \label{S_general}
S = (\rho + p)\, h^{AB} u_A u_B + a^2 (\rho - p) + 2\, h^{AB} u_A j_B + h^{AB} \pi_{AB} \, ,
\ee
which generalises \eqref{S_fluid}. The sources of the hypersurface equations therefore contain none of the metric functions $\beta$, $U^A$ and $V$, and the general solution of \eqref{hyp_V} again involves the integration function $\mathcal{M}$. These variables contain $D-1$ redundant functions, related to the choice of $u^\mu$, which can be removed, e.g., by choosing the Landau frame, in which $j_\mu = 0$ \cite{landau2013fluid}.

Note, however, that if $p$, $j_\mu$ and $\pi_{\mu\nu}$ are expressed in terms of $\nabla_{\!\mu} u_\nu$ via first-order constitutive relations, as for a Navier--Stokes fluid \cite{landau2013fluid}, they could involve $V$, and this may affect the previous hypersurface equations too.
Such models therefore also fall outside the analysis leading to \eqref{Tur_M} below, which assumes that $\Delta T_{rr}$ and $\Delta T_{rA}$ are specified independently of the metric, and we defer their analysis to future work.

% -------
\paragraph{\boldmath Source depending on $V$.} The variables in \eqref{T_general} are not always the most convenient ones, since they are non-linearly related to the components of $T_{\mu\nu}$, in terms of which the fall-offs \eqref{deltaT_fall-offs} are naturally expressed. It may therefore be convenient to characterise a generic energy-momentum tensor directly via its fluctuations $\Delta T_{\mu\nu}$ as, e.g., in \cite{Enriquez-Rojo:2020miw}.
In this case, $V$ enters the right-hand side of \eqref{hyp_V} explicitly (cf.~\eqref{deltaS}), and a contribution of the form \eqref{V_hom} is admissible only if $\Delta T_{ur}$ compensates the dependence on $\mathcal{M}$ that it induces in these terms.
We propose to keep the function $\mathcal{M}$ nevertheless, and to use the equation $E_{ur} = 0$ to fix the term in $\Delta T_{ur}$ that must accompany it to solve \eqref{hyp_V}:
\be \label{Tur_M}
\Delta T_{ur} = - \frac{(k+1)\mathcal{M}}{(ra)^{D-3}\, \partial_r(ra)}\, T_{rr} + \Delta \widetilde{T}_{ur}
= - \frac{(D-2)\, k\,(k+1) \mathcal{M}}{a^{D-2}\, r^{D-1}}\, \Big( 1 + \cO(r^{-1}) \Big) + \Delta \widetilde{T}_{ur} \, ,
\ee
where $\Delta \widetilde{T}_{ur}$ collects the contributions that do not depend on $\mathcal{M}$ and that we treat as specified independently of the metric, as we did for $\Delta T_{rr}$ and $\Delta T_{rA}$. With the choice \eqref{Tur_M}, which is compatible with the fall-offs \eqref{deltaT_fall-offs} for any $D \geq 3$ and $k > 0$, the terms in~$\mathcal{M}$ cancel exactly in \eqref{deltaS}, and the previous homogeneous solution \eqref{V_hom} can still be added to any solution of eq.~\eqref{hyp_V}. Equivalently, \eqref{Tur_M} states that the combination $S$ defined in \eqref{S} does not depend on $\mathcal{M}$. Moreover, the absence of logarithmic terms in $V$ requires $\Delta \widetilde{T}_{ur}$ to have no term of order $a^{2-D} r^{1-D}$, that is, at the order at which $\mathcal{M}$ appears in $\Delta T_{ur}$ (see footnote~\ref{log-V}). Contrary to the examples discussed above, however, the part of $V$ that does not depend on $\mathcal{M}$ still enters the source via $(1 + V/r)\, T_{rr}$.
The equation thus also admits the homogeneous solution \eqref{V_C} discussed below, which we set to zero whenever it is not already fixed by the remaining Einstein equations. In the following, we shall therefore restrict the analysis to matter models admitting solutions of eq.~\eqref{hyp_V} of the form \eqref{V_expansion}. The remaining equations also propagate the dependence on $\mathcal{M}$ to the other components of the energy-momentum tensor: the resulting perturbation and its compatibility with the energy conditions satisfied by the background are discussed in Section~\ref{subsec:Tmunu}.

The function $\mathcal{M}$ and the corresponding term in the expansion of $\Delta T_{ur}$ describe a single datum of the coupled system of metric and matter, that we identify as the generalisation of the Bondi mass aspect. We shall provide further support to this identification by discussing how $\mathcal{M}$ contributes to surface charges in Section~\ref{sec:charges}.
Let us already stress that the function $\mathcal{M}$ is also singled out by the remaining Einstein equations.
As anticipated in Section~\ref{subsec:Einstein} and shown in Section~\ref{subsec:Tmunu}, the contracted Bianchi identities imply that the equations $E_{uA} = 0$ and $E_{uu} = 0$ only have to be imposed at order $(ra)^{2-D}$. This is precisely the order at which $\partial_u \mathcal{M}$ enters $E_{uu}$ and at which $\partial_u \mathcal{N}_A$ enters $E_{uA}$. Both functions thus satisfy flux-balance laws (see Section~\ref{subsec:evolution}), as the Bondi mass and angular-momentum aspects do for $a = 1$, and they mix under supertranslations (see Section~\ref{sec:solution_space}).

% -------
\paragraph{\boldmath Alternative discussion of $E_{ur} = 0$.} The identification of $\mathcal{M}$ with the generalisation of the Bondi mass aspect rests on the condition \eqref{Tur_M} or, equivalently, on the assumption that the source of \eqref{hyp_V} that does not depend on $V$ is the combination $S$. Alternatively, one could treat the component $\Delta T_{ur}$ as a source that does not depend on $V$, as we did for $\Delta T_{rr}$ and $\Delta T_{rA}$ in the analysis of the hypersurface equations \eqref{hyp_beta} and \eqref{hyp_U}. The term $(1 + V/r)\, \bar{T}_{rr}$ in \eqref{deltaS} then has to be combined with the left-hand side of \eqref{hyp_V} and, using \eqref{Tbar_alpha}, the equation $E_{ur} = 0$ can be cast in the form
\be \label{hyp_V_alt}
\frac{a^2\, (ra)^{2-D}}{\partial_r(ra)}\, \partial_r \bigg[ \frac{(ra)^{D-3}\, \big( \partial_r(ra) \big)^2}{a^2} \Big( 1 + \frac{V}{r} \Big) \bigg]
= \cdots + \frac{2}{D-2} \left( \Delta T_{ur} + \frac{V}{2r}\, \Delta T_{rr} + U^A \Delta T_{rA} \right) ,
\ee
where the dots denote the terms on the right-hand side of \eqref{hyp_V} that do not involve the energy-momentum tensor. In this form, $V$ only enters the sources multiplied by the subleading term $\Delta T_{rr} = \cO(r^{-3})$, and the general solution involves an integration function $Z(u,\mathbf{x})$, entering via the solution of the homogeneous equation
\be \label{V_C}
1 + \frac{V}{r} = \frac{Z(u,\mathbf{x})\, a^2}{(ra)^{D-3}\, \big( \partial_r(ra) \big)^2}
= \frac{Z(u,\mathbf{x})}{(k+1)^2}\, a^{3-D}\, r^{3-D}\, \Big( 1 + \cO(r^{-1}) \Big) \, .
\ee
The solutions \eqref{V_hom} and \eqref{V_C} coincide for $a = 1$, where both reduce to the term in $r^{3-D}$ accommodating the Bondi mass aspect, but for $a \neq 1$ they differ in several respects. First of all, \eqref{V_C} takes the form \eqref{V_hom} with $2(k+1)\mathcal{M}$ replaced by $Z\, a^2 / \partial_r(ra)$, which grows as $a$ at large $r$: the function $Z$ thus enters $V$ at order $a^{3-D}\, r^{4-D}$ rather than at order $a^{2-D}\, r^{4-D}$. For $D = 3$ this is the order of the leading coefficient $V_{(-1)}$ in \eqref{V_expansion}, which is fixed by the remaining Einstein equations, so that $Z$ is not an independent function, while for $D > 3$ it gives rise to an additional branch in the solution.
Moreover, the computation of boundary charges in Section~\ref{sec:charges} suggests that the Bondi-like mass and angular-momentum aspects $\cM$ and $\cN_A$ encode the Coulombic data of asymptotically FLRW spacetimes, since they are the only terms that provide a finite contribution to the charges, while $Z$ would give a contribution without any $\cO(r^0)$ term. For these reasons, in the following we do not consider the option of including this new function so that, for $D > 3$, we set $Z = 0$ and leave such an extension to future work.

%%%%%%%%%%%%%%%%%%%%%%%%%%%%%%%%%%%%%%%%%%%%%%%%%%%%%%%%%%%%%%%%
\subsection{Conservation of the energy-momentum tensor} \label{subsec:Tmunu}

Once the hypersurface equations are satisfied, the conservation of the energy-momentum tensor plays two roles. On the one hand, thanks to the contracted Bianchi identities, it is equivalent to a subset of the remaining Einstein equations. On the other hand, it fixes some components of the energy-momentum tensor in terms of the others, thus justifying the choice of independent data made in the analysis of the hypersurface equations. We discuss these two roles in turn, and we then use the conservation law to characterise the matter fluctuation that must accompany the mass aspect $\mathcal{M}$.
In particular, we check its compatibility with the energy conditions satisfied by the background.

% -------
\paragraph{Contracted Bianchi identities.} As shown in Appendix~\ref{app:contracted_bianchi}, when the hypersurface equations $E_{rr} = E_{rA} = E_{ur} = 0$ are satisfied, the radial component of the contracted Bianchi identity $\nabla^\mu E_{\mu\nu} = - \nabla^\mu T_{\mu\nu}$ implies
\be \label{cons_r}
\nabla^\mu T_{\mu r} = \frac{1}{a^2} \left[ \partial_r \ln(ra)\, h^{AB} E_{AB} + \frac{1}{r^2}\, K^{AB} E_{AB} \right] ,
\ee
where we recall that angular indices are raised and lowered with $h_{AB}$ and its inverse. If also $E_{AB} = 0$, its angular components become
\be \label{cons_A}
\nabla^\mu T_{\mu A} = \frac{e^{-2\beta}}{a^2\, (ra)^{D-2}}\, \partial_r \Big[ (ra)^{D-2} E_{uA} \Big] \, ,
\ee
and, if $E_{uA} = 0$ too, the remaining component reads
\be \label{cons_u}
\nabla^\mu T_{\mu u} = \frac{e^{-2\beta}}{a^2\, (ra)^{D-2}}\, \partial_r \Big[ (ra)^{D-2} E_{uu} \Big] \, .
\ee
Consequently, if the energy-momentum tensor is conserved, the trace of $E_{AB} = 0$ follows from its traceless part, since $K^A{}_B$ is traceless and $\partial_r \ln(ra)$ never vanishes, while $(ra)^{D-2} E_{uA}$ and $(ra)^{D-2} E_{uu}$ do not depend on $r$. The independent evolution equations are thus the traceless part of $E_{AB} = 0$, together with the equations $E_{uA} = 0$ and $E_{uu} = 0$ at order $(ra)^{2-D}$.
For $a = 1$ and $T_{\mu\nu} = 0$ one recovers the familiar setup of asymptotically flat spacetimes, in which the trace of $E_{AB} = 0$ is implied by the other equations and $E_{uA} = 0$ and $E_{uu} = 0$ only have to be imposed at order $r^{2-D}$, where they give the evolution equations of the Bondi aspects. Conversely, if all Einstein equations are imposed, the energy-momentum tensor is conserved. One can thus equivalently impose the conservation law or the full set of remaining Einstein equations.
In the following, we choose to first impose the conservation law, which we analyse in the rest of this subsection, and we discuss the remaining independent evolution equations in Section~\ref{subsec:evolution}.

% -------
\paragraph{\boldmath Equation $\nabla^\mu T_{\mu r} = 0$.} To identify the components of the energy-momentum tensor that are fixed by its conservation, we now write the conservation law explicitly, using the covariant divergence of a generic symmetric tensor given in \eqref{app:divX_r}--\eqref{app:divX_u}. Imposing the determinant condition $\det\gamma = \det q$, its radial component gives
\be \label{cons:r}
\begin{split}
& e^{2\beta} \Big( \partial_r \ln(ra)\, h^{AB} + \frac{1}{r^2}\, K^{AB} \Big)\, T_{AB} = - (ra)^{2-D} \Big( \partial_u + \frac{V}{2r}\, \partial_r \Big) \Big[ (ra)^{D-2}\, T_{rr} \Big] - \partial_r \Big( \frac{V}{r} \Big)\, T_{rr} \\[2pt]
& \hspace{50pt} - \frac{e^{2\beta}}{2\, r^{D-2} a^{D-4}}\, \partial_r \Big[ r^{D-2} a^{D-4}\, S \Big] - 2\, e^{2\beta}\, n^A\, T_{rA} + \mathscr{D}_A \Big( e^{2\beta}\, T_r{}^A - U^A\, T_{rr} \Big) \, ,
\end{split}
\ee
where $S$ is the combination of $T_{ur}$, $T_{rr}$ and $T_{rA}$ defined in \eqref{S}. This equation contains neither $T_{uu}$ nor $T_{uA}$, and $T_{AB}$ only enters its left-hand side, without derivatives. Since $K^{AB}$ is traceless, the trace $h^{AB} T_{AB}$ only appears there multiplied by $e^{2\beta}\, \partial_r \ln(ra)$, which never vanishes. As for~\eqref{cons_r}, eq.~\eqref{cons:r} is thus an algebraic relation that determines $h^{AB} T_{AB}$ in terms of $T_{rr}$, $T_{rA}$, $S$ and the traceless part of $T_{AB}$, without the need for any radial expansion.
Note also that $T_{ur}$ only enters \eqref{cons:r} through $S$, and that this equation contains no retarded-time derivatives of the metric functions $\beta$, $U^A$ and $V$: the only retarded-time derivative acts on $T_{rr}$. As we shall see below, the other components of the conservation law can be rewritten so that retarded-time derivatives act on $T_{rr}$, $T_{rA}$ and $S$, rather than on $T_{ur}$ and on the metric functions determined by the hypersurface equations. This further supports the choice of considering $S$ as the independent datum on the hypersurfaces of constant $u$ which, as we have seen in Section~\ref{subsec:hypersurface}, simplifies the analysis of the hypersurface equations.

If $h^{AB} T_{AB}$ is instead fixed in terms of other matter variables, the same equation can constrain the latter.  For instance, in the example of a perfect fluid,  \eqref{T_fluid_r} implies
\be \label{TAB_fluid}
T_{AB} =  (\rho + p)\, u_A u_B + a^2 p\, h_{AB} = \frac{T_{rA}\, T_{rB}}{T_{rr}} + a^2 p\, h_{AB} \, .
\ee
The traceless part of $T_{AB}$, which sources the evolution equation for $\gamma_{AB}$ discussed in Section~\ref{subsec:evolution}, is thus fixed by $T_{rr}$ and $T_{rA}$, while the pressure only enters the trace. As for a generic energy-momentum tensor, one can therefore take as data on a given hypersurface of constant $u$ the sources $T_{rr}$, $T_{rA}$ and $S$ of the hypersurface equations: \eqref{cons:r} then determines the pressure, while $\rho$, $u_r$ and $u_A$ can be extracted by solving \eqref{S_fluid} and \eqref{T_fluid_r} in terms of them.

If no equation of state is imposed, $T_{rr}$ can be specified freely for all values of $u$, and \eqref{cons:r} only fixes how $S$ splits into the contributions of $\rho$ and $p$, without affecting the Bondi hierarchy. As we shall see below, the other components of the conservation law determine instead the retarded-time evolution of $T_{rA}$ and $S$. The pressure obtained in this way depends on the metric functions, but this does not conflict with the discussion of Section~\ref{subsec:hypersurface}, which only requires the sources of the hypersurface equations to be fixed by the values of the fluid variables on the hypersurface on which they are integrated. In particular, since \eqref{cons:r} contains $V$, the pressure and, through it, the other fluid variables acquire terms proportional to $\mathcal{M}$, while $T_{rr}$, $T_{rA}$ and $S$ can be taken independent of $\mathcal{M}$, which thus remains an integration function of \eqref{hyp_V}. A minimally coupled scalar field behaves in a similar way: $S = \frac{1}{2}\, h^{AB} \partial_A \Phi\, \partial_B \Phi$ does not contain $V$, while the equation of motion $\Box \Phi = 0$ does, and so do its solutions.

If the fluctuations satisfy an equation of state that fixes the pressure in terms of the other thermodynamic variables, \eqref{cons:r} becomes an evolution equation for $T_{rr}$, so that the conservation law determines the retarded-time evolution of all independent sources of the hypersurface equations. However, if $\partial_u T_{rr}$ does not contribute to \eqref{cons:r} at a specific order of the radial expansion, the latter becomes a constraint on the data on each hypersurface. As we discuss after \eqref{rho_M} and, for $D = 3$, in Section~\ref{subsubsec. 3D-fluid}, for a perfect fluid this situation is realised when $(D-2)k$ is not an integer and this implies that a linear equation of state with $w \neq 1$ is not compatible with a non-vanishing $\mathcal{M}$, unless $T_{rr}$ contains specific terms (of order $a^{2-D} r^{1-D}$ or $a^{2-D} r^{-D}$).

% -------
\paragraph{\boldmath Equations $\nabla^\mu T_{\mu A} = 0$ and $\nabla^\mu T_{\mu u} = 0$.} The remaining components of the conservation law read
\begin{align}
(ra)^{2-D}\, \partial_r \Big[ (ra)^{D-2}\, \mathcal{P}_A \Big]
& = - (ra)^{2-D}\, \partial_u \Big[ (ra)^{D-2}\, T_{rA} \Big] + \mathscr{D}^B \Big( e^{2\beta}\, T_{AB} \Big) - \mathscr{D}_B \Big( U^B\, T_{rA} \Big) \nn \\[2pt]
& \quad - T_{rB}\, \mathscr{D}_A U^B + e^{2\beta} S\, \partial_A \beta - \frac{1}{2}\, T_{rr}\, \partial_A \frac{V}{r} \, , \label{cons:A} \\[8pt]
(ra)^{2-D}\, \partial_r \Big[ (ra)^{D-2}\, \mathcal{P}_u \Big]
& = - \frac{e^{2\beta}}{2}\, (ra)^{2-D}\, \partial_u \Big[ (ra)^{D-2}\, S \Big] + \frac{V}{2r}\, (ra)^{2-D}\, \partial_u \Big[ (ra)^{D-2}\, T_{rr} \Big] \nn \\[2pt]
& \quad + U^A (ra)^{2-D}\, \partial_u \Big[ (ra)^{D-2}\, T_{rA} \Big] + \mathscr{D}_A \Big( e^{2\beta}\, T_u{}^A - U^A\, T_{ur} \Big) \nn \\[2pt]
& \quad - e^{2\beta} \Big( \alpha\, h^{AB} + \frac{1}{r}\, L^{AB} \Big)\, T_{AB} + \alpha\, e^{2\beta} S \, , \label{cons:u}
\end{align}
where
\be \label{cons:P}
\mathcal{P}_A := T_{uA} + \frac{V}{r}\, T_{rA} + U^B T_{AB} \, , \qquad
\mathcal{P}_u := T_{uu} + \frac{V}{r}\, T_{ur} + U^A T_{uA} \, .
\ee
The left-hand sides of \eqref{cons:A} and \eqref{cons:u} correspond to the contributions of $\partial_r \big( \sqrt{-g}\, T^r{}_\mu \big)$ to the divergence.
To obtain \eqref{cons:u} from \eqref{app:divX_u} we traded $T_{ur}$ for $S$ in the term containing its retarded-time derivative. The divergence \eqref{app:divX_u} indeed contains the retarded-time derivatives
\be \label{cons:u_dot}
- (ra)^{2-D}\, \partial_u \Big[ (ra)^{D-2}\, T_{ur} \Big] + e^{2\beta}\, \partial_u \beta\; S - T_{rA}\, \partial_u U^A - \frac{1}{2}\, T_{rr}\, \partial_u \frac{V}{r} \, ,
\ee
and the definition of $S$ in \eqref{S} gives
\be \label{dot_Tur}
\begin{split}
- (ra)^{2-D}\, \partial_u \Big[ (ra)^{D-2}\, T_{ur} \Big] & = - \frac{e^{2\beta}}{2}\, (ra)^{2-D}\, \partial_u \Big[ (ra)^{D-2}\, S \Big] + \frac{V}{2r}\, (ra)^{2-D}\, \partial_u \Big[ (ra)^{D-2}\, T_{rr} \Big] \\[2pt]
& \hspace{-50pt} + U^A (ra)^{2-D}\, \partial_u \Big[ (ra)^{D-2}\, T_{rA} \Big] - e^{2\beta}\, \partial_u \beta\; S + T_{rA}\, \partial_u U^A + \frac{1}{2}\, T_{rr}\, \partial_u \frac{V}{r} \, .
\end{split}
\ee
The last three terms in \eqref{dot_Tur} cancel exactly the retarded-time derivatives of the metric functions in \eqref{cons:u_dot}. As a result, once $T_{ur}$ is traded for $S$, none of the components of the conservation law contains the retarded-time derivatives of $\beta$, $U^A$ and $V$: $\partial_u$ only acts on $T_{rr}$, $T_{rA}$ and $S$, that is, on the sources of the hypersurface equations, and on $\gamma_{AB}$, whose retarded-time derivative is contained in the term $L^{AB}$ in the last line of \eqref{cons:u}.

This rewriting shows that the conservation law is naturally formulated in terms of the sources $T_{rr}$, $T_{rA}$ and $S$ of the hypersurface equations, rather than in terms of $T_{ur}$.
In particular, when written in this form, it does not involve the retarded-time derivatives of the integration functions $\mathcal{M}$ and $\mathcal{N}_A$, which enter $V$ and $U^A$ via \eqref{V_hom} and \eqref{N_homogeneous}. If one expresses $\nabla^\mu T_{\mu u} = 0$ in terms of $T_{ur}$ as in \eqref{app:divX_u}, the last term in \eqref{cons:u_dot} contains instead, by \eqref{V_hom},
\be
\frac{T_{rr}\, \partial_u \mathcal{M}}{(ra)^{D-3}\, \partial_r(ra)} = \frac{(D-2)\, k\, \partial_u \mathcal{M}}{a^{D-2}\, r^{D-1}}\, \Big( 1 + \cO(r^{-1}) \Big) \, .
\ee
This term is compensated in \eqref{cons:u_dot} by the contribution in $\mathcal{M}$ introduced in $\Delta T_{ur}$ by \eqref{Tur_M}. This is the counterpart, in the conservation law, of the cancellation of the terms in $\mathcal{M}$ in the source of the last hypersurface equation: when $\nabla^\mu T_{\mu u}$ is expressed in terms of $T_{ur}$ it relies on the choice \eqref{Tur_M}, while it is manifest in its rewriting \eqref{cons:u}, where $S$ is chosen as independent source.

The combinations \eqref{cons:P} entering the left-hand sides of the previous conservation equations are such that the components $T_{uA}$ only enter \eqref{cons:A} through $\mathcal{P}_A$, and the component $T_{uu}$ only enters~\eqref{cons:u} through $\mathcal{P}_u$. Contrary to \eqref{cons:r}, these equations are therefore first-order radial equations, to be solved in this order, whose homogeneous solutions are proportional to $(ra)^{2-D}$. They fix the radial dependence of $T_{uA}$ and $T_{uu}$ up to $D-1$ integration functions, which we parametrise as
\be \label{fluxes}
\Delta T_{uA} = (ra)^{2-D}\, \mathcal{T}_{uA}(u,\mathbf{x}) + \cdots \, , \qquad
\Delta T_{uu} = (ra)^{2-D}\, \mathcal{T}_{uu}(u,\mathbf{x}) + \cdots \, ,
\ee
where the dots denote the other terms in the radial expansion, which are determined by the sources of the inhomogeneous equations. More precisely, the integration functions of \eqref{cons:A} and \eqref{cons:u} are the coefficients of $(ra)^{2-D}$ in $\mathcal{P}_A$ and $\mathcal{P}_u$, which differ from $\mathcal{T}_{uA}$ and $\mathcal{T}_{uu}$ by terms of the same order that are fixed by the other independent data (see the discussion of \eqref{balance_N} below). In a radial expansion, all other terms are fixed algebraically.

The conservation law thus eliminates $D$ of the components of the energy-momentum tensor, $h^{AB} T_{AB}$, $T_{uA}$ and $T_{uu}$, in terms of $T_{rr}$, $T_{rA}$, $S$ (or, equivalently, $T_{ur}$), of the traceless part of $T_{AB}$ and of the functions $\mathcal{T}_{uA}$ and $\mathcal{T}_{uu}$. The latter are compatible with the fall-offs \eqref{deltaT_fall-offs}, with the exception of $\mathcal{T}_{uu}$ for $D = 3$ and $k < 1$. Nevertheless, as discussed in Section~\ref{subsubsec:3D-gen}, the fall-off conditions \eqref{deltaT_fall-offs} on the energy-momentum tensor can be relaxed so as to accommodate all these integration functions for any $k > 0$ and for any $D \geq 3$. They enter precisely the order at which $E_{uA} = 0$ and $E_{uu} = 0$ are not implied by the other equations (cf.~\eqref{cons_A} and \eqref{cons_u}): as we shall see in Section~\ref{subsec:evolution}, they are part of the fluxes that drive the evolution of $\mathcal{N}_A$ and $\mathcal{M}$. For $a = 1$ and $D = 4$, $\mathcal{T}_{uA}$ and $\mathcal{T}_{uu}$ are the coefficients of $r^{-2}$ in $T_{uA}$ and $T_{uu}$, that is, the matter fluxes entering the Bondi balance laws.

At the leading orders, the fall-offs \eqref{deltaT_fall-offs} constrain instead the remaining free functions in the solution space. Denoting by $\Delta T^{(n)}_{\mu\nu}$ and $\Delta S^{(n)}$ the coefficients of $r^{-n}$ in $\Delta T_{\mu\nu}$ and in the combination~\eqref{deltaS}, the leading orders of \eqref{cons:A} and \eqref{cons:u} give
\be \label{cons:leading}
\begin{split}
\Delta T_{uA} & = - \frac{\partial_u \Delta T^{(1)}_{rA}}{(D-2)(k+1)} + \cO(r^{-1}) \, , \\[4pt]
\Delta T_{uu} & = - \frac{\partial_u \Delta S^{(2)} - 2\, U^A_{(1)}\, \partial_u \Delta T^{(1)}_{rA}}{2 \big[ (D-2)(k+1) - 1 \big]\, r} + \cO(r^{-2}) \, ,
\end{split}
\ee
where in the second expression we used the fall-off $\Delta T_{uA} = \cO(r^{-1})$. The fall-offs \eqref{deltaT_fall-offs} do not allow for terms of order $r^0$ in $\Delta T_{uA}$ and of order $r^{-1}$ in $\Delta T_{uu}$, so that both numerators must vanish, that is, $\partial_u \Delta T^{(1)}_{rA} = 0$ and $\partial_u \Delta S^{(2)} = 0$. The leading order of $E_{rA} = 0$ gives
\be \label{TrA_leading}
\Delta T^{(1)}_{rA} = - \frac{1}{2}\, (D-2)(k+1)\, q_{AB} U^B_{(1)} \, ,
\ee
while the leading order of $E_{ur} = 0$ gives
\be \label{S_leading}
\Delta S^{(2)} = (D-2)(k+1) \big[ (D-2)(k+1) - 1 \big] \big( 1 + V_{(-1)} \big) + \cdots \, ,
\ee
where the dots denote terms involving $U^A_{(1)}$. For any $D \geq 3$ and $k > 0$, this implies that the leading coefficients in \eqref{U_expansion} and \eqref{V_expansion} do not depend on the retarded time:
\be \label{stationary}
\partial_u U^A_{(1)} = 0 \, , \qquad \partial_u V_{(-1)} = 0 \, .
\ee
Note that these conditions only concern the leading-order coefficients of the expansion that are sourced by matter and they do not restrict $\mathcal{M}$ and $\mathcal{N}_A$, which appear at subleading orders for any $D \geq 3$ and $k>0$.

In analogy with our discussion of the radial component of the conservation law, when $T_{uA}$ and $T_{uu}$ are fixed in terms of other matter variables, the same equations may instead constrain the latter. For instance, for a perfect fluid \eqref{uu_norm} gives
\be \label{P_fluid}
\mathcal{P}_A = \frac{\mu\, u_A}{2\, u_r}\, \Big[ \frac{V}{r}\, u_r^2 + e^{2\beta} \big( a^2 + h^{BC} u_B u_C \big) \Big] , \qquad
\mathcal{P}_u = \frac{\mu\, u_u}{2\, u_r}\, \Big[ \frac{V}{r}\, u_r^2 + e^{2\beta} \big( a^2 + h^{BC} u_B u_C \big) \Big] ,
\ee
so that $\mathcal{P}_A$ and $\mathcal{P}_u$ are fixed by the fluid variables. Equations \eqref{cons:A} and \eqref{cons:u} then do not determine the radial dependence of $T_{uA}$ and $T_{uu}$, but rather the retarded-time evolution of $T_{rA}$ and $S$, as anticipated in the discussion of \eqref{cons:r}. Since their right-hand sides do not contain the retarded-time derivatives of $\beta$, $U^A$ and $V$, they give $\partial_u T_{rA}$ and $\partial_u S$ in terms of fields evaluated on the same hypersurface of constant $u$. The only other retarded-time derivatives appearing in these equations are indeed those of $T_{rr}$, which is either specified freely or determined by \eqref{cons:r}, and of $\gamma_{AB}$, which are fixed by the evolution equation \eqref{evol_gamma} discussed in Section~\ref{subsec:evolution}.
Once the sources~$T_{rr}$, $T_{rA}$ and $S$ are known on a given hypersurface, the conservation law thus determines them on the following one, on which the hypersurface equations can then be integrated, in agreement with the Bondi hierarchy. In this case, the functions $\mathcal{T}_{uA}$ and $\mathcal{T}_{uu}$ in \eqref{fluxes} are no longer independent data, since they are fixed by the fluid variables.

% -------
\paragraph{\boldmath Matter fluctuation accompanying $\mathcal{M}$.} Whether one takes~$S$ as independent source of \eqref{hyp_V} or adds the term \eqref{Tur_M} to a generic energy-momentum tensor, on a background with $\bar{\rho} + \bar{p} \neq 0$ the mass aspect $\mathcal{M}$ cannot be introduced without a matter perturbation at the same relative order. The origin is the same in both cases: $V$ enters the conservation law~\eqref{cons:r} explicitly, multiplied by $\bar{T}_{rr} = a^2 (\bar{\rho} + \bar{p})$, independently of this choice. Considering~$S$ as independent source does not remove the dependence of the energy-momentum tensor on $\mathcal{M}$: it moves it from the sources of the hypersurface equations to the components that are fixed by the conservation law. Indeed, when $T_{rr}$, $T_{rA}$ and $S$ do not depend on $\mathcal{M}$ and, as for these sources, neither does the traceless part of $T_{AB}$ (as is the case, e.g., for a perfect fluid, cf.~\eqref{TAB_fluid}), eq.~\eqref{cons:r} gives
\be \label{trace_M}
h^{AB}\, T_{AB} = - (k+1)\,\mathcal{M}\, e^{-2\beta}\, \partial_r \bigg[ \frac{(ra)^{4-D}\, T_{rr}}{\big( \partial_r(ra) \big)^2} \bigg] + \cdots \, ,
\ee
where the dots denote terms that do not depend on $\mathcal{M}$.
Moreover, the conservation law leaves undetermined the term of order $(ra)^{2-D}$ in $\Delta T_{uu}$, which is related to $\partial_u \mathcal{M}$ by the equation $E_{uu} = 0$. The flux-balance law \eqref{balance_M} below can thus be read either as an evolution equation for $\mathcal{M}$ or as fixing the matter flux that accompanies a given evolution of $\mathcal{M}$.
At leading order, the terms depending on $\mathcal{M}$ thus read
\be \label{TAB_M}
\Delta T_{AB} = \frac{(D-2)\, k(k+1)\, \mathcal{M}}{a^{D-2}\, r^{D-3}}\, q_{AB} + \cdots \, , \qquad
\Delta T_{uu} = - \frac{(D-2)(k+1)\, \partial_u \mathcal{M}}{(ra)^{D-2}} + \cdots \, ,
\ee
where the expression for $\Delta T_{uu}$ follows from \eqref{balance_M}, up to the terms denoted by dots therein.

To clarify the properties of the matter perturbation proportional to $\cM$ we now only focus on it, thus setting to zero all other perturbations in both the metric and the energy-momentum tensor.
On the FLRW background, characterised by the background energy and enthalpy densities
\be \label{rho_background}
\bar{\rho} = \frac{(D-1)(D-2)\, k^2}{2\, a^2\, (u+r)^2} \, , \qquad
\bar{\rho} + \bar{p} = \frac{(D-2)\, k\, (k+1)}{a^2\, (u+r)^2} \, ,
\ee
and for $\partial_u \mathcal{M} = 0$, the perturbations in \eqref{V_hom}, \eqref{Tur_M} and \eqref{TAB_M} can be interpreted, at leading order in $1/r$, as a perturbation of the energy density and of the pressure of the background fluid,
\be \label{rho_M}
\delta \rho = \delta p = \frac{(D-2)\, k(k+1)\, \mathcal{M}}{a^{D}\, r^{D-1}}\, \Big( 1 + \cO(r^{-1}) \Big) \, ,
\ee
accompanied by a radial perturbation of its velocity, while the deviations of these terms from the perfect-fluid form are suppressed by a further power of $1/r$. 
Using \eqref{V_hom} and \eqref{rho_background}, the pressure perturbation can be written at leading order as $\delta p = \frac{1}{2}\, (\bar{\rho} + \bar{p}) \big( 1 + \frac{V}{r} \big)$, which is proportional to the background enthalpy density and thus disappears for $\bar{\rho} + \bar{p} = 0$.
Let us stress that this characterises the $\mathcal{M}$-sourced perturbation, but it does not restrict the other fluctuations of the energy-momentum tensor, which we denote by $\Delta \widetilde{T}_{\mu\nu}$ in analogy with \eqref{Tur_M} and which can contain, e.g., anisotropic stresses of the same order as the background. An example of perturbation of this type is provided by cosmological Vaidya's solution \cite{Vaidya:1977zza}, as shown by its reparametrisation in retarded Bondi coordinates \cite{Enriquez-Rojo:2021blc}.

We now verify that the perturbation  \eqref{rho_M} does not spoil the energy conditions satisfied by the background. Indeed, the corrections it induces are suppressed by a factor of order $\mathcal{M} / (a^{D-2}\, r^{D-3})$ with respect to the background values \eqref{rho_background}, and this suppression also holds around configurations in which the other fluctuations $\Delta \widetilde{T}_{\mu\nu}$ are of the same order as the background. Consequently, any energy condition that is satisfied as a strict inequality at leading order in the absence of $\mathcal{M}$ continues to hold at large $r$, for any value and for either sign of $\mathcal{M}$. On the FLRW background this is the case for the null, weak and strong energy conditions for all $k > 0$, and for the dominant energy condition for $k > \frac{1}{D-2}$, i.e.\ for $w < 1$. For $k = \frac{1}{D-2}$, which includes a minimally coupled massless scalar field, the background saturates the dominant energy condition and \eqref{rho_M} preserves $\rho - p$ at leading order, while for $k < \frac{1}{D-2}$ this condition is already violated by the background. When $\partial_u \mathcal{M} \neq 0$, the term in $\Delta T_{uu}$ in \eqref{TAB_M} is instead a null-fluid contribution with energy density proportional to $- \partial_u \mathcal{M}$, whose ratio to $\bar{\rho}$ scales as $r^{4-D} a^{2-D}\, \partial_u \mathcal{M}$. It is therefore negligible at large $r$ for $D \geq 4$, and for $D = 3$ when $k > 1$. For $D = 3$ and $k < 1$ it is instead excluded by the fall-offs \eqref{deltaT_fall-offs}, which impose $\partial_u \mathcal{M} = 0$, while for $D = 3$ and $k = 1$ it is of the same order as the background. The energy-momentum tensor selected by \eqref{Tur_M} is therefore compatible with the fall-offs and with the energy conditions satisfied by the background, at least in a neighbourhood of null infinity, without any assumption on the nature of the fluctuations $\Delta \widetilde{T}_{\mu\nu}$, which in particular need not preserve the perfect-fluid form of the background.

For a perfect fluid parametrised as in Section~\ref{subsec:hypersurface}, the perturbation \eqref{rho_M} is realised as follows. The term in $\Delta T_{ur}$ introduced in \eqref{Tur_M} follows directly from \eqref{Tur_fluid}, without any variation of $\rho$, $p$, $u_r$ and $u_A$. Taking $T_{rr}$, $T_{rA}$ and $S$ as data that do not depend on $\mathcal{M}$, as discussed after \eqref{cons:r}, and assuming that $T_{rr}$ has no term whose retarded-time derivative enters \eqref{cons:r} at the order at which $\mathcal{M}$ appears, the pressure and the other fluid variables acquire instead terms proportional to $\mathcal{M}$, which are fixed by \eqref{trace_M}. Since the trace of \eqref{TAB_fluid} gives $(D-2)\, a^2 p = h^{AB} T_{AB} - h^{AB} T_{rA} T_{rB} / T_{rr}$, at leading order one obtains
\be \label{fluid_M}
\delta \rho = \delta p = \frac{(D-2)\, k(k+1)\, \mathcal{M}}{a^D\, r^{D-1}} + \cdots \, , \qquad
\delta u_i = - \frac{\delta p}{\mu}\, u_i + \cdots \, , \qquad i \in \{ r, A \} \, ,
\ee
where the relation between $\delta\rho$ and $\delta p$ follows from \eqref{S_fluid}, and the one for the velocity from \eqref{T_fluid_r}. This holds for any leading behaviour of the fluid variables compatible with the fall-offs and, on the FLRW background, it reproduces \eqref{rho_M}, with $\delta u_r = \mathcal{M}\, a^{3-D} r^{3-D} + \cdots$. The function $\mathcal{M}$ and the perturbation of the fluid that it induces thus describe a single datum. For $D = 3$, these are the relations of Section~\ref{subsubsec. 3D-fluid}, where the conditions that we obtained here by keeping $T_{rr}$, $T_{rA}$ and $S$ fixed follow instead from the fall-offs of $T_{rr}$ and $T_{r\phi}$ of what we call Coulombic ($m=2$) branch and from the absence of logarithmic terms in $V$.

Note that the perturbation \eqref{fluid_M} is compatible with a linear equation of state $\delta p = w\, \delta \rho$ for the fluctuations only if $w = 1$, i.e.\ for $k = \frac{1}{D-2}$, as for a massless scalar field. 
More complicated equations of state could instead support $\mathcal{M}$: for instance, a non-barotropic fluid could do this through its additional thermodynamic variables, such as the entropy per particle, or through the relative densities of several components, provided that $\mathcal{M}$ is compatible with their own evolution equations (see, e.g., the reviews \cite{Kodama:1984ziu, Mukhanov:1990me, Malik:2008im}). Moreover, the incompatibility with
a linear equation of state relies on the assumption that $T_{rr}$ does not contain terms of order $a^{2-D} r^{1-D}$ or $a^{2-D} r^{-D}$, which are compatible with the fall-offs \eqref{deltaT_fall-offs} and would modify \eqref{cons:r} at the order at which $\mathcal{M}$ appears, therefore modifying \eqref{TAB_M} as well. For integer $(D-2)k$, such terms are part of the expansion of $T_{rr}$ in powers of $r$, so that the separation between the two branches on which the previous argument relies does not hold and linear equations of state with $w \neq 1$ would have to be reconsidered as well. We leave to future work the analysis of these options, as well as a classification of the matter models that can accommodate~$\mathcal{M}$.

%%%%%%%%%%%%%%%%%%%%%%%%%%%%%%%%%%%%%%%%%%%%%%%%%%%%%%%%%%
\subsection{Evolution equations} \label{subsec:evolution}

When the hypersurface equations are satisfied and the energy-momentum tensor is conserved, the contracted Bianchi identities \eqref{cons_r}--\eqref{cons_u} leave as independent equations the traceless part of $E_{AB} = 0$ and the equations $E_{uA} = 0$ and $E_{uu} = 0$ at order $(ra)^{2-D}$. Their analysis serves two purposes. On the one hand, it allows one to identify the data that describe gravitational radiation reaching null infinity. On the other hand, and independently of the latter, it provides evolution equations for the aspects $\mathcal{M}$ and $\mathcal{N}_A$ introduced in Section~\ref{subsec:hypersurface}.

% -------
\paragraph{\boldmath Equation $E_{\langle AB \rangle} = 0$.} We denote by $X_{\langle AB \rangle} = X_{AB} - \frac{1}{D-2}\, h_{AB}\, h^{CD} X_{CD}$ the traceless part of a symmetric tensor with respect to $h_{AB}$. Since the traceless part of the Einstein tensor coincides with that of the Ricci tensor, using \eqref{app:RAB_det} the traceless part of $E_{AB} = 0$ can be cast in the form
\be \label{evol_gamma}
2\, (ra)^{\frac{2-D}{2}}\, \partial_r \Big[ \frac{(ra)^{\frac{D-2}{2}}}{r}\, L^A{}_B \Big] + \frac{2}{r^3}\, \big[ K , L \big]^A{}_B
= e^{2\beta}\, h^{AC}\, T_{\langle CB \rangle} - h^{AC} \mathscr{S}_{CB} \, ,
\ee
where $[K,L]^A{}_B = K^A{}_C L^C{}_B - L^A{}_C K^C{}_B$, while $\mathscr{S}_{AB}$ collects the contributions that do not involve derivatives with respect to the retarded time and is given in \eqref{app:S_AB}. Since $\bar{T}_{AB}$ is proportional to $q_{AB}$, on the right-hand side of \eqref{evol_gamma} the background energy-momentum tensor only contributes via $\gamma_{AB} - q_{AB}$, so that $T_{\langle AB \rangle} = \Delta T_{\langle AB \rangle} + \cO(r^{-1})$. Compared with the asymptotically flat case, the factor $r^{\frac{D-2}{2}}$ is replaced by $(ra)^{\frac{D-2}{2}}$ in the first term on the left-hand side, and the coefficients in front of the sources are modified. When $D = 3$ all terms in \eqref{evol_gamma} vanish identically, compatibly with the absence of gravitational radiation.

Eq.~\eqref{evol_gamma} is a first-order differential equation for $L^A{}_B$, that is, for $\partial_u \gamma_{AB}$. On a hypersurface of constant $u$, the hypersurface equations determine $\beta$, $U^A$ and $V$ in terms of $\gamma_{AB}$, of the energy-momentum tensor and of the integration functions $\mathcal{M}$ and $\mathcal{N}_A$. Hence $K^A{}_B$ and the right-hand side of \eqref{evol_gamma} are known functions of $r$, and eq.~\eqref{evol_gamma} can be seen as a linear equation for $L^A{}_B$. It takes a simple form in terms of
\be \label{L_rescaled}
\mathcal{L}^A{}_B := \frac{(ra)^{\frac{D-2}{2}}}{r}\, L^A{}_B = \frac{(ra)^{\frac{D-2}{2}}}{2}\, \gamma^{AC} \partial_u \gamma_{CB} \, .
\ee
Multiplying eq.~\eqref{evol_gamma} by $\frac{1}{2}\, (ra)^{\frac{D-2}{2}}$, one obtains
\be \label{evol_L}
\partial_r \mathcal{L}^A{}_B + \frac{1}{r^2}\, \big[ K , \mathcal{L} \big]^A{}_B = \mathcal{J}^A{}_B \, , \qquad
\mathcal{J}^A{}_B := \frac{(ra)^{\frac{D-2}{2}}}{2} \Big( e^{2\beta}\, h^{AC}\, T_{\langle CB \rangle} - h^{AC} \mathscr{S}_{CB} \Big) \, .
\ee
For $a = 1$ and $D = 4$ this is eq.~(4.43) of \cite{Barnich:2010eb}. There, the general solution is written in terms of a path-ordered exponential, and it contains a symmetric traceless integration function that is identified with the news.

Alternatively, \eqref{evol_L} can be solved order by order in $r$, by introducing
\be \label{L_expansion}
\mathcal{L}^A{}_B = \sum_n r^n\, \ell_{(n)}{}^A{}_B \, , \qquad
\mathcal{J}^A{}_B = \sum_n r^{n-1}\, j_{(n)}{}^A{}_B \, , \qquad
K^A{}_B = \sum_{n \geq 0} r^{-n}\, K_{(n)}{}^A{}_B \, ,
\ee
where the exponents need not be integers. The expansion of $\mathcal{L}^A{}_B$ is bounded from above: $\partial_u \gamma_{AB} = \cO(r^{-1})$ by \eqref{fall-offs_2}, and
\be \label{ra_power}
(ra)^{\frac{D-2}{2}} = r^{\frac{(D-2)(k+1)}{2}} \big( 1 + \cO(u/r) \big) \, ,
\ee
so that $\mathcal{L}^A{}_B = \cO\big(r^{\frac{(D-2)(k+1)}{2}-1}\big)$. Eq.~\eqref{evol_L} then gives
\be \label{L_recursion}
n\, \ell_{(n)}{}^A{}_B = j_{(n)}{}^A{}_B - \sum_{p \geq 0} \big[ K_{(p)} , \ell_{(n+p+1)} \big]^A{}_B \, .
\ee
Since $K^A{}_B = \cO(1)$ thanks to \eqref{gamma-expansion}, the commutator in \eqref{evol_L} is suppressed by $r^{-2}$ with respect to $\partial_r \mathcal{L}^A{}_B$. In \eqref{L_recursion} it therefore only involves coefficients $\ell_{(n')}$ with $n' > n$, which have already been determined when one proceeds from the leading order downwards. Eq.~\eqref{L_recursion} thus fixes all $\ell_{(n)}{}^A{}_B$ with $n \neq 0$, while $\ell_{(0)}{}^A{}_B$ is not constrained.\footnote{When $\frac{(D-2)(k+1)}{2}$ is an integer, the expansion of $\mathcal{L}^A{}_B$ in powers of $r$ can also contain the exponent $n = 0$ in the terms fixed by the sources. Eq.~\eqref{L_recursion} at $n = 0$ then requires its right-hand side to vanish. Otherwise, $\mathcal{L}^A{}_B$ must include a term proportional to $\ln r$, as happens for the sources of \eqref{hyp_U} and \eqref{hyp_V} discussed in footnotes~\ref{log-U} and~\ref{log-V}.} For $k = 0$ and $D = 4$ this corresponds to the order $r^{-1}$ in $\gamma_{AB}$, so that the free coefficient is the retarded-time derivative of the shear tensor $C_{AB}$ in \eqref{KL_leading}, that is, the Bondi news. For $k > 0$ and $D \geq 4$, instead, $\frac{(D-2)(k+1)}{2} > 1$, and $C_{AB}$ can no longer carry free radiative data.

The free data are therefore encoded in $\ell_{(0)}{}^A{}_B =: \frac{1}{2}\, N^A{}_B(u,\mathbf{x})$, where $N_{AB}$ is symmetric and traceless with respect to $q_{AB}$. As such, it has $D(D-3)/2$ independent components, corresponding to the graviton degrees of freedom. This contribution enters the expansions of $L^A{}_B$ and $\partial_u \gamma_{AB}$ as
\be \label{news}
L^A{}_B = \frac{r}{2}\, (ra)^{\frac{2-D}{2}}\, N^A{}_B + \cdots
\qquad \Longleftrightarrow \qquad
\partial_u \gamma_{AB} = (ra)^{\frac{2-D}{2}}\, N_{AB} + \cdots \, ,
\ee
where the dots denote terms of both higher and lower order in $r$ that are fixed by eq.~\eqref{L_recursion}.
In particular, note that if the right-hand side of \eqref{evol_gamma} vanishes up to a given order, all coefficients of $\gamma_{AB}$ of order $r^{-p}$ with $p < \frac{(D-2)(k+1)}{2}$ are independent of $u$ up to that order, while the retarded-time derivatives of those with $p > \frac{(D-2)(k+1)}{2}$ are determined by $N_{AB}$.

The new integration function $N_{AB}$ corresponds to the Bondi news for $k=0$ and $D=4$, while the previous considerations show that describing gravitational radiation requires a new branch in the expansion of the transverse metric,
\be \label{gamma_rad}
\gamma_{AB} = q_{AB} + \frac{1}{r}\, C_{AB} + \cO(r^{-2}) + (ra)^{\frac{2-D}{2}} \Big[ \mathscr{C}_{AB}(u,\mathbf{x}) + \cO(r^{-1}) \Big] + \cdots \, ,
\ee
where $N_{AB} = \partial_u \mathscr{C}_{AB}$. In analogy with \eqref{U_expansion} and \eqref{V_expansion}, the dots denote terms of the form $a^{\frac{(2-D)m}{2}}\, r^{-n}$ with $m \geq 2$, which are generated by the non-linearity of the field equations.
The new branch is compatible with the fall-offs \eqref{fall-offs_2} for any $D \geq 4$ and $k > 0$. The radiative data decay as $(ra)^{\frac{2-D}{2}}$, that is, with the appropriate power of the areal radius $ra$ of the spheres at constant $u$ and $r$. For $D = 4$, this is the radial decay of the amplitude of linearised metric fluctuations in an expanding universe \cite{Chu:2015yua}. As for the Bondi aspects, for generic values of $k$ the exponent $\frac{(D-2)(k+1)}{2}$ is not an integer and the radiative branch does not overlap with the expansion in powers of $r$, while the two mix when it is an integer.

% -------
\paragraph{\boldmath Equations $E_{uu} = 0$ and $E_{uA} = 0$.} According to \eqref{cons_A} and \eqref{cons_u}, when the energy-momentum tensor is conserved these equations only have to be imposed at order $(ra)^{2-D}$. This is precisely the order at which the retarded-time derivatives of the functions $\mathcal{N}_A$ in \eqref{N_homogeneous} and $\mathcal{M}$ in \eqref{V_hom} enter $E_{uA}$ and $E_{uu}$. Moreover, these derivatives enter neither the traceless part of $E_{AB} = 0$ nor the conservation law, when the latter is written in terms of $S$ as in \eqref{cons:r}, \eqref{cons:A} and \eqref{cons:u} (see the discussion after \eqref{dot_Tur}). The evolution of $\mathcal{M}$ and $\mathcal{N}_A$ is thus determined by the equations $E_{uu} = 0$ and $E_{uA} = 0$ alone.

For generic values of $k$, at this order the equation $E_{uu} = 0$ gives
\be \label{balance_M}
(D-2)(k+1)\, \partial_u \mathcal{M} = - \mathcal{T}_{uu} + \mathcal{F}_{uu}[\mathscr{C}] + \cdots \, ,
\ee
with $\mathcal{T}_{uu}$ defined in \eqref{fluxes}, while the equation $E_{uA} = 0$ gives
\be \label{balance_N}
\partial_u \mathcal{N}_A = \partial_A \mathcal{M} + (D-2)(1-k^2)\, \mathcal{M}\, U_{(1) A} - \mathcal{T}_{uA} + \mathcal{F}_{uA}[\mathscr{C}] + \cdots \, .
\ee
Here $\mathcal{F}_{uu}$ and $\mathcal{F}_{uA}$ collect the contributions of the radiative branch in \eqref{gamma_rad}. Since the latter is proportional to $(ra)^{\frac{2-D}{2}}$, for generic values of $k$ they are quadratic in $\mathscr{C}_{AB}$, while linear terms, such as those entering the usual Bondi mass-loss formula, only appear when $\frac{(D-2)(k+1)}{2}$ is an integer. Since $\mathscr{C}_{AB}$ and $N_{AB}$ contribute at the same order to $K^A{}_B$ and $L^A{}_B$, $\mathcal{F}_{uu}$ and $\mathcal{F}_{uA}$ may also contain $\mathscr{C}_{AB}$ without retarded-time derivatives.
The dots denote instead possible non-linear terms in the other metric functions.

In $D=3$ and $D=4$, the latter non-linear contributions are absent with the fall-offs adopted in Section~\ref{sec:solution_space}, in which the relevant branches start at the next order. For $\mathscr{C}_{AB} = 0$, eqs.~\eqref{balance_M} and \eqref{balance_N} then reduce to eqs.~\eqref{gen3:balances} and \eqref{gen4:balances} discussed below.
The structure of the terms in $\partial_u \mathcal{M}$, $\partial_u \mathcal{N}_A$ and $\partial_A \mathcal{M}$ can be fixed by looking at the linearisation of $E_{uu}$ and $E_{uA}$ around the FLRW background, using the $r$-dependence of the homogeneous solutions \eqref{N_homogeneous} and \eqref{V_hom}. The second term on the right-hand side of \eqref{balance_N} also has a simple origin. The conservation law \eqref{cons:A} is a radial equation for the combination $\mathcal{P}_A$ defined in \eqref{cons:P}, rather than for $T_{uA}$. Using \eqref{V_hom}, \eqref{TAB_M} and the leading order of $E_{rA} = 0$, the coefficient of $(ra)^{2-D}$ in $\mathcal{P}_A$ is $\mathcal{T}_{uA} - (D-2)(1-k^2)\, \mathcal{M}\, U_{(1) A}$, which reproduces the combination entering \eqref{balance_N}. 

Eqs.~\eqref{balance_M} and \eqref{balance_N} are the flux-balance laws for the mass and angular-momentum aspects. The energy-momentum tensor only enters them via the integration functions of its conservation law, and in the absence of radiation the mass aspect decreases whenever $\mathcal{T}_{uu} \geq 0$. For $a = 1$ and $D = 4$, eq.~\eqref{balance_M} reproduces the Bondi mass-loss formula.
Whether for $k > 0$ the function $\mathcal{F}_{uu}$ still contains a negative-definite term in $N_{AB}$ requires its explicit expression. For $D = 3$ there is no radiative branch, and for $k < 1$ the fall-offs \eqref{deltaT_fall-offs} impose $\mathcal{T}_{uu} = 0$, so that $\mathcal{M}$ does not depend on $u$.
Moreover, the components of the energy-momentum tensor that carry the integration functions of the conservation law, i.e.\ the fluxes $\mathcal T_{uu}$ and $\mathcal T_{uA}$ of \eqref{fluxes}, transform covariantly under the asymptotic symmetries \eqref{residual gauge diffeo}, which can be computed from $\delta_\xi T_{\mu\nu}=\mathcal L_\xi T_{\mu\nu}$. Introducing the weighted operator
\be\label{weighted_D_general}
\mathbb D_h X:=f\,\partial_uX+\mathscr L_YX+h\,\psi_Y X ,\qquad \psi_Y:=\cD_AY^A,
\ee
where $\mathscr{L}_Y$ is the angular Lie derivative, including its action on tensor indices, the coefficients of $(ra)^{2-D}$ in $\delta_\xi\Delta T_{uu}$ and $\delta_\xi\Delta T_{uA}$ transform as
\begin{subequations}\label{flux_transform}
\begin{align}
\delta_\xi\mathcal T_{uu}&=\mathbb D_{1+\frac{2w_k}{D-2}}\,\mathcal T_{uu} \, ,\label{flux_transform_uu}\\
\delta_\xi\mathcal T_{uA}&=\mathbb D_{1+\frac{w_k}{D-2}}\,\mathcal T_{uA}+\mathcal T_{uu}\,\cD_Af-2k^2\,\cM\,\cD_A\psi_Y \, ,\label{flux_transform_uA}
\end{align}
\end{subequations}
where we focussed on generic values of $k$, i.e.\ $(D-2)k\notin\mathbb N$, and we assumed $\mathscr{C}_{AB}=0$.
These expressions are consistent with the transformation laws of the Coulombic aspects, as required by their combined appearance in the flux-balance laws \eqref{balance_M} and \eqref{balance_N}:\footnote{For $D=3$, the one-form $\cN_A$ reduces to the scalar function $\mathcal N=\cN_\phi$; therefore $\mathbb D_1\cN_A$ becomes $\mathbb D_2\mathcal N$ as in~\eqref{gen3:Coulombic-transformation}. The same argument applies to $\cT_{uA}$.}
\begin{subequations}\label{aspects_transform}
\begin{align}
\delta_\xi \cM&=\mathbb D_{1+\frac{w_k}{D-2}}\,\cM \, ,\label{aspects_transform_M}\\
\delta_\xi \cN_A&=\mathbb D_{1}\,\cN_A+\big[(D-2)(k+1)+1\big]\,\cM\,\cD_Af \, .\label{aspects_transform_N}
\end{align}
\end{subequations}
The absence of field-independent terms in \eqref{flux_transform} distinguishes the fluxes from other matter perturbations, whose transformations contain inhomogeneous terms and which can therefore be generated by acting with the residual symmetries on the FLRW background (see Section~\ref{subsec. sol-3D} for a more detailed discussion of soft and hard modes in three-dimensional examples). The only terms in \eqref{flux_transform_uA} that do not involve $\mathcal T_{uA}$ are proportional to $\mathcal T_{uu}$ and $\cM$. They reflect the familiar mixing of the angular-momentum flux with the energy flux and with the mass under supertranslations and boosts. Since the transformation laws of $\cM$, $\cN_A$, $\mathcal T_{uu}$ and $\mathcal T_{uA}$ are homogeneous in these four quantities, non-vanishing values cannot be generated from the vacuum by residual gauge transformations. In the terminology of Section~\ref{subsubsec:3D-gen}, the Coulombic aspects $\cM$ and $\cN_A$ as well as the matter perturbations $\mathcal T_{uu}$ and $\mathcal T_{uA}$ are hard data, which is a necessary condition for the latter to carry radiative matter data that reach null infinity. Whether they actually do so depends on the specific matter dynamics.

Independently of the role of radiation, the previous analysis shows that, if one does not impose a constant equation of state, the functions $\mathcal{M}$ and $\mathcal{N}_A$ introduced by the hypersurface equations are not subject to any further constraint. The traceless part of $E_{AB} = 0$ only fixes the retarded-time derivatives of the coefficients of $\gamma_{AB}$, except at the radiative order, and it is absent for $D = 3$. For $D = 4$ we shall verify explicitly in Section~\ref{subsec:sol-4D} that, at the order at which $\mathcal{M}$ first appears, the equations $E_{AB} = 0$ do not involve $\mathcal{M}$ and $\mathcal{N}_A$, besides fixing the term in the trace of the energy-momentum tensor displayed in \eqref{TAB_M}. 
In the absence of radiation, and in the cases $D = 3$ and $D = 4$ that we analysed explicitly, the values of $\mathcal{M}$ and $\mathcal{N}_A$ at a given retarded time can thus be chosen arbitrarily, and their evolution is then determined by the fluxes $\mathcal{T}_{uu}$ and $\mathcal{T}_{uA}$, as for the Bondi aspects in asymptotically flat spacetimes. Further restrictions can only originate from the matter sector, when a specific model relates the components of the energy-momentum tensor to one another, as for the perfect fluid discussed in Section~\ref{subsec:Tmunu}.

%%%%%%%%%%%%%%%%%%%%%%%%%%%%%%%%%%%%%%%%%%%%%%%%%%%%%%%%%%%%%%%%%%%%
%%%%%%%%%%%%%%%%%%%%%%%%%%%%%%%%%%%%%%%%%%%%%%%%%%%%%%%%%%%%%%%%%%%%

\section{Asymptotic solution space} \label{sec:solution_space}

Section~\ref{sec:Bondi_hierarchy} shows that, for a generic value of the exponent $k$ in the conformal factor $a$ (cf.~\eqref{a}), the expansion in powers of $r$ must be complemented by an expansion in powers of $a$: gravitational radiation appears at order~$(ra)^{\frac{2-D}{2}}$ in $\gamma_{AB}$ (cf.~\eqref{gamma_rad}), while the mass and angular-momentum aspects appear via terms proportional to $a^{2-D}$ in $V$ and $U^A$, respectively (cf.~\eqref{V_expansion} and~\eqref{U_expansion}). Through the hypersurface equations and the non-linearity of Einstein's equations, each of these branches propagates to the other metric functions; for instance, the radiative branch \eqref{gamma_rad} sources~$\beta$ via the term in $K^A{}_B K^B{}_A$ in \eqref{hyp_beta} and $U^A$ via the term in $\mathscr{D}_B K^B{}_A$ in \eqref{hyp_U}. All metric functions and all components of the energy-momentum tensor can thus be expanded as 
\be \label{double_expansion}
f(u,r,\mathbf{x}) = \sum_{m \geq 0}\, a^{- \frac{m(D-2)}{2}} \sum_n r^{-n} f_{(m,n)}(u,\mathbf{x}) \, ,
\ee
where the terms with $m = 0$, which we call the leading branch, correspond to the expansion in integer powers of $r$ considered in \cite{Enriquez-Rojo:2020miw, Enriquez-Rojo:2021blc, Enriquez-Rojo:2022onp, EnriquezRojo:2022swn}, while radiation first enters at $m = 1$ and the Bondi-like aspects at $m = 2$, in what we call the Coulombic branch. For special values of $k$ the branches with $m > 0$ overlap with the expansion in powers of $r$, for instance when $\frac{(D-2)(k+1)}{2}$ is an integer for $m = 1$ and when $(D-2)\,k$ is an integer for $m = 2$, and in these cases logarithmic terms may also be required (see footnotes~\ref{log-U} and~\ref{log-V}).

The terms with $m$ odd are required to describe gravitational radiation, but one can consistently exclude them from the solution space. This however imposes the condition
\be \label{no_radiation}
\mathscr{C}_{AB} = 0 \quad \Rightarrow \quad N_{AB} = 0 \, ,
\ee
which is compatible with the asymptotic symmetries of our solution space, since the shear transforms as
\be
\delta_\xi \mathscr{C}_{AB} = \mathbb D_{\frac{D-6}{2(D-2)}}\, \mathscr{C}_{AB} \, ,
\ee
under diffeomorphisms generated by \eqref{residual gauge diffeo}, and where $\mathbb{D}_h$ is the operator defined in \eqref{weighted_D_general}. The radial expansion then only involves powers of $r^{-1}$ and of $a^{2-D}$, which considerably simplifies the analysis of the solution space and of the surface charges in Section~\ref{sec:charges}. For this reason, in the following we shall mainly focus on this consistent truncation of the solution space. For $D = 3$ the condition~\eqref{no_radiation} is not a restriction, since the transverse metric is fixed by the determinant condition, consistently with the absence of propagating degrees of freedom in three-dimensional gravity (see, e.g., \cite{Carlip:1998uc} for a review). In this case, the terms with odd $m$ in \eqref{double_expansion} can only be sourced by matter: they are present for the scalar field of Section~\ref{subsubsec:3D-scalar}, whose radiative datum enters at order $(ra)^{-1/2}$, while they are absent from the ansatz \eqref{falloff 3D} adopted below for non-integer $k$. For $D \geq 4$ the condition~\eqref{no_radiation} selects a sector that still contains the mass and angular-momentum aspects, but in which the retarded-time dependence of $\gamma_{AB}$ is entirely determined by the energy-momentum tensor. We defer to future work the analysis of the radiative branch and of its interplay with the Bondi aspects and the matter sector.

We now analyse this restricted solution space in detail for $D = 3$ and $D = 4$. The goal is twofold: on the one hand, we provide explicit solutions up to a certain order in the radial expansions, thus clarifying the structures emerging while solving Einstein's equations using the Bondi hierarchy of Section~\ref{sec:Bondi_hierarchy}. On the other hand, we profit from the simplifications brought by the absence of radiation to discuss the action of asymptotic symmetries on the solution space, allowing us to distinguish, at least in three dimensions, independent gravitational and matter fluctuations (the hard modes) from the vacuum orbit of the residual symmetries (the soft modes). Except in Section~\ref{subsubsec:3D-scalar}, we assume that $(D-2)k$ is not an integer, so that the leading and Coulombic branches do not overlap.
The Coulombic branch thus always corresponds to $m = 2$, i.e.\ to the factor $a^{-1}$ for $D = 3$ and $a^{-2}$ for $D = 4$, and the Coulombic order $(ra)^{2-D}$ to the labels $(2,D-2)$ in the expansion \eqref{double_expansion}. 
For the leading branch, $m = 0$, we drop the first label in the same expansion, so that $\Delta T^{(n)}_{\mu\nu}$, $U^A_{(n)}$ and $V_{(n)}$ are the coefficients of~$r^{-n}$ already used in Section~\ref{sec:Bondi_hierarchy}.

%%%%%%%%%%%%%%%%%%%%%%%%%%%%%%%%%%%%%%%%%%%%%%%%%%%%%%%%%%%%%%%%%%%%

\subsection{Three dimensions} \label{subsec. sol-3D}

We now specialise the Bondi hierarchy of Section~\ref{sec:Bondi_hierarchy} to three spacetime dimensions, with~$x^\mu = (u,r,\phi)$ and $\phi \sim \phi+2\pi$ the celestial angular coordinate. In this case the determinant condition completely fixes the transverse metric, $\gamma_{\phi\phi}=1$, and the metric involves only the three functions~$\beta$, $U \equiv U^\phi$ and $V$. A three-dimensional asymptotically FLRW solution space was previously investigated in~\cite{Campoleoni:2026abr} for $k=1$, with matter given either by a free scalar field or by its electromagnetic dual. We first revisit the scalar construction, emphasising the features relevant to the Bondi hierarchy. We then consider a class of perfect-fluid sources at positive non-integer $k$, before removing this constitutive restriction and discussing generic matter. These steps distinguish the consequences of a particular matter realisation from the model-independent asymptotic  constraints induced by Einstein's equations.

As shown in Section~\ref{subsec:residual-symmetries}, the three-dimensional boundary conditions on the metric already admit arbitrary smooth superrotations. Whether these transformations preserve the complete solution space nevertheless depends on the boundary conditions imposed on the matter fields, and hence on their energy-momentum tensor. Throughout this subsection, we select matter sectors compatible with the full $\mathfrak{bms}_3^k$ residual algebra.

For non-integer $k$, the minimal ansatz involving the Bondi-like aspects contains, besides the leading branch, the Coulombic branch ($m=2$ in \eqref{double_expansion}), proportional to $a^{-1}$:
\begin{subequations}\label{falloff 3D}
\begin{align}
 \beta &=\sum_{n\geq1}\frac{\beta_{(n)}}{r^n}
     +a^{-1}\sum_{n\geq2}\frac{\beta_{(2,n)}}{r^n}
     +\cdots,\label{fall-off beta 3D}\\
 U&=\sum_{n\geq1}\frac{U_{(n)}}{r^n}
    +a^{-1}\left(-\frac{2\,\mathcal N}{(2+k)\,r^2}
    +\sum_{n\geq3}\frac{U_{(2,n)}}{r^n}\right)+\cdots,\\
 V&=\sum_{n\geq-1}\frac{V_{(n)}}{r^n}
    +a^{-1}\left(2r\mathcal M
    +\sum_{n\geq0}\frac{V_{(2,n)}}{r^n}\right)+\cdots,
\end{align}
\end{subequations}
where $\mathcal{M}$ and $\mathcal{N} \equiv \mathcal{N}_\phi$ are the Coulombic integration functions introduced in Section~\ref{subsec:hypersurface}, normalised as in \eqref{V_hom} and \eqref{U_expansion}. All coefficients depend on $(u,\phi)$ unless constrained by the field equations; the dots represent the higher branches of \eqref{double_expansion}, with even $m \geq 4$, i.e.\ higher powers of $a^{-1}$, with internal expansions in powers of $r$ that make them subleading.
The higher powers of $r$ in the Coulombic branches in $U$ and $V$ are those corresponding to the Coulombic data, while the fall-offs of the $a^{-1}$ branch in \eqref{fall-off beta 3D} can be fixed by requiring that the solution space be stable under the residual symmetries \eqref{residual gauge diffeo}. Since these vector fields depend on the metric, they inherit its branch structure. In particular, the term in $U$ in \eqref{xi^r} transfers the Coulombic function $\mathcal N$ to $\xi^r$. For non-integer $k$, inserting \eqref{falloff 3D} into \eqref{xi^r} gives, with $f:=T+w_k\,uY'$,
\begin{equation}\label{3D:xir-branch}
\xi^r=-\frac{r\,Y'}{1+k}+O(1)+a^{-1}\left(-\frac{2f'\,\mathcal N}{(1+k)(2+k)\, r} +O(r^{-2})\right)+\cdots.
\end{equation}
The variation of $g_{ur}=-a^2e^{2\beta}$ gives
\begin{equation}\label{3D:dbeta}
\delta_\xi\beta=\xi^\mu\partial_\mu\beta+\alpha\,(\xi^u+\xi^r)+\tfrac12\big(\partial_u\xi^u+\partial_r\xi^r\big)+\tfrac12\,r^2e^{-2\beta}\,U\,\partial_r\xi^\phi .
\end{equation}
Eventually, by expanding this expression one finds
\begin{equation}\label{3D:beta22-transform}
\delta_\xi\beta_{(2,2)}=\mathbb D_{(2+k)/(1+k)}\,\beta_{(2,2)}-\frac{2k}{(1+k)(2+k)}\,f'\,\mathcal N ,
\end{equation}
with $\mathbb D_h$ as in \eqref{weighted_D_general}. A configuration with $\mathcal N\neq0$ and $\beta_{(2,2)}=0$ is therefore mapped by any residual transformation with $f'\neq0$ to one with $\beta_{(2,2)}\neq0$. Stability under the residual symmetries thus requires the $a^{-1}$ branch of $\beta$ to start at order $r^{-2}$, and, by \eqref{hyp_beta}, the corresponding branch of $\Delta T_{rr}$ to start at order $a^{-1}r^{-4}$. Conversely, since no term of order $a^{-1}r^{-1}$ is generated, the branch of $\beta$ can consistently start at $r^{-2}$.

At $k=1$ the distinction between the two branches is no longer meaningful, and it will be reorganised explicitly in the scalar analysis. The details of the subleading branches and their possible resonances are collected in Appendix~\ref{app:generic3}.

%%%%%%%%%%%%%%%%%%%%%%%%%%%%%%%%%%%%%%%%%%%%%%%%%%%%%%%%%%%%%%%%%%%%

\subsubsection{Scalar matter} \label{subsubsec:3D-scalar}

The case $k=1$ is special from the perspective of the ansatz \eqref{falloff 3D}. Since $a = u+r$, the Coulombic branch becomes degenerate with the expansion in integer powers of $r^{-1}$, so that the Coulombic data can be accommodated within an ordinary power series. Despite this degeneracy, the $k=1$ model provides a useful starting point, since it supplies an explicit matter Lagrangian. It admits two matter descriptions related by scalar--electromagnetic duality, both analysed in~\cite{Campoleoni:2026abr}. Here we restrict ourselves to the scalar description, which avoids the additional gauge redundancy of the electromagnetic formulation, and we review only the ingredients needed to identify the independent asymptotic data and determine their evolution.

We thus consider Einstein gravity minimally coupled to a free massless scalar field $\Phi$, with Lagrangian density $\sqrt{-g} \left( \frac{1}{2}\, R - \frac{1}{4}\, \nabla^\mu \Phi\, \nabla_\mu \Phi \right)$ and energy-momentum tensor \eqref{T_scalar}. Whenever $\nabla_\mu \Phi$ is timelike, the latter takes the perfect-fluid form \eqref{Tmunu_fluid}, with
\begin{equation}\label{scalar field PF}
    \rho = p=-\frac14(\nabla\Phi)^2, \qquad u_\mu=-\frac{\nabla_\mu\Phi} {\sqrt{-(\nabla\Phi)^2}} \, ,
\end{equation}
where the sign is chosen so that $u^\mu$ is future-directed on the FLRW background. The scalar field thus behaves as an irrotational stiff fluid, with equation of state $p=\rho$, corresponding to $w=1$ and hence to $k=1$ in three dimensions. The background %scalar field supporting the 
FLRW solution fixes the metric to take the value \eqref{FLRW_Bondi} and the scalar field to take the value $\bar\Phi = 2 \ln \tau$, where $\tau = u + r$ is the conformal time of \eqref{FLRW_conformal}. The perfect-fluid parametrisation remains meaningful away from homogeneity and isotropy, and it therefore provides a natural bridge towards the non-integer $k$ sectors discussed in Sections~\ref{subsubsec. 3D-fluid} and~\ref{subsubsec:3D-gen}.

Assuming boundary conditions compatible with superrotations, as discussed in~\cite{Campoleoni:2026abr}, we expand the scalar field around its background configuration as
\begin{equation}
    \Phi(u,r,\phi) = 2\ln(u+r) + \sum_{n=0}^{\infty}\frac{\Phi_n(u,\phi)}{r^n} \, ,
\end{equation}
and we do not allow for additional logarithmic terms at subleading orders. At leading order, the Klein--Gordon equation $\Box\Phi = 0$ imposes $\partial_u\Phi_0=0$, so that we introduce the time-independent field~$\Phi_0 \equiv \psi(\phi)$. The next coefficient, $\Phi_1 \equiv C(u,\phi)$, is instead left unconstrained and constitutes the independent radiative spin-zero datum, with news
\begin{equation}
    N(u,\phi) \equiv \dot C(u,\phi) \, .
\end{equation}
Note that it enters $\Phi$ at order $r^{-1} \simeq (ra)^{-1/2}$, that is, at the same order $(ra)^{\frac{2-D}{2}}$ at which gravitational radiation enters the transverse metric for $D \geq 4$, cf.~\eqref{gamma_rad}. 
The next equation in the Klein--Gordon hierarchy already shows that no further free functions of $u$ are allowed:
\begin{equation}\label{scalar3:Phi2}
 2\dot\Phi_2=-(C+u\,\dot C) \quad \Rightarrow \quad
 \Phi_2=-\frac{1}{2}\,u\,C+\psi_2(\phi) \,. 
\end{equation}
Higher coefficients are similarly recursively constrained by the Klein--Gordon equation, up to angle-dependent integration functions.\footnote{Allowing an unrestricted $\psi_2$ generally forces logarithmic terms in the radial expansion. We therefore set it to zero as in~\cite{Campoleoni:2026abr}, while keeping all subleading angle-dependent integration functions.\label{nopsi2}} This restriction does not affect the freedom of $C(u,\phi)$, but it must be kept in mind when interpreting the solution space as a complete class of asymptotic fields.

Since the matter dynamics is explicitly specified, the scalar realisation allows one to identify an independent radiative degree of freedom and to study its contribution to the flux-balance laws and the associated covariant notion of news. This will not be possible at the same level of generality in the following subsections: without a prescribed equation of state, the perfect fluid and generic matter do not single out a universal radiative datum analogous to $C$. This does not exclude radiative degrees of freedom in these models, but their identification would require additional information on the matter sector.

\paragraph{Hypersurface equations.}

Following the Bondi hierarchy of Section~\ref{sec:Bondi_hierarchy}, we begin by solving the hypersurface equations. At the orders relevant for identifying the Coulombic data, one finds
\begin{subequations} \label{scalar with Psi0 solution space}
    \begin{align}
        \label{beta scalar}
        \beta &= \frac{C}{2r} -\frac{C(6u+C)}{16r^2} +\mathcal{O}(r^{-3}) \, ,\\
        U &= -\frac{\psi'}{r} +\frac{C'+u\psi'}{2\,r^2} +\frac{P}{r^3} +\mathcal{O}(r^{-4}) \, ,\\
        V &= r\left( -1+\frac{1}{2}(\psi')^2+\frac{3}{2}\psi'' \right) +2M +\mathcal{O}(r^{-1}) \, ,
    \end{align}
\end{subequations}
where a prime and a dot denote derivatives with respect to $\phi$ and $u$, respectively. The leading terms follow directly from the general analysis of Section~\ref{sec:Bondi_hierarchy}. Since $\Delta T^{(1)}_{r\phi} = \psi'$, the relation~\eqref{TrA_leading} gives~$U_{(1)} = - \psi'$. Moreover, the source $S = \frac{1}{2}\, h^{AB} \partial_A \Phi\, \partial_B \Phi$ of \eqref{hyp_V} does not depend on $V$~(cf.~\eqref{Tur_scalar}), and the leading order of \eqref{hyp_V} directly fixes $V_{(-1)}$ in terms of $\Delta S^{(2)} = \frac{1}{2}(\psi')^2$ and~$U_{(1)}$.

The functions $M(u,\phi)$ and $P(u,\phi)$ arise as radial integration functions and play the roles of the mass and angular-momentum aspects of the scalar model. They appear in the expansion in integer powers of $1/r$ because, at $k=1$, $a=u+r$ and the Coulombic branch of \eqref{falloff 3D} overlaps with the leading one:
\begin{equation} \label{scalar3:branch-degeneracy}
    -\frac{2\, a^{-1}\mathcal N}{3\,r^2} = -\frac{2\,\mathcal N}{3\,r^3} +\mathcal{O}(r^{-4}) \, , \qquad 2a^{-1}\mathcal M\,r = 2\mathcal M +\mathcal{O}(r^{-1}) \, .
\end{equation}
These are the radial orders at which $P$ and $M$ appear in~\eqref{scalar with Psi0 solution space}. This does not imply a direct identification with the Coulombic functions $\mathcal{M}$ and $\mathcal{N}$ of \eqref{falloff 3D}, since at $k = 1$ the same orders also receive contributions from the leading branch; for this reason we denote the scalar aspects by the upright letters $M$ and $P$. For comparison, setting~$k=0$ formally gives $a=1$, so that $- \mathcal N/r^2$ and $2\mathcal M r$ are, respectively, the conventional~$r^{-2}$ and $r$ orders of $U$ and $V$ in the asymptotically flat three-dimensional Bondi gauge~\cite{Barnich:2006av}. 

\paragraph{Conservation law and radiative data.}

For the free scalar field $\nabla^\mu T_{\mu\nu} = \frac{1}{2}\,\partial_\nu\Phi\,\Box\Phi$, so that, for a non-constant scalar configuration, the conservation of the energy-momentum tensor is equivalent to the Klein--Gordon equation and does not supply independent equations. In the language of Section~\ref{subsec:Tmunu}, its leading orders impose $\partial_u \Delta T^{(1)}_{r\phi} = \partial_u \Delta S^{(2)} = 0$, which here both follow from~$\partial_u \Phi_0 = 0$ since $\Delta T^{(1)}_{r\phi} = \psi'$ and $\Delta S^{(2)} = \frac{1}{2}(\psi')^2$, so that \eqref{stationary} holds. No equation constrains instead the retarded-time dependence of $C$, consistently with its interpretation as the independent spin-zero radiative datum, while the subsequent orders determine the retarded-time evolution of the higher coefficients $\Phi_{n}$ with $n \geq 2$, up to the corresponding angular integration functions.

\paragraph{Flux-balance laws.}

The remaining Einstein equations provide the flux-balance laws of the two Coulombic integration functions. In the present $k=1$ scalar model, the relevant contributions arise at order $r^{-2}$ in the $(uu)$- and $(u\phi)$-equations, yielding respectively
\begin{subequations} \label{scalar flux laws}
    \begin{align}
        \dot{M} &= -\frac{1}{4}\big(N^2+2N+N''\big) \nn \\
        &\quad  -\frac{1}{8}\Big[ 3(\psi'')^2 +3\psi'\psi''' +3\psi'''' -9(\psi')^2\psi'' +4(1+N)\big(\psi''-(\psi')^2\big) \Big] \, ,\\
        \dot{P} &= -\frac{1}{12} \big( 8M'-C'(1+7N)+3(u-C)N' \big) +\frac{1}{12}\psi' \big( 16M-13u+4C'' \big) \nn \\
        &\quad -\frac{1}{12}(u+C) \Big[ 2(\psi')^3 +6\psi''' -2\psi''\psi' -5\psi'(1+N) \Big] +\frac{1}{3}C' \big( \psi''-(\psi')^2 \big) \, .
    \end{align}
\end{subequations}
These equations are the $k=1$ counterparts of the balance laws \eqref{gen3:balances} derived below for non-integer $k$, which are the $D = 3$ case of \eqref{balance_M} and \eqref{balance_N}. 
At $k=1$, the degeneracy \eqref{scalar3:branch-degeneracy} causes contributions originating from distinct branches to mix at precisely the orders at which $M$ and $P$ appear. This explains why the balance laws~\eqref{scalar flux laws} are considerably more involved and depend directly on the radiative data~$C$ and $N$, as well as on the overleading field $\psi$. In particular, they cannot be obtained by simply setting~$k=1$ in \eqref{gen3:balances}: the separation into branches must first be reorganised. The physical interpretation nevertheless remains unchanged: the retarded-time evolution of the mass and angular-momentum aspects is governed by fluxes through null infinity.

\paragraph{Solution space.}

Collecting the results above, the scalar solution space may be parametrised as
\begin{equation}
    \mathcal{S}_{\mathrm{scalar}} = \left\{ M(u,\phi), P(u,\phi), \psi(\phi), C(u,\phi), \Phi_{n\geq3} \right\},
\end{equation}
subject to the evolution equations derived above. Here $N=\dot C$, while $\Phi_2$ is determined by~\eqref{scalar3:Phi2} with the condition $\psi_2=0$ motivated in footnote~\ref{nopsi2}. In particular, $C(u,\phi)$ carries the independent radiative scalar degree of freedom, whereas the retarded-time dependence of~$M$ and $P$ is governed by the flux-balance laws.

\paragraph{Gauge transformations.}

We now determine how the asymptotic data transform under residual diffeomorphisms. This will be useful for distinguishing the non-trivial action of residual symmetries from genuine radiative excitations, and it provides the starting point for the vacuum-orbit construction below. At null infinity, the residual transformations \eqref{residual gauge diffeo} are generated by the vector fields \eqref{residual diffeo on scri}, which for $D = 3$ and $k = 1$ read
\begin{equation} \label{scalar3:residual-boundary-generator}
    \xi\big|_{\scri^+}=f(u,\phi)\,\partial_u +Y(\phi)\,\partial_\phi \, , \qquad f(u,\phi)=T(\phi)+\frac32 uY'(\phi) \, ,
\end{equation}
where $3/2$ is the value at $k=1$ of the weight $w_k$ introduced in \eqref{supertranslation representation}. 
Acting on the scalar field and on the metric, and matching the coefficients of their large-$r$ expansions as in \cite{Campoleoni:2026abr}, yields the following transformations for the overleading scalar mode, the scalar shear and the news:
\begin{subequations} \label{scalar3:raw-scalar-laws}
    \begin{align}
        \delta_\xi\psi &=Y\psi'-Y' \, ,\label{scalar3:raw-psi-law}\\
        \delta_\xi C &=\mathbb D_{1/2}C +f+f''-2f'\psi'+\frac12uY' \, ,\label{scalar3:raw-C-law}\\
        \delta_\xi N &=\mathbb D_{2}N +2Y'-3Y''\psi'+\frac32Y''' \, ,\label{scalar3:raw-N-law}
    \end{align}
\end{subequations}
where $\mathbb D_{h}$ is the differential operator introduced in \eqref{weighted_D_general}.

Two features are worth emphasising. First, the inhomogeneous shift $-Y'$ in $\delta_\xi\psi$ shows that the condition $\psi=0$ is not preserved by arbitrary superrotations.  
Second, the terms independent of $N$ in \eqref{scalar3:raw-N-law} imply that the naive condition $N=0$ is not invariant either, so that the news cannot by itself characterise the absence of radiation in the presence of superrotations. Similarly, the inhomogeneous terms in the transformations of $M$ and $P$ should not be identified with those of the separated Coulombic branch at generic $k$. These observations motivate the construction of the vacuum orbit and of covariant radiative data.

\paragraph{Vacuum orbit and covariant radiative data.}

Following the construction of~\cite{Campoleoni:2026abr}, we use the orbit of the exact FLRW background under finite diffeomorphisms generated by \eqref{residual gauge diffeo} to identify the vacuum contributions to the scalar shear and to the Bondi-like aspects. This is closely related to the vacuum-orbit and covariant-news constructions for four-dimensional asymptotically flat spacetimes with extended or generalised BMS symmetries; see, for instance,~\cite{Compere:2016jwb,Compere:2018ylh}. 
Acting with the finite residual $\mathfrak{bms}_3^{k=1}$ transformations on the Einstein-scalar background produces a two-function family of solutions (see \cite{Campoleoni:2026abr} and Appendix~\ref{app:vacuum3long}). These are parametrised by the supertranslation field $\mathscr T(\phi)$ and the superboost field $\mathcal W(\phi)$, which transform as
\begin{equation} \label{scalar3:goldstone-law}
        \delta_\xi\mathcal W =Y\mathcal W'+Y' \, , \qquad
        \delta_\xi\mathscr T =\left(Y\partial_\phi-\frac32Y'\right)\mathscr T+T \, .
\end{equation}
Comparing the transformed fields with the scalar expansion used above yields $\psi_{\rm vac}=-\mathcal W$ and
\begin{equation} \label{scalar3:C-vac}
    C_{\rm vac} = 2\mathscr T'\mathcal W'+\mathscr T'' +(\mathscr T+u) \left[e^{2\mathcal W} +\frac34\big((\mathcal W')^2+2\mathcal W''\big)\right]-u \, .
\end{equation}
In particular, its retarded-time derivative only depends on the superboost field,
\begin{equation} \label{scalar3:N-vac}
    N_{\rm vac}\equiv\dot C_{\rm vac} =e^{2\mathcal W}-1 +\frac34(\mathcal W')^2+\frac32\mathcal W''.
\end{equation}
Thus $C_{\rm vac}$ may have a non-vanishing news $N_{\rm vac}$, which is independent of $u$, even though the configuration is generated entirely by a diffeomorphism of the exact FLRW solution. This illustrates concretely why $N$ by itself is not an invariant measure of radiation. The corresponding vacuum values $M_{\rm vac}$ and $P_{\rm vac}$ of the gravitational integration functions are given in \eqref{scalar3:MP-vac}.

The vacuum contribution~\eqref{scalar3:N-vac} singles out the covariant scalar news
\begin{equation} \label{scalar3:cov-news}
    \widehat N \equiv N-N_{\rm vac}\big|_{\mathcal W=-\psi} =\dot C+\frac32\psi''-\frac34(\psi')^2 +1-e^{-2\psi} \, ,
\end{equation}
where here and in the following we identify $\cW$ in all vacuum values of the fields with $- \psi$, in agreement with $\psi_{\rm vac}=-\mathcal W$.
Unlike $N$, this combination transforms homogeneously under the full residual symmetry algebra,
\begin{equation} \label{scalar3:cov-news-law}
    \delta_\xi\widehat N = \mathbb{D}_2 \widehat N \, .
\end{equation}
It reduces to the ordinary news $\widehat N=N$ when $\psi=0$ and vanishes on the entire vacuum orbit. In this three-dimensional scalar model, the $\psi$-dependent subtraction thus plays the role of the angular vacuum contribution that is removed by the Geroch construction in four dimensions \cite{Geroch:1977big, Compere:2018ylh}. The covariant condition $\widehat N=0$ therefore characterises the absence of scalar radiation. It does not, however, imply that the full solution belongs to the diffeomorphism orbit of FLRW. Indeed, it only fixes the retarded-time dependence of the scalar shear,
\begin{equation} \label{scalar3:non-rad-C}
    \widehat N=0 \qquad\Longrightarrow\qquad C(u,\phi)=C_0(\phi) +u\left[e^{-2\psi}-1 +\frac34(\psi')^2-\frac32\psi''\right],
\end{equation}
while membership in the orbit also requires $C_0$ to take the value fixed by~\eqref{scalar3:C-vac} for some $\mathscr T$, as well as the corresponding vacuum values of $M$ and $P$. In other words, the non-radiative sector can contain non-vacuum Coulombic excitations.

This distinction can be made more precise by subtracting the vacuum contributions from the Bondi-like aspects. Let $M_{\rm vac}[\mathcal W,C]$ and $P_{\rm vac}[\mathcal W,C]$ denote the functionals on the right-hand sides of~\eqref{scalar3:MP-vac}, with $C$ treated as an arbitrary scalar shear. We define
\begin{subequations} \label{scalar3:cov-aspects}
    \begin{align}
        \widehat{M} &\equiv M-M_{\rm vac}[-\psi,C] +\frac14(C+u)\widehat N\notag\\
        &=M-\frac u4-\frac12\psi'C' +\frac{u+C}{16} \left[4e^{-2\psi}-5(\psi')^2-6\psi''\right] +\frac14(C+u)\widehat N \, ,\label{scalar3:cov-M}\\
        \widehat{P} &\equiv -\frac32 \Big( P-P_{\rm vac}[-\psi,C] \Big) \notag\\
        &=-\frac32\, P+\frac38(u+3C)C' +\frac{9}{16}\, C(C+2u)\psi' \, .\label{scalar3:cov-P}
    \end{align}
\end{subequations}
Both improved aspects vanish on the complete vacuum orbit. The additional term proportional to~$\widehat N$ in $\widehat{M}$ leaves this property unchanged; its coefficient is chosen so that the improved aspects fit into the covariant transformation hierarchy discussed in \cite{Campoleoni:2026abr}, while $\widehat{P}$ is normalised as $\mathcal{N}$, cf.~\eqref{scalar3:branch-degeneracy}. One finds
\begin{subequations} \label{scalar3:cov-aspect-laws}
    \begin{align}
        \delta_\xi\widehat{M} &= \mathbb{D}_{5/2}  \widehat{M} -\frac{f'}{2}(\widehat N'+2\psi'\widehat N)\, ,\\
        \delta_\xi\widehat{P} &= \mathbb{D}_2 \widehat{P} +3f'\widehat{M} \, .
    \end{align}
\end{subequations}
Consequently, when $\widehat N=0$, the improved aspects transform among themselves without inhomogeneous radiative contributions. These laws anticipate the transformations \eqref{gen3:Coulombic-transformation} of the Coulombic functions for non-integer $k$: the weight $5/2$ of $\widehat{M}$ is the value of $(2+3k)/(1+k)$ at $k=1$, and the mixing coefficient $3$ is the value of $2+k$.

There is, nevertheless, an important distinction between the two constructions. At $k=1$, the $1/r$ expansion already contains the Coulombic data, and the vacuum values of $M$ and $P$ are non-trivial functions of $(\mathscr T,\mathcal W)$ because the leading and Coulombic branches coincide. At non-integer $k$, the Coulombic integration functions are instead identified in the separate~$a^{-1}$ branch, where they vanish on the vacuum orbit. One therefore cannot recover the full $k=1$ orbit by a naive substitution in the generic-$k$ expansion: the coincident radial orders must first be recombined. Finally, whenever $\nabla_{\!\mu}\Phi$ is timelike, the vacuum orbit admits the perfect-fluid interpretation \eqref{scalar field PF}. In the next subsection we retain the idea of a joint metric--matter vacuum orbit, but allow non-integer~$k$ and generic perfect-fluid perturbations.  
The subsequent extension to generic matter will keep the geometric orbit while no longer requiring the energy-momentum tensor to have perfect-fluid form.

%%%%%%%%%%%%%%%%%%%%%%%%%%%%%%%%%%%%%%%%%%%%%%%%%%%%%%%%%%%%%%%%%%%%
\subsubsection{Perfect fluid} \label{subsubsec. 3D-fluid}

A perfect fluid provides a natural intermediate step towards generic matter. In three dimensions, such a model is parametrised by four fluid variables. In analogy with Section~\ref{subsec:Tmunu}, we choose them to be the pressure $p$, the enthalpy density $\mu=\rho+p$ (which we use instead of the energy density for convenience), and the components $u_r$ and $u_\phi$ of the future-directed unit fluid velocity. The remaining component $u_u$ is fixed by the normalisation condition \eqref{uu_norm}. The FLRW background obeys $\bar p=\bar\rho/k$, but no equation of state is imposed on the perturbed fluid: $\mu$ and $p$ are independent variables, subject only to the conservation of the energy-momentum tensor, whose expression is given in \eqref{Tmunu_fluid}. We thus consider a class of perfect-fluid sources rather than a closed hydrodynamic model. 
In this subsection we take $k\notin\mathbb N$, which avoids degeneracies between branches and allows us to show explicitly how the first orders of the leading and Coulombic branches are solved. 

\paragraph{Asymptotic fluid data.}

Solving the equations of motion requires fall-off conditions for each branch of the radial expansion of the four fluid variables $p$, $\mu$, $u_r$ and $u_\phi$. 
The fall-offs detailed in \eqref{pf3:ansatz} below are motivated as follows. First, they are consistent with the boundary conditions \eqref{fall-offs_2} and \eqref{stress tensor variation fall-offs} that lead to the $\mathfrak{bms}^k_3$ asymptotic symmetries. In the leading branch ($m=0$), they are manifestly compatible with the fall-offs \eqref{fall-offs_2}, while the leading powers in the $r$ expansion within each branch with $m\geq1$ are chosen so that the solution space is stable under the full set of residual gauge diffeomorphisms, in agreement with the discussion at the beginning of Section~\ref{subsec. sol-3D}.
Second, we fix some of the leading asymptotic data so that they correspond to the FLRW vacuum orbit of the perfect fluid, which is presented in Appendix~\ref{app:vacuum3long}. The latter is parametrised by two angular functions, the superboost field $\mathcal W$ and the supertranslation field $\mathscr T$, and we require the perturbations of the hydrodynamic frame to enter at next-to-leading order with respect to the vacuum orbit. This parametrisation of the leading orders will allow us to discuss the role of soft modes in the solution space in Section~\ref{subsubsec:3D-gen}.

Including the first corrections in the leading and in the Coulombic ($m=2$) branches, we take
\begin{subequations} \label{pf3:ansatz}
    \begin{align}
        a^{-1} u_r &= \bigg( -e^{-\mathcal W}+\frac{\hat u_r^{(1)}}{r} +\mathcal O(r^{-2}) \bigg) +a^{-1}\mathcal O(1)+\cdots,\\
        a^{-1} u_\phi&= \bigg( \frac{r e^{-\mathcal W}\mathcal W'}{1+k} +\hat u_\phi^{(0)}+\mathcal O(r^{-1}) \bigg) +a^{-1}\mathcal O(r)+\cdots,\\
        a^2\mu &= \bigg( \frac{k(1+k)e^{2\mathcal W}}{r^2} +\frac{\mu^{(3)}}{r^3}+\mathcal O(r^{-4}) \bigg)+a^{-1}\bigg(\frac{\mu^{(2,2)}}{r^2} +\mathcal O(r^{-3})\bigg)+\cdots,\\
        a^2p &=\bigg(\frac{p^{(2)}}{r^2}+\mathcal O(r^{-3}) \bigg)+a^{-1}\bigg(\frac{p^{(2,2)}}{r^2} +\mathcal O(r^{-3})\bigg)+\cdots .
    \end{align}
\end{subequations}
At this stage, the coefficients $\hat u_r^{(1)}$, $\hat u_\phi^{(0)}$, $\mu^{(3)}$, $p^{(2)}$, $\mu^{(2,2)}$ and $p^{(2,2)}$ are functions of $(u,\phi)$; the constraints imposed by the equations of motion are derived below. Recall that the time component of the fluid velocity is fixed by~\eqref{uu_norm} (see also \eqref{app:3D:fluid-normalization}). The interpretation of $\mathcal W$ as the superboost field is discussed in the next subsection, more specifically around \eqref{Identification U-W}. Since $\mu = k(1+k)e^{2\mathcal W}a^{-2}r^{-2}\,[1+o(1)] > 0$ the selected fluid sector satisfies the null energy condition $T_{\mu\nu}\ell^\mu\ell^\nu = \mu\,(u_\mu\ell^\mu)^2\geq0$ for every null vector $\ell^\mu$ at sufficiently large $r$, in agreement with the general discussion of Section~\ref{subsec:Tmunu}.

\paragraph{Hypersurface equations.}

Solving the hypersurface equations gives
\begin{subequations} \label{pf3:metric}
    \begin{align}
        \beta &=\bigg(\frac{\beta_{(1)}}{r}+\mathcal O(r^{-2})\bigg) +a^{-1}\mathcal O(r^{-2})+\cdots,\\
        U &=\bigg(\frac{U_{(1)}}{r}+\frac{U_{(2)}}{r^2}+\mathcal O(r^{-3}) \bigg) +a^{-1}\bigg(-\frac{2\,\mathcal N}{(2+k)\,r^2} +\mathcal O(r^{-3})\bigg)+\cdots,\\
        \frac Vr &= \bigg( V_{(-1)}+\mathcal O(r^{-1}) \bigg)+a^{-1}\bigg(2\mathcal M+\mathcal O(r^{-1})\bigg)+\cdots,
    \end{align}
\end{subequations}
where
\begin{subequations} \label{pf3:leading-metric}
    \begin{align}
        \beta_{(1)}&=-ku+k e^{\mathcal W}\hat u_r^{(1)} -\frac{e^{-2\mathcal W}}{2(1+k)}\,\mu^{(3)} \, ,\\
        U_{(1)}&=\frac{2k}{1+k}\,\mathcal W' \, ,\label{pf3:b-w}\\
        \begin{split}
        V_{(-1)}&=e^{2\mathcal W}-\frac{2k}{1+k} -\frac{2p^{(2)}}{k(1+k)} +\frac{1+3k}{(1+k)^3}(\mathcal W')^2 -\frac{2(1+2k)}{(1+k)^2}\mathcal W''\\
        & =V^{\rm vac}_{(-1)}-\frac{2}{k(1+k)}\,\Pi \, .\label{pf3:v}    
        \end{split}
    \end{align}
\end{subequations}
In the last expression, we have used the notation $V_{(-1)}^{\text{vac}}$ of \eqref{Vlead Vac} to collect the terms that are not included in
\begin{equation}\label{pf3:pressure-departure}
 \Pi:=p^{(2)}-k e^{2\mathcal W} \,.
\end{equation}
This split will be useful in the next subsection when discussing the distinction between hard and soft modes. The coefficient $U_{(2)}$ is fixed by the subleading fluid data and is given in \eqref{app:3D:fluid-h-compact}. The fluid enters the hypersurface equations only through $T_{rr}$, $T_{r\phi}$ and the source \eqref{S_fluid} of the $(ur)$-equation, which in the variables of \eqref{pf3:ansatz} reads $S = \mu\,(a^2+ u_\phi^2/r^2)-2a^2p$; none of these quantities contains~$V$ or $U$. As anticipated in Section~\ref{subsec:hypersurface}, $\mathcal M$ is therefore a genuine integration function of \eqref{hyp_V}. In particular, the $(ur)$-equation does not involve $\mathcal M$ at order $a^{-1}r^{-2}$: once the equations of motion have fixed the leading $a^{-1}$ corrections to the velocity in terms of $\mu^{(2,2)}$, see \eqref{app:3D:fluid-velocity-coulombic}, the coefficient of $a^{-1}r^{-2}$ in $S$ reduces to $\mu^{(2,2)}-2\,p^{(2,2)}$. This coefficient must vanish, since it would otherwise generate a term in $a^{-1}\ln r$ in $V/r$ (see footnote~\ref{log-V}), so that
\begin{equation} \label{pf3:enthalpy-pressure}
    \mu^{(2,2)}=2\,p^{(2,2)} \, ,
\end{equation}
i.e.\ the coefficients of order $a^{-1}r^{-2}$ in $a^2\rho$ and $a^2p$ coincide. The term $-k(1+k)\mathcal M$ in $\Delta T_{ur}^{(2,2)}$ (cf.~\eqref{gen3:ur-coulomb}) then arises entirely from the term in $V$ in the normalisation \eqref{uu_norm}, in agreement with~\eqref{Tur_M} and with the discussion preceding \eqref{fluid_M}.

\paragraph{Conservation equations.}

At the leading orders, the remaining Einstein equations imply
\begin{equation} \label{pf3:ordinary-evolution}
    \partial_u p^{(2)}=0 \, ,\qquad \partial_u V_{(-1)}=0 \, ,\qquad \partial_u \beta_{(1)}=B_{\mathrm f}(\phi) \, ,
\end{equation}
with
\begin{equation} \label{pf3:Bf}
    B_{\mathrm f} =\frac12\left[p^{(2)}-k\big(V_{(-1)}+2\big) +\frac{k(1+4k)}{(1+k)^2}(\mathcal W')^2\right].
\end{equation}
The second condition is \eqref{stationary} and, by \eqref{pf3:v}, it implies the first one. Moreover, \eqref{pf3:leading-metric} determines~$\mu^{(3)}$ in terms of $\hat u_r^{(1)}$. The equation $\nabla_\mu  T^\mu{}_\phi=0$ governs the velocity combination
\begin{equation}\label{pf3:regular-combination}
 \chi_{\rm f}:=(1+k)\,\hat u_\phi^{(0)}+\mathcal W'\hat u_r^{(1)},
 \qquad
 \partial_u \chi_{\rm f}=J_{\rm f}(\phi),
\end{equation}
while the metric coefficient $U_{(2)}$ obeys $\partial_u U_{(2)}=J_U(\phi)$, with $J_{\rm f}$ and $J_U$ given in \eqref{pf3:Jf} and \eqref{pf3:Jh}. Both sources are determined by the stationary data $p^{(2)}$ and $\mathcal W$. 

Integrating the leading conservation equations \eqref{pf3:ordinary-evolution} gives
\begin{equation}\label{pf3:integrated-ordinary}
 \beta_{(1)}=\beta^0_{(1)}(\phi)+uB_{\rm f}(\phi)\,,
 \qquad
 \chi_{\rm f}=\chi_0(\phi)+uJ_{\rm f}(\phi)\,.
\end{equation}
Choosing $\hat u_r^{(1)}(u,\phi)$ as the independent velocity function, the remaining coefficients are reconstructed as
\begin{subequations}\label{pf3:regular-reconstruction}
\begin{align}
 \hat u_\phi^{(0)}
 &=\frac{\chi_0+uJ_{\rm f}-\mathcal W'\hat u_r^{(1)}}{1+k}\,,
 \\
 \mu^{(3)}
 &=2(1+k)e^{2\mathcal W}
   \left[k e^{\mathcal W}\hat u_r^{(1)}-ku-\beta^0_{(1)}-uB_{\rm f}\right].
\end{align}
\end{subequations}

In the Coulombic ($m=2$) branch, the radial component \eqref{cons:r} of the conservation law, which is algebraic at this order (equivalently, the transverse Einstein equation $E_{\phi\phi} = 0$), fixes
\begin{equation} \label{pf3:coulomb-fluid}
    p^{(2,2)}=k(1+k)\mathcal M \, , \qquad \mu^{(2,2)}=2k(1+k)\mathcal M \, .
\end{equation}
This relation determines the leading coefficients of the $a^{-1}$ branch of the fluid in terms of $\mathcal M$. Together with \eqref{pf3:enthalpy-pressure} and \eqref{app:3D:fluid-velocity-coulombic}, it shows that this branch carries no fluid data of its own: at leading order, it consists of the perturbation $\delta\rho=\delta p=k(1+k)\mathcal M/(a^3r^2)$, accompanied by corrections to the velocity that leave $T_{rr}$, $T_{r\phi}$ and the source \eqref{S_fluid} unaltered. This is \eqref{fluid_M} for $D=3$. It follows directly from \eqref{pf3:coulomb-fluid} that imposing the background relation $p=\rho/k$ on the perturbations sets~$\mathcal M=0$ for non-integer $k$, which is the case in which these equations hold. For integer $k$, the leading and Coulombic branches would instead merge and give rise to new constraint equations. Similarly, adding additional branches in the expansion of the energy-momentum tensor, as discussed in Section~\ref{subsec:Tmunu}, would also modify \eqref{pf3:coulomb-fluid} and require a new analysis.\footnote{For $k=1$ the constraint $(k-1)k(1+k)\mathcal M=0$ is empty, consistently with the discussion of a free scalar field in Section~\ref{subsubsec:3D-scalar}, which behaves as an irrotational stiff fluid with $p=\rho$. By contrast, a self-interacting scalar field does not fit in the present class of backgrounds: with a potential $\mathcal V(\Phi)$, one has $\rho=-\frac14(\nabla\Phi)^2+\mathcal V$ and $p=-\frac14(\nabla\Phi)^2-\mathcal V$, so that $w=p/\rho$, and hence $k$, is in general not constant.} This is not an inconsistency of the perfect-fluid Bondi-like hierarchy: it only shows that supporting the Coulombic sector for this family of matter models requires the perturbations to depart from the linear equation of state of the background.

\paragraph{Flux-balance laws.}

The matter coefficients entering the balance equations \eqref{gen3:balances} are
\begin{equation} \label{pf3:fluxes}
    \Delta T_{uu}^{(2,1)}=0 \, , \qquad \Delta T_{u\phi}^{(2,1)}=-2k^2\mathcal M\mathcal W' \, , \qquad \Delta T_{r\phi}^{(1)}=-k\mathcal W' \, .
\end{equation}
Consequently,
\begin{equation} \label{pf3:balances}
    \partial_u\mathcal M=0 \, , \qquad \partial_u\mathcal N=\mathcal M'+2k\mathcal M\mathcal W' \, ,
\end{equation}
or, equivalently,
\begin{equation} \label{pf3:integrated-balances}
    \mathcal M=\mathcal M(\phi) \, ,\qquad \mathcal N=\mathcal N_0(\phi) +u\left(\mathcal M'+2k\mathcal M\mathcal W'\right).
\end{equation}
The Bondi-like mass-loss equation \eqref{pf3:balances} thus implies mass conservation for the perfect fluids characterised by \eqref{pf3:ansatz}.

\paragraph{Solution space.} Including the Coulombic sector, the leading perfect-fluid data can be summarised as
\begin{equation}\label{pf3:solution-space}
 \mathcal S_{\rm fluid}^{\rm lead}
 =\big\{\mathcal W(\phi),p^{(2)}(\phi),\beta^0_{(1)}(\phi),\chi_0(\phi),
 \hat u_r^{(1)}(u,\phi),\mathcal M(\phi),\mathcal N_0(\phi);
 \ \text{higher constrained data}\big\}.
\end{equation}
The integration function $U^0_{(2)}$ of $U_{(2)}$ is fixed by $\beta^0_{(1)}$ and $\chi_0$ through the radial equations, see \eqref{app:3D:fluid-h0}, and is therefore not an additional datum. Similarly, $\mu^{(2,2)}$, $p^{(2,2)}$ and the leading $a^{-1}$ corrections to the velocity are not additional data, since they are fixed by $\mathcal M$ through \eqref{pf3:enthalpy-pressure}, \eqref{pf3:coulomb-fluid} and \eqref{app:3D:fluid-velocity-coulombic}. This list parametrises the orders of the expansion displayed here. Higher pressure and enthalpy coefficients remain subject to the subleading conservation equations, and a closed matter model would require an additional constitutive prescription. 

The distinction between hard and soft modes within the boundary data \eqref{pf3:solution-space} will be discussed directly in the next subsection, as a special case of the analysis of the vacuum orbit for a generic energy-momentum tensor.

%%%%%%%%%%%%%%%%%%%%%%%%%%%%%%%%%%%%%%%%%%%%%%%%%%%%%%%%%%%%%%%%%%%%

\subsubsection{Generic matter} \label{subsubsec:3D-gen}

We now remove the perfect-fluid restriction and consider a generic energy-momentum tensor $T_{\mu\nu}=\bar T_{\mu\nu}+\Delta T_{\mu\nu}$ within the ansatz~\eqref{falloff 3D}, characterised directly by its components $\Delta T_{\mu\nu}$, as in the discussion of sources depending on $V$ in Section~\ref{subsec:hypersurface}. No matter Lagrangian or constitutive relation are specified. As in the preceding subsection, we take $k>0$ with $k\notin\mathbb N$. Since the scalar and perfect-fluid examples have already illustrated the integration scheme for Einstein's equations, we display here directly the asymptotic solution space at the orders needed 
to characterise the Coulombic sector. Some subleading coefficients are collected in Appendix~\ref{app:generic3}.

The fall-offs of $\Delta T_{\mu\nu}$ in the leading and Coulombic branches are detailed in \eqref{app:3D:gen-matter-falloffs}. In particular, the leading branch of $\Delta T_{uu}$ starts at order $r^{-2}$, whereas its $a^{-1}$ branch may start at order $r^{-1}$:
\begin{equation} \label{gen3:Tuu-falloff}
    \Delta T_{uu} = \bigg( \frac{\Delta T_{uu}^{(2)}}{r^2}+\mathcal O(r^{-3}) \bigg) +a^{-1}\bigg(\frac{\Delta T_{uu}^{(2,1)}}{r} +\mathcal O(r^{-2})\bigg)+\cdots .
\end{equation}
This branch-wise bookkeeping must nevertheless be reconciled with the total fall-off $T_{uu}=\mathcal O(r^{-2})$ of~\eqref{stress tensor fall-offs}. Since $a^{-1}r^{-1}=r^{-1-k}(1+\mathcal O(r^{-1}))$, the coefficient $\Delta T_{uu}^{(2,1)}$ can be non-vanishing only if $k>1$. For $0<k<1$, to fulfil the fall-offs \eqref{stress tensor fall-offs} one should impose $\Delta T_{uu}^{(2,1)}=0$, and hence $\partial_u\mathcal M=0$ by~\eqref{gen3:mass-balance}. However, these conditions can be relaxed to accommodate such contributions within the solution space. This modification is consistent with the $\mathfrak{bms}_3^k$ residual symmetries: the branches with and without $a$ in \eqref{gen3:Tuu-falloff} are indeed mapped into each other at their leading orders, and the new fall-offs just allow the $a$-branch to be leading with respect to the one in $r$.

\paragraph{Hypersurface equations.}

Solving the $(rr)$-, $(r\phi)$- and $(ur)$-equations in turn gives
\begin{subequations} \label{gen3:metric}
    \begin{align}
        \beta &= \bigg( -\frac{\Delta T_{rr}^{(3)}}{2(1+k)r} +\mathcal O(r^{-2}) \bigg) +a^{-1}\mathcal O(r^{-2})+\cdots ,\label{gen3:beta}\\
        U &= \bigg( -\frac{2\Delta T_{r\phi}^{(1)}}{(1+k)r} +\mathcal O(r^{-2}) \bigg)+a^{-1}\bigg(-\frac{2\,\mathcal N}{(2+k)\,r^2} +\mathcal O(r^{-3})\bigg)+\cdots ,\label{gen3:U}\\
        \frac Vr &= \bigg( V_{(-1)}+\mathcal O(r^{-1}) \bigg)+a^{-1}\bigg(2\mathcal M+\mathcal O(r^{-1})\bigg)+\cdots ,\label{gen3:V}
    \end{align}
\end{subequations}
in agreement with \eqref{hyp_beta} and \eqref{TrA_leading}.
As in the general analysis of Section~\ref{subsec:hypersurface}, the boundary conditions exclude the order-one integration functions of $\beta$ and $U$, and the remaining integration functions $\mathcal N$ and $\mathcal M$ parametrise the Coulombic sector. The $(ur)$-equation further relates the matter coefficients to these metric data:
\begin{subequations} \label{gen3:ur-constraints}
    \begin{align}
        \Delta T_{ur}^{(2)} &=\frac{1+2k}{(1+k)^2} \left[ \big(\Delta T_{r\phi}^{(1)}\big)^2 -(1+k)\partial_\phi\Delta T_{r\phi}^{(1)} \right],\label{gen3:ur-ordinary}\\
        \Delta T_{ur}^{(2,2)}&=-k(1+k)\mathcal M.\label{gen3:ur-coulomb}
    \end{align}
\end{subequations}
The second relation is \eqref{Tur_M} for $D=3$: $\mathcal M$ and $\Delta T_{ur}^{(2,2)}$ are not independent, but describe a single datum of the coupled metric--matter system, whose compatibility with a given set of matter variables can only be assessed once the matter model is specified. The first relation instead displays a feature specific to $D = 3$. The coefficient of $1+V_{(-1)}$ on the left-hand side of \eqref{hyp_V} is cancelled at leading order by the background contribution $(1+V/r)\,\bar T_{rr}$ in \eqref{deltaS}, so that, when $\Delta T_{ur}$ is treated as an independent datum, the leading order of the $(ur)$-equation constrains $\Delta T_{ur}^{(2)}$ rather than fixing $V_{(-1)}$. In the language of Section~\ref{subsec:hypersurface}, $V_{(-1)}$ is the homogeneous solution \eqref{V_C}, which for $D = 3$ is fixed by the remaining Einstein equations, as we now show.

\paragraph{Conservation equations.}

Since there is no trace-free transverse Einstein equation in three dimensions, once the hypersurface equations hold, the remaining $(\phi\phi)$-equation is equivalent to the radial component \eqref{cons:r} of the conservation law. Its leading terms in the two branches give
\begin{subequations} \label{gen3:transverse}
    \begin{align}
        V_{(-1)} &=-1+\frac{\Delta T_{\phi\phi}^{(0)}}{k} +\frac{3\big(\Delta T_{r\phi}^{(1)}\big)^2}{k(1+k)^2} +\frac{\partial_u\Delta T_{rr}^{(3)}}{k(1+k)},\label{gen3:Vleading}\\
        \Delta T_{\phi\phi}^{(2,0)}&=k(1+k)\mathcal M,\label{gen3:angular-coulomb}
    \end{align}
\end{subequations}
where the second relation is \eqref{TAB_M} for $D=3$. The leading terms of the $(u\phi)$- and $(uu)$-equations, i.e.\ the conditions \eqref{stationary}, further impose
\begin{equation} \label{gen3:stationary-leading}
    \partial_u\Delta T_{r\phi}^{(1)}=0 \, , \qquad (1+k)\partial_u\Delta T_{\phi\phi}^{(0)} +\partial_u^2\Delta T_{rr}^{(3)}=0 \, ,
\end{equation}
which, together with~\eqref{gen3:Vleading}, imply $\partial_uV_{(-1)}=0$. Equivalently, the leading matter data can be organised as
\begin{equation} \label{gen3:B}
    \Delta T_{\phi\phi}^{(0)} =k\cB(\phi) -\frac{\partial_u\Delta T_{rr}^{(3)}}{1+k} \, , \qquad V_{(-1)} =-1+\frac{3\big(\Delta T_{r\phi}^{(1)}\big)^2}{k(1+k)^2} +\cB(\phi) \, .
\end{equation}
As in the perfect-fluid example, it is convenient to introduce the notation
\begin{equation} \label{gen3:W}
    \Delta T_{r\phi}^{(1)}=-k\mathcal W'(\phi),
\end{equation}
whose relation to the superboost field is discussed below: this notation anticipates the identification of $\Delta T_{r\phi}^{(1)}$ with $\mathcal W'$, as in the scalar case, where $\psi=-\mathcal{W}$. Subleading equations constrain further coefficients of the energy-momentum tensor: Appendix~\ref{app:generic3} gives the constraints on $\Delta T_{\phi\phi}^{(1)}$, $\Delta T_{\phi\phi}^{(2,1)}$ and $\Delta T_{u\phi}^{(1)}$, while we do not need an explicit expression for $\Delta T_{uu}^{(2)}$. 

\paragraph{Flux-balance laws.}

By \eqref{cons_A} and \eqref{cons_u}, when the energy-momentum tensor is conserved, the $(u\phi)$- and $(uu)$-equations only need to be imposed at order $(ra)^{-1}$, where they give
\begin{subequations} \label{gen3:balances}
    \begin{align}
        -(1+k)\partial_u\mathcal M &=\Delta T_{uu}^{(2,1)} \, ,\label{gen3:mass-balance}\\
        \partial_u\mathcal N &=\partial_\phi\mathcal M +2(k-1)\mathcal M\Delta T_{r\phi}^{(1)} -\Delta T_{u\phi}^{(2,1)} \, .\label{gen3:angular-balance}
    \end{align}
\end{subequations}
These are the mass and angular-momentum balance equations. They are the $D=3$ case of \eqref{balance_M} and \eqref{balance_N}, with $\mathcal T_{uu}=\Delta T_{uu}^{(2,1)}$ and $\mathcal T_{u\phi}=\Delta T_{u\phi}^{(2,1)}$, and without the additional terms denoted by dots there, which are excluded by the ansatz \eqref{falloff 3D}. Unlike in the two preceding examples, the fluxes are not expressed in terms of specified matter fields: in particular, the perfect-fluid relations~\eqref{pf3:fluxes} need not hold, and the mass aspect need not be time independent.

At the orders displayed, the solution is thus described by $\mathcal M$, $\mathcal N$, the time-independent data~$\Delta T_{r\phi}^{(1)}$ and $\cB$, and $\Delta T_{rr}^{(3)}$, together with further matter coefficients subject to the remaining constraints. The flux-balance equations determine the evolution of $\mathcal M$ and $\mathcal N$ once the corresponding matter fluxes are specified. This characterises the gravitational hierarchy within the chosen ansatz, rather than a complete matter phase space: identifying the independent propagating degrees of freedom requires additional matter dynamics. The terms retained in~\eqref{gen3:metric} determine the leading constraints, the two flux-balance equations and the finite Coulombic contribution to the Einstein--Hilbert surface charge discussed in Section~\ref{sec:charges}; the power counting establishing this statement, and the treatment of possible coincidences between higher branches for rational $k$, are discussed in Appendix~\ref{app:generic3}.

\paragraph{Action of the residual symmetries.}

In the previous paragraphs, we discussed the leading perturbations of the energy-momentum tensor. Under the residual symmetries \eqref{residual gauge diffeo}, they transform as $\delta_\xi T_{\mu\nu}=\mathscr{L}_\xi T_{\mu\nu}$.
The transformations of the leading matter coefficients that enter the hierarchy are given in \eqref{app:3D:gen-matter-transformation}, while the Coulombic functions transform as
\begin{equation} \label{gen3:Coulombic-transformation}
        \delta_\xi\mathcal M= \mathbb{D}_{(2+3k)/(1+k)} \mathcal M,\qquad
        \delta_\xi\mathcal N= \mathbb{D}_2 \mathcal N+(2+k)f'\mathcal M, \qquad f=T+w_k uY',
\end{equation}
with $\mathbb D_h$ defined in \eqref{weighted_D_general}. 
The last term in $\delta_\xi\mathcal N$ shows that the angular-momentum aspect mixes with the mass aspect, in agreement with the general discussion of Section~\ref{subsec:evolution}. Up to this mixing, these transformations are homogeneous, unlike those of the scalar functions $M$ and $P$ at $k=1$. This is an important advantage of keeping the Coulombic branch separated, with $k\notin \mathbb{N}$: the gravitational integration functions are identified without involving contributions from the leading, $m=0$ branch. In turn, the matter sources on the right-hand sides of~\eqref{gen3:balances} must transform compatibly with these equations, that is,
\begin{subequations} \label{gen3:flux-transform}
    \begin{align}
        \delta_\xi\Delta T_{uu}^{(2,1)} &= \mathbb{D}_{(3+5k)/(1+k)} \Delta T_{uu}^{(2,1)},\\
        \delta_\xi\Delta T_{u\phi}^{(2,1)} &= \mathbb{D}_{(3+4k)/(1+k)} \Delta T_{u\phi}^{(2,1)} -2k^2\mathcal M Y''+f'\Delta T_{uu}^{(2,1)}.
    \end{align}
\end{subequations}
These transformation laws are consistent with \eqref{flux_transform} for $D=3$.

\paragraph{Vacuum orbit: soft and hard modes.}
As already emphasised in Section~\ref{subsubsec:3D-scalar} for the scalar field, the FLRW metric written in Bondi gauge is not an isolated solution but a representative point of a whole family of solutions: the FLRW vacuum orbit. This orbit is generated by finite residual $\mathfrak{bms}_3^k$ transformations acting jointly on the FLRW background metric \eqref{FLRW_Bondi} and on its corresponding energy-momentum tensor \eqref{FLRW_T}. It is derived in Appendix~\ref{app:vacuum3long}, where it is shown that it is parametrised by the supertranslation and superboost fields $\mathscr T(\phi)$ and $\mathcal W(\phi)$, transforming as
\begin{equation}\label{gen3:goldstone}
    \delta_\xi\mathscr T =\left(Y\partial_\phi-w_k Y'\right) \mathscr T+T, \qquad \delta_\xi\mathcal W=Y\mathcal W'+Y'.
\end{equation}
We refer to the configurations that can be reached in this way as soft modes. On top of a given point of the orbit, the solution space contains genuine physical perturbations, such as matter fluctuations, gravitational radiation in $D\geq4$, or the Coulombic aspects, which we refer to as hard modes. The practical criterion distinguishing the two is the following. Given a coefficient $f_{(m,n)}$ of the asymptotic expansion \eqref{double_expansion}, we compare it with its value $f_{(m,n)}^{\rm vac}[\mathscr T,\mathcal W]$ on the vacuum orbit. If the orbit fields can be chosen such that $f_{(m,n)}=f_{(m,n)}^{\rm vac}$, the coefficient only carries soft data. If instead $f_{(m,n)}-f_{(m,n)}^{\rm vac}$ transforms homogeneously under the residual symmetries and cannot be set to zero by the remaining freedom in $\mathscr T$ and $\mathcal W$, it defines a hard mode, which no residual transformation can generate or remove. Note also that some coefficients $f_{(m,n)}$ can be decomposed into soft and hard contributions. For instance, as we have seen, the leading coefficient $\psi(\phi)$ in the scalar field expansion \eqref{scalar with Psi0 solution space} can be identified with $-\cW(\phi)$ (and is therefore a soft mode), whereas the scalar shear $C(u,\phi)$ receives contributions from both the soft and hard sectors.

Since the orbit is parametrised by only two functions of $\phi$, whereas the asymptotic solution space contains more independent data, the main question is which combinations of the leading coefficients can be absorbed into $\mathscr T$ and $\mathcal W$ by a residual gauge transformation \eqref{gen3:goldstone}. In the rest of this paragraph, we address this question for the leading coefficients $U_{(1)}$, $V_{(-1)}$ and $\beta_{(1)}$, comparing the three matter models discussed in this section. The values of these coefficients on the vacuum orbit are collected in Appendix~\ref{app:vacuum3long}.

We first consider $U_{(1)}$, the leading coefficient in the expansion of the Bondi function $U^\phi\equiv U$. By \eqref{gen3:U} and \eqref{gen3:stationary-leading}, $U_{(1)}=U_{(1)}(\phi)$ is time independent. Using its transformation law 
\begin{equation} \label{gen3:delta-U1}
\delta_\xi U_{(1)}
= \mathbb D_1 U_{(1)} + \frac{2k}{1+k}\,Y'' \, ,
\end{equation}
and vacuum value $U_{(1)}^{\rm vac}=\frac{2k}{1+k}\cW^{\prime}$, one finds that its deviation from the vacuum value transforms homogeneously:
\be \label{transfo delta U}
\delta_\xi \left(U_{(1)} - U_{(1)}^{\text{vac}} \right)
= \left(\mathscr{L}_Y + Y'\right)\left(U_{(1)} - U_{(1)}^{\text{vac}} \right).
\ee
Moreover, the conditions $U_{(1)}=U_{(1)}(\phi)$ and $U_{(1)}^{\rm vac}=\frac{2k}{1+k}\cW^{\prime}(\phi)$ show that one can impose the condition $U_{(1)}=U_{(1)}^{\rm vac}[\cW]$. This corresponds to a first-order equation for the arbitrary function $\cW(\phi)$, which is always solved locally by
\be\label{Identification U-W}
\cW(\phi)=\frac{1+k}{2k}\int_{\phi_0}^\phi U_{(1)}(\theta)\,\de \theta .
\ee
The leading shift can thus locally be absorbed into a choice of superboost field: $U_{(1)}$ selects the point of the vacuum orbit around which the solution is expanded. It can thus be chosen to be a soft mode and this identification is preserved by the residual symmetries as \eqref{transfo delta U} manifests.

The three matter models realise this identification in different ways. For the scalar field, the identification of $\psi(\phi)$ with the superboost field, $\psi=-\cW$, directly enforces $U_{(1)}=\cW'$ (at $k=1$), see the discussion after \eqref{scalar3:cov-news}. For the perfect fluid, the boundary conditions \eqref{pf3:ansatz} require the hydrodynamic frame to be built from perturbations that are subleading with respect to the velocity $u_\mu$ of the transported vacuum fluid, which again imposes $U_{(1)}=U_{(1)}^{\rm vac}[\cW]$, see \eqref{pf3:b-w}. Finally, for generic matter we have used precisely this freedom to parametrise $\Delta T^{(1)}_{r\phi}$ in terms of $\cW$ in \eqref{gen3:W}.

We now turn to $V_{(-1)}$, the leading coefficient of the Bondi function $V$. On-shell and on the vacuum orbit, it can be written respectively as
\be
V_{(-1)}=-1+\frac{3}{4k}\left( U_{(1)}\right)^2+\cB\,,\qquad \qquad V_{(-1)}^{\text{vac}}=-1+\frac{3 k}{(1+k)^2}\left(\cW^{\prime}\right)^2+\cB_{\text {vac}} \,,
\label{def B}
\ee
where $\cB=\cB(\phi)$ is the retarded-time integration constant arising from \eqref{gen3:B}. The two quadratic terms coincide once $U_{(1)}=U_{(1)}^{\rm vac}$, so that the information contained in $V_{(-1)}$ beyond $U_{(1)}$ is entirely captured by $\cB$. The latter transforms as
\be
\delta_\xi\cB=\left( \mathscr{L}_Y+2Y'\right)\cB + \frac{2(3+5k)}{(1+k)^3}\,\Delta T_{r\phi}^{(1)}\,Y^{\prime\prime}
+ \frac{2(k-1)}{1+k}\,Y^{\prime}
- \frac{2(1+2k)}{(1+k)^2}\,Y^{\prime\prime\prime},
\ee
while its value on the vacuum orbit is
\begin{equation} \label{B_vac}
(1+k)^3 \cB_{\text{vac}}=  \left(1-3 k^2\right)\left(\cW^{\prime}\right)^2
+(1+k)\left[\left(k^2-1\right)\left(e^{2 \cW}-1\right)-2(1+2 k) \cW^{\prime \prime}\right].
\end{equation}
The inhomogeneous terms in $\delta_\xi\cB$ are exactly reproduced by those of $\delta_\xi\cB_{\rm vac}$ once $\cW$ is identified through \eqref{Identification U-W}, so that

\be \label{transfo delta B}
\delta_\xi \left(\cB- \cB_{\text{vac}} \right)
= \left( \mathscr{L}_Y + 2Y'\right)\left(\cB- \cB_{\text{vac}}\right).
\ee
The crucial point is that, once $\cW$ has been used to absorb $U_{(1)}$, no freedom is left in the orbit to impose $\cB=\cB_{\rm vac}[\cW]$ as well, since $\cB_{\rm vac}$ does not depend on $\mathscr T$. The covariant combination $\cB-\cB_{\rm vac}$ is therefore a hard mode in general. Equivalently, one could invert \eqref{B_vac} and use $\cB$, rather than~$U_{(1)}$, to define the superboost field; the hard datum would then be carried by $U_{(1)}-U_{(1)}^{\rm vac}$. Which of the two coefficients is called soft is thus a matter of parametrisation, but the leading data $\big(U_{(1)},\cB\big)$ always contain one soft and one potential hard combination: they cannot both be generated by residual transformations. The scalar field and the perfect fluid illustrate the two possible outcomes.

For the scalar field, both $U_{(1)}=U_{(1)}^{\rm vac}$ and $\cB=\cB_{\rm vac}$ hold, so that the leading data are purely soft and \eqref{transfo delta B} is trivially satisfied. For the perfect fluid, the hydrodynamic boundary conditions fix $U_{(1)}=U_{(1)}^{\rm vac}$, but leave $\cB(\phi)$ free. Comparing \eqref{def B} with \eqref{pf3:v} indeed gives
\begin{equation}\label{gen3:fluid-match}
    \cB-\cB_{\rm vac}[\mathcal W]=\frac{2}{k(1+k)} \big(ke^{2\mathcal W}-p^{(2)}\big) = -\frac{2}{k(1+k)}\,\Pi,
\end{equation}
so that the departure of $\cB$ from its vacuum value is carried by the leading pressure deviation~$\Pi$. Consistently with \eqref{transfo delta B}, $\Pi$ transforms homogeneously, and therefore cannot be induced by a residual transformation: it is a hard mode. Indeed, varying the perfect-fluid expression $\Delta T_{\phi\phi}^{(0)}=p^{(2)}-k+ k(\mathcal W')^2/(1+k)$, or equivalently comparing it with the generic transformation law \eqref{app:3D:gen-matter-transformation}, one finds
\begin{equation} \label{pf3:pressure-transform}
        \delta_\xi\Pi = \mathbb{D}_2 \Pi , \qquad
        \delta_\xi p^{(2)} = \mathbb{D}_2 p^{(2)} \, .
\end{equation}

Once the superboost field has been fixed by $U_{(1)}$, the supertranslation field $\mathscr T$ remains available. It enters the vacuum value of $\beta_{(1)}$, which by \eqref{beta1 vac} is at most affine in $u$. This immediately provides a model-independent obstruction: by \eqref{gen3:stationary-leading}, $\beta_{(1)}$ is at least quadratic in $u$ as soon as $\Delta T_{\phi\phi}^{(0)}$ grows at least linearly in $u$ (see also \eqref{gen3:B}). Such configurations cannot lie on the vacuum orbit, and $\beta_{(1)}$ then encodes genuine physical, i.e.\ hard, perturbations. For the perfect fluid, the deviation from the vacuum value reads
\begin{equation}\label{beta 1 hard and soft}
\beta_{(1)}-\beta_{(1)}^{\rm vac}=\beta^0_{(1)}-\beta^{0}_{\rm vac}[\mathscr T,\cW]
+u\,\frac{3+k}{2(1+k)}\,\Pi \, ,
\end{equation}
where all the functions on the right-hand side depend on $\phi$ only and where
\begin{equation}\label{beta0 vac}
(1+k)^3\beta^{0}_{\rm vac}=k\Big[(1+k)(1+3k)\,\mathscr T'\cW'+(1+k)^2\,\mathscr T''
+(1+2k)\,\mathscr T\big(k(\cW')^2+(1+k)\cW''\big)+(1+k)^2e^{2\cW}\mathscr T\Big] ,
\end{equation}
in agreement with \eqref{beta1 vac}. The deviation thus splits into a $u$-independent part and a part linear in $u$, which have different interpretations. The term linear in $u$ is controlled by the hard mode $\Pi$, which already appears in $V_{(-1)}$, or equivalently in $\cB$. The $u$-independent part instead involves the supertranslation field $\mathscr T$ together with the function $\beta^0_{(1)}(\phi)$. Requiring it to vanish gives a linear second-order differential equation for $\mathscr T$, sourced by $\beta^0_{(1)}$. Whenever this equation admits a globally smooth solution, the $u$-independent part of $\beta_{(1)}$ can be absorbed into a supertranslation and is a soft mode. Otherwise, the departure of $\beta^0_{(1)}$ from its vacuum value carries a hard mode.

For the scalar field, using \eqref{beta scalar} and \eqref{scalar3:C-vac}, one finds instead
\be
\beta_{(1)}-\beta_{(1)}^{\rm vac}=\frac{1}{2}\left(C- C_{\rm vac}\right)=:\frac{1}{2}\,\Delta C .
\ee
As discussed in Section~\ref{subsubsec:3D-scalar}, $\Delta C$ is the covariant scalar shear, which contains the propagating scalar degree of freedom. Hence $C$, and therefore $\beta_{(1)}$, splits into a soft part, $C_{\rm vac}$, and a hard part, $\Delta C$, which also carries the information on scalar radiation.

The results of this paragraph are collected in Table~\ref{tab:soft-hard-3D}. In all three models, the leading shift~$U_{(1)}$ is (or can be gauge-fixed to be) a soft mode, which fixes the superboost field. The hard data then appear in the remaining leading coefficients, in a model-dependent way: they are absent from $V_{(-1)}$ for the scalar field, whose hard mode is the scalar shear $\Delta C$ entering $\beta_{(1)}$; they are carried by the pressure deviation $\Pi$ for the perfect fluid, both in $\cB$ and in the term of $\beta_{(1)}$ linear in $u$; and they are given by unconstrained components of the energy-momentum tensor for generic matter.
\begin{table}
\centering
\renewcommand{\arraystretch}{1.2}
\setlength{\tabcolsep}{8pt}
\begin{tabular}{|c|c|c|c|}
\hline
\rule{0pt}{14pt}
 & $U_{(1)}^{\rm vac}-U_{(1)}$
 & $\cB_{\rm vac}-\cB$
 & $\beta_{(1)}^{\rm vac}-\beta_{(1)}$ \\[4pt]
\hline
\rule[-17pt]{0pt}{42pt}\begin{tabular}{@{}c@{}}Generic\\ matter\end{tabular}
& $\begin{gathered}
    \dfrac{2}{1+k}\Big(\Delta T_{r\phi}^{(1)}+k\,\cW'\Big)\\[2pt]
    \overset{\eqref{gen3:W}}{=} 0
  \end{gathered}$
& $\cB_{\rm vac} - \dfrac{1}{k}\,\Delta T_{\phi \phi}^{(0)}
       -\dfrac{\partial_u \Delta T_{rr}^{(3)}}{k(1+k)}$
& $\dfrac{\Delta T_{rr}^{(3)}}{2(1+k)} + b_{\mathscr T} + u\, b_{\cW}$ \\
\hline
\rule[-17pt]{0pt}{42pt}\begin{tabular}{@{}c@{}}Perfect\\ fluid\end{tabular}
& $0$
& $\dfrac{2}{k(1+k)}\,\Pi$
& $\beta^{0}_{\rm vac} -\beta^0_{(1)} -\dfrac{(3+k)\,u}{2(1+k)}\,\Pi$ \\
\hline
\rule[-11pt]{0pt}{30pt}\begin{tabular}{@{}c@{}}Scalar\\ field\end{tabular}
& $0$
& $0$
& $- \dfrac{1}{2}\,\Delta C$ \\
\hline
\end{tabular}
\caption{Deviations of the leading Bondi coefficients from their values on the FLRW vacuum orbit, for the three-dimensional matter models of this section. A vanishing entry means that the corresponding coefficient only carries soft data.}
\label{tab:soft-hard-3D}
\end{table}

\paragraph{Comparison of the three matter sectors.}

Let us close the three-dimensional analysis by separating the robust conclusions about the gravitational hierarchy from the properties of the sources used to illustrate it. The free scalar at $k=1$ admits a genuine radiative datum $C(u,\phi)$ and a covariant news $\widehat N$, but the integer power of its scale factor forces the leading and Coulombic branches to overlap, and the raw Bondi functions must be improved by vacuum-dependent terms, involving soft data such as $\cW(\phi)$, before their transformation properties become transparent. The perfect fluid at non-integer $k$ separates these branches. At leading orders, the Coulombic branch ($m=2$) contains the Coulombic data $\cM(\phi)$ and $\cN_0(\phi)$, while in the leading branch ($m=0$) the hydrodynamic fields decompose into soft modes and hard modes, such as $\Pi(\phi)$; in the absence of an equation of state, however, the perfect fluid is not a closed matter model. Finally, with a generic energy-momentum tensor, the Bondi hierarchy and the balance equations remain meaningful independently of any microscopic matter model, but the matter fluxes are not determined and no universal radiative news can be inferred from Einstein's equations alone. The separation into branches is therefore a structural property of the solution method, and does not imply that the three matter models have identical physical phase spaces.

These results complement the scalar and Maxwell constructions of \cite{Campoleoni:2026abr} by extending the three-dimensional Coulombic analysis to perfect-fluid sources and to a generic energy-momentum tensor within the chosen asymptotic ansatz. They also prepare the four-dimensional analysis, although the angular symmetry sectors considered in the two cases differ: in three dimensions we retain the full algebra of smooth superrotations, whereas in four dimensions we keep the leading round metric and restrict the angular generators to globally smooth Lorentz transformations. The comparison therefore mainly concerns the organisation of the Bondi hierarchy and the identification of the Coulombic data.

%%%%%%%%%%%%%%%%%%%%%%%%%%%%%%%%%%%%%%%%%%%%%%%%%%%%%%%%%%%%%%%%%%%%

\subsection{Four dimensions}\label{subsec:sol-4D}

We now turn to four dimensions, where the angular metric carries independent trace-free coefficients. We keep the leading round sphere and consider a generic energy-momentum tensor satisfying~\eqref{stress tensor fall-offs}, characterised by the components $\Delta T_{\mu\nu}$ as in Section~\ref{subsubsec:3D-gen}. We take $k>0$ and $2k\notin\mathbb N$, so that the leading branch and the Coulombic branch, now multiplied by $a^{-2}$, have distinct radial powers; at any higher order at which branches coincide, their contributions must be combined. Angular indices on the expansion coefficients are moved with $q_{AB}$, and $\langle AB\rangle$ denotes the symmetric trace-free projection with respect to $q_{AB}$.

\paragraph{Hypersurface equations.}

We use the minimal expansion retaining the two Coulombic integration functions,
\begin{subequations} \label{falloff 4D}
    \begin{align}
        \beta&= \bigg(\frac{\beta_{(1)}}{r}+\mathcal O(r^{-2})\bigg)+a^{-2}\mathcal O(r^{-3})+\cdots,\\
        U^A&=\bigg(\frac{U^A_{(1)}}{r}+\mathcal O(r^{-2})\bigg) +a^{-2}\bigg(-\frac{2\,\mathcal N^A}{(3+2k)\,r^3}+\mathcal O(r^{-4})\bigg)+\cdots,\\
        \frac{V}{r}&=\bigg(V_{(-1)}+\mathcal O(r^{-1})\bigg) +a^{-2}\bigg(\frac{2\mathcal M}{r}+\mathcal O(r^{-2})\bigg)+\cdots ,
    \end{align}
\end{subequations}
with $\mathcal{M}$ and $\mathcal{N}_A$ normalised as in \eqref{V_hom} and \eqref{U_expansion}. The angular metric has the ordinary expansion $\gamma_{AB}=q_{AB}+C_{AB}/r+D_{AB}/r^2+\cdots$, with the first~$a^{-2}$~correction starting at order $r^{-3}$, and its determinant fixes the traces of $C_{AB}$ and $D_{AB}$ as in~\eqref{app:4D:angular-expansion}. These assumptions, together with the matter fall-offs~\eqref{app:4D:stress-falloffs}, define the sector considered below. In particular, $\beta$ and $\gamma_{AB}$ have no terms of order $(ra)^{-2}$, so that the balance laws \eqref{balance_M} and \eqref{balance_N} do not receive the contributions denoted by dots there.

At leading order, the $(rr)$-, $(rA)$- and $(ur)$-equations give
\begin{subequations} \label{gen4:ordinary-hypersurface}
    \begin{align}
        \beta_{(1)}&=-\frac{\Delta T_{rr}^{(3)}}{4(1+k)},\\
        U_{(1)A}&=-\frac{\Delta T_{rA}^{(1)}}{1+k},\\
        V_{(-1)}&=-1+\frac{1}{(1+k)^2}\left[ \Delta T_{ur}^{(2)} -\frac{3+4k}{2}\left(\mathcal D_AU^A_{(1)}+\tfrac12 U_{(1)A}U^A_{(1)}\right)\right],\label{V-1 hypersurface 4D}
    \end{align}
\end{subequations}
which are the $D=4$ cases of \eqref{hyp_beta}, \eqref{TrA_leading} and \eqref{S_leading}, with $\Delta S^{(2)}$ expressed in terms of $\Delta T_{ur}^{(2)}$ via \eqref{deltaS}. The boundary conditions exclude order-one integration functions in $\beta$ and $U^A$. The remaining integration function of the $(rA)$-equation is $\mathcal N_A$, which is the coefficient of $(ar)^{-2}$ in $n_A$. Together, $\mathcal M$ and $\mathcal N_A$ parametrise the Coulombic sector.

\paragraph{Conservation and evolution equations.}

The conditions \eqref{stationary} impose $\partial_u U_{(1)A}=\partial_u V_{(-1)}=0$. The angular equations then relate the leading transverse components of the energy-momentum tensor to the remaining coefficients,
\begin{subequations} \label{gen4:ordinary-angular}
    \begin{align}
        \Delta T_{\langle AB\rangle}^{(0)} &=k\,\partial_u C_{AB} +(1+2k)\mathcal D_{\langle A}U_{(1)B\rangle} -\tfrac12 U_{(1)\langle A}U_{(1)B\rangle},\label{Evol eq Cab}\\
        q^{AB}\Delta T_{AB}^{(0)} &=4\,\partial_u \beta_{(1)}-U_{(1)A}U^A_{(1)} -(1+2k)\mathcal D_AU^A_{(1)}-2k^2\big(1+V_{(-1)}\big).
    \end{align}
\end{subequations}
For $k>0$, these relations determine $\partial_u C_{AB}$ and $\partial_u \beta_{(1)}$ once the leading components of the energy-momentum tensor are specified. The dependence of the ordinary angular evolution on the source also appears in~\cite{Enriquez-Rojo:2022onp}. In the formal flat limit $k\to 0$, eq.~\eqref{Evol eq Cab} leaves the first-order perturbation of the transverse metric $C_{AB}$ unconstrained, and the latter becomes the flat-space gravitational shear. For non-vanishing $k$, instead, the retarded-time evolution of $C_{AB}$ is fixed by the matter sources. Contrary to what is inferred in~\cite{Enriquez-Rojo:2022onp}, this does not exclude gravitational radiation: the corresponding free data are encoded in the tensor $\mathscr{C}_{AB}$ introduced in Section~\ref{subsec:evolution}.

At the first Coulombic order, \eqref{Tur_M} and \eqref{TAB_M} give
\begin{equation} \label{gen4:coulomb-stress}
    \Delta T_{ur}^{(2,3)}=-2k(1+k)\,\mathcal M,\qquad \Delta T_{AB}^{(2,1)}=2k(1+k)\,\mathcal M\,q_{AB},
\end{equation}
so that $\mathcal M$ and $\Delta T_{ur}^{(2,3)}$ describe one datum of the coupled metric--matter expansion, on which a matter model could impose further restrictions (see Section~\ref{subsec:Tmunu}). The independent supplementary equations occur at order $(ar)^{-2}$ and give
\begin{subequations} \label{gen4:balances}
    \begin{align}
        -2(1+k)\,\partial_u\mathcal M&=\Delta T_{uu}^{(2,2)},\\
        \partial_u\mathcal N_A&=\mathcal D_A\mathcal M +2(1-k^2)U_{(1)A}\mathcal M-\Delta T_{uA}^{(2,2)},
    \end{align}
\end{subequations}
which are \eqref{balance_M} and \eqref{balance_N} for $D=4$ (see Appendix~\ref{app:generic4} for an explicit check). Given the aspects on a cut, these equations fix their evolution from the two matter fluxes. The contribution $a^{-2}r^{-2}$ to either flux satisfies the total bounds \eqref{stress tensor fall-offs} for every $k>0$. Specifying the fluxes and counting the independent matter degrees of freedom requires matter dynamics in addition to the gravitational hierarchy.

\paragraph{Residual symmetries: soft and hard modes.}
In the three-dimensional case, the scalar-field and perfect-fluid examples of Section~\ref{subsec. sol-3D} showed that the various components of the energy-momentum tensor carry soft and/or hard modes, and that their distribution can only be determined once a specific matter model is fixed (see in particular Table~\ref{tab:soft-hard-3D}). The same conclusions extend to the four-dimensional case.

We first specialise the general discussion of Section~\ref{subsec:evolution} to the present sector. For $D=4$, and in the absence of the radiative branch, as in~\eqref{falloff 4D}, the Coulombic aspects and the fluxes entering the balance laws~\eqref{gen4:balances} transform as
\begin{subequations} \label{gen4:flux-transform}
\begin{align}
\delta_\xi\mathcal M&=\mathbb D_{(3+4k)/(2(1+k))}\,\mathcal M \, ,\label{gen4:delta-M}\\
\delta_\xi\cN_A&=\mathbb D_1\cN_A+(3+2k)\,\mathcal M\,\cD_Af \, ,\label{gen4:delta-N}\\
\delta_\xi\Delta T_{uu}^{(2,2)}&=\mathbb D_{(2+3k)/(1+k)}\,\Delta T_{uu}^{(2,2)} \, ,\\
\delta_\xi\Delta T_{uA}^{(2,2)}&=\mathbb D_{(3+4k)/(2(1+k))}\,\Delta T_{uA}^{(2,2)}+\Delta T_{uu}^{(2,2)}\,\cD_Af-2k^2\,\mathcal M\,\cD_A\psi_Y \, ,
\end{align}
\end{subequations}
with $\psi_Y$ and $\mathbb D_h$ defined in~\eqref{weighted_D_general}. These are~\eqref{aspects_transform} and~\eqref{flux_transform} for $D=4$. One checks directly that these transformation laws leave the balance laws~\eqref{gen4:balances} invariant. The transformations of $\mathcal M$, $\cN_A$, $\Delta T_{uu}^{(2,2)}$ and $\Delta T_{uA}^{(2,2)}$ are homogeneous in these four quantities, the only mixing being that of the angular-momentum aspect and flux with the mass aspect and the energy flux. Since all four vanish on the FLRW solution, they cannot be generated from the vacuum by residual transformations: as in three dimensions, they are hard data. This is a necessary condition for the fluxes to carry radiative matter data reaching null infinity, although whether they actually do so depends on the matter dynamics. By contrast, the transformations of the leading coefficients of the metric and of the energy-momentum tensor contain inhomogeneous terms.

As in the previous subsection, we now discuss the leading coefficients of the Bondi functions $\beta$, $U^A$ and $V$, whose transformation laws are
\begin{subequations} \label{gen4:leading-transform}
\begin{align}
\delta_\xi U_{(1)A}&= \mathscr{L}_YU_{(1)A}+\frac{k}{1+k}\,\cD_A\psi_Y \, ,\label{gen4:delta-U}\\
\delta_\xi V_{(-1)}&=\mathbb D_1V_{(-1)}+\frac{1}{2(1+k)^2}\,U^A_{(1)}\cD_A\psi_Y+\frac{2k}{1+k}\,\psi_Y-\frac{1+2k}{2(1+k)^2}\,\Delta\psi_Y \, ,\label{gen4:delta-V}\\
\delta_\xi\beta_{(1)}&=\mathbb D_{1/(2(1+k))}\beta_{(1)}+\frac{w_k}{2}\,U^A_{(1)}\cD_Af+\frac{k}{1+k}\big(T+u\,\psi_Y\big)+\frac{k}{2(1+k)}\,\Delta f \, .\label{gen4:delta-beta1}
\end{align}
\end{subequations}
Unlike~\eqref{gen4:flux-transform}, all three laws contain field-independent terms.

Let us first consider the leading term in the expansion of $U_A$, $U_{(1)A}$, that we can decompose into its electric and magnetic  parts:
\be \label{gen4:U-W}
U_{(1)A}=\frac{k}{1+k}\Big(\cD_A\cW_U+\epsilon_A{}^{B}\cD_B\Psi_U\Big) \, ,
\ee
Using that the Lie derivative along a conformal Killing vector commutes with the Hodge dual on one-forms of the sphere, \eqref{gen4:delta-U} is equivalent to
\be
\delta_\xi\cW_U=Y^A\partial_A\cW_U+\psi_Y \, , \qquad \delta_\xi\Psi_U=Y^A\partial_A\Psi_U \, .
\ee
The electric potential $\cW_U$ therefore transforms exactly as the superboost field, as in the three-dimensional identification~\eqref{Identification U-W}. The electric part of $U_{(1)A}$ is thus the soft sector associated with the superboosts, whereas the magnetic part transforms homogeneously and cannot be generated by any residual transformation: it is a hard mode. However, the electric part is not purely soft either. With the round metric held fixed, the smooth generators $Y^A$ are conformal Killing vectors of the sphere, and no extended superrotations are available. The superboost fields that can actually be reached by residual transformations are therefore restricted to the conformal factors of conformal maps of the sphere, and a generic electric potential $\cW_U$ does not belong to this family. Reaching it would require a larger class of superrotations, such as $\mathrm{Diff}(S^2)$, which also acts on $q_{AB}$ and is excluded by our boundary conditions. Hence, part of the hard data can also be carried by the electric part of $U_{(1)A}$. This differs from three dimensions, where the superboosts are generated by arbitrary functions $Y(\phi)$ and any $U_{(1)}$ is locally the derivative of a function on the circle, so that the leading shift is purely soft.

Second, the part of $V_{(-1)}$ that is not determined by $U_{(1)A}$ plays the role of $\cB$ as in \eqref{gen3:B}. We define it through
\be \label{gen4:def-B}
V_{(-1)}=-1-\frac{1+2k}{2k(1+k)}\,\cD_AU^A_{(1)}+\frac{U_{(1)A}U^A_{(1)}}{4k(1+k)}+\cB \, ,
\ee
or equivalently, using~\eqref{V-1 hypersurface 4D},
$(1+k)^2\,\cB=\Delta T^{(2)}_{ur}+\frac{1-2k^2}{2k}\,\cD_AU^A_{(1)}-\frac{(1+2k)^2}{4k}\,U_{(1)A}U^A_{(1)}$, where the coefficients are chosen such that all the terms involving $U_{(1)A}$ cancel in the transformation law of $\cB$.\footnote{The same redefinition can be performed in three dimensions: $\tilde\cB=\cB+\frac{1+2k}{k(1+k)}\,U_{(1)}'+\frac{3k^2-1}{4k^2(1+k)}\,U_{(1)}^2$ transforms as $\delta_\xi\tilde\cB=\left( \mathscr{L}_Y+2Y'\right)\tilde\cB+\frac{2(k-1)}{1+k}\,Y'$, and its value $\tilde\cB_{\rm vac}=\frac{k-1}{1+k}\big(e^{2\cW}-1\big)$ on the vacuum orbit reproduces~\eqref{B_vac}. Since $\tilde\cB-\tilde\cB_{\rm vac}=\cB-\cB_{\rm vac}$ once $U_{(1)}=U_{(1)}^{\rm vac}$, this redefinition does not affect the identification of the hard modes.} Indeed, \eqref{gen4:delta-U} and~\eqref{gen4:delta-V} give
\be \label{gen4:delta-B}
\delta_\xi\cB=\mathbb D_1\cB+\frac{k-1}{1+k}\,\psi_Y \, .
\ee
This law and that of $\beta_{(1)}$ in~\eqref{gen4:delta-beta1} both contain inhomogeneous terms. As in three dimensions, $\cB$ is shifted by the superboosts only, whereas $\beta_{(1)}$ is shifted by both supertranslations and superboosts. Each of these coefficients therefore contains a soft part, which can be generated by residual transformations. Once the superboost field has been identified through $U_{(1)A}$, however, the transformations left to absorb the remaining data are the supertranslations, which do not act on $\cB$. Just as $\cB$ and $U_{(1)}$ in three dimensions, $\cB$ and $\cW_U$ thus contain at most one soft combination, and the remaining one is potentially hard. Similarly, supertranslations can only absorb the part of $\beta_{(1)}$ that is compatible with the inhomogeneous terms in~\eqref{gen4:delta-beta1}.

These transformation laws thus show which combinations can be soft, but not which hard combinations are actually present. As in three dimensions, where the scalar field and the perfect fluid lead to different distributions of hard data (see Table~\ref{tab:soft-hard-3D}), determining the hard parts requires fixing a particular matter model. We leave this analysis for future work, as discussed in Section~\ref{sec:outlook}.

\paragraph{Radiative extension.} As discussed in Section~\ref{sec:Bondi_hierarchy}, in four dimensions gravitational radiation is encoded in the coefficient~$\mathscr{C}_{AB}$ of order $(ar)^{-1}$ in the expansion of $\gamma_{AB}$. Unlike that of $C_{AB}$, the retarded-time derivative of $\mathscr{C}_{AB}$ is not fixed by Einstein's equations. Allowing for a non-vanishing $\mathscr{C}_{AB}$ would also require relaxing some of the asymptotic expansions considered in this section. We defer the analysis of the resulting solution space and of the associated fluxes to future work.

%%%%%%%%%%%%%%%%%%%%%%%%%%%%%%%%%%%%%%%%%%%%%%%%%%%%%%%%%%%%%%%%%%%%
%%%%%%%%%%%%%%%%%%%%%%%%%%%%%%%%%%%%%%%%%%%%%%%%%%%%%%%%%%%%%%%%%%%%

\section{Asymptotic charges}\label{sec:charges}

In this section, we associate surface charges with the residual symmetries of Section~\ref{subsec:residual-symmetries} for the generic matter content discussed in Sections~\ref{subsubsec:3D-gen} and~\ref{subsec:sol-4D}, where the solution spaces split into several scale-factor-dependent branches. We also study the algebra of these charges and their evolution along $\scri^+$. 
In Section~\ref{sec:EH charges} we compute the Einstein--Hilbert contribution to the charges, which is the only part that can be evaluated explicitly, since we do not specify the matter Lagrangian.
Section~\ref{sec:FLRW bracket} contains the main structural result: when evaluated on a residual symmetry, the matter contribution to the charge algebra splits into a universal part and two model-dependent generalised cocycles.
The universal part allows one to define a modified bracket, which we call the FLRW bracket, and which represents the asymptotic symmetry algebra on the Einstein--Hilbert charges. 
Section~\ref{sec:charge evolution} shows that the same bracket governs the retarded-time evolution of the charges.

Although in most of this section we consider asymptotically FLRW spacetimes in $D = 3$ or $4$ dimensions with $(D-2)k\notin\mathbb{N}$, we also discuss a free massless scalar field which falls outside of this class and whose surface charges were computed in three dimensions in \cite{Campoleoni:2026abr}. In this case we show that the FLRW bracket coincides with the Barnich--Troessaert bracket of the full Einstein--scalar theory. The conventions for the covariant phase space formalism used in this section and the proofs of the cocycle properties are collected in Appendix~\ref{app:CPS}.

%%%%%%%%%%%%%%%%%%%%%%%%%%%%%%%%%%%%%%%%%%%%%%%%%%%%%
\subsection{Einstein--Hilbert charges}\label{sec:EH charges}

\paragraph{Surface charges.}
We consider the Lagrangian
\begin{equation}\label{Full Lagrangian}
L_{\rm tot}[g,\Psi] := L_{\rm EH}[g]+L_{\rm mat}[g,\Psi] = \sqrt{-g}\left(\frac{1}{2}\,R[g]+\mathcal{L}_{\rm mat}[g,\Psi]\right)\mathrm{d}^Dx\,,
\end{equation}
where $\Psi$ denotes a collection of matter fields $\psi^I$, $I\in\{1,2,\ldots\}$, giving the energy-momentum tensor
\begin{equation}\label{Stress-energy tensor}
T_{\mu\nu}=-\frac{2}{\sqrt{-g}}\frac{\delta\left(\sqrt{-g}\,\mathcal{L}_{\rm mat}\right)}{\delta g^{\mu\nu}}\,.
\end{equation}
The scalar field of Section~\ref{subsubsec:3D-scalar} is an example, but here we keep $L_{\rm mat}$ arbitrary.
We only assume that $L_{\rm tot}$ is generally covariant, $\delta_\xi L_{\rm tot}=\mathscr{L}_\xi L_{\rm tot}$, where we recall that $\mathscr{L}_\xi$ denotes the Lie derivative along the vector $\xi$.\footnote{Equivalently, the Lagrangian is free of anomalies in the sense of~\cite{Freidel:2021cjp}, see Appendix~\ref{app:notations} for further details.} Since $L_{\rm EH}$ is covariant, so is $L_{\rm mat}$. 

For any covariant Lagrangian $L$, the presymplectic potential $\Theta$ is defined by
\be
\delta L=E_i[\phi]\,\delta\phi^i+\de\Theta[\phi;\delta\phi] \, ,
\ee
where $\phi^i=(g_{\mu\nu},\psi^I)$ collectively denotes the fields and $E_i$ the equations of motion (see~\eqref{def pr pot}). The Noether--Wald charge $Q_\xi$ is obtained by acting on $\Theta[\phi;\delta_\xi\phi]$ 
with the homotopy operator $\mathbb{I}^{D-1}_\xi$ (see~\eqref{app:homotopy} and~\eqref{Noether-Wald charge}), which generalises the usual integration by parts. Here $\delta_\xi\phi^i = \mathscr{L}_\xi \phi^i$; in the following and in Appendix~\ref{app:CPS}, to distinguish generic variations from those induced by a diffeomorphism, we shall often use the shorthands $\Theta[\delta]$ and $\Theta[\delta_\xi]$ for the presymplectic potential or related objects. The infinitesimal surface charges associated with residual diffeomorphisms are given by the Iyer--Wald prescription~\cite{Lee:1990nz, Wald:1993nt, Iyer:1994ys}:
\begin{equation}\label{Iyer-Wald}
\delta\!\!\!/ K_\xi=\oint_{S}\left(\delta Q_{\xi}-Q_{\delta\xi}-\iota_\xi\Theta[\delta]\right),
\end{equation}
where $S$ is a closed codimension-two surface and $\iota_\xi$ denotes the interior contraction of the vector~$\xi$ with the $(D-1)$-form $\Theta$. The term $Q_{\delta\xi}$ accounts for the field dependence of the bulk residual vectors~\eqref{xi^A}. 

\paragraph{Einstein--Hilbert contribution.}
For the Einstein--Hilbert Lagrangian $L_{\rm EH}$, introducing $h_{\mu\nu}:=\delta g_{\mu\nu}$ (not to be confused with the $h_{AB}$ used in Section~\ref{sec:Bondi_hierarchy}), together with $h^{\mu\nu} =g^{\mu\alpha}g^{\nu\beta}h_{\alpha\beta}$ and $h=h^\mu{}_\mu$, one has
\begin{equation}\label{EH presymp}
\Theta_{\rm EH}[\delta]=\frac{\sqrt{-g}}{2}\left(\nabla_\nu h^{\mu\nu}-\nabla^\mu h\right)\left(\mathrm{d}^{D-1}x\right)_\mu\,,\qquad
Q^{\rm EH}_\xi=\frac{\sqrt{-g}}{2}\left(\nabla^\nu\xi^\mu-\nabla^\mu\xi^\nu\right)\left(\mathrm{d}^{D-2}x\right)_{\mu\nu}\,,
\end{equation}
where the basis elements in the space of $p$-forms are defined in \eqref{app:basis}.
The Einstein--Hilbert contribution to~\eqref{Iyer-Wald} is then $\delta\!\!\!/ K^{\rm EH}_\xi=\oint_S k^{\mu\nu}_\xi\left(\mathrm{d}^{D-2}x\right)_{\mu\nu}$, with
\begin{equation}\label{k EH}
k^{\mu\nu}_\xi=\frac{\sqrt{-g}}{2}\Big(\xi^\mu\nabla_\lambda h^{\nu\lambda}-\xi^\mu\nabla^\nu h+\xi_\lambda\nabla^\nu h^{\mu\lambda}+\frac{1}{2}h\,\nabla^\nu\xi^\mu-h^{\lambda\nu}\nabla_\lambda\xi^\mu-(\mu\leftrightarrow\nu)\Big).
\end{equation}

\paragraph{Radial structure and finite part.}

Boundary charges are defined on a codimension-two surface at null infinity.
We therefore integrate them over the comoving $(D-2)$-sphere $S^{D-2}_\infty$ at fixed~$u$ and $r\to\infty$. Since the non-radiative solution spaces we consider in this section include the Coulombic branches (see Section~\ref{sec:solution_space}), the radial expansion of~\eqref{k EH} splits into various scale-factor-dependent branches,
\begin{equation}\label{IW branches}
k^{\mu\nu}_\xi = a^{D-2}\sum_n r^{-n}\,\widetilde k^{\mu\nu}_{\xi,(n)} + a^0\sum_n r^{-n}\,k^{\mu\nu}_{\xi,(n)} + \ldots\,.
\end{equation}
The first sum collects the contributions of the leading branch ($m=0$ in \eqref{double_expansion}), and the second one those of the Coulombic branch ($m=2$), which contains the Bondi-like aspects; the ellipsis denotes branches involving negative powers of $a$, which are not relevant to this discussion. Note that the factor $a^{2-D}$ that identifies the Coulombic branch in \eqref{double_expansion} cancels against the combined contribution of the volume element and of the inverse metrics in \eqref{k EH}. Indeed,
\be
\sqrt{-g}\;\mathrm{d}^{D-2}x = a^{D}\, e^{2\beta}\, r^{D-2}\, \mathrm{d}^{D-2}\Omega\,,
\ee
where $\mathrm{d}^{D-2}\Omega$ denotes the volume form on the unit $(D-2)$-sphere, $\sqrt{q}\, \mathrm{d}^{D-2}x$, while the inverse metrics, together with the overall $a^2$ in $h_{\mu\nu}$, contribute a factor $a^{-2}$.

Since $a^{D-2}r^{-n}=r^{k(D-2)-n}\left(1+\cO\left(r^{-1}\right)\right)$, the leading branch only involves terms $r^{k(D-2)-n-p}$, $p\in\mathbb{N}$. These are never of order one when $(D-2)k\notin\mathbb{N}$, as assumed in Sections~\ref{subsubsec:3D-gen} and~\ref{subsec:sol-4D}. Moreover, for the solution spaces of Section~\ref{sec:solution_space}, the contribution of the Coulombic branch to \eqref{k EH} contains no positive powers of $r$, so that all divergences carry non-integer powers of $r$ and cannot mix with the finite part. This is reminiscent of odd-dimensional asymptotically flat spacetimes, where radiative contributions involve half-integer powers of $r$ and are distinct from the Coulombic ones that determine the finite charges (see, e.g., \cite{Tanabe:2011es, Campoleoni:2017qot, Satishchandran:2019pyc}), as well as of holographic renormalisation with non-integer exponents, where scheme ambiguities only arise at resonant orders signalled by logarithms \cite{deHaro:2000vlm, Skenderis:2002wp, Kanitscheider:2008kd}.
The finite part of the charge is therefore entirely given by the coefficient $k^{\mu\nu}_{\xi,(0)}$, which is built from the Coulombic data. The divergent contributions can then be removed by the presymplectic renormalisation procedure of \cite{Compere:2018ylh, Freidel:2019ohg, Flanagan:2019vbl, Chandrasekaran:2021vyu, Geiller:2022vto, McNees:2023tus, Campoleoni:2023eqp, Ciambelli:2023ott, Capone:2023roc, Riello:2024uvs, McNees:2024iyu, Campoleoni:2025bhn} (see also \cite{Fiorucci:2021pha, Delfante:2024npo} for reviews), i.e.\ by adding a corner term to the presymplectic potential, $\Theta\to\Theta+\de B$.
Since these contributions involve non-integer powers of $r$, such a renormalisation does not affect the $\mathcal{O}(r^0)$ coefficient.\footnote{This is true if $B$ is linear in the fields, or more generally if it only contains terms of the leading branch. A corner term that is non-linear in the fields could combine a divergent term of the leading branch ($\propto a^{D-2}$) with a term of the Coulombic branch (which is proportional to $a^{2-D}$ if one excludes the contribution from the volume form and the inverse metrics) and produce a finite term, e.g., proportional to $U^A_{(1)}\mathcal{N}_A$ or $V_{(-1)}\mathcal{M}$. For simplicity, we assume that the counterterms do not contain Coulombic data and we defer an analysis of these options to future work.}
In the following, all charges, brackets and cocycles are therefore understood as their $\mathcal{O}(r^0)$ parts. 

\paragraph{Finite charges.}
In both $D=3$ and $D=4$, for the generic matter content of Sections~\ref{subsubsec:3D-gen} and~\ref{subsec:sol-4D}, the finite part of the $(ur)$ component of~\eqref{IW branches} can be written uniformly as
\begin{equation}
\oint_{S^{D-2}_\infty} k^{\mu\nu}_{\xi,(0)}\left(\mathrm{d}^{D-2}x\right)_{\mu\nu}= \oint_{S^{D-2}_\infty}\mathrm{d}^{D-2}\Omega\left( (D-2)(1+k)\,f\,\delta\mathcal{M}+ Y^A\,\delta\mathcal{N}_A\right),
\end{equation}
where $\mathcal{M}$ and $\mathcal{N}_A$ are the Bondi-like mass and angular-momentum aspects of~\eqref{gen3:metric} and~\eqref{falloff 4D}, while $f$ and $Y^A$ are the free functions in the residual symmetries~\eqref{residual gauge diffeo}, with
\begin{equation}
f=T+\frac{1+2k}{(D-2)(1+k)}\,u\,\cD_A Y^A\,.
\end{equation}
Since $f$ and $Y^A$ are field-independent, this expression is integrable and gives
\begin{equation}\label{EH Charge}
\cH_\xi= \oint_{S^{D-2}_\infty}\mathrm{d}^{D-2}\Omega\left( (D-2)(1+k)\,f\,\mathcal{M}+ Y^A\mathcal{N}_A\right).
\end{equation}
Here $T$ and $Y^A$ generate supertranslations and asymptotic Lorentz transformations (superrotations in $D=3$), which couple to the mass and angular-momentum aspects respectively. For the flat case $k=0$,~\eqref{EH Charge} reduces to the Coulombic part of the BMS charges of~\cite{Barnich:2006av, Barnich:2010eb,Barnich:2011mi}.

%%%%%%%%%%%%%%%%%%%%%%%%%%%%%%%%%%%%%%%%%%%%%%%%%%%%%
\subsection{Matter contribution and FLRW bracket}\label{sec:FLRW bracket}

\paragraph{Non-integrable charges and the Barnich--Troessaert bracket.}
The full charge~\eqref{Iyer-Wald} includes the matter contribution, which is in general not integrable. One can however split it into an integrable part $H_\xi$ and a non-integrable part $\Xi_\xi[\delta]$,
\begin{equation}\label{split charge}
\delta\!\!\!/ K_\xi=\delta H_\xi +\Xi_\xi[\delta]\,,
\end{equation}
where the field dependence reads explicitly $H_\xi=H_\xi[g,\Psi]$ and $ \Xi_\xi[\delta] =\Xi_\xi[g,\Psi;\delta g,\delta\Psi]$.
The Poisson bracket $\{H_{\xi_1},H_{\xi_2}\}=\delta_{\xi_2}H_{\xi_1}$ then no longer provides a representation of the asymptotic symmetry algebra. Instead, one can use the Barnich--Troessaert (BT) bracket~\cite{Barnich:2011mi}
\begin{equation}\label{BT bracket}
\{H_{\xi_1},H_{\xi_2}\}_{\rm BT}:=\delta_{\xi_2}H_{\xi_1}+\Xi_{\xi_2}[\delta_{\xi_1}]\,.
\end{equation} 
In the cases studied in the literature, this bracket represents the algebra up to a possibly field-dependent cocycle,
\begin{equation}
\{H_{\xi_1},H_{\xi_2}\}_{\rm BT}=H_{[\xi_1,\xi_2]_*}+\cK_{\xi_1,\xi_2}\,,
\end{equation}
where $[\cdot,\cdot]_*$ is the modified bracket~\eqref{app:modified bracket}. With the convention $[\delta_{\xi_1},\delta_{\xi_2}]=-\delta_{[\xi_1,\xi_2]_*}$ of~\eqref{commut delta}, the cocycle $\cK_{\xi_1,\xi_2}$ is antisymmetric and satisfies the generalised cocycle condition\footnote{With the convention~\eqref{commut delta}, this condition has a plus sign in front of $\delta_{\xi_3}\cK_{\xi_1,\xi_2}$. This differs from the form given in~\cite{Barnich:2011mi}, because the latter uses the opposite convention $[\delta_{\xi_1},\delta_{\xi_2}]=+\delta_{[\xi_1,\xi_2]_*}$.}
\begin{equation}\label{Generalized cocycle}
\cK_{[\xi_1,\xi_2]_*,\xi_3}+\delta_{\xi_3}\cK_{\xi_1,\xi_2}+{\rm cyclic}(1,2,3)=0\,.
\end{equation}
This generalised version of the cocycle condition takes into account the possible field dependence of the quantities involved. 

The split~\eqref{split charge} is however ambiguous. Under
\begin{equation}\label{split ambiguity}
H_\xi\to H_\xi+N_\xi\,,\qquad \Xi_\xi\to\Xi_\xi-\delta N_\xi\,,
\end{equation}
the charge $\delta\!\!\!/ K_\xi$ is unchanged, while the cocycle is shifted by a trivial one,
\begin{equation}\label{cocycle shift}
\cK_{\xi_1,\xi_2}\to\cK_{\xi_1,\xi_2}+\delta_{\xi_2}N_{\xi_1}-\delta_{\xi_1}N_{\xi_2}-N_{[\xi_1,\xi_2]_*}\,.
\end{equation}
As a consistency check, one can easily show that this shift satisfies~\eqref{Generalized cocycle} for any functional $N_\xi$ linear in $\xi$.

\paragraph{FLRW split.}
Since we do not specify $\mathcal{L}_{\rm mat}$, we take advantage of the previous ambiguity to choose the split in which the integrable part is the Einstein--Hilbert charge \eqref{EH Charge}, while all matter contributions are put in the non-integrable part:\footnote{Integrability is not the only criterion explored in the literature to fix the ambiguity in the split~\eqref{split charge}. Prescriptions based on covariance arguments have also been explored, see for instance~\cite{Speranza:2022lxr, Freidel:2021cjp, Odak:2022ndm, Rignon-Bret:2024wlu, Rignon-Bret:2024gcx}. The Noether--Wald charge can then be constructed via~\eqref{Noether-Wald charge} from a covariantised matter presymplectic potential (i.e.\ with vanishing anomaly), as argued e.g.\ in~\cite{Odak:2022ndm,Rignon-Bret:2024wlu,Rignon-Bret:2024gcx}, in order to introduce a refined Wald--Zoupas procedure \cite{Wald:1999wa, Grant:2021sxk} for defining asymptotic charges. In this work, we use~\eqref{split FLRW} instead as a natural prescription for the ambiguity~\eqref{split ambiguity} in the split, in order to bypass the fact that we do not fix the matter Lagrangian. 
Note that this choice does not fix the ambiguity $\Theta\to\Theta+\de B$ of the presymplectic potential discussed in Appendix~\ref{app:notations}.} 
\begin{equation}\label{split FLRW}
H_\xi[g,\Psi]=\cH_\xi[g]\,,\qquad
\Xi_\xi[g,\Psi;\delta g,\delta\Psi]=\oint_{S^{D-2}_\infty}\left(\delta Q^{\rm mat}_\xi-Q^{\rm mat}_{\delta\xi}-\iota_\xi\Theta^{\rm mat}[\delta]\right).
\end{equation}
For generic variations, $\Xi_\xi[\delta]$ depends on the matter model. However, when it is evaluated on a diffeomorphism, as in the BT bracket \eqref{BT bracket}, covariance determines its relevant part, as we now show.

\paragraph{Matter presymplectic potential on a diffeomorphism.}
From now on, $\approx$ denotes equalities which hold when the matter equations of motion are satisfied, $\frac{\delta L_{\rm mat}}{\delta\psi^I}\approx0$; Einstein's equations are not imposed unless stated otherwise. The action of a diffeomorphism on the matter Lagrangian is given by
\begin{equation}\label{delta L mat}
\delta_\xi L_{\rm mat}=\frac{\delta L_{\rm mat}}{\delta\psi^I}\,\delta_\xi\psi^I+\frac{\delta L_{\rm mat}}{\delta g_{\mu\nu}}\,\delta_\xi g_{\mu\nu}+\de\Theta_{\rm mat}[\delta_\xi]\,.
\end{equation}
General covariance gives $\delta_\xi L_{\rm mat}= \mathscr{L}_\xi L_{\rm mat}$. Using Cartan's formula, $ \mathscr{L}_\xi L_{\rm mat}=\de\iota_\xi L_{\rm mat}$, so that~\eqref{delta L mat}, together with~\eqref{Stress-energy tensor} and $\delta_\xi g_{\mu\nu}=2\nabla_{\!(\mu}\xi_{\nu)}$, yields
\begin{equation}\label{interm theta}
\partial_\mu\!\left(\xi^\mu\sqrt{-g}\,\mathcal{L}_{\rm mat}\right)\mathrm{d}^Dx\approx\left(\sqrt{-g}\,T^{\mu\nu}\nabla_{\mu}\xi_{\!\nu}+\partial_\mu\theta^\mu_{\rm mat}[\delta_\xi]\right)\mathrm{d}^Dx\,,
\end{equation}
with $\Theta_{\rm mat}[\delta]=\theta^\mu_{\rm mat}[\delta]\left(\mathrm{d}^{D-1}x\right)_\mu$. Since the energy-momentum tensor is conserved on the matter equations of motion, we can integrate this relation by parts, which gives
\begin{equation}
\partial_\mu\Big(\theta^\mu_{\rm mat}[\delta_\xi]-\sqrt{-g}\left(\xi^\mu\mathcal{L}_{\rm mat}-T^\mu{}_\nu\xi^\nu\right)\Big)\approx0\,.
\end{equation}
Let us denote by $V_\xi=V^\mu_\xi\left(\mathrm{d}^{D-1}x\right)_\mu$ the $(D-1)$-form whose components are in parentheses. It is local and linear in $\xi$ and its derivatives, since $\theta_{\rm mat}$ is linear in $\delta_\xi\phi^i= \mathscr{L}_\xi\phi^i$, and it is closed on-shell for any $\xi$. The homotopy identity~\eqref{app:homotopy identity} then gives $V_\xi=\mathbb{I}^{D}_\xi\,\de V_\xi+\de\,\mathbb{I}^{D-1}_\xi V_\xi\approx\de\,\mathbb{I}^{D-1}_\xi V_\xi$, because $\de V_\xi$ is built from the matter equations of motion and their derivatives. Moreover, the terms $\sqrt{-g}\left(\xi^\mu\mathcal{L}_{\rm mat}-T^\mu{}_\nu\xi^\nu\right)$ contain no derivative of $\xi$ and are annihilated by the homotopy operator, so that $\mathbb{I}^{D-1}_\xi V_\xi=\mathbb{I}^{D-1}_\xi\Theta_{\rm mat}[\delta_\xi]=Q^{\rm mat}_\xi$ is the matter Noether--Wald charge~\eqref{Noether-Wald charge}. The matter presymplectic potential evaluated on a diffeomorphism is therefore constrained on-shell to take the form
\begin{equation}\label{presymp pot}
\theta^\mu_{\rm mat}[\delta_\xi]\approx\sqrt{-g}\left(\xi^\mu\mathcal{L}_{\rm mat}-T^\mu{}_\nu\xi^\nu\right)+\partial_\nu Q^{\mu\nu}_{{\rm mat},\xi}\,,
\end{equation}
with $Q^{\rm mat}_\xi=Q^{\mu\nu}_{{\rm mat},\xi}\left(\mathrm{d}^{D-2}x\right)_{\mu\nu}$ and $Q^{\mu\nu}_{{\rm mat},\xi}=-Q^{\nu\mu}_{{\rm mat},\xi}$. This skew-symmetric tensor is thus not an arbitrary integration constant: it is local and linear in $\xi$ by construction, and it is fixed up to exact terms, which do not contribute to surface integrals. It vanishes whenever $\Theta_{\rm mat}[\delta_\xi]$ contains no derivative of $\xi$. This is the case for scalar fields minimally coupled to the metric through a Lagrangian depending at most on their first derivatives, $\mathcal{L}_{\rm mat}(g_{\mu\nu},\psi^I,\partial_\mu\psi^I)$, since $\Theta_{\rm mat}$ is then linear in $\delta\psi^I$ without derivatives and $\delta_\xi\psi^I=\xi^\mu\partial_\mu\psi^I$. It does not vanish in general if $\Theta_{\rm mat}$ contains derivatives of $\delta\psi^I$, as in higher-derivative theories, or of $\delta g_{\mu\nu}$, as for non-minimal couplings $f(\psi)R$. In terms of forms,~\eqref{presymp pot} reads
\begin{equation}\label{presymp pot form}
\Theta_{\rm mat}[\delta_\xi]\approx\iota_\xi L_{\rm mat}-\sqrt{-g}\,T^\mu{}_\nu\xi^\nu\left(\mathrm{d}^{D-1}x\right)_\mu+\de Q^{\rm mat}_\xi\,.
\end{equation}

\paragraph{Decomposition of the matter contribution.}
We insert~\eqref{presymp pot form} into~\eqref{split FLRW}, evaluated on $\delta=\delta_{\xi_1}$ with $\xi=\xi_2$. Using $\iota_{\xi_2}\iota_{\xi_1}=-\iota_{\xi_1}\iota_{\xi_2}$, the presymplectic term becomes
\begin{equation}
-\iota_{\xi_2}\Theta_{\rm mat}[\delta_{\xi_1}]\approx\iota_{\xi_1}\iota_{\xi_2}L_{\rm mat}+\iota_{\xi_2}\!\left(\sqrt{-g}\,T^\mu{}_\alpha\xi_1^\alpha\left(\mathrm{d}^{D-1}x\right)_\mu\right)-\iota_{\xi_2}\de Q^{\rm mat}_{\xi_1}\,.
\end{equation}
We write $L_{\rm mat}=L_{\rm tot}-L_{\rm EH}$ in the first term, and use $-\iota_{\xi_1}\iota_{\xi_2}L_{\rm EH}=\iota_{\xi_2}\big(\frac12\sqrt{-g}\,R\,\xi_1^\mu\left(\mathrm{d}^{D-1}x\right)_\mu\big)$. The non-integrable part in \eqref{split FLRW} then decomposes as
\begin{equation}\label{Xi decomposition}
\;\Xi_{\xi_2}[\delta_{\xi_1}]\approx\Xi^{\rm FLRW}_{\xi_2}[\delta_{\xi_1}]+\cK^{\rm L}_{\xi_1,\xi_2}+\cK^{\rm Q}_{\xi_1,\xi_2}\;
\end{equation}
with
\begin{equation}\label{FLRW matter}
\begin{aligned}
\Xi^{\rm FLRW}_{\xi_2}[\delta_{\xi_1}]&:=\oint \iota_{\xi_2}\!\left(\sqrt{-g}\left(T^\mu{}_\alpha+\frac12R\,\delta^\mu{}_\alpha\right)\xi_1^\alpha\left(\mathrm{d}^{D-1}x\right)_\mu\right)\\
&\,=\frac12\oint \sqrt{-g}\left[\left(2T^\mu{}_\alpha\xi_1^\alpha+R\,\xi_1^\mu\right)\xi_2^\nu-(\mu\leftrightarrow\nu)\right]\left(\mathrm{d}^{D-2}x\right)_{\mu\nu}
\end{aligned}
\end{equation}
and
\begin{equation}\label{FLRW cocycles}
\cK^{\rm L}_{\xi_1,\xi_2}:=\oint \iota_{\xi_1}\iota_{\xi_2}L_{\rm tot}\,,\qquad
\cK^{\rm Q}_{\xi_1,\xi_2}:=\oint \left(\delta_{\xi_1}Q^{\rm mat}_{\xi_2}-Q^{\rm mat}_{\delta_{\xi_1}\xi_2}-\iota_{\xi_2}\de Q^{\rm mat}_{\xi_1}\right).
\end{equation}
Here and below the sphere $S^{D-2}_\infty$ on which the integrals are computed is omitted for brevity. The component expression in~\eqref{FLRW matter} follows from~\eqref{app:iota iota}. The three terms in~\eqref{Xi decomposition} play distinct roles.
\begin{itemize}
\item $\Xi^{\rm FLRW}$ does not depend on the matter Lagrangian. %On the full shell, 
When all equations of motion are imposed, it can moreover be written in terms of the metric alone. Indeed, Einstein's equations $T^\mu{}_\nu=G^\mu{}_\nu$ give $T^\mu{}_\nu+\frac12R\,\delta^\mu_\nu=R^\mu{}_\nu$, so that
\begin{equation}\label{FLRW matter Ricci}
\Xi^{\rm FLRW}_{\xi_2}[\delta_{\xi_1}]\approx\oint \iota_{\xi_2}\!\left(\sqrt{-g}\,R^\mu{}_\nu\xi_1^\nu\left(\mathrm{d}^{D-1}x\right)_\mu\right)
=\oint \sqrt{-g}\left(R^\mu{}_\alpha\xi_1^\alpha\,\xi_2^\nu-R^\nu{}_\alpha\xi_1^\alpha\,\xi_2^\mu\right)\left(\mathrm{d}^{D-2}x\right)_{\mu\nu}\,.
\end{equation}
It can therefore be evaluated on the asymptotic solution space
without any information on the matter model.
\item $\cK^{\rm L}$ is a Lagrangian cocycle of the type discussed in~\cite{Chandrasekaran:2020wwn, Freidel:2021cjp}. It satisfies the generalised cocycle condition~\eqref{Generalized cocycle} off-shell, as a consequence of the covariance of $L_{\rm tot}$ alone (see~\eqref{app:KL cocycle}). In general it does not vanish, and its value depends on the on-shell value of $L_{\rm tot}$, hence on the matter model. For a perfect fluid the on-shell matter Lagrangian is $\sqrt{-g}\,p$ \cite{Schutz:1970my, Brown:1992kc}, so that the trace of Einstein's equations gives $L_{\rm tot} \approx \frac{\rho - p}{D-2}\,\sqrt{-g}\,\de^D x$. Hence $\cK^{\rm L} \approx 0$ only for a stiff fluid, consistently with the results of \cite{Campoleoni:2026abr} for a minimally coupled massless scalar generalised below.
\item $\cK^{\rm Q}$ contains the matter Noether--Wald charge. It is a trivial cocycle of the form~\eqref{cocycle shift} with $ N_\xi=-\oint_{S^{D-2}_\infty}Q^{\rm mat}_\xi$ (see~\eqref{matter cocycle}), which can be removed by the change of split $\cH_\xi\to\cH_\xi+\oint_{S^{D-2}_\infty}Q^{\rm mat}_\xi$. Its explicit form can only be determined once a matter theory has been fixed.
\end{itemize}

\paragraph{FLRW bracket.}
The decomposition~\eqref{Xi decomposition} motivates the introduction of the FLRW bracket for the Einstein--Hilbert charges,
\begin{equation}\label{FLRW bracket}
\{\cH_{\xi_1},\cH_{\xi_2}\}_{\rm FLRW}:=\delta_{\xi_2}\cH_{\xi_1}+\Xi^{\rm FLRW}_{\xi_2}[\delta_{\xi_1}]\,,
\end{equation}
which is related to the BT bracket by
\begin{equation}\label{BT vs FLRW}
\{\cH_{\xi_1},\cH_{\xi_2}\}_{\rm BT}\approx\{\cH_{\xi_1},\cH_{\xi_2}\}_{\rm FLRW}+\cK^{\rm L}_{\xi_1,\xi_2}+\cK^{\rm Q}_{\xi_1,\xi_2}\,.
\end{equation}
In this sense, the FLRW bracket is close in spirit to the Noetherian split of~\cite{Freidel:2021cjp}, in which a Lagrangian cocycle is incorporated into the definition of the bracket. We show below, explicitly in three and four dimensions, that the FLRW bracket represents $\mathfrak{bms}^k_D$ without central extension on the finite parts of the charges~\eqref{EH Charge}, and that the BT bracket then closes up to $\cK^{\rm L}+\cK^{\rm Q}$, which satisfies~\eqref{Generalized cocycle}, as detailed in Appendix~\ref{app:cocycles}.

\paragraph{Example: free scalar field.}
For a free massless scalar field $\Phi$ with $\mathcal{L}_{\rm mat}=-\frac14(\nabla\Phi)^2$, the trace of Einstein's equations gives $R\approx\frac12(\nabla\Phi)^2$. Hence $L_{\rm tot}\approx0$ and $\cK^{\rm L}\approx0$ in any dimension. Moreover, $\cK^{\rm Q}=0$, and~\eqref{FLRW matter} reduces to
\begin{equation}\label{scalar Xi}
\Xi^{\rm FLRW}_{\xi_2}[\delta_{\xi_1}] \approx\frac12\oint\sqrt{-g}\left(\xi_2^\nu\,\nabla^\mu\Phi-\xi_2^\mu\,\nabla^\nu\Phi\right) \mathscr{L}_{\xi_1}\Phi\left(\mathrm{d}^{D-2}x\right)_{\mu\nu} =-\oint\iota_{\xi_2}\Theta_\Phi[\delta_{\xi_1}]\,,
\end{equation}
with $\Theta_\Phi[\delta]=-\frac12\sqrt{-g}\,\nabla^\mu\Phi\,\delta\Phi\left(\mathrm{d}^{D-1}x\right)_\mu$. Since $\cK^{\rm L}\approx0$ and $\cK^{\rm Q}=0$, the FLRW bracket coincides with the BT bracket of the Einstein--scalar theory for the split~\eqref{split FLRW}. This coincidence is specific to the free massless scalar and does not hold for generic matter.

\paragraph{Three dimensions with generic matter.}
Using the transformations~\eqref{gen3:Coulombic-transformation}
of the Coulombic aspects, one finds
\begin{equation}\label{delta H 3D}
\begin{aligned}
\delta_{\xi_2}\cH_{\xi_1}=\frac12\oint_{S^1_\infty}\mathrm{d}\phi\,\Big[&2(1+k)\,f_1\Big(f_2\,\partial_u\mathcal{M}+Y_2\,\mathcal{M}'+\frac{2+3k}{1+k}\,Y_2'\,\mathcal{M}\Big)\\
&+2\,Y_1\Big(f_2\,\partial_u\mathcal{N}+Y_2\,\mathcal{N}'+2\,Y_2'\,\mathcal{N}+(2+k)\,f_2'\,\mathcal{M}\Big)\Big],
\end{aligned}
\end{equation}
while the finite part of~\eqref{FLRW matter} is
\begin{equation}\label{Xi 3D}
\Xi^{\rm FLRW}_{\xi_2}[\delta_{\xi_1}]=\oint_{S^1_\infty}\mathrm{d}\phi\,f_2\Big[f_1\,\Delta T^{(2,1)}_{uu}+Y_1\Big(\Delta T^{(2,1)}_{u\phi}-2(k-1)\,\mathcal{M}\,\Delta T^{(1)}_{r\phi}\Big)-2k\,Y_1'\,\mathcal{M}\Big].
\end{equation}
The flux-balance laws~\eqref{gen3:balances} express the matter fluxes in terms of the time derivatives of the aspects. Since these laws follow from Einstein's equations, in the closure relations below $\approx$ denotes equality on the full mass shell, i.e., on both the matter and Einstein's equations. Using them and integrating by parts on the circle, all fluxes cancel, and one obtains
\begin{equation}
\begin{aligned}
\delta_{\xi_2}\cH_{\xi_1}+\Xi^{\rm FLRW}_{\xi_2}[\delta_{\xi_1}]\approx\frac12\oint_{S^1_\infty}\mathrm{d}\phi\Big[&2\,\mathcal{N}\left(Y_1Y_2'-Y_2Y_1'\right)\\
&+2(1+k)\,\mathcal{M}\Big(Y_1f_2'+\frac{1+2k}{1+k}\,f_1Y_2'-(1\leftrightarrow2)\Big)\Big].
\end{aligned}
\end{equation}
Comparing with~\eqref{residual algebra parameters}, this gives
\begin{equation}\label{FLRW closure 3D}
\{\cH_{\xi_1},\cH_{\xi_2}\}_{\rm FLRW}\approx\cH_{[\xi_1,\xi_2]}\,.
\end{equation}
The charges~\eqref{EH Charge} therefore represent the $\mathfrak{bms}^k_3$ algebra~\eqref{bmsk algebra 3D}
through the FLRW bracket.

\paragraph{Four dimensions with generic matter.}
Using~\eqref{gen4:flux-transform}, one finds
\begin{equation}\label{delta H 4D}
\begin{aligned}
\delta_{\xi_2}\cH_{\xi_1}=\frac12\oint_{S^2_\infty}\mathrm{d}^2\Omega\,\Big[&4(1+k)\,\mathcal{M}\Big(\frac{1+2k}{2(1+k)}\,f_1\psi_{Y_2}-Y_2^A \cD_A f_1+\frac{3+2k}{2(1+k)}\,Y_1^A \cD_A f_2\Big)\\
&+4(1+k)\,f_1f_2\,\partial_u\mathcal{M}+2\,\mathcal{N}_A\left(Y_1^B \cD_B Y_2^A-Y_2^B \cD_B Y_1^A\right)+2\,Y_1^Af_2\,\partial_u\mathcal{N}_A\Big],
\end{aligned}
\end{equation}
and
\begin{equation}\label{Xi 4D}
\Xi^{\rm FLRW}_{\xi_2}[\delta_{\xi_1}]=\oint_{S^2_\infty}\mathrm{d}^2\Omega\,f_2\Big[f_1\,\Delta T^{(2,2)}_{uu}-2k\,\psi_{Y_1}\,\mathcal{M}+Y_1^A\Big(\Delta T^{(2,2)}_{uA}-2(1-k^2)\,U_{(1)A}\,\mathcal{M}\Big)\Big].
\end{equation}
Using the balance laws~\eqref{gen4:balances} (hence Einstein's equations) and integrating by parts on the sphere, the fluxes cancel again, and one obtains
\begin{equation}
\begin{aligned}
\delta_{\xi_2}\cH_{\xi_1}+\Xi^{\rm FLRW}_{\xi_2}[\delta_{\xi_1}]\approx\frac12\oint_{S^2_\infty}\mathrm{d}^2\Omega\,\Big[&\,2\,\mathcal{N}_A\left(Y_1^B \cD_B Y_2^A-Y_2^B \cD_B Y_1^A\right)\\
&+4(1+k)\,\mathcal{M}\Big(Y_1^A \cD_A f_2+\frac{1+2k}{2(1+k)}\,f_1\psi_{Y_2}-(1\leftrightarrow2)\Big)\Big].
\end{aligned}
\end{equation}
From the residual symmetry algebra~\eqref{residual algebra parameters}, we conclude that the FLRW bracket closes as
\begin{equation}\label{FLRW closure 4D}
\{\cH_{\xi_1},\cH_{\xi_2}\}_{\rm FLRW}\approx\cH_{[\xi_1,\xi_2]}\,.
\end{equation}
The charges~\eqref{EH Charge} therefore represent the asymptotic symmetry algebra $\mathfrak{bms}^k_4$ through the FLRW bracket.

%%%%%%%%%%%%%%%%%%%%%%%%%%%%%%%%%%%%%%%%%%%%%%%%%%%%%
\subsection{Evolution of the charges}\label{sec:charge evolution}

As emphasised in~\cite{Barnich:2011mi} for the BT bracket, the bracket also encodes the retarded-time evolution of the charges. We denote by $\partial_u$ the vector generating the residual symmetry transformation \eqref{residual diffeo on scri} with $T=1$ and $Y^A=0$. Let us begin with the standard evolution equation for the integrable part of the charge in~\eqref{split charge}:
\begin{equation}
\frac{\de}{\de u}H_{\xi} = \frac{\partial}{\partial u} H_{\xi} + \delta_{\partial_u} H_{\xi}.
\label{evolution equation charge}
\end{equation}
For an FLRW-type split~\eqref{split FLRW} with $H_\xi=\cH_\xi$ we now show that, once the closure of the FLRW bracket is used, the right-hand side is given by the correction term~\eqref{FLRW matter} in the FLRW bracket. From~\eqref{EH Charge}, we see that the explicit $u$-dependence of the charge $\cH_\xi$ arises solely through the function $f$, so that
\be
\frac{\partial}{\partial u} \cH_{\xi} = -\cH_{[\xi, \partial_u]},
\ee
given the linearity of $\cH_\xi$ in $\xi$. Moreover, the closure of the FLRW bracket, $\cH_{[\xi_1, \xi_2]} = \{\cH_{\xi_1}, \cH_{\xi_2}\}_{\text{FLRW}}$, with $\xi_1=\xi$ and $\xi_2=\partial_u$, gives $\delta_{\partial_u}\cH_\xi=\cH_{[\xi,\partial_u]}-\Xi^{\rm FLRW}_{\partial_u}[\delta_\xi]$. The evolution equation~\eqref{evolution equation charge} can therefore be rewritten as
\begin{equation}\label{flux formula}
\frac{\de}{\de u} \cH_{\xi} \approx -\Xi_{\partial_u}^{\operatorname{FLRW}}[\delta_\xi]\,.
\end{equation}
This expression shows how the additional term in the FLRW bracket encodes the dynamical evolution of the charges. In other words, the term added to the Poisson bracket in~\eqref{FLRW bracket} is precisely the flux of the charges.

\paragraph{Three dimensions.}
Evaluating~\eqref{Xi 3D} for $f_2=1$ and $Y_2=0$ gives
\begin{equation}\label{dH/du 3D}
\frac{\mathrm{d}}{\mathrm{d}u}\cH_\xi=-\oint_{S^1_\infty}\mathrm{d}\phi\,\Big[f\,\Delta T^{(2,1)}_{uu}+Y\Big(\Delta T^{(2,1)}_{u\phi}-2(k-1)\,\mathcal{M}\,\Delta T^{(1)}_{r\phi}\Big)-2k\,Y'\,\mathcal{M}\Big].
\end{equation}
For $\xi=\partial_u$ and $\xi=\partial_\phi$, this gives
\begin{equation}
\begin{aligned}
&\frac{\mathrm{d}}{\mathrm{d}u}\oint_{S^1_\infty}\mathrm{d}\phi\,(1+k)\,\mathcal{M}=-\oint_{S^1_\infty}\mathrm{d}\phi\,\Delta T^{(2,1)}_{uu}\,,\\
&\frac{\mathrm{d}}{\mathrm{d}u}\oint_{S^1_\infty}\mathrm{d}\phi\,\mathcal{N}=- \oint_{S^1_\infty}\mathrm{d}\phi\,\Big(\Delta T^{(2,1)}_{u\phi}-2(k-1)\,\mathcal{M}\,\Delta T^{(1)}_{r\phi}\Big),
\end{aligned}
\end{equation}
which are the balance laws~\eqref{gen3:balances} integrated over the circle.

\paragraph{Four dimensions.}
Similarly,~\eqref{Xi 4D} gives
\begin{equation}\label{dH/du 4D}
\frac{\mathrm{d}}{\mathrm{d}u}\cH_\xi=-\oint_{S^2_\infty}\mathrm{d}^2\Omega\,\Big[f\,\Delta T^{(2,2)}_{uu}-2k\,\psi_Y\,\mathcal{M}+Y^A\Big(\Delta T^{(2,2)}_{uA}-2(1-k^2)\,U_{(1)A}\,\mathcal{M}\Big)\Big].
\end{equation}
For $\xi=\partial_u$, and for a rotation $Y^A$ (with $\psi_Y=0$, hence $f=0$ for $T=0$), this reduces to
\begin{equation}
\begin{aligned}
&\frac{\mathrm{d}}{\mathrm{d}u}\oint_{S^2_\infty}\mathrm{d}^2\Omega\,2(1+k)\,\mathcal{M}=-\oint_{S^2_\infty}\mathrm{d}^2\Omega\,\Delta T^{(2,2)}_{uu}\,,\\
&\frac{\mathrm{d}}{\mathrm{d}u}\oint_{S^2_\infty}\mathrm{d}^2\Omega\,Y^A\mathcal{N}_A=-\oint_{S^2_\infty}\mathrm{d}^2\Omega\,Y^A\Big(\Delta T^{(2,2)}_{uA}-2(1-k^2)\,U_{(1)A}\,\mathcal{M}\Big),
\end{aligned}
\end{equation}
which are the balance laws~\eqref{gen4:balances} integrated over the sphere.

%%%%%%%%%%%%%%%%%%%%%%%%%%%%%%%%%%%%%%%%%%%%%%%%%%%%%%%%%%%%%%%%%%%%
%%%%%%%%%%%%%%%%%%%%%%%%%%%%%%%%%%%%%%%%%%%%%%%%%%%%%%%%%%%%%%%%%%%%

\section{Outlook} \label{sec:outlook}

We have revisited asymptotically FLRW spacetimes built upon spatially flat FLRW backgrounds in decelerated expansion, which admit a one-parameter family of BMS-like symmetries at null infinity denoted by $\mathfrak{bms}^k_D$. Compared to previous works on the same class of spacetimes \cite{Kehagias:2016zry, Bonga:2020fhx, Enriquez-Rojo:2020miw, Enriquez-Rojo:2021blc, Enriquez-Rojo:2022onp, EnriquezRojo:2022swn}, we presented a finer analysis of the subleading orders of the asymptotic solution space, by developing an analogue of the Bondi--Sachs formalism to integrate Einstein's equations along the lines of \cite{Campoleoni:2026abr}. We also computed the integrable portion of the asymptotic charges associated with $\mathfrak{bms}^k_D$ from first principles.
Most of our analysis of Einstein's equations holds in arbitrary spacetime dimension, thereby also extending various earlier results to $D > 4$, while the asymptotic charges have been computed only in three and four spacetime dimensions.

Our main observation is that, for generic values of the parameter $w = \frac{2-(D-3)k}{(D-1)k}$ in the equation of state $p = w\rho$ of the background matter, not all physically relevant gravitational data at null infinity are captured by an expansion in integer powers of the radial coordinate $r$ of the retarded Bondi coordinates adopted here and in \cite{Enriquez-Rojo:2020miw, Enriquez-Rojo:2021blc, Enriquez-Rojo:2022onp, EnriquezRojo:2022swn, Campoleoni:2026abr}. The asymptotic expansion must involve two variables: the radial coordinate $r$, which organises the fall-offs and the action of the asymptotic symmetries, and the areal radius $\mathsf{R} = a\,r$, where $a$ is the FLRW scale factor. As shown in Section~\ref{sec:Bondi_hierarchy}, gravitational radiation indeed decays as $\mathsf{R}^{\frac{2-D}{2}}$, while the Bondi-like aspects $\mathcal{M}$ and $\mathcal{N}_A$ involve both variables, as they appear at relative order $r\,\mathsf{R}^{2-D}$ with respect to the FLRW background. Since $a$ grows as $r^k$ at large $r$, neither variable suffices on its own, and the metric has to be expanded in integer powers of both $r$ and $\mathsf{R}$ (or, equivalently, $r$ and $a$). For special values of $w$ the two expansions overlap, so that all terms fall within a single expansion in powers of $r$, possibly supplemented by logarithms, but they still appear at orders that differ from the asymptotically flat ones.

We also argued that $\mathcal{M}$ and $\mathcal{N}_A$ satisfy flux-balance laws driven by the integration functions of the conservation law of the energy-momentum tensor, as well as by contributions from gravitational radiation, and in Section~\ref{sec:solution_space} we gave their explicit form in three and four spacetime dimensions in the absence of radiation.
In the same setup, we showed that these Coulombic data are precisely what is needed to obtain a finite contribution to the asymptotic charges from the Einstein--Hilbert action. Exploiting the ambiguity in the split between integrable and non-integrable contributions (see, e.g., \cite{Compere:2018aar, Speziale:2025lkm} for reviews), we then identified the integrable part of the charges with this contribution. The FLRW bracket introduced in Section~\ref{sec:charges} encodes the flux at null infinity of this integrable part, and the charges represent $\mathfrak{bms}^k_D$ under it, as expected for a bona fide asymptotic symmetry algebra.

The main conceptual difference with respect to the asymptotically flat case is that the Coulombic data are tied to matter fluctuations at infinity. For instance, within the asymptotic expansion considered in this work, the conservation of the energy-momentum tensor forces $\mathcal{M}$ to be accompanied, at the same relative order, by a perturbation of the cosmic fluid with $\delta\rho = \delta p \propto \mathcal{M}\,(\bar\rho + \bar p)$ (see eq.~\eqref{rho_M}). For $w \neq 1$, this is a non-adiabatic pressure perturbation \cite{Kodama:1984ziu, Malik:2008im}. Hence, a perfect fluid whose fluctuations obey the same equation of state as the background admits $\mathcal{M} \neq 0$ only if further terms are included in the asymptotic expansion of the matter fields or $w$ takes special values, as $(D-2)k \in \mathbb{N}$. In the latter case, the asymptotic expansions in $r$ and $a$ indeed overlap and \eqref{rho_M} has to be reconsidered. More generally, the analysis of Section~\ref{sec:Bondi_hierarchy} shows that, for any specific matter model, our integration scheme for Einstein's equations must be checked and possibly complemented by additional branches in the asymptotic expansion, so as to avoid constraints of this kind originating from the conservation of the energy-momentum tensor. Let us stress that these features should not be ascribed to a technical limitation of our setup. Rather, they appear to be the non-linear counterpart near null infinity of the observation, already recalled in Section~\ref{sec:intro}, that localised sources necessarily perturb the cosmic fluid outside them \cite{Compere:2026xoe, Compere:2026xwy}. They also echo the long-standing difficulties in embedding a point mass in an expanding universe \cite{McVittie:1933zz, Carrera:2008pi, Kaloper:2010ec}.
Our asymptotic analysis may thus provide a solid framework to revisit these issues.

A first step in this direction would be to explicitly study further matter models, beyond the example of a free massless scalar field in three dimensions reviewed in Section~\ref{subsec. sol-3D}. Natural candidates are the perfect fluids underlying matter- and radiation-dominated cosmologies in four dimensions (with $k = 2$ and $k = 1$, respectively). These are precisely among the special cases in which the leading, radiative and Coulombic branches of the asymptotic expansion overlap, so that no additional branches are expected to be needed to accommodate fluctuations obeying a linear equation of state. The study of generic perfect fluids, possibly including a full computation of their asymptotic charges based on the action principles \cite{Schutz:1970my, Brown:1992kc}, is also expected to be instructive, and we plan to report on all these issues soon. A further step would be to consider matter models with more realistic features, admitting, for instance, entropy perturbations or dissipative contributions, and to compare $\mathcal{M}$ with quasi-local notions of mass in cosmology, such as the Misner--Sharp mass~\cite{Misner:1964je, Hayward:1994bu}. Along similar lines, it would be interesting to generalise our integration scheme for Einstein's equations to backgrounds with an evolving equation of state $p = w(t)\,\rho$, describing a universe that goes through successive cosmological eras.

Several further extensions of our work can be foreseen. First of all, in line with the motivations of earlier work on asymptotically FLRW spacetimes \cite{Kehagias:2016zry, Bonga:2020fhx, Enriquez-Rojo:2020miw, Enriquez-Rojo:2021blc, Enriquez-Rojo:2022onp, EnriquezRojo:2022swn, Campoleoni:2026abr}, developing the preliminary analysis of gravitational radiation in Section~\ref{subsec:evolution} could pave the way towards cosmological analogues of the infrared triangle of \cite{Strominger:2017zoo}, i.e., relations between BMS-like symmetries, cosmological memory effects~\cite{Tolish:2016ggo, Bieri:2017vni, Jokela:2022rhk} and a suitable counterpart of Weinberg's soft theorems \cite{Weinberg:1965nx}. It would also be natural to enlarge the solution space, by exploring the alternative fall-offs \eqref{fall-offs_extra} and additional branches of the asymptotic expansion such as \eqref{V_C}, as well as the symmetry algebra, by considering Weyl or generalised BMS extensions \cite{Campiglia:2014yka, Freidel:2021fxf, Enriquez-Rojo:2022onp}. On a more formal level, our class of solutions may provide a non-trivial testing ground for the covariant renormalisation of divergent asymptotic charges, along the lines of \cite{Wald:1999wa, Compere:2018ylh, Grant:2021sxk, McNees:2024iyu}. Moreover, the null-infinity boundary of these spacetimes carries a Carrollian structure that, as for asymptotically flat spacetimes (see, e.g., \cite{Donnay:2023mrd, Bagchi:2025vri, Ciambelli:2025unn, Nguyen:2025zhg, Ruzziconi:2026bix} for reviews), could be the starting point for a holographic description of decelerating cosmologies. Finally, extending these considerations to accelerating cosmologies, whose future boundary is spacelike, would bridge the gap with the larger body of work on asymptotically de~Sitter spacetimes; see, e.g., \cite{Strominger:2001pn, Balasubramanian:2001nb, Anninos:2010zf, Ashtekar:2014zfa, Compere:2019bua, Poole:2021avh}. 

%%%%%%%%%%%%%%%%%%%%%%%%%%%%%%%%%%%%%%%%%%%%%%%%%%%%%%%%%%%%%%%%%%%%
%%%%%%%%%%%%%%%%%%%%%%%%%%%%%%%%%%%%%%%%%%%%%%%%%%%%%%%%%%%%%%%%%%%%

\section*{Acknowledgements}

We thank Marc Geiller, Chrysoula Markou and Matthieu Vilatte for useful discussions. The work of AC and NM was supported by the Fonds de la Recherche Scientifique -- FNRS under Grants No.~T.0047.24 and FC.60445. The work of AD was supported by the Brain Pool Program funded by the Ministry of Science and ICT through the National Research Foundation of Korea (RS-2025-25457100).

\section*{Statement on the use of AI} The ideas and results presented in this paper were developed by the authors and draw their origin from the Master's thesis of NM, defended at the University of Mons on 26 June 2024 and supervised by the other two authors \cite{xxx}. We used the Claude
models Opus~5.5 and Fable~5.2 to improve the
writing and to check or reorganise various formulae, especially in Section~\ref{sec:Bondi_hierarchy} and Appendix~\ref{app:geometry}. All results were verified by the authors, who take full responsibility for the content. AC thanks Anthropic for providing access to Claude through a Claude Team plan for scientists.

%%%%%%%%%%%%%%%%%%%%%%%%%%%%%%%%%%%%%%%%%%%%%%%%%%%%%%%%%%%%%%%%%%%%
%%%%%%%%%%%%%%%%%%%%%%%%%%%%%%%%%%%%%%%%%%%%%%%%%%%%%%%%%%%%%%%%%%%%

\appendix

%%%%%%%%%%%%%%%%%%%%%%%%%%%%%%%%%%%%%%%%%%%%%%%%%%%%%%%%%%%%%%%%%%%%
%%%%%%%%%%%%%%%%%%%%%%%%%%%%%%%%%%%%%%%%%%%%%%%%%%%%%%%%%%%%%%%%%%%%

\section{Geometry of asymptotically FLRW spacetimes} \label{app:geometry}

In this appendix we collect a number of technical results on the Christoffel symbols and the Ricci tensor of a generic metric of the form \eqref{gmunu}. To simplify the comparison between asymptotically flat and asymptotically FLRW spacetimes, to begin with we do not impose any determinant condition.\footnote{This would also simplify possible extensions of our findings to the case in which the determinant of the metric on the $(D-2)$-dimensional transverse manifold is not fixed, as would be required, e.g., to introduce Weyl-BMS symmetries \cite{Freidel:2021fxf, Enriquez-Rojo:2022onp} or to consider an asymptotically FLRW counterpart of the partial Bondi gauge of \cite{Geiller:2022vto}.} We rather parametrise the transverse metric as $a^{-2} g_{AB} = h_{AB} = \varrho^2\, \gamma_{AB}$ with $\det \gamma_{AB} = \det q_{AB}$, so that the function $a(u,r) \varrho(u,r,\mathbf{x})$ plays the role of areal radius of the surfaces at constant $u$ and~$r$ (we recall that $q_{AB}$ denotes the round metric on the unit sphere).
We thus consider metrics of the form
\be \label{app:metric}
\de s^2 = a^2 \left[ \frac{V}{r}\, e^{2\beta}\, \de u^2 - 2\, e^{2\beta}\, \de u\, \de r + \varrho^2\, \gamma_{AB} \left( \de x^A - U^A \de u \right) \left( \de x^B - U^B \de u \right) \right] ,
\ee
with $\varrho$, $V$, $\beta$, $U^A$ and $\gamma_{AB}$ depending on $(u,r,\mathbf{x})$, while $a$ is given by \eqref{a}.
Imposing the determinant condition used in the main body of the text, $\det g_{AB} = (ar)^{2(D-2)} \det q_{AB}$, amounts to fixing $\varrho(u,r,\mathbf{x}) = r$.
Throughout this appendix angular indices are raised and lowered with $h^{AB}$ and $h_{AB}$, while $\mathscr{D}_A$ and $\mathscr{R}_{AB}$ denote the Levi-Civita covariant derivative and the Ricci tensor of~$h_{AB}$.
The inverse of the metric \eqref{app:metric} has non-vanishing components
\be \label{app:inverse}
g^{ur} = - a^{-2} e^{-2\beta} \, , \qquad
g^{rr} = - a^{-2}\, \frac{V}{r}\, e^{-2\beta} \, , \qquad
g^{rA} = - a^{-2} e^{-2\beta}\, U^A \, , \qquad
g^{AB} = a^{-2} h^{AB} \, ,
\ee
and its determinant is $\sqrt{-g} = a^D e^{2\beta} \varrho^{D-2} \sqrt{q}$.

The metric \eqref{app:metric} can be written as $g_{\mu\nu} = a^2\, \hat{g}_{\mu\nu}$, where $\hat{g}_{\mu\nu}$ is a metric suited to describing asymptotically flat spacetimes. The former can be recovered from the latter via the redefinitions
\be \label{app:shifts}
\beta \to \beta + \ln a \, , \qquad
\varrho \to a\, \varrho \, ,
\ee
while leaving $\gamma_{AB}$, $V$ and $U^A$ untouched. The determinant condition is not preserved by \eqref{app:shifts}, and this is the main reason for not imposing it from the outset: expressions derived for $\hat{g}_{\mu\nu}$ under this restriction cannot be directly converted into expressions for $g_{\mu\nu}$. By contrast, any expression derived for $\hat{g}_{\mu\nu}$ with an arbitrary $\varrho$ gives the corresponding expression for $g_{\mu\nu}$ upon implementing~\eqref{app:shifts}. For instance, $\sqrt{-\hat{g}} = e^{2\beta} \varrho^{D-2} \sqrt{q} \,\to\, a^D e^{2\beta} \varrho^{D-2} \sqrt{q} = \sqrt{-g}$, as it should.

The Christoffel symbols and the Ricci tensor are conveniently expressed in terms of the quantities $k_{AB}$, $l_{AB}$ and $n_A$ introduced in \eqref{kl}, where now $h_{AB} = \varrho^2 \gamma_{AB}$. Their traces are logarithmic derivatives of $\varrho$, while their traceless parts only depend on $\gamma_{AB}$:
\be \label{app:kl_split}
\begin{alignedat}{3}
k^A{}_B & = \partial_r \ln\varrho\; \delta^A{}_B + \mathring{k}^A{}_B \, , & \qquad
\mathring{k}^A{}_B & = \frac{1}{2}\, \gamma^{AC} \partial_r \gamma_{CB} \, , \\[4pt]
l^A{}_B & = \partial_u \ln\varrho\; \delta^A{}_B + \mathring{l}^A{}_B \, , & \qquad
\mathring{l}^A{}_B & = \frac{1}{2}\, \gamma^{AC} \partial_u \gamma_{CB} \, ,
\end{alignedat}
\ee
with $\mathring{k}^A{}_A = \mathring{l}^A{}_A = 0$ thanks to the condition $\det \gamma_{AB} = \det q_{AB}$. When $\varrho = r$, the traceless tensors introduced in \eqref{KL} are $K^A{}_B = r^2\, \mathring{k}^A{}_B$ and $L^A{}_B = r\, \mathring{l}^A{}_B$. When $D = 3$, the condition $\det\gamma_{AB} = \det q_{AB}$ fixes $\gamma_{\phi\phi} = 1$, so that $\mathring{k}^A{}_B = \mathring{l}^A{}_B = 0$.

Since the conformal factor only depends on $u$ and $r$, the redefinitions \eqref{app:shifts} shift the derivatives of $\beta$ and $\ln\varrho$ as
\be \label{app:shift_derivatives}
\partial_r \beta \to \partial_r \beta + \alpha \, , \qquad
\partial_u \beta \to \partial_u \beta + \alpha \, , \qquad
\partial_r \ln\varrho \to \partial_r \ln\varrho + \alpha \, , \qquad
\partial_u \ln\varrho \to \partial_u \ln\varrho + \alpha \, ,
\ee
where $\alpha = \partial_r \ln a$ as in \eqref{alpha} and we used that $a = |u+r|^k$ implies $\partial_u \ln a = \partial_r \ln a$. The angular derivatives $\partial_A \beta$ and $\partial_A \ln\varrho$ are not affected, and neither are $\mathring{k}^A{}_B$, $\mathring{l}^A{}_B$, $n_A$ and the Christoffel symbols of $h_{AB}$, which are invariant under the rescaling $h_{AB} \to a^2 h_{AB}$ since $a$ does not depend on the transverse coordinates. Equivalently,
\be \label{app:shift_kl}
e^{-2\beta} k_{AB} \to e^{-2\beta} \left( k_{AB} + \alpha\, h_{AB} \right) , \qquad
e^{-2\beta} l_{AB} \to e^{-2\beta} \left( l_{AB} + \alpha\, h_{AB} \right) , \qquad
n_A \to n_A \, .
\ee

%--------------------------------------------------------------------
\subsection{Christoffel symbols}
%--------------------------------------------------------------------

Since the Christoffel symbols of the metric \eqref{app:metric} are obtained from those of the corresponding metric with $a = 1$, the vanishing components are the same in both cases:
\be
\Gamma^u{}_{ur} = \Gamma^u{}_{rr} = \Gamma^u{}_{rA} = \Gamma^A{}_{rr} = 0 \, .
\ee
The non-vanishing components can be obtained by implementing the shifts \eqref{app:shift_derivatives} and \eqref{app:shift_kl} in the $a = 1$ expressions collected, e.g., below eq.~(4.32) of \cite{Barnich:2010eb}.\footnote{Even if in \cite{Barnich:2010eb} the Christoffel symbols have been presented for $D=4$, the results do not rely on the determinant condition and hold for any $D$.} This gives
\begingroup
\allowdisplaybreaks
\begin{align}
\Gamma^u{}_{uu} & = 2 \left( \partial_u \beta + \alpha \right) + \frac{1}{2} \Big[ \partial_r + 2 \left( \partial_r \beta + \alpha \right) \Big] \frac{V}{r} + U^A \Big[ e^{-2\beta} \left( k_{AB} + \alpha\, h_{AB} \right) U^B + 2\, n_A \Big] , \\[6pt]
\Gamma^u{}_{uA} & = \partial_A \beta - n_A - e^{-2\beta} \left( k_{AB} + \alpha\, h_{AB} \right) U^B \, , \\[6pt]
\Gamma^u{}_{AB} & = e^{-2\beta} \left( k_{AB} + \alpha\, h_{AB} \right) , \\[6pt]
\Gamma^r{}_{uu} & = - \frac{1}{2} \Big[ \partial_u - 2 \left( \partial_u \beta + \alpha \right) \Big] \frac{V}{r} + \frac{1}{2}\, \frac{V}{r} \Big[ \partial_r + 2 \left( \partial_r \beta + \alpha \right) \Big] \frac{V}{r} + \frac{1}{2}\, U^A \left( \partial_A + 2\, \partial_A \beta \right) \frac{V}{r} \nn \\*
& \quad + \frac{V}{r}\, U^A \Big[ e^{-2\beta} \left( k_{AB} + \alpha\, h_{AB} \right) U^B + 2\, n_A \Big] \nn \\*
& \quad + e^{-2\beta} \left( l_{AB} + \alpha\, h_{AB} \right) U^A U^B + e^{-2\beta}\, U^A U^B \mathscr{D}_A U_B \, , \\[6pt]
\Gamma^r{}_{ur} & = - \frac{1}{2} \Big[ \partial_r + 2 \left( \partial_r \beta + \alpha \right) \Big] \frac{V}{r} - U^A \left( \partial_A \beta + n_A \right) , \\[6pt]
\Gamma^r{}_{uA} & = - \frac{1}{2} \left( \partial_A + 2\, n_A \right) \frac{V}{r} \nn \\*
& \quad - e^{-2\beta}\, U^B \Big[ \mathscr{D}_{(A} U_{B)} + l_{AB} + \alpha\, h_{AB} + \frac{V}{r} \left( k_{AB} + \alpha\, h_{AB} \right) \Big] , \\[6pt]
\Gamma^r{}_{rr} & = 2 \left( \partial_r \beta + \alpha \right) , \\[6pt]
\Gamma^r{}_{rA} & = \partial_A \beta + n_A \, , \\[6pt]
\Gamma^r{}_{AB} & = e^{-2\beta} \Big[ \mathscr{D}_{(A} U_{B)} + l_{AB} + \alpha\, h_{AB} + \frac{V}{r} \left( k_{AB} + \alpha\, h_{AB} \right) \Big] , \\[6pt]
\Gamma^A{}_{uu} & = 2 \left( U^A \partial_u \beta - l^A{}_B U^B \right) + \frac{1}{2}\, U^A \Big[ \partial_r + 2 \left( \partial_r \beta + \alpha \right) \Big] \frac{V}{r} - \frac{1}{2}\, e^{2\beta} h^{AB} \left( \partial_B + 2\, \partial_B \beta \right) \frac{V}{r} \nn \\*
& \quad - \left( \partial_u - 2\, U^B n_B \right) U^A + e^{-2\beta}\, U^A U^B U^C \left( k_{BC} + \alpha\, h_{BC} \right) - \frac{1}{2}\, \mathscr{D}^A \left( U_B U^B \right) , \label{app:Gamma_Auu} \\[6pt]
\Gamma^A{}_{ur} & = e^{2\beta} h^{AB} \left( \partial_B \beta - n_B \right) - \left( k^A{}_B + \alpha\, \delta^A{}_B \right) U^B \, , \\[6pt]
\Gamma^A{}_{uB} & = \frac{1}{2} \left( \mathscr{D}^A U_B - \mathscr{D}_B U^A \right) + U^A \left( \partial_B \beta - n_B \right) + l^A{}_B + \alpha\, \delta^A{}_B \nn \\*
& \quad - e^{-2\beta}\, U^A U^C \left( k_{BC} + \alpha\, h_{BC} \right) , \\[6pt]
\Gamma^A{}_{rB} & = k^A{}_B + \alpha\, \delta^A{}_B \, , \\[6pt]
\Gamma^A{}_{BC} & = e^{-2\beta}\, U^A \left( k_{BC} + \alpha\, h_{BC} \right) + {}^{(h)}\Gamma^A{}_{BC} \, ,
\end{align}
\endgroup
where ${}^{(h)}\Gamma^A{}_{BC}$ denotes the Christoffel symbols of $h_{AB}$. Using \eqref{app:kl_split}, the combinations entering the Christoffel symbols read
\be
k^A{}_B + \alpha\, \delta^A{}_B = \partial_r \ln(a\varrho)\, \delta^A{}_B + \mathring{k}^A{}_B \, , \qquad
l^A{}_B + \alpha\, \delta^A{}_B = \partial_u \ln(a\varrho)\, \delta^A{}_B + \mathring{l}^A{}_B \, ,
\ee
so that the conformal factor only affects their trace parts. 

Alternatively, one could also derive the Christoffel symbols of \eqref{app:metric} from those of $\hat{g}_{\mu\nu}$ using the standard relation between the Christoffel symbols of two conformally related metrics:
\be \label{app:Gamma_conformal}
\Gamma^\lambda{}_{\mu\nu} = \hat{\Gamma}^\lambda{}_{\mu\nu} + \delta^\lambda{}_\mu\, \partial_\nu \ln a + \delta^\lambda{}_\nu\, \partial_\mu \ln a - \hat{g}_{\mu\nu}\, \hat{g}^{\lambda\sigma} \partial_\sigma \ln a \, .
\ee
%

%--------------------------------------------------------------------
\subsection{Ricci tensor}
%--------------------------------------------------------------------

The Ricci tensor of the metric \eqref{app:metric} can be obtained by implementing the redefinitions \eqref{app:shifts} in the Ricci tensor of $\hat{g}_{\mu\nu}$. For this reason, we begin by recalling the form of the latter without imposing any condition on $\varrho$. Our notation is chosen so as to recover the expressions presented in \cite{Barnich:2010eb} when $D=4$ and $\varrho = r\, e^{\varphi(u,\mathbf{x})}$.

%--------------------------------------------------------------------
\paragraph{Ricci tensor of asymptotically flat metrics}
%--------------------------------------------------------------------

The Ricci tensor of $\hat{g}_{\mu\nu}$ can be conveniently computed as
\be \label{app:Ricci_formula}
\hat{R}_{\mu\nu} = \left( \partial_\lambda + \partial_\lambda \ln\sqrt{-\hat{g}} \right) \hat{\Gamma}^\lambda{}_{\mu\nu} - \partial_\mu \partial_\nu \ln\sqrt{-\hat{g}} - \hat{\Gamma}^\lambda{}_{\mu\sigma} \hat{\Gamma}^\sigma{}_{\nu\lambda} \, ,
\ee
with $\ln\sqrt{-\hat{g}} = 2\beta + \ln\sqrt{h}$.
The components that enter the first two hypersurface equations in Section~\ref{subsec:hypersurface} are
\begin{align}
\hat{R}_{rr} & = (D-2) \left[ 2\, \partial_r \ln\varrho\; \partial_r \beta - \frac{\partial_r^2 \varrho}{\varrho} \right] - \mathring{k}^A{}_B\, \mathring{k}^B{}_A \, , \label{app:hRrr} \\[8pt]
\hat{R}_{rA} & = \varrho^{2-D}\, \partial_r \Big( \varrho^{D-2}\, n_A \Big) - \varrho^{D-2}\, \partial_r \Big( \varrho^{2-D}\, \partial_A \beta \Big) - (D-3)\, \partial_A \partial_r \ln\varrho + \mathscr{D}_B \mathring{k}^B{}_A \, . \label{app:hRrA}
\end{align}
The angular components read
\begin{align}
\hat{R}_{AB} & = e^{-2\beta} \Big[ \partial_u k_{AB} + \partial_r l_{AB} + (D-2) \left( \partial_u \ln\varrho\; k_{AB} + \partial_r \ln\varrho\; l_{AB} \right) - 4\, k_{C(A}\, l_{B)}{}^C \Big] \nn \\[5pt]
& + \mathscr{R}_{AB} - 2 \left( \mathscr{D}_A \partial_B \beta - \mathscr{D}_{(A} n_{B)} \right) - 2 \left( \partial_A \beta - n_A \right) \left( \partial_B \beta - n_B \right) \nn \\[5pt]
& + e^{-2\beta} \bigg[ \partial_r \Big( \frac{V}{r}\, k_{AB} \Big) - \frac{V}{r} \Big( 2\, k_{AC}\, k_B{}^C - (D-2)\, \partial_r \ln\varrho\; k_{AB} \Big) \bigg] + 2\, e^{-2\beta}\, U^C \mathscr{D}_C k_{AB} \nn \\[5pt]
& + e^{-2\beta} \Big[ k_{AB}\, \mathscr{D}_C U^C + 2\, k_{C(A} \mathscr{D}_{B)} U^C - 2\, k_{C(A} \mathscr{D}^C U_{B)} + (D-2)\, \partial_r \ln\varrho\; \mathscr{D}_{(A} U_{B)} \Big] \, , \label{app:hRAB}
\end{align}
where we stress that all derivatives with respect to the retarded time appear in the first line. The trace of \eqref{app:hRAB}, which enters the last hypersurface equation in Section~\ref{subsec:hypersurface}, reads
\be \label{app:htrace}
\begin{split}
h^{AB} \hat{R}_{AB} & = (D-2)\, e^{-2\beta} \varrho^{2-D} \bigg[ \partial_r \Big( \varrho^{D-3} \partial_r \varrho\; \frac{V}{r} \Big) + 2\, \partial_u \Big( \varrho^{D-3} \partial_r \varrho \Big) \bigg] \\
& + 2(D-2)\, e^{-2\beta}\, \mathscr{D}_A \big( U^A \partial_r \ln\varrho \big) + \mathscr{R} - 2 \left( \mathscr{D}_A \mathscr{D}^A \beta - \mathscr{D}_A n^A \right) \\[5pt]
& - 2\, \partial_A \beta\, \partial^A \beta - 2\, n_A n^A + 4\, n^A \partial_A \beta \, ,
\end{split}
\ee
where $\mathscr{R} = h^{AB} \mathscr{R}_{AB}$. In deriving \eqref{app:hRAB} we used the identities
\begin{align}
\partial_r {}^{(h)}\Gamma^C{}_{AB} & = \mathscr{D}_A k_B{}^C + \mathscr{D}_B k_A{}^C - \mathscr{D}^C k_{AB} \, , \\[5pt]
e^{-2\beta}\, \partial_r \mathscr{D}_{(A} U_{B)} & = 2\, \mathscr{D}_{(A} n_{B)} + 4\, n_{(A} \partial_{B)} \beta + e^{-2\beta} \left( 2\, k_{C(A} \mathscr{D}_{B)} U^C + U^C \mathscr{D}_C k_{AB} \right) .
\end{align}
The traceless part of \eqref{app:hRAB} enters the evolution equation for $\gamma_{AB}$ discussed in Section~\ref{subsec:evolution}. To study it, it is convenient to raise an index in the first line of \eqref{app:hRAB}: since $\partial_u h^{AB} = - 2\, l^{AB}$ and $\partial_r h^{AB} = - 2\, k^{AB}$, one has
\be \label{app:u_terms}
h^{AC} \Big[ \partial_u k_{CB} + \partial_r l_{CB} - 4\, k_{D(C}\, l_{B)}{}^D \Big] = \partial_u k^A{}_B + \partial_r l^A{}_B \, ,
\ee
and the traceless part of the right-hand side is $2\, \partial_r \mathring{l}^A{}_B + 2\, [ \mathring{k} , \mathring{l} ]^A{}_B$, because the definitions \eqref{app:kl_split} imply $\partial_u \mathring{k}^A{}_B - \partial_r \mathring{l}^A{}_B = 2\, [ \mathring{k} , \mathring{l} ]^A{}_B$, with $[ \mathring{k} , \mathring{l} ]^A{}_B = \mathring{k}^A{}_C\, \mathring{l}^C{}_B - \mathring{l}^A{}_C\, \mathring{k}^C{}_B$.

The components that enter the remaining evolution equations read
\begingroup
\allowdisplaybreaks
\begin{align}
\hat{R}_{uA} & = - \varrho^{D-2}\, \partial_u \Big( \varrho^{2-D}\, \partial_A \beta \Big) - \varrho^{2-D}\, \partial_u \Big( \varrho^{D-2}\, n_A \Big) - (D-2)\, \partial_A \partial_u \ln\varrho \nn \\*[5pt]
& + n^B \mathscr{D}_B U_A - \partial_B \beta\, \mathscr{D}_A U^B + 2\, U^B \left( \partial_A \beta\, \partial_B \beta + n_A n_B \right) + 2\, n_B\, l^B{}_A \nn \\*[5pt]
& + \mathscr{D}_B \Big[ l^B{}_A + \frac{1}{2} \left( \mathscr{D}^B U_A - \mathscr{D}_A U^B \right) + U^B \left( \partial_A \beta - n_A \right) \Big] \nn \\*[5pt]
& - \frac{1}{2}\, e^{-2\beta} \varrho^{2-D}\, \partial_r \Big( e^{2\beta} \varrho^{D-2}\, \partial_A \frac{V}{r} \Big) - \frac{V}{r}\, \varrho^{2-D}\, \partial_r \Big( \varrho^{D-2}\, n_A \Big) \nn \\*[5pt]
& + k^B{}_A \Big( \partial_B \frac{V}{r} + 2\, \frac{V}{r}\, n_B \Big) - e^{-2\beta} \varrho^{2-D}\, \partial_r \Big[ \varrho^{D-2}\, U^B \Big( l_{AB} + \frac{V}{r}\, k_{AB} + \mathscr{D}_{(A} U_{B)} \Big) \Big] \nn \\*[5pt]
& - e^{-2\beta}\, U^B \Big[ \varrho^{2-D}\, \partial_u \Big( \varrho^{D-2}\, k_{AB} \Big) - 4\, l^C{}_{(A}\, k_{B)C} - 2\, \frac{V}{r}\, k^C{}_A\, k_{BC} \nn \\*[5pt]
& \phantom{- e^{-2\beta}\, U^B \Big[} + \mathscr{D}_C \big( k_{AB}\, U^C \big) - 2\, k_{C(A} \mathscr{D}^C U_{B)} \Big] , \label{app:hRuA} \\[10pt]
\hat{R}_{uu} & = \Big( \partial_u + 2\, \partial_u \beta + (D-2)\, \partial_u \ln\varrho \Big) \hat{\Gamma}^u{}_{uu} + \Big( \partial_r + 2\, \partial_r \beta + (D-2)\, \partial_r \ln\varrho \Big) \hat{\Gamma}^r{}_{uu} \nn \\*[5pt]
& + \Big( \mathscr{D}_A + 2\, \partial_A \beta \Big) \hat{\Gamma}^A{}_{uu} - 2\, \partial_u^2 \beta - (D-2)\, \partial_u^2 \ln\varrho \nn \\*[5pt]
& - \big( \hat{\Gamma}^u{}_{uu} \big)^2 - \big( \hat{\Gamma}^r{}_{ur} \big)^2 - 2\, \hat{\Gamma}^u{}_{uA}\, \hat{\Gamma}^A{}_{uu} - 2\, \hat{\Gamma}^r{}_{uA}\, \hat{\Gamma}^A{}_{ur} - \hat{\Gamma}^A{}_{uB}\, \hat{\Gamma}^B{}_{uA} \, , \label{app:hRuu}
\end{align}
\endgroup
where the Christoffel symbols $\hat{\Gamma}^\lambda{}_{\mu\nu}$ entering \eqref{app:hRuu} are given by the expressions listed above with $\alpha = 0$. We do not display the component $\hat{R}_{ur}$: it drops out of the hypersurface equation $E_{ur} = 0$, see \eqref{Eur}, and it is not needed in the remaining equations either, see \eqref{app:trace_reversed} below.

%--------------------------------------------------------------------
\paragraph{Ricci tensor of asymptotically FLRW metrics.}
%--------------------------------------------------------------------

We now implement the redefinitions \eqref{app:shifts} in \eqref{app:hRrr}--\eqref{app:hRuu} to obtain the Ricci tensor of the metric \eqref{app:metric}. In terms of the areal radius $a\varrho$ of the full metric one obtains
\begin{align}
R_{rr} & = (D-2) \left[ 2\, \partial_r \ln(a\varrho) \left( \partial_r \beta + \alpha \right) - \frac{\partial_r^2 (a\varrho)}{a\varrho} \right] - \mathring{k}^A{}_B\, \mathring{k}^B{}_A \, , \label{app:Rrr} \\[8pt]
R_{rA} & = (a\varrho)^{2-D}\, \partial_r \Big( (a\varrho)^{D-2}\, n_A \Big) - (a\varrho)^{D-2}\, \partial_r \Big( (a\varrho)^{2-D}\, \partial_A \beta \Big) \nn \\*
& \quad - (D-3)\, \partial_A \partial_r \ln\varrho + \mathscr{D}_B \mathring{k}^B{}_A \, , \label{app:RrA}
\end{align}
and, focussing on the trace of the angular components that is relevant for the discussion of hypersurface equations in Section~\ref{subsec:hypersurface},
\be \label{app:trace}
\begin{split}
h^{AB} R_{AB} & = (D-2)\, e^{-2\beta} (a\varrho)^{2-D} \bigg[ \partial_r \Big( (a\varrho)^{D-3} \partial_r (a\varrho)\; \frac{V}{r} \Big) + 2\, \partial_u \Big( (a\varrho)^{D-3} \partial_r (a\varrho) \Big) \bigg] \\
& + 2(D-2)\, e^{-2\beta}\, \mathscr{D}_A \big( U^A \partial_r \ln(a\varrho) \big) + \mathscr{R} - 2 \left( \mathscr{D}_A \mathscr{D}^A \beta - \mathscr{D}_A n^A \right) \\[5pt]
& - 2\, \partial_A \beta\, \partial^A \beta - 2\, n_A n^A + 4\, n^A \partial_A \beta \, .
\end{split}
\ee
Equivalently, the same results can be obtained by computing the shifts of the components induced by the conformal factor using \eqref{Ricci_conformal}.
For the components that enter the evolution equations, this relation gives
\begin{align}
R_{\langle AB \rangle} & = \hat{R}_{\langle AB \rangle} + (D-2)\, \alpha\, e^{-2\beta} \Big[ l_{\langle AB \rangle} + \Big( 1 + \frac{V}{r} \Big) k_{\langle AB \rangle} + \mathscr{D}_{\langle A} U_{B \rangle} \Big] \, , \label{app:shift_AB} \\[8pt]
R_{uA} & = \hat{R}_{uA} + (D-2)\, \alpha \left( \hat{\Gamma}^u{}_{uA} + \hat{\Gamma}^r{}_{uA} \right) - U_A\, \Lambda \, , \label{app:shift_uA} \\[8pt]
R_{uu} & = \hat{R}_{uu} - (D-2) \Big[ \partial_r \alpha - \alpha^2 - \alpha \left( \hat{\Gamma}^u{}_{uu} + \hat{\Gamma}^r{}_{uu} \right) \Big] + \Big( e^{2\beta}\, \frac{V}{r} + U_A U^A \Big)\, \Lambda \, , \label{app:shift_uu}
\end{align}
where $X_{\langle AB \rangle} = X_{AB} - \frac{1}{D-2}\, h_{AB}\, h^{CD} X_{CD}$ denotes the traceless part of a symmetric tensor with respect to $h_{AB}$, and we used $\partial_u \alpha = \partial_r \alpha$. The scalar $\Lambda$ is the coefficient of $\hat{g}_{\mu\nu}$ in \eqref{Ricci_conformal}, and for the metric \eqref{app:metric} it reads
\be \label{app:Lambda}
\begin{split}
\Lambda & = e^{-2\beta} \bigg\{ \Big( 2 + \frac{V}{r} \Big) \Big( \partial_r \alpha + (D-2)\, \alpha^2 \Big) + \alpha\, \partial_r \Big( \frac{V}{r} \Big) \\
& \phantom{e^{-2\beta}\qquad}+ \alpha \bigg[ (D-2) \Big( \partial_u + \Big( 1 + \frac{V}{r} \Big) \partial_r \Big) \ln\varrho + \mathscr{D}_A U^A \bigg] \bigg\} \, .
\end{split}
\ee

Imposing the determinant condition used in the main text, i.e.\ $\varrho = r$, the areal radius of the full metric becomes $ra$, and \eqref{app:Rrr}--\eqref{app:trace} reduce to
\begin{align}
R_{rr} & = 2(D-2) \left( \frac{1}{r} + \alpha \right) \partial_r \beta - (D-2) \left( \partial_r \alpha - \alpha^2 \right) - \frac{1}{r^4}\, K^A{}_B\, K^B{}_A \, , \label{app:Rrr_det} \\[8pt]
R_{rA} & = (ra)^{2-D}\, \partial_r \Big( (ra)^{D-2}\, n_A \Big) - (ra)^{D-2}\, \partial_r \Big( (ra)^{2-D}\, \partial_A \beta \Big) + \frac{1}{r^2}\, \mathscr{D}_B K^B{}_A \, , \label{app:RrA_det}
\end{align}
and
\be \label{app:trace_det}
\begin{split}
e^{2\beta} h^{AB} R_{AB} & = (D-2)\, (ra)^{2-D}\, \partial_r \Big[ (ra)^{D-3}\, \partial_r(ra) \Big( 1 + \frac{V}{r} \Big) \Big] \\[2pt]
& + (ra)^{-2(D-2)}\, \partial_r \Big[ (ra)^{2(D-2)}\, \mathscr{D}_A U^A \Big] - 2\, e^{2\beta}\, n_A n^A \\[2pt]
& + e^{2\beta} \Big( \mathscr{R} - 2\, \mathscr{D}_A \mathscr{D}^A \beta - 2\, \mathscr{D}_A \beta\, \mathscr{D}^A \beta \Big) \\[2pt]
& - \frac{(D-2)(D-3)}{r^2} + (D-2) \left( \partial_r \alpha + (D-2)\, \alpha^2 \right) ,
\end{split}
\ee
where we used $K^A{}_B = r^2\, \mathring{k}^A{}_B$. To obtain \eqref{app:trace_det} we also used that, for $\varrho = r$, the divergence of a vector field, $\mathscr{D}_A W^A$, commutes with $\partial_r$ and $2\, e^{2\beta} \big( \mathscr{D}_A n^A + 2\, n^A \partial_A \beta \big) = \partial_r \mathscr{D}_A U^A$.
Combined with \eqref{Tbar_alpha}, eqs.~\eqref{app:Rrr_det}, \eqref{app:RrA_det} and \eqref{app:trace_det} give the hypersurface equations \eqref{Err}, \eqref{hyp_U} and \eqref{hyp_V} discussed in Section~\ref{subsec:hypersurface}.

Similarly, combining \eqref{app:hRAB}, \eqref{app:u_terms} and \eqref{app:shift_AB}, for $\varrho = r$ the traceless part of the angular components takes the form
\be \label{app:RAB_det}
e^{2\beta}\, h^{AC} R_{\langle CB \rangle} = 2\, (ra)^{\frac{2-D}{2}}\, \partial_r \Big[ \frac{(ra)^{\frac{D-2}{2}}}{r}\, L^A{}_B \Big] + \frac{2}{r^3}\, \big[ K , L \big]^A{}_B + h^{AC} \mathscr{S}_{CB} \, ,
\ee
where we used $L^A{}_B = r\, \mathring{l}^A{}_B$, while $\mathscr{S}_{AB}$ collects the contributions that do not involve derivatives with respect to the retarded time:
\be \label{app:S_AB}
\begin{split}
\mathscr{S}_{AB} & = e^{2\beta} \Big[ \mathscr{R}_{\langle AB \rangle} - 2\, \mathscr{D}_{\langle A} \partial_{B \rangle} \beta + 2\, \mathscr{D}_{\langle A} n_{B \rangle} - 2 \left( \partial_{\langle A} \beta - n_{\langle A} \right) \left( \partial_{B \rangle} \beta - n_{B \rangle} \right) \Big] \\[2pt]
& + \partial_r \Big( \frac{V}{r}\, k_{\langle AB \rangle} \Big) - 2\, \frac{V}{r}\, k_{C \langle A}\, k_{B \rangle}{}^C + (D-2) \Big[ \frac{V}{r}\, \partial_r \ln(ra) + \alpha \Big]\, k_{\langle AB \rangle} + 2\, U^C \mathscr{D}_C k_{\langle AB \rangle} \\[2pt]
& + k_{\langle AB \rangle}\, \mathscr{D}_C U^C + 2\, k_{C \langle A} \mathscr{D}_{B \rangle} U^C - 2\, k_{C \langle A} \mathscr{D}^C U_{B \rangle} + (D-2)\, \partial_r \ln(ra)\, \mathscr{D}_{\langle A} U_{B \rangle} \, .
\end{split}
\ee
The components $R_{uA}$ and $R_{uu}$ for $\varrho = r$ can be obtained along the same lines from \eqref{app:hRuA}, \eqref{app:hRuu}, \eqref{app:shift_uA} and \eqref{app:shift_uu}.

%--------------------------------------------------------------------
\subsection{Contracted Bianchi identities} \label{app:contracted_bianchi}
%--------------------------------------------------------------------

We finally collect the expressions that relate the Einstein equations to the conservation of the energy-momentum tensor in Section~\ref{subsec:Tmunu}. Let $X_{\mu\nu}$ be an arbitrary symmetric tensor. For a metric of the form \eqref{app:metric}, the inverse metric \eqref{app:inverse} gives $X^u{}_\nu = - a^{-2} e^{-2\beta} X_{r\nu}$ and $X^r{}_\nu = - a^{-2} e^{-2\beta}\, \mathcal{P}_\nu[X]$, with
\be \label{app:P_def}
\mathcal{P}_\nu[X] := X_{u\nu} + \frac{V}{r}\, X_{r\nu} + U^B X_{B\nu} \, .
\ee
Introducing also
\be
S[X] := e^{-2\beta} \left( 2\, X_{ur} + \frac{V}{r}\, X_{rr} + 2\, U^A X_{rA} \right)
\ee
then gives $\mathcal{P}_r[X] = \frac{1}{2}\, e^{2\beta} S[X] + \frac{V}{2r}\, X_{rr}$. Using $\nabla_\mu X^\mu{}_\nu = \frac{1}{\sqrt{-g}}\, \partial_\mu \big( \sqrt{-g}\, X^\mu{}_\nu \big) - \frac{1}{2}\, \partial_\nu g_{\alpha\beta}\, X^{\alpha\beta}$, one obtains
\begingroup
\allowdisplaybreaks
\begin{align}
a^2 e^{2\beta}\, \nabla^\mu X_{\mu r} & = - e^{2\beta} \left( k^{AB} + \alpha\, h^{AB} \right) X_{AB}
- (a\varrho)^{2-D} \Big( \partial_u + \frac{V}{2r}\, \partial_r \Big) \Big[ (a\varrho)^{D-2} X_{rr} \Big] \nn \\*[4pt]
& \quad - \partial_r \Big( \frac{V}{r} \Big)\, X_{rr} - \frac{1}{2}\, e^{2\beta}\, a^2 (a\varrho)^{2-D}\, \partial_r \Big[ a^{-2} (a\varrho)^{D-2}\, S[X] \Big] \nn \\*[4pt]
& \quad + \mathscr{D}_A \Big( e^{2\beta} X_r{}^A - U^A X_{rr} \Big) - 2\, e^{2\beta}\, n^A X_{rA} \, , \label{app:divX_r} \\[10pt]
a^2 e^{2\beta}\, \nabla^\mu X_{\mu A} & = - (a\varrho)^{2-D}\, \partial_r \Big[ (a\varrho)^{D-2}\, \mathcal{P}_A[X] \Big]
- (a\varrho)^{2-D}\, \partial_u \Big[ (a\varrho)^{D-2} X_{rA} \Big] + \mathscr{D}^B \Big( e^{2\beta} X_{AB} \Big) \nn \\*[4pt]
& \quad - \mathscr{D}_B \Big( U^B X_{rA} \Big) - X_{rB}\, \mathscr{D}_A U^B + e^{2\beta} S[X]\, \partial_A \beta - \frac{1}{2}\, X_{rr}\, \partial_A \frac{V}{r} \, , \label{app:divX_A} \\[10pt]
a^2 e^{2\beta}\, \nabla^\mu X_{\mu u} & = - (a\varrho)^{2-D}\, \partial_r \Big[ (a\varrho)^{D-2}\, \mathcal{P}_u[X] \Big]
- (a\varrho)^{2-D}\, \partial_u \Big[ (a\varrho)^{D-2} X_{ur} \Big] \nn \\*[4pt]
& \quad + \mathscr{D}_A \Big( e^{2\beta} X_u{}^A - U^A X_{ur} \Big) - e^{2\beta} \left( l^{AB} + \alpha\, h^{AB} \right) X_{AB} + e^{2\beta} \left( \partial_u \beta + \alpha \right) S[X] \nn \\*[4pt]
& \quad - X_{rA}\, \partial_u U^A - \frac{1}{2}\, X_{rr}\, \partial_u \frac{V}{r} \, , \label{app:divX_u}
\end{align}
\endgroup
where $X_r{}^A = h^{AB} X_{rB}$, $X_u{}^A = h^{AB} X_{uB}$ and, in \eqref{app:divX_A}, $X_{rA}$ is treated as a one-form on the surfaces at constant $u$ and $r$. These expressions hold for an arbitrary symmetric tensor and they make its dependence on the various components manifest: the component $X_{uu}$ only enters \eqref{app:divX_u}, via $\mathcal{P}_u[X]$; the components $X_{uA}$ enter \eqref{app:divX_A} only via $\mathcal{P}_A[X]$, and \eqref{app:divX_u} via $\mathcal{P}_u[X]$ and $X_u{}^A$; neither of them enters \eqref{app:divX_r}, which is the only equation in which $X_{AB}$ appears without derivatives. The reason is that $X_{uu}$ and $X_{uA}$ only contribute to the mixed components $X^r{}_u$, $X^r{}_A$ and $X^A{}_u$, while the gauge conditions $g_{rr} = g_{rA} = 0$ remove the components $X^{rr}$ and $X^{rA}$ from $\partial_\nu g_{\alpha\beta}\, X^{\alpha\beta}$.

Let now $E_{\mu\nu}$ be a symmetric tensor satisfying $E_{rr} = E_{rA} = E_{ur} = 0$, so that $S[E] = 0$. Equation \eqref{app:divX_r} reduces to
\be \label{app:div_r}
\nabla^\mu E_{\mu r} = - \frac{1}{a^2} \left( k^{AB} + \alpha\, h^{AB} \right) E_{AB} \, ,
\ee
and, if also $E_{AB} = 0$, eqs.~\eqref{app:divX_A} and \eqref{app:divX_u} become
\begin{align}
\nabla^\mu E_{\mu A} & = - \frac{e^{-2\beta}}{a^2\, (a\varrho)^{D-2}}\, \partial_r \Big[ (a\varrho)^{D-2} E_{uA} \Big] \, , \label{app:div_A} \\[8pt]
\nabla^\mu E_{\mu u} & = - \frac{e^{-2\beta}}{a^2\, (a\varrho)^{D-2}}\, \partial_r \Big[ (a\varrho)^{D-2} \left( E_{uu} + U^A E_{uA} \right) \Big] + \frac{e^{-2\beta}}{a^2}\, \mathscr{D}_A \Big( e^{2\beta} h^{AB} E_{uB} \Big) \, . \label{app:div_u}
\end{align}
For $E_{\mu\nu} = R_{\mu\nu} - \frac{1}{2}\, g_{\mu\nu} R - T_{\mu\nu}$ the contracted Bianchi identities give $\nabla^\mu E_{\mu\nu} = - \nabla^\mu T_{\mu\nu}$, and for $\varrho = r$ eqs.~\eqref{app:div_r}--\eqref{app:div_u} reduce to \eqref{cons_r}--\eqref{cons_u}, where in the first one we used $k^{AB} + \alpha\, h^{AB} = \partial_r \ln(ra)\, h^{AB} + r^{-2} K^{AB}$. For $X_{\mu\nu} = T_{\mu\nu}$ and $\varrho = r$, eqs.~\eqref{app:divX_r}--\eqref{app:divX_u} give instead the explicit form \eqref{cons:r}--\eqref{cons:u} of the conservation law, which does not rely on the Einstein equations.

Moreover, when $E_{rr} = E_{rA} = E_{ur} = 0$ and $E_{AB} = 0$, the form of the inverse metric \eqref{app:inverse} implies $g^{\mu\nu} E_{\mu\nu} = 0$, that is, $R = - \frac{2}{D-2}\, g^{\mu\nu} T_{\mu\nu}$. The remaining components of $E_{\mu\nu}$ can thus be written in the trace-reversed form
\be \label{app:trace_reversed}
E_{uA} = R_{uA} - T_{uA} + \frac{g_{uA}}{D-2}\, g^{\mu\nu} T_{\mu\nu} \, , \qquad
E_{uu} = R_{uu} - T_{uu} + \frac{g_{uu}}{D-2}\, g^{\mu\nu} T_{\mu\nu} \, ,
\ee
which does not involve the component $R_{ur}$ of the Ricci tensor.

%%%%%%%%%%%%%%%%%%%%%%%%%%%%%%%%%%%%%%%%%%%%%%%%%%%%%%%%%%%%%%%%%%%%
%%%%%%%%%%%%%%%%%%%%%%%%%%%%%%%%%%%%%%%%%%%%%%%%%%%%%%%%%%%%%%%%%%%%

\section{Three-dimensional asymptotic expansions and vacuum orbits} \label{app:3D}

This appendix provides the subleading relations used in Section~\ref{subsec. sol-3D} and the finite-diffeomorphism representatives of the FLRW background. We first collect the inhomogeneous transformations and the vacuum values of the Coulombic functions of the $k=1$ Einstein--scalar system, whose Coulombic coefficients occur in an expansion in integer powers of $r$. We then turn to perfect-fluid and generic sources, with $k>0$ and $k\notin\mathbb N$, for which the Coulombic ($m=2$) branch, proportional to $a^{-1}$, can be treated separately from the leading branch. Throughout, $a=(u+r)^k$, a dot and a prime denote $\partial_u$ and~$\partial_\phi$, the energy-momentum tensor is decomposed as in~\eqref{deltaT}, and the coefficients of the expansions are labelled as in Section~\ref{sec:solution_space}.

\subsection{Scalar matter} \label{app:scalar3long}

The gravitational integration functions $M$ and $P$ appearing in \eqref{scalar with Psi0 solution space} transform under the residual symmetries \eqref{scalar3:residual-boundary-generator} as
\begin{subequations} \label{scalar3:raw-aspect-laws}
    \begin{align}
        \delta_\xi M={}&\mathbb D_{5/2}M -\frac14\big[f+2f'N'+f''(1+N)\big] -\frac14 f'\big[(\psi')^3+7\psi'\psi''+3\psi'''\big] -\frac12 f''(\psi')^2+\frac12 f'''\psi'\notag\\
        &-\frac58uY'-\frac12Y''C'-\frac38(u+C)Y''' \, ,\label{scalar3:raw-M-law}\\
        \delta_\xi P={}&\mathbb D_2P +\frac14\Big\{3(f''C)'+uf'''+2fC' +f'\big[u-8M+C+(C-u)N\big]\Big\} +\frac34fu\psi'\notag\\
        &-\frac12f'\big[(u+C)(\psi')^2 +(u+3C)\psi''+C'\psi'\big] +\frac14f''(u-3C)\psi' +\frac18u(3u\psi'+2C')Y'\notag\\
        &+\frac18u(u-2C)Y'' \, ,\label{scalar3:raw-P-law}
    \end{align}
\end{subequations}
with $\mathbb D_h$ defined in \eqref{weighted_D_general}. The higher scalar coefficients $\Phi_{n\geq3}$ transform as
\begin{equation} \label{scalar3:higher-scalar-transformations}
    \delta_\xi\Phi_n =\bigl[r^{-n}\bigr]\bigl(\xi^\mu\partial_\mu\Phi\bigr) \, ,\qquad n\geq3 \, ,
\end{equation}
where $[r^{-n}]$ denotes the extraction of the corresponding coefficient in the large-$r$ expansion, using the residual vector field to the required order. These higher-order laws are not needed for the leading radiative and Coulombic sectors.

On the vacuum orbit generated by $\mathscr T$ and $\mathcal W$, with the scalar shear \eqref{scalar3:C-vac}, the gravitational integration functions take the values
\begin{subequations} \label{scalar3:MP-vac}
    \begin{align}
        M_{\rm vac} &=\frac u4-\frac12\mathcal W'C_{\rm vac}' +\frac{u+C_{\rm vac}}{16} \left[5(\mathcal W')^2-6\mathcal W'' -4 e^{2\mathcal W}\right],\label{scalar3:M-vac}\\
        P_{\rm vac} &=\frac18\left[ 2(u+3C_{\rm vac})C_{\rm vac}' -3C_{\rm vac}\mathcal W'(2u+C_{\rm vac})\right].\label{scalar3:P-vac}
    \end{align}
\end{subequations}
The term $u/4$ in $M_{\rm vac}$ is required by the normalisation of the mass aspect adopted in \eqref{scalar with Psi0 solution space}. For the identity transformation $\mathscr T=\mathcal W=0$, one recovers $\psi_{\rm vac}=C_{\rm vac}=M_{\rm vac}=P_{\rm vac}=0$, in agreement with the exact FLRW background $\beta=U=0$, $V=-r$. Moreover, substituting~\eqref{scalar3:C-vac} and~\eqref{scalar3:MP-vac} into the flux-balance laws~\eqref{scalar flux laws} satisfies them identically, as expected for diffeomorphic images of an exact solution.

%%%%%%%%%%%%%%%%%%%%%%%%%%%%%%%%%%%%%%%%%%%%%%%%%%%%%%%%%%%%%%%%%%%%

\subsection{Perfect fluid} \label{app:fluid3}

\paragraph{Normalisation and Coulombic branch of the velocity.}

In terms of the rescaled velocity $\hat u_\mu=a^{-1}u_\mu$, the normalisation condition \eqref{uu_norm} reads
\begin{equation} \label{app:3D:fluid-normalization}
    2\,\hat u_r\hat u_u=e^{2\beta}\left(1+\frac{\hat u_\phi^2}{r^2}\right) -\frac{V}{r}\,\hat u_r^2-2\,U\hat u_r\hat u_\phi \, .
\end{equation}
Substituting the leading data~\eqref{pf3:ansatz} determines the leading time component of the fluid velocity:
\begin{equation} \label{app:3D:fluid-leading-S}
    \hat u_u^{(0)}=-\frac{e^{\mathcal W}}2+\frac{e^{-\mathcal W}}2\left[V_{(-1)}-\frac{1+4k}{(1+k)^2}(\mathcal W')^2\right].
\end{equation}
At $\mathcal W=\mathscr T=0$, the background values are $\hat u_r^{(0)}=\hat u_u^{(0)}=-1$ and $\hat u_\phi^{(-1)}=0$. The leading terms in the Coulombic ($m=2$) branch are constrained by the prescribed fall-offs of $T_{rr}$ and $T_{r\phi}$:
\begin{equation} \label{app:3D:fluid-velocity-coulombic}
    \hat u_r\big|_{a^{-1}}=\frac{e^{-3\mathcal W}\mu^{(2,2)}}{2k(1+k)}+\mathcal O(r^{-1}),\qquad \hat u_\phi\big|_{a^{-1}}=-r\,\frac{e^{-3\mathcal W}\mu^{(2,2)}\mathcal W'} {2k(1+k)^2}+\mathcal O(1).
\end{equation}
With these coefficients the terms of order $a^{-1}r^{-2}$ in $T_{rr}$ and of order $a^{-1}r^{-1}$ in $T_{r\phi}$ vanish, consistently with the branch-wise fall-offs \eqref{app:3D:gen-matter-falloffs}. The remaining coefficients of $\hat u_u$ follow from~\eqref{app:3D:fluid-normalization}.

\paragraph{Subleading hypersurface equations.}

In the leading branch, the fluid energy-momentum tensor gives
\begin{subequations} \label{app:3D:fluid-stress-components}
    \begin{align}
        \Delta T_{rr}^{(3)}&=e^{-2\mathcal W}\mu^{(3)}-2k(1+k)e^{\mathcal W}\hat u_r^{(1)}+2k(1+k)u,\\
        \Delta T_{r\phi}^{(1)}&=-k\mathcal W',\\
        \Delta T_{r\phi}^{(2)}&=-k(1+k)e^{\mathcal W}\hat u_\phi^{(0)}+k e^{\mathcal W}\mathcal W'\hat u_r^{(1)}-\frac{e^{-2\mathcal W}\mu^{(3)}\mathcal W'}{1+k},\\
        \Delta T_{\phi\phi}^{(0)}&= p^{(2)}-k+\frac{k}{1+k}(\mathcal W')^2.
    \end{align}
\end{subequations}
The $(rr)$-equation, $2\big(r^{-1}+k/(u+r)\big)\partial_r\beta=\Delta T_{rr}$, fixes $\beta_{(1)}=-\Delta T_{rr}^{(3)}/[2(1+k)]$, in accordance with~\eqref{pf3:leading-metric}. In terms of the combination $\chi_{\rm f}$ introduced in~\eqref{pf3:regular-combination}, the $(r\phi)$-equation then determines
\begin{equation} \label{app:3D:fluid-h-compact}
    U_{(2)}=e^{\mathcal W}\chi_{\rm f}+\frac{k+2}{k}\,\beta_{(1)}'+\left[\frac{2(k^2-k-1)}{k(1+k)}\,\beta_{(1)}-\frac{k+2}{1+k}\,u\right]\mathcal W'.
\end{equation}
This expression is well defined for all smooth $\mathcal W(\phi)$. Upon using $\beta_{(1)}=\beta^0_{(1)}+uB_{\rm f}$ and $\chi_{\rm f}=\chi_0+uJ_{\rm f}$, its value at $u=0$ is
\begin{equation} \label{app:3D:fluid-h0}
    U^0_{(2)}=e^{\mathcal W}\chi_0+\frac{k+2}{k}\,\big(\beta^0_{(1)}\big)'+\frac{2(k^2-k-1)}{k(1+k)}\,\beta^0_{(1)}\mathcal W',
\end{equation}
while its retarded-time derivative is $\partial_u U_{(2)} = J_U$, with
\begin{equation}\label{pf3:Jh}
 J_U=e^{\mathcal W}J_{\rm f}
 +\frac{k+2}{k}\,\partial_\phi B_{\rm f}
 +\left[
   \frac{2(k^2-k-1)}{k(1+k)}B_{\rm f}
   -\frac{k+2}{1+k}
  \right]\mathcal W'.
\end{equation}

\paragraph{Evolution of the velocity corrections.}

The leading equations imply $\partial_u p^{(2)}=\partial_u V_{(-1)}=0$ and $\partial_u \beta_{(1)}=B_{\rm f}(\phi)$, with $B_{\rm f}$ given in~\eqref{pf3:Bf}. The remaining angular equation fixes the evolution of $\chi_{\rm f}$ as in \eqref{pf3:regular-combination}, with
\begin{equation}\label{pf3:Jf}
\begin{aligned}
 J_{\rm f}=e^{-\mathcal W}\Bigg[
 &-\frac{2}{k}\,\partial_\phi p^{(2)}
 +\left(\frac{k}{1+k}
       +\frac{3+2k}{k(1+k)}\,p^{(2)}\right)\mathcal W'
 +\frac{k(1+2k)}{(1+k)^3}(\mathcal W')^3\\
 &+\frac{1-4k^2}{(1+k)^2}\mathcal W'\mathcal W''
 -\frac{1+2k}{1+k}\mathcal W'''
 \Bigg].
\end{aligned}
\end{equation}
This equation remains valid at the zeros of $\mathcal W'$, where it reduces to $(1+k)\,\partial_u\hat u_\phi^{(0)}=J_{\rm f}$. It constrains one linear combination of the two velocity corrections, without fixing the orthogonal one, which we parametrise with $\hat u_r^{(1)}(u,\phi)$ as in \eqref{pf3:regular-reconstruction}. The resulting parametrisation \eqref{pf3:solution-space} describes the asymptotic system under the boundary condition~\eqref{pf3:ansatz}; it does not amount to a parametrisation of the unrestricted perfect-fluid solution space. Higher-order conservation equations and any imposed equation of state give further relations among the subleading coefficients.

%%%%%%%%%%%%%%%%%%%%%%%%%%%%%%%%%%%%%%%%%%%%%%%%%%%%%%%%%%%%%%%%%%%%

\subsection{Subleading coefficients for generic matter} \label{app:generic3}

\paragraph{Radial branches and fall-offs.}

For $k>0$ and $k\notin\mathbb N$, we expand the metric functions in the leading branch and in powers of $a^{-1}$, retaining the Coulombic branch ($m=2$ in \eqref{double_expansion}) that contains the integration functions $\mathcal M$ and $\mathcal N$. In agreement with the discussion around~\eqref{falloff 3D}, we consider the expansions
\begin{subequations} \label{app:3D:gen-metric-expansion}
    \begin{align}
        \beta&=\bigg[ \frac{\beta_{(1)}}r+\frac{\beta_{(2)}}{r^2}+\mathcal O(r^{-3}) \bigg] +a^{-1}\bigg[\frac{\beta_{(2,2)}}{r^2}+\mathcal O(r^{-3})\bigg]+\cdots,\\
        U&= \bigg[ \frac{U_{(1)}}r+\frac{U_{(2)}}{r^2}+\frac{U_{(3)}}{r^3}+\mathcal O(r^{-4}) \bigg] +a^{-1}\bigg[-\frac{2\,\mathcal N}{(2+k)\,r^2} +\frac{U_{(2,3)}}{r^3}+\mathcal O(r^{-4})\bigg]+\cdots,\\
        \frac Vr&=\bigg[V_{(-1)}+\frac{V_{(0)}}r+\mathcal O(r^{-2}) \bigg] +a^{-1}\bigg[2\mathcal M+\frac{V_{(2,0)}}r+\mathcal O(r^{-2})\bigg]+\cdots.
    \end{align}
\end{subequations}
where we stress that we set to zero the branches with odd $m$ in \eqref{double_expansion}, which would involve half-integer powers of $a^{-1}$.
These conditions define the restricted asymptotic sector considered here. In the same branch-wise notation the matter fluctuations satisfy
\begin{align} \label{app:3D:gen-matter-falloffs}
    \Delta T_{rr}&=\mathcal O(r^{-3})+a^{-1}\mathcal O(r^{-4})+\cdots, & \Delta T_{r\phi}&=\mathcal O(r^{-1})+a^{-1}\mathcal O(r^{-3})+\cdots,\notag\\
    \Delta T_{ur}&=\mathcal O(r^{-2})+a^{-1}\mathcal O(r^{-2})+\cdots, & \Delta T_{\phi\phi}&=\mathcal O(1)+a^{-1}\mathcal O(1)+\cdots,\\
    \Delta T_{u\phi}&=\mathcal O(r^{-1})+a^{-1}\mathcal O(r^{-1})+\cdots, & \Delta T_{uu}&=\mathcal O(r^{-2})+a^{-1}\mathcal O(r^{-1})+\cdots.\notag
\end{align}
The bound on the Coulombic ($m=2$) branch of $\Delta T_{r\phi}$ removes a source at the homogeneous order of~$n_\phi$ in~\eqref{hyp_U} (cf.\ footnote~\ref{log-U}). The branch-wise conditions must also satisfy the total fall-offs~\eqref{stress tensor fall-offs}. In particular, for $0<k<1$ the contribution $a^{-1}r^{-1}\Delta T_{uu}^{(2,1)}$ would decay more slowly than $r^{-2}$, so that the total condition $T_{uu}=\mathcal O(r^{-2})$ imposes $\Delta T_{uu}^{(2,1)}=0$. The equations below refer to coefficients associated with the indicated formal branches. When $k$ is rational, terms from different branches may have the same inverse-radial order. For instance, at $k=1/2$ one has $a^{-3}=a^{-1}/(u+r)$, and the branch $m=6$ can contribute at the first subleading order of the Coulombic branch. At such orders the coincident contributions must be combined before applying the coefficient equations; logarithmic terms are needed only when a resonant equation has an obstruction to a pure-power solution. The expressions that follow apply when additional resonant contributions at those orders are absent, or after their consistent recombination.

\paragraph{Hypersurface coefficients.}

Writing $\mathsf A=\Delta T_{rr}^{(3)}$ and $\mathsf Q=\Delta T_{r\phi}^{(1)}$, the $(rr)$- and $(r\phi)$-equations determine
\begin{subequations} \label{app:3D:gen-leading-coeff}
    \begin{align}
        \beta_{(1)}&=-\frac {\mathsf A}{2(1+k)}, & U_{(1)}&=-\frac{2\mathsf Q}{1+k},\\
        \beta_{(2)}&=-\frac{ku \mathsf A+(1+k)\Delta T_{rr}^{(4)}}{4(1+k)^2}, & \beta_{(2,2)}&=-\frac{\Delta T_{rr}^{(2,4)}}{2(1+k)(2+k)},
    \end{align}
\end{subequations}
and
\begin{equation}
    U_{(2)}=-\frac{2k[(1+k)u-\mathsf A]\mathsf Q +(1+k)\left[2(1+k)\Delta T_{r\phi}^{(2)} +(2+k)\mathsf A'\right]}{2k(1+k)^2}.
\end{equation}
The $(ur)$-equation gives, at the next order in the first Coulombic branch,
\begin{equation} \label{app:3D:gen-vc}
    V_{(2,0)}=\frac{1}{(1+k)^3}\Big[ 2(1+k)\mathcal M\big(k(3+2k)u-\mathsf A\big) -\frac{4}{2+k}\,\mathcal N \mathsf Q -2(1+k)\Delta T_{ur}^{(2,3)} -\frac{2k(1+k)}{2+k}\,\mathcal N'\Big].
\end{equation}
Thus the subleading radial coefficient $V_{(2,0)}$ receives contributions from both Coulombic integration functions and from the matter coefficients of the same branch.

\paragraph{Subleading angular equations.}

The first angular constraint reads
\begin{align} \label{app:3D:gen-uphi1}
    \Delta T_{u\phi}^{(1)}=-\frac{1}{2k(1+k)^2} \Big\{&6\mathsf Q^3-2(1+k)\mathsf Q\big[2k^2+(k-1)\Delta T_{\phi\phi}^{(0)}+3\mathsf Q'-\dot {\mathsf A}\big]\notag\\
    &+(1+k)\Big[(k^2-1)\big(\Delta T_{\phi\phi}^{(0)}\big)'+6ku\dot {\mathsf Q} +(1+k)\big(2\partial_u\Delta T_{r\phi}^{(2)}+(\dot {\mathsf A})'\big)\Big]\Big\}.
\end{align}
Substituting the perfect-fluid coefficients~\eqref{app:3D:fluid-stress-components} and the leading pressure constraint into this equation gives~\eqref{pf3:regular-combination}, including the term proportional to $\mathcal W^{\prime\prime\prime}$ in \eqref{pf3:Jf}.

The $(r\phi)$-equation fixes the next coefficient of the first Coulombic branch in $U$:
\begin{align} \label{app:3D:gen-wc}
    U_{(2,3)}=\frac{1}{3+k}\bigg\{&-\frac{2\,\mathcal N}{2+k}\bigg[ku-\frac{k+2}{k+1}\,\mathsf A\bigg] +2\bigg[\frac{\Delta T_{rr}^{(2,4)}\mathsf Q}{(1+k)^2(2+k)}+\Delta T_{r\phi}^{(2,3)}\bigg]\notag\\
    &+\frac{3+2k}{(1+k)(2+k)} \partial_\phi\Delta T_{rr}^{(2,4)}\bigg\}.
\end{align}
The $r^{-1}$ coefficient in $V/r$ follows from the $(ur)$-equation:
\begin{align} \label{app:3D:gen-v1}
    V_{(0)}=\frac{1}{k(1+k)^4}\Big\{& k(1+k)^3V_{(-1)}(2ku-\mathsf A) +2k\big[(k^2-1)u-k\mathsf A\big]\mathsf Q^2\notag\\
    &+(1+k)^2\mathsf Q\left[(6k-2)\Delta T_{r\phi}^{(2)} +(3k-2)\mathsf A'\right]\notag\\
    &+k(1+k)\Big[-2(1+k)^2\Delta T_{ur}^{(3)} +2k\big((1+k)u+\mathsf A\big)\mathsf Q'\notag\\
    &+(1+k)^2\big(2ku-2(\Delta T_{r\phi}^{(2)})'-\mathsf A''\big) \Big]\Big\}.
\end{align}
The coefficients $U_{(3)}$ and $\Delta T_{uu}^{(2)}$ enter at orders beyond those necessary for the two Coulombic balance laws~\eqref{gen3:balances}. Their determination requires extending the corresponding leading and Coulombic expansions.

\paragraph{Transverse Einstein equation.}

The $(\phi\phi)$-equation gives additional conditions on the energy-momentum tensor. Its first subleading coefficient in the leading branch reads
\begin{align} \label{app:gen3:Tphiphi1}
    \Delta T_{\phi\phi}^{(1)}={}&(2k-1)V_{(0)}-2\beta_{(1)}\big[(1+k)V_{(-1)}+2k\big]+3U_{(1)} \beta_{(1)}'+4\dot \beta_{(2)}-4\beta_{(1)}\dot \beta_{(1)}\notag\\
    &-2ku\big(V_{(-1)}+1\big)-3U_{(1)}U_{(2)}+3\beta_{(1)}U_{(1)}^2.
\end{align}
In the first Coulombic branch, the corresponding coefficient is
\begin{align} \label{app:gen3:Tphiphi11}
    \Delta T_{\phi\phi}^{(2,1)}={}&-2(k^2+2k+2)\beta_{(1)}\mathcal M+3U_{(1)}\mathcal N-2uk(1+k)\mathcal M\notag\\
    &+2(k+2)\dot \beta_{(2,2)}+\frac{k^2+k-2}{2}\,V_{(2,0)}.
\end{align}
Equations~\eqref{app:3D:gen-leading-coeff} and~\eqref{app:3D:gen-vc} express these constraints entirely in terms of matter data and of the Coulombic integration functions. For completeness, the angular component of the Einstein tensor can be written directly in terms of $V/r$, $\beta$ and $U$ as
\begin{align} \label{app:gen3:Einstein-phiphi}
    G_{\phi\phi}={}&r^2 e^{-2\beta}\Bigg[ -\frac12\partial_r^2\frac{V}{r}-\frac{V}{r}\,\partial_r^2\beta -2U\partial_r\partial_\phi\beta -(\partial_r\beta)\Big(\partial_r\frac{V}{r}\Big) -(\partial_\phi\beta)(\partial_rU) -2\partial_r\partial_u\beta\notag\\
    &-\frac{k}{u+r}\,\partial_r\frac{V}{r} +\frac{k}{(u+r)^2}\Big(\frac{V}{r}+2\Big)\Bigg] -\frac34r^4 e^{-4\beta}(\partial_rU)^2 +(\partial_\phi\beta)^2.
\end{align}
Expanding this expression with~\eqref{app:3D:gen-metric-expansion} and subtracting $\bar T_{\phi\phi}=kr^2/(u+r)^2$ yields~\eqref{app:gen3:Tphiphi1} and~\eqref{app:gen3:Tphiphi11} at their respective radial orders.

\paragraph{Residual transformations.}

With $f=T+w_k uY'$ and $\mathbb D_h$ defined in \eqref{weighted_D_general}, the leading matter coefficients transform as
\begin{subequations} \label{app:3D:gen-matter-transformation}
    \begin{align}
        \delta_\xi\Delta T_{rr}^{(3)}={}&\mathbb D_{1/(1+k)}\Delta T_{rr}^{(3)}-\frac{2k(1+3k)}{1+k}f'\mathcal W'-2kf-2kf''-\frac{2k}{1+k}uY',\\
        \delta_\xi\Delta T_{r\phi}^{(1)}={}&\mathbb D_1\Delta T_{r\phi}^{(1)}-kY'',\label{transfo Trphi}\\
        \delta_\xi\Delta T_{\phi\phi}^{(0)}={}&\mathbb D_2\Delta T_{\phi\phi}^{(0)} +2kY'+\frac{2k}{1+k}\mathcal W'Y'' ,
\end{align}
\end{subequations}
while the Coulombic functions and the two fluxes transform as in \eqref{gen3:Coulombic-transformation} and \eqref{gen3:flux-transform}. The transformations of the fluxes follow consistently from the balance laws~\eqref{gen3:balances}. In particular, the weight $1+w_k$ of $\mathcal M$ implies $\delta_\xi\dot{\mathcal M}=\mathbb D_{1+2w_k}\dot{\mathcal M}$, which matches the transformation of $\Delta T_{uu}^{(2,1)}$. The inhomogeneous terms in $\delta_\xi\Delta T_{u\phi}^{(2,1)}$ are likewise required by the transformation of the angular-momentum balance law.

%%%%%%%%%%%%%%%%%%%%%%%%%%%%%%%%%%%%%%%%%%%%%%%%%%%%%%%%%%%%%%%%%%%%

\subsection{Finite vacuum orbit} \label{app:vacuum3long}

\paragraph{Finite residual diffeomorphisms.}
In analogy with the finite BMS transformations of asymptotically flat spacetimes \cite{Barnich:2016lyg, Compere:2016jwb}, we construct the vacuum orbit by pulling back the reference metric, 
\be
\mathrm d\bar s^2=\tau^{2k}(-\mathrm d\tau^2+\mathrm d\tilde r^2+\tilde r^2\mathrm d\theta^2) \, , 
\ee
from conformal polar coordinates $(\tau,\tilde r,\theta)$ to Bondi coordinates~$(u,r,\phi)$. Let $F(\phi)$ denote the orientation-preserving angular map, $F'>0$. We parametrise the map and its supertranslation component by
\begin{equation} \label{app:vac:finite-parameters}
    F'(\phi)= e^{\mathcal W(\phi)},\qquad \mathcal A(\phi)= e^{w_k\mathcal W(\phi)}\mathscr T(\phi).
\end{equation}
The Bondi gauge conditions fix the radial expansion of the coordinate transformation to the required orders:
\begin{subequations} \label{app:vac:finite-coordinates}
    \begin{align}
        \tau(u,r,\phi)&=r(F')^{-\frac1{1+k}}+\tilde r_0(u,\phi) +(F')^{w_k}u+\mathcal A(\phi)+o(1),\\
        \tilde r(u,r,\phi)&=r(F')^{-\frac1{1+k}}+\tilde r_0(u,\phi)+o(1),\\
        \theta(u,r,\phi)&=F(\phi)+\frac1r \left[-\mathcal A'(F')^{-\frac{k}{1+k}} -w_k\,uF''\right]+o(r^{-1}).
    \end{align}
\end{subequations}
The subleading radial coefficient $\tilde r_0(u,\phi)$ is
\begin{align} \label{app:vac:rho0}
    &(1+k)^3 e^{\frac{\mathcal W}{1+k}}\tilde r_0 =k(1+k)^2u(1-e^{2\mathcal W})\notag\\
    &\quad +(1+k)\left[(1+3k)\mathscr T'\mathcal W' +(1+k)\mathscr T''\right] +(1+2k)u\left[k(\mathcal W')^2+(1+k)\mathcal W''\right] \notag\\
    &\quad +\mathscr T\left[-k(1+k)^2e^{2\mathcal W} +(1+2k)\left(k(\mathcal W')^2+(1+k)\mathcal W''\right)\right].
\end{align}
The associated infinitesimal transformations of the orbit parameters are given in \eqref{gen3:goldstone}. For a degree-one diffeomorphism of the same angular circle, the lift of $F$ must satisfy
\begin{equation} \label{app:vac:global-diffeo}
    F(\phi+2\pi)=F(\phi)+2\pi,\qquad \oint_0^{2\pi}e^{\mathcal W(\phi)}\,\mathrm d\phi=2\pi.
\end{equation}
In particular, a constant $\mathcal W$ satisfies this condition only for $\mathcal W=0$. Non-vanishing constant values are admissible locally, or for a different choice of angular identification, but not as degree-one superrotations of the fixed circle. In the scalar realisation $\psi=-\mathcal W$, the integral condition~\eqref{app:vac:global-diffeo} becomes $\oint_0^{2\pi}e^{-\psi(\phi)}\,\mathrm d\phi=2\pi$.

\paragraph{Metric representative of the orbit.}

Applying the preceding coordinate transformation to the reference metric yields a family of Bondi-gauge solutions labelled by $\mathscr T$ and $\mathcal W$. At the leading orders, the metric functions take the form
\begin{equation}
    \beta_{\rm vac}=\frac{\beta^{\rm vac}_{(1)}}r+\mathcal O(r^{-2}),\quad U_{\rm vac}=\frac{U^{\rm vac}_{(1)}}r+\mathcal O(r^{-2}),\quad (V/r)_{\rm vac}=V^{\rm vac}_{(-1)}+\mathcal O(r^{-1}),
\end{equation}
with
\begin{subequations} \label{app:3D:vac-metric}
    \begin{align}
        U^{\rm vac}_{(1)}&=\frac{2k}{1+k}\mathcal W',\label{U1 3D Vac}\\
        %\
        \label{Vlead Vac}
        V^{\rm vac}_{(-1)}&= \frac{(1+3k)(\mathcal W')^2 +(1+k)\left[-2k(1+k)+(k^2-1)e^{2\mathcal W} -2(1+2k)\mathcal W''\right]}{(1+k)^3},\\
        \label{beta1 vac}
        \beta^{\rm vac}_{(1)}&=b_{\mathscr T}+u\, b_{\mathcal W},\\
        b_{\mathscr T}&=\frac{k}{(1+k)^3}\Big[ (1+k)^2 e^{2\mathcal W}\mathscr T +(1+k)(1+3k)\mathscr T'\mathcal W' +k(1+2k)\mathscr T(\mathcal W')^2 +(1+k)^2\mathscr T''\notag\\
        &\hspace{1em} +(1+k)(1+2k)\mathscr T\mathcal W''\Big],\\
        b_{\mathcal W}&=-k+\frac{k}{(1+k)^3}\Big[ (1+k)^2 e^{2\mathcal W} +k(1+2k)(\mathcal W')^2 +k(1+k)^2+(1+k)(1+2k)\mathcal W''\Big].
\end{align}
\end{subequations}
At the identity element $\mathscr T=\mathcal W=0$, these expressions reduce to $\beta^{\rm vac}_{(1)}=U^{\rm vac}_{(1)}=0$ and $V^{\rm vac}_{(-1)}=-1$. Separating the angular background contribution gives
\begin{equation}
    V^{\rm vac}_{(-1)}=-1+\frac{3k}{(1+k)^2}(\mathcal W')^2 +\cB_{\rm vac} \, ,
\end{equation}
where $\cB_{\rm vac}$ is given in~\eqref{B_vac}. Under residual superrotations, $\cB$ and $\cB_{\rm vac}$ have the same inhomogeneous variation, so that their difference $\cB-\cB_{\rm vac}$ transforms with weight two. For $k\notin\mathbb N$, the separate Coulombic ($m=2$) branch vanishes on this orbit, so that $\mathcal M_{\rm vac}=\mathcal N_{\rm vac}=0$. This does not, by itself, determine the surface charges associated with the residual symmetries.

\paragraph{Global restrictions.}

The function $\mathcal W$ describes the angular reparametrisation and $\mathscr T$ the supertranslation dependence of the orbit, the reference FLRW configuration corresponding to $\mathcal W=\mathscr T=0$. The distinction between local and global orbit coordinates is relevant here. A constant non-vanishing $\mathcal W$ rescales $e^{2\mathcal W}$ locally, but it does not satisfy~\eqref{app:vac:global-diffeo} on the fixed circle. Moreover, the local identification $U_{(1)}=2k\mathcal W'/(1+k)$ gives a periodic $\mathcal W$ only if $\oint U_{(1)}\,\mathrm d\phi=0$. These are global requirements on the vacuum-orbit parametrisation, rather than consequences of the local field equations.

\paragraph{Perfect-fluid representative.}
The tensorial pull-back of the homogeneous FLRW fluid preserves its perfect-fluid form. Its leading energy density, pressure and enthalpy density are
\begin{equation}
    \rho_{\rm vac}=\frac{k^2 e^{2\mathcal W}}{a^2r^2} +\mathcal O\!\left(\frac1{a^2r^3}\right),\qquad p_{\rm vac}=\frac1k\,\rho_{\rm vac},\qquad \mu_{\rm vac}=\rho_{\rm vac}+p_{\rm vac},
\end{equation}
while the rescaled velocity is
\begin{subequations} \label{app:3D:vac-fluid-velocity}
    \begin{align}
        (\hat u_r)_{\rm vac}&=-e^{-\mathcal W}+\mathcal O(r^{-1}),\\
        (\hat u_\phi)_{\rm vac}&= \frac{r e^{-\mathcal W}\mathcal W'}{1+k}+\mathcal O(1),\\
        (\hat u_u)_{\rm vac}&= -\frac{e^{-\mathcal W}}{(1+k)^3} \Big\{k(1+2k)(\mathcal W')^2 +(1+k)\big[(1+k)(e^{2\mathcal W}+k) +(1+2k)\mathcal W''\big]\Big\}+\mathcal O(r^{-1}).
    \end{align}
\end{subequations}
The leading radial velocity is therefore $\hat u^{(0)}_r=-e^{-\mathcal W}$, and the pressure coefficient is $p^{(2)}_{\rm vac}=ke^{2\mathcal W}$, as used in~\eqref{pf3:ansatz} and~\eqref{pf3:pressure-departure}. The value of $(\hat u_u)_{\rm vac}$ agrees with \eqref{app:3D:fluid-leading-S} for $V_{(-1)} = V^{\rm vac}_{(-1)}$. The complete orbit also fixes subleading fluid and metric coefficients through the same coordinate transformation.

\paragraph{The $k=1$ limit.}

At $k=1$, $a^{-1}=(u+r)^{-1}=r^{-1}-ur^{-2}+\cdots$, and the leading and Coulombic expansions cease to define independent sets of coefficients. The scalar vacuum functionals~\eqref{scalar3:MP-vac} encode the resulting mixing of radial orders. Although the transformation weight $(2+3k)/(1+k)$ tends to $5/2$, matching that of the improved scalar mass aspect, the $k=1$ solution must be obtained by combining coincident terms before comparing the corresponding Bondi coefficients.

%%%%%%%%%%%%%%%%%%%%%%%%%%%%%%%%%%%%%%%%%%%%%%%%%%%%%%%%%%%%%%%%%%%%%%%%%%%%%%%%%%%%%%%%%%%%%%%%%%%%%%%%%%%%%%%%%%%%%%%%%%%%%%%%%%%%%%%%

\section{Four-dimensional asymptotic expansion} \label{app:generic4}

This appendix gives the radial coefficients and the covariance checks used in Section~\ref{subsec:sol-4D}. We use the coefficient notation of Section~\ref{sec:solution_space}, all angular indices on expansion coefficients are moved with the unit round metric $q_{AB}$, and $\Delta=\mathcal D_A\mathcal D^A$.

\paragraph{Angular expansion and matter fall-offs.}

The transverse metric in the Coulombic sector is
\begin{equation} \label{app:4D:angular-expansion}
    \begin{aligned}
        \gamma_{AB}&=q_{AB}+\frac{C_{AB}}r+\frac{D_{AB}}{r^2} +\mathcal O(r^{-3})+a^{-2}\mathcal O(r^{-3})+\cdots,\\
        q^{AB}C_{AB}&=0,\\
        D_{AB}&=D_{\langle AB\rangle}+\tfrac14 q_{AB}C_{CD}C^{CD}.
    \end{aligned}
\end{equation}
The trace conditions follow from $\det\gamma=\det q$. If
$\Delta T_{\mu\nu}|_m$ denotes the coefficient series with its common factor $a^{-m}$ (i.e.\ $a^{-\frac{m(D-2)}{2}}$ for $D=4$, cf.~\eqref{double_expansion}) stripped off, the matter assumptions through the Coulombic branch are
\begin{equation} \label{app:4D:stress-falloffs}
    \begin{array}{c|cccccc}
        &rr&rA&ur&AB&uA&uu\\ \hline
        m=0&\mathcal O(r^{-3})&\mathcal O(r^{-1})&\mathcal O(r^{-2}) &\mathcal O(1)&\mathcal O(r^{-1})&\mathcal O(r^{-2})\\
        m=2&\mathcal O(r^{-5})&\mathcal O(r^{-4})&\mathcal O(r^{-3}) &\mathcal O(r^{-1})&\mathcal O(r^{-2})&\mathcal O(r^{-2})
    \end{array}
\end{equation}
In particular, the second-row $(rA)$ bound removes a source at the homogeneous order of $n_A$ in~\eqref{hyp_U} (cf.\ footnote~\ref{log-U}). The higher branches retained in this sector have even $m\geq4$, with $\beta$, $U^A$ and $\gamma_{AB}-q_{AB}$ of order $a^{-m}r^{-3}$ or smaller, and $V/r$ of order $a^{-m}r^{-1}$ or smaller. Their matter coefficients follow from the equations and must obey the total bounds~\eqref{stress tensor fall-offs}.

When $2k$ is a positive integer, the leading and first Coulombic series overlap. More generally, higher branches can meet at rational values of~$k$. Coefficients at the same radial power must then be combined before solving the equations. A resonant radial source can impose an additional compatibility condition or require logarithmic terms. The expressions below apply at separated orders, or after a consistent recombination of coincident contributions.

\paragraph{Radial coefficients.}

Write the leading series and the first Coulombic terms as
\begin{subequations}
    \begin{align}
        \beta&=\bigg[\frac{\beta_{(1)}}r+\frac{\beta_{(2)}}{r^2}+\frac{\beta_{(3)}}{r^3} +\mathcal O(r^{-4}) \bigg] +a^{-2}\bigg[\frac{\beta_{(2,3)}}{r^3}+\mathcal O(r^{-4})\bigg]+\cdots,\\
        U^A&=\bigg[\frac{U^A_{(1)}}r+\frac{U^A_{(2)}}{r^2}+\frac{U^A_{(3)}}{r^3} +\mathcal O(r^{-4})\bigg] +a^{-2}\bigg[-\frac{2\,\mathcal N^A}{(3+2k)\,r^3}+\mathcal O(r^{-4})\bigg]+\cdots,\\
        n_A&=\bigg[ n_{0A}+\frac{n_{1A}}r+\frac{n_{2A}}{r^2} +\mathcal O(r^{-3})\bigg] +a^{-2}\bigg[\frac{\mathcal N_A}{r^2}+\mathcal O(r^{-3})\bigg]+\cdots,\\
        \frac{V}{r}&=\bigg[V_{(-1)}+\frac{V_{(0)}}r+\mathcal O(r^{-2})\bigg] +a^{-2}\bigg[\frac{2\mathcal M}r+\mathcal O(r^{-2})\bigg]+\cdots .
    \end{align}
\end{subequations}
Let $\mathsf A_j=\Delta T_{rr}^{(j)}$, $\mathsf Q_{jA}=\Delta T_{rA}^{(j)}$ and $\mathsf J_j=\Delta T_{ur}^{(j)}$. The first hypersurface equation gives
\begin{subequations} \label{app:4D:beta}
    \begin{align}
        \beta_{(2)}&=-\frac1{8(1+k)}\left(\mathsf A_4+\tfrac14 C_{AB}C^{AB} +\frac{ku}{1+k}\,\mathsf A_3\right),\\
        \beta_{(3)}&=-\frac1{12(1+k)}\left[ \mathsf A_5+C^{AB}D_{AB} +\frac{ku}{1+k}\left(\mathsf A_4+\tfrac14 C_{AB}C^{AB}\right) -\frac{ku^2}{(1+k)^2}\,\mathsf A_3\right],\\
        \beta_{(2,3)}&=-\frac{\Delta T_{rr}^{(2,5)}}{4(1+k)(3+2k)} .
    \end{align}
\end{subequations}
To integrate the second hypersurface equation, expand $\mathscr D_BK^B{}_A=\kappa_{0A}+\kappa_{1A}/r+\cdots$ in the leading branch, with
\begin{equation} \label{app:4D:Kdiv}
    \begin{aligned}
        \kappa_{0A}&=-\tfrac12\mathcal D_BC^B{}_A,\\
        \kappa_{1A}&=-\mathcal D^BD_{\langle AB\rangle} +\tfrac18\mathcal D_A(C_{BC}C^{BC}).
    \end{aligned}
\end{equation}
Equation \eqref{hyp_U} then determines
\begin{subequations} \label{app:4D:n}
    \begin{align}
        2(1+k)\,n_{0A}&=\mathsf Q_{1A},\\
        (1+2k)\,n_{1A}&=\mathsf Q_{2A}-(3+2k)\mathcal D_A\beta_{(1)}-\kappa_{0A} +2ku\,n_{0A},\\
        2k\,n_{2A}&=\mathsf Q_{3A}-(4+2k)\mathcal D_A\beta_{(2)} +2ku\,\mathcal D_A\beta_{(1)}-\kappa_{1A} +2ku\,n_{1A}-2ku^2n_{0A}.
    \end{align}
\end{subequations}
The shift follows from $\partial_rU^A=2r^{-2}e^{2\beta}\gamma^{AB}n_B$. Defining $\mathsf L_{1A}{}^B=2\beta_{(1)}\delta_A{}^B-C_A{}^B$ and $\mathsf L_{2A}{}^B=(2\beta_{(2)}+2\beta_{(1)}^2)\delta_A{}^B-2\beta_{(1)}C_A{}^B+C_A{}^CC_C{}^B-D_A{}^B$, the integration gives
\begin{align} \label{app:4D:U}
    U_{(1)A}&=-2n_{0A}, \nn \\
    U_{(2)A}&=-n_{1A}-\mathsf L_{1A}{}^Bn_{0B}, \\
    U_{(3)A}&=-\tfrac23\left(n_{2A}+\mathsf L_{1A}{}^Bn_{1B} +\mathsf L_{2A}{}^Bn_{0B}\right), \nn
\end{align}
while for the homogeneous Coulombic term the same equation reproduces \eqref{U_expansion}, with $\mathcal N_A$ the coefficient of $(ar)^{-2}$ in $n_A$.

At the next order, the $(ur)$-equation gives
\begin{align} \label{app:4D:v1}
    2k(1+k)\,V_{(0)}={}&4k^2u\big(1+V_{(-1)}\big)-(2+4k)\mathcal D_AU^A_{(2)} +4ku\,\mathcal D_AU^A_{(1)}\notag\\
    &+4n_{0A}n_1^A+\big(4\beta_{(1)}q^{AB}-2C^{AB}\big)n_{0A}n_{0B}\notag\\
    &-\mathcal D_A\mathcal D_BC^{AB}-4\beta_{(1)}+2\Delta \beta_{(1)} +2\mathsf J_3+V_{(-1)}\mathsf A_3+2U^A_{(1)}\mathsf Q_{2A}+2U^A_{(2)}\mathsf Q_{1A}.
\end{align}
As in~\eqref{deltaS}, the coordinate component $\Delta T_{ur}$ is kept explicit in this expression. The leading order of the same equation gives~\eqref{gen4:ordinary-hypersurface}.

\paragraph{Angular and supplementary equations.}

The trace-free part of the angular equations at leading order is the case $D = 4$ of \eqref{evol_gamma}, while their trace follows from the leading order of \eqref{cons:r}. Equivalently, for $D=4$ the angular Einstein trace obeys the exact identity
\begin{equation} \label{app:4D:angular-trace}
    h^{AB}G_{AB}= e^{-2\beta}\left(2R_{ur}+\frac{V}{r}\, R_{rr}+2U^AR_{rA}\right),
\end{equation}
which, together with the hypersurface equations, also yields the trace in~\eqref{gen4:ordinary-angular}.

For the Coulombic mass coefficient, write $\delta(V/r)=2\mathcal M a^{-2}r^{-1}$. Its leading radial derivative is $\partial_r\delta(V/r)=-(1+2k)\,\delta(V/r)/r+\mathcal O(a^{-2}r^{-3})$. At order $a^{-2}r^{-3}$ the mass contributions to $R_{ur}$ and to $h^{AB}R_{AB}$ vanish separately. The $(ur)$-equation therefore gives $\Delta T_{ur}^{(2,3)}=-2k(1+k)\mathcal M$, while the term $(V/r)\, R_{rr}$ in \eqref{app:4D:angular-trace} contributes $4k(1+k)\mathcal M$ at this order. The trace-free angular equation then completes~\eqref{gen4:coulomb-stress}, in agreement with \eqref{Tur_M} and \eqref{TAB_M}.

At order $a^{-2}r^{-2}$ in $G_{uu}$, the term $-(r^{-1}+\alpha)\,\partial_u(V/r)$ gives $-2(1+k)\,\partial_u\mathcal M$. For $G_{uA}$, separating the conformal correction from $\hat G_{uA}$ gives
\begin{align}
    [a^{-2}r^{-2}]\hat G_{uA} &=-\partial_u\mathcal N_A+(1+2k)\mathcal D_A\mathcal M +2(1+k+2k^2)\,U_{(1)A}\mathcal M,\\
    [a^{-2}r^{-2}](G_{uA}-\hat G_{uA}) &=-2k\mathcal D_A\mathcal M -2k(1+3k)\,U_{(1)A}\mathcal M ,
\end{align}
where square brackets denote coefficient extraction in the indicated branch. The sum gives the angular balance in~\eqref{gen4:balances}. Formally setting $a=1$ puts the integration functions at the usual four-dimensional Bondi orders. Comparison with the asymptotically flat hierarchy~\cite{Barnich:2010eb} requires combining the coincident leading and Coulombic terms before taking $k=0$.

\paragraph{Residual action.}

With $\mathbb D_h$ and $\psi_Y$ as in Section~\ref{subsec:sol-4D}, the leading coefficients transform as
\begin{subequations} \label{app:4D:ordinary-transform}
    \begin{align}
        \delta_\xi \beta_{(1)}={}&\mathbb D_{1/(2(1+k))}\beta_{(1)} +\frac{w_k}{2}\,U^A_{(1)}\mathcal D_Af +\frac{k}{1+k}(T+u\psi_Y)+\frac{k}{2(1+k)}\Delta f,\\
        \delta_\xi V_{(-1)}={}&\mathbb D_1V_{(-1)} +\frac1{2(1+k)^2}U^A_{(1)}\mathcal D_A\psi_Y +\frac{2k}{1+k}\psi_Y-\frac{1+2k}{2(1+k)^2}\Delta\psi_Y,\\
        \delta_\xi C_{AB}={}&\mathbb D_{-w_k/2}C_{AB} -2\mathcal D_{\langle A}\mathcal D_{B\rangle}f -2U_{(1)\langle A}\mathcal D_{B\rangle}f,\\
        \delta_\xi\Delta T_{AB}^{(0)}={}&\mathbb D_0\Delta T_{AB}^{(0)} +k(2-k)\psi_Yq_{AB}-\frac1{1+k}\,\mathsf Q_{1(A}\mathcal D_{B)}\psi_Y .
    \end{align}
\end{subequations}
The expression for $\delta_\xi V_{(-1)}$ uses $\partial_uU_{(1)A}=0$. Since the sphere metric is held fixed under variations but obeys $\mathscr L_Yq_{AB}=\psi_Yq_{AB}$, the raised shift coefficient transforms as $\delta_\xi U^A_{(1)}=\mathscr L_YU^A_{(1)}+\psi_YU^A_{(1)}+\frac{k}{1+k}\,\mathcal D^A\psi_Y$. The first Coulombic fluxes obey
\begin{subequations} \label{app:4D:flux-transform}
    \begin{align}
        \delta_\xi\Delta T_{uu}^{(2,2)}={}& \mathbb D_{(2+3k)/(1+k)}\Delta T_{uu}^{(2,2)},\\
        \delta_\xi\Delta T_{uA}^{(2,2)}={}& \mathbb D_{(3+4k)/(2(1+k))}\Delta T_{uA}^{(2,2)} +\Delta T_{uu}^{(2,2)}\mathcal D_Af -2k^2\mathcal M\mathcal D_A\psi_Y .
    \end{align}
\end{subequations}
The last term receives contributions from both components in~\eqref{gen4:coulomb-stress}. Differentiating the transformations~\eqref{gen4:flux-transform} and using the transformation of the leading shift reproduces these two laws from the balance equations.

%===============================================================================

\section{Charges and cocycles}\label{app:CPS}

This appendix consists of two parts. Appendix~\ref{app:notations} collects the conventions of the covariant phase space formalism used in Section~\ref{sec:charges}, see e.g.~\cite{Barnich:2018gdh, Compere:2018aar, Ruzziconi:2019pzd, Harlow:2019yfa, Fiorucci:2021pha, Ciambelli:2022vot, Delfante:2024npo, Speziale:2025lkm} for pedagogical reviews. Appendix~\ref{app:cocycles} proves the properties of the two cocycles $\cK^{\rm L}$ and $\cK^{\rm Q}$ that appear in the decomposition~\eqref{Xi decomposition} of the matter contribution to the charges.

\subsection{Elements of covariant phase space formalism}\label{app:notations}

\paragraph{Field space.}
We collectively denote by $\phi^i=(g_{\mu\nu},\psi^I)$ the fields of the theory. We denote by $\delta$ the exterior derivative on field space and by $\de$ the spacetime exterior derivative, and we adopt the convention that they commute, $[\delta,\de]=0$. A vector field $\xi$ on spacetime, possibly field-dependent, defines a vector field $V_\xi$ on field space. We denote by $I_\xi$ the contraction with $V_\xi$, which is fixed by its action on the field-space one-forms $\delta\phi^i$:
\be
I_\xi\,\delta\phi^i:= \mathscr{L}_\xi\phi^i\,.
\ee
For any field-space form $A$, we use the shorthand $A[\delta_\xi]:=I_\xi A$. The field-space Lie derivative along $V_\xi$ is given by Cartan's formula on field space,
\be\label{app:field space Cartan}
\delta_\xi:=I_\xi\delta+\delta I_\xi\,.
\ee
On field-space $0$-forms, such as the fields themselves, Lagrangians or charges, the contraction vanishes, $I_\xi F=0$, and~\eqref{app:field space Cartan} reduces to $\delta_\xi F=I_\xi\delta F$. This is the full variation of $F$ along $V_\xi$, which includes the variation of $\xi$ when $\xi$ is field-dependent. In particular, $\delta_\xi\phi^i=I_\xi\delta\phi^i= \mathscr{L}_\xi\phi^i$. On field-space one-forms, both terms of~\eqref{app:field space Cartan} contribute. For the presymplectic potential, for instance, $\delta_\xi\Theta=I_\xi\delta\Theta+\delta\big(\Theta[\delta_\xi]\big)$, which should not be confused with $\Theta[\delta_\xi]=I_\xi\Theta$.

\paragraph{Spacetime forms.}
We use the basis
\begin{equation} \label{app:basis}
\left(\mathrm{d}^{D-\ell} x\right)_{\mu_1 \ldots \mu_\ell}=\frac{1}{\ell!(D-\ell)!} \varepsilon_{\mu_1 \ldots \mu_\ell \alpha_1 \ldots  \alpha_{D-\ell}} \mathrm{~d} x^{ \alpha_1} \wedge \cdots \wedge \mathrm{~d} x^{ \alpha_{D-\ell}}\,,
\end{equation}
with $\varepsilon_{01\ldots D-1}=1$. The volume form is $\boldsymbol{\epsilon}:=\sqrt{-g}\,\mathrm{d}^Dx$. The following identities are used throughout:
\be\label{app:forms}
\begin{aligned}
&\iota_\xi\,\mathrm{d}^Dx=\xi^\mu\left(\mathrm{d}^{D-1}x\right)_\mu\,, \qquad
\iota_V \left(\mathrm{d}^{D-1}x\right)_\mu=2\,V^\nu\left(\mathrm{d}^{D-2}x\right)_{\mu\nu}\,,\qquad
\frac{\partial}{\partial\mathrm{d}x^\nu}\left(\mathrm{d}^{D-1}x\right)_\mu=2\left(\mathrm{d}^{D-2}x\right)_{\mu\nu}\,,\\
&\de\left(y^\mu\left(\mathrm{d}^{D-1}x\right)_\mu\right)=\partial_\mu y^\mu\,\mathrm{d}^Dx\,,\qquad
\de\left(z^{\mu\nu}\left(\mathrm{d}^{D-2}x\right)_{\mu\nu}\right)=\partial_\nu z^{\mu\nu}\left(\mathrm{d}^{D-1}x\right)_\mu \,,
\end{aligned}
\ee
for the codimension-1 form $y^\mu\left(\mathrm{d}^{D-1}x\right)_\mu$ and the codimension-2 form $z^{\mu\nu}\left(\mathrm{d}^{D-2}x\right)_{\mu\nu}$. Here $\partial/\partial\mathrm{d}x^\nu$ acts from the left. In particular, for two vectors $V$ and $W$,
\be\label{app:iota iota}
\iota_W\left(\sqrt{-g}\,V^\mu\left(\mathrm{d}^{D-1}x\right)_\mu\right)=\sqrt{-g}\left(V^\mu W^\nu-V^\nu W^\mu\right)\left(\mathrm{d}^{D-2}x\right)_{\mu\nu}\,.
\ee

\paragraph{Commutation relations.}
Besides Cartan's formula $ \mathscr{L}_\xi=\iota_\xi\de+\de\iota_\xi$, we use
\be\label{Commutators CPS}
[\delta_\xi,\de]=0, \qquad  \left[ \mathscr{L}_{\xi_1}, \iota_{\xi_2}\right]=\iota_{[{\xi_1}, {\xi_2}]}, \qquad \left[\delta_{\xi_1}, \iota_{\xi_2}\right]=\iota_{\delta_{\xi_1}\xi_2},\qquad \left[\delta_{\xi_1},  \mathscr{L}_{\xi_2}\right]= \mathscr{L}_{\delta_{\xi_1}\xi_2},\qquad \{\iota_{\xi_1},\iota_{\xi_2}\}=0\,.
\ee
For field-dependent vectors, the modified bracket
\be\label{app:modified bracket}
[\xi_1,\xi_2]_*=[\xi_1,\xi_2]+\delta_{\xi_2}\xi_1-\delta_{\xi_1}\xi_2
\ee
is such that
\be\label{commut delta}
[\delta_{\xi_1},\delta_{\xi_2}]=-\delta_{[\xi_1,\xi_2]_*}\,.
\ee
Indeed, $\delta_{\xi_1}\left( \mathscr{L}_{\xi_2}\phi^i\right)= \mathscr{L}_{\delta_{\xi_1}\xi_2}\phi^i+ \mathscr{L}_{\xi_2} \mathscr{L}_{\xi_1}\phi^i$. Since~\eqref{commut delta} expresses the commutator of field-space vector fields, the modified bracket satisfies the Jacobi identity.

\paragraph{Covariance.}
The anomaly operator is
\be
\Delta_\xi:=\delta_\xi- \mathscr{L}_\xi - I_{\delta\xi}\,,
\ee
where $I_{\delta\xi}$ vanishes on field-space $0$-forms and acts as $I_{\delta\xi}\Theta=\Theta[ \mathscr{L}_{\delta\xi}\phi^i]$ on field-space one-forms. Following the terminology of~\cite{Freidel:2021cjp}, a Lagrangian is covariant if $\Delta_\xi L=0$, i.e.
\be\label{app:cov L}
\delta_\xi L= \mathscr{L}_\xi L=\de\,\iota_\xi L\,.
\ee
Consider a form $Q_\eta$ built covariantly from the fields and depending linearly on a vector $\eta$. Then
\be\label{app:cov Q}
\delta_\xi Q_\eta= \mathscr{L}_\xi Q_\eta-Q_{[\xi,\eta]}+Q_{\delta_\xi\eta}\,,
\ee
where the second term on the right-hand side corrects the action of the Lie derivative on $\eta$, since $\delta$ only acts on the fields, and the last term accounts for a possible field dependence of $\eta$.

\paragraph{Noether current and Noether--Wald charge.}
The presymplectic potential is defined by
\be\label{def pr pot}
\delta L=E_i\,\delta\phi^i+\de\Theta\,,
\ee
where $E_i$ denotes the equations of motion. This definition leaves some residual ambiguities. First, $\Theta$ is only defined up to the addition of an exact form, $\Theta\to \Theta + \de B$. Second, one can add a boundary term to the Lagrangian, $L\to L+\de \cB$, which leaves the equations of motion unchanged and thereby modifies the presymplectic potential as $\Theta\to \Theta + \delta \cB$, since $\delta\,\de\cB=\de\,\delta\cB$. Together with the Lagrangian, the presymplectic potential allows one to introduce the Noether current associated with diffeomorphisms,
\be\label{app:J}
J_\xi:=\Theta[\delta_\xi]-\iota_\xi L\,.
\ee
Covariance~\eqref{app:cov L} gives $\de J_\xi=-E_i\, \mathscr{L}_\xi\phi^i$, which vanishes on-shell for any $\xi$. Hence $J_\xi=\de Q_\xi$ on-shell, where $Q_\xi$ is the Noether--Wald charge, obtained by integration by parts. To construct the Noether--Wald charge explicitly, one can also use the homotopy operator acting on the variables $\xi$ and their derivatives~\cite{Anderson1989, Barnich:2000zw, Barnich:2001jy, Fiorucci:2021pha}. For a $p$-form $\boldsymbol{\omega}_\xi$ linear in $\xi$, it reads
\be\label{app:homotopy}
\mathbb{I}^p_\xi\,\boldsymbol{\omega}_\xi=\sum_{(\mu)}\frac{|\mu|+1}{D-p+|\mu|+1}\,\partial_{(\mu)}\!\left(\xi^\alpha\,\frac{\partial^S}{\partial\,\partial_\nu\partial_{(\mu)}\xi^\alpha}\,\frac{\partial}{\partial\mathrm{d}x^\nu}\,\boldsymbol{\omega}_\xi\right),
\ee
where $(\mu)$ is a symmetric multi-index of length $|\mu|$, where $\partial^S/\partial\,\partial_{(\nu)}\xi^\alpha$ denotes the higher-order Euler operator~\cite{Barnich:2000zw}. By construction, $\mathbb{I}^p_\xi$ annihilates forms containing no derivative of $\xi$, and it inverts the exterior derivative on forms linear in $\xi$:
\be\label{app:homotopy identity}
\boldsymbol{\omega}_\xi=\mathbb{I}^{p+1}_\xi\,\de\boldsymbol{\omega}_\xi+\de\,\mathbb{I}^{p}_\xi\,\boldsymbol{\omega}_\xi\,,\qquad p<D\,.
\ee
Applied to the Noether current, this gives $J_\xi=\mathbb{I}^{D}_\xi\,\de J_\xi+\de\,\mathbb{I}^{D-1}_\xi J_\xi$. The first term is built from the equations of motion and their derivatives, and therefore vanishes on-shell. In the second term, $\iota_\xi L$ contains no derivative of $\xi$ and drops out, so that
\be\label{Noether-Wald charge}
Q_\xi=\mathbb{I}^{D-1}_\xi\,\Theta[\delta_\xi]\,,
\ee
defined up to exact terms, which do not contribute to integrals over closed surfaces. Applying this definition to the Einstein--Hilbert presymplectic potential, we recover the Komar charge.

\subsection{Lagrangian and matter Noether cocycles}\label{app:cocycles}

\paragraph{The Lagrangian cocycle $\cK^{\rm L}$.}
We now show that $\cK^{\rm L}_{\xi_1,\xi_2}=\oint_S\iota_{\xi_1}\iota_{\xi_2}L$, defined in~\eqref{FLRW cocycles}, satisfies~\eqref{Generalized cocycle} for any covariant top form $L$ and any closed codimension-2 surface $S$. The proof holds off-shell and for field-dependent vectors, along the lines of~\cite{Chandrasekaran:2020wwn, Freidel:2021cjp}, where such Lagrangian cocycles were first discussed.

We start from an identity valid for any top form $L$ and any vectors $\xi_1,\xi_2,\xi_3$. Since $\de L=0$, Cartan's formula gives $\de\iota_{\xi_3}L= \mathscr{L}_{\xi_3}L$. Hence
\be
\de\left(\iota_{\xi_1}\iota_{\xi_2}\iota_{\xi_3}L\right)= \mathscr{L}_{\xi_1}\iota_{\xi_2}\iota_{\xi_3}L-\iota_{\xi_1}\de\iota_{\xi_2}\iota_{\xi_3}L
= \mathscr{L}_{\xi_1}\iota_{\xi_2}\iota_{\xi_3}L-\iota_{\xi_1} \mathscr{L}_{\xi_2}\iota_{\xi_3}L+\iota_{\xi_1}\iota_{\xi_2} \mathscr{L}_{\xi_3}L\,.
\ee
Commuting the Lie derivatives through the contractions with~\eqref{Commutators CPS}, and reordering the contractions with $\{\iota_{\xi_a},\iota_{\xi_b}\}=0$, one obtains
\be\label{app:identity}
\de\left(\iota_{\xi_1}\iota_{\xi_2}\iota_{\xi_3}L\right)=\iota_{[\xi_1,\xi_2]}\iota_{\xi_3}L+\iota_{\xi_1}\iota_{\xi_2} \mathscr{L}_{\xi_3}L+\operatorname{cyclic}(1,2,3)\,.
\ee

Consider now a covariant Lagrangian. Using~\eqref{Commutators CPS} and~\eqref{app:cov L},
\be
\delta_{\xi_3}\cK^{\rm L}_{\xi_1,\xi_2}=\oint_S\left(\iota_{\delta_{\xi_3}\xi_1}\iota_{\xi_2}L+\iota_{\xi_1}\iota_{\delta_{\xi_3}\xi_2}L+\iota_{\xi_1}\iota_{\xi_2} \mathscr{L}_{\xi_3}L\right),
\ee
while~\eqref{app:modified bracket} gives
\be
\cK^{\rm L}_{[\xi_1,\xi_2]_*,\xi_3}=\oint_S\left(\iota_{[\xi_1,\xi_2]}\iota_{\xi_3}L+\iota_{\delta_{\xi_2}\xi_1}\iota_{\xi_3}L-\iota_{\delta_{\xi_1}\xi_2}\iota_{\xi_3}L\right).
\ee
Under the cyclic sum, the twelve terms involving variations of the vectors cancel pairwise. The remaining terms are those of~\eqref{app:identity}, so that
\be\label{app:KL cocycle}
\cK^{\rm L}_{[\xi_1,\xi_2]_*,\xi_3}+\delta_{\xi_3}\cK^{\rm L}_{\xi_1,\xi_2}+\operatorname{cyclic}(1,2,3)
=\oint_S\de\left(\iota_{\xi_1}\iota_{\xi_2}\iota_{\xi_3}L\right)=0
\ee
by Stokes' theorem. Note that this argument only uses the covariance of $L$ and holds off-shell, which makes it compatible with our study of a generic matter content, for which no matter model is specified.

\paragraph{The matter Noether cocycle $\cK^{\rm Q}$.}
Let us now consider the cocycle associated with the matter Noether--Wald charge $Q^{\rm mat}_\xi$. Its triviality relies on the covariance~\eqref{app:cov Q} of $Q^{\rm mat}_\xi$, which is an assumption on the matter sector. It holds if (i) $L_{\rm mat}$ is constructed covariantly from the dynamical fields, without background structure, and (ii) $\Theta_{\rm mat}$ is chosen covariantly, $\Delta_\xi\Theta_{\rm mat}=0$~\cite{Iyer:1994ys}.
For a covariant Lagrangian, such a choice of $\Theta_{\rm mat}$ always exists, but the ambiguity $\Theta_{\rm mat}\to\Theta_{\rm mat}+\de B$ may break (ii) if $B$ depends on background structures. Under (i) and (ii), $Q^{\rm mat}_\xi$ given by~\eqref{Noether-Wald charge} is covariant up to exact terms, which drop out of $\cK^{\rm Q}$. In the present setting, one should also make sure that the renormalisation of the divergent terms preserves~\eqref{app:cov Q} for the finite part of $Q^{\rm mat}_\xi$; we assume that this is the case. We recall the definition of $\cK^{\rm Q}$:
\be\label{recall Kmat}
\cK^{\rm Q}_{\xi_1,\xi_2}:=\oint_{S^{D-2}_\infty}\left(\delta_{\xi_1}Q^{\rm mat}_{\xi_2}-Q^{\rm mat}_{\delta_{\xi_1}\xi_2}-\iota_{\xi_2}\de Q^{\rm mat}_{\xi_1}\right).
\ee
Its last term can be rewritten using Cartan's formula for spacetime forms:
\be
\iota_{\xi_2}\de Q^{\rm mat}_{\xi_1}= \mathscr{L}_{\xi_2}Q^{\rm mat}_{\xi_1}-\de \iota_{\xi_2}Q^{\rm mat}_{\xi_1}=\delta_{\xi_2}Q^{\rm mat}_{\xi_1}- Q^{\rm mat}_{[\xi_1,\xi_2]}-Q^{\rm mat}_{\delta_{\xi_2}\xi_1}+\de\left(\ldots\right),
\ee
where we used~\eqref{app:cov Q} in the last equality. Inserting this expression into~\eqref{recall Kmat}, the total derivative drops out by Stokes' theorem and, using~\eqref{app:modified bracket}, we recover a cocycle of the form~\eqref{cocycle shift}:
\be\label{matter cocycle}
\cK^{\rm Q}_{\xi_1,\xi_2}=\delta_{\xi_2}N_{\xi_1}-\delta_{\xi_1}N_{\xi_2}-N_{[\xi_1,\xi_2]_*}, \qquad N_\xi:=-\oint_{S^{D-2}_\infty}Q^{\rm mat}_\xi.
\ee
$\cK^{\rm Q}$ is thus a trivial cocycle. It therefore satisfies~\eqref{Generalized cocycle} identically, and it can be removed by the change of split $\cH_\xi\to\cH_\xi+\oint_{S^{D-2}_\infty}Q^{\rm mat}_\xi$.

\paragraph{Remark.}
All identities above hold on any closed surface $S$ at finite $r$. They therefore hold coefficient by coefficient in the radial expansion, and in particular for the $\mathcal{O}(r^0)$ coefficients retained in Section~\ref{sec:charges}. However, $\cK^{\rm L}$ and $\Xi^{\rm FLRW}$ generically contain divergent contributions, already on the FLRW background. These must be treated with the same renormalisation prescription as for the charges.

%%%%%%%%%%%%%%%%%%%%%%%%%%%%%%%%%%%%%%%%%%%%%%%%%%%%%%%%%%%%%%%%%%%%%%%%%%%%%%%%%%%%%%%%%%%%%%%%%%%%%%%%%%%%%%%%%%%%%%%%%%%%%%%%%%%%%%%%

\bibliography{References.bib}

@article{Balasubramanian:2001nb,
    author = "Balasubramanian, Vijay and de Boer, Jan and Minic, Djordje",
    title = "{Mass, entropy and holography in asymptotically de Sitter spaces}",
    eprint = "hep-th/0110108",
    archivePrefix = "arXiv",
    reportNumber = "VPI-IPPAP-01-01, UPR-964-T",
    doi = "10.1103/PhysRevD.65.123508",
    journal = "Phys. Rev. D",
    volume = "65",
    pages = "123508",
    year = "2002"
}

@article{Nguyen:2025zhg,
    author = "Nguyen, Kevin",
    title = "{Lectures on Carrollian holography}",
    eprint = "2511.10162",
    archivePrefix = "arXiv",
    primaryClass = "hep-th",
    doi = "10.1140/epjc/s10052-026-15952-1",
    journal = "Eur. Phys. J. C",
    volume = "86",
    number = "6",
    pages = "733",
    year = "2026"
}

@article{Ciambelli:2025unn,
    author = "Ciambelli, Luca and Jai-akson, Puttarak",
    title = "{Foundations of Carrollian geometry}",
    eprint = "2510.21651",
    archivePrefix = "arXiv",
    primaryClass = "hep-th",
    reportNumber = "RIKEN-iTHEMS-Report-26, RIKEN-iTHEMS-Report-25",
    doi = "10.1016/j.physrep.2026.05.005",
    journal = "Phys. Rept.",
    volume = "1188",
    pages = "1--51",
    year = "2026"
}

@article{Poole:2021avh,
    author = "Poole, Aaron and Skenderis, Kostas and Taylor, Marika",
    title = "{Charges, conserved quantities, and fluxes in de Sitter spacetime}",
    eprint = "2112.14210",
    archivePrefix = "arXiv",
    primaryClass = "hep-th",
    doi = "10.1103/PhysRevD.106.L061901",
    journal = "Phys. Rev. D",
    volume = "106",
    number = "6",
    pages = "L061901",
    year = "2022"
}

@article{Hartong:2026rbr,
    author = "Hartong, Jelle and Have, Emil and Nenmeli, Vijay and Oling, Gerben",
    title = "{The Energy-Momentum-News Complex near Future Null Infinity}",
    eprint = "2607.07872",
    archivePrefix = "arXiv",
    primaryClass = "hep-th",
    month = "7",
    year = "2026"
}

@article{Hartong:2025jpp,
    author = "Hartong, Jelle and Have, Emil and Nenmeli, Vijay and Oling, Gerben",
    title = "{Boundary Energy-Momentum Tensors for Asymptotically Flat Spacetimes}",
    eprint = "2505.05432",
    archivePrefix = "arXiv",
    primaryClass = "hep-th",
    month = "5",
    year = "2025"
}

@article{Kanitscheider:2008kd,
    author = "Kanitscheider, Ingmar and Skenderis, Kostas and Taylor, Marika",
    title = "{Precision holography for non-conformal branes}",
    eprint = "0807.3324",
    archivePrefix = "arXiv",
    primaryClass = "hep-th",
    reportNumber = "ITFA-2008-25",
    doi = "10.1088/1126-6708/2008/09/094",
    journal = "JHEP",
    volume = "09",
    pages = "094",
    year = "2008"
}

@article{Satishchandran:2019pyc,
    author = "Satishchandran, Gautam and Wald, Robert M.",
    title = "{Asymptotic behavior of massless fields and the memory effect}",
    eprint = "1901.05942",
    archivePrefix = "arXiv",
    primaryClass = "gr-qc",
    doi = "10.1103/PhysRevD.99.084007",
    journal = "Phys. Rev. D",
    volume = "99",
    number = "8",
    pages = "084007",
    year = "2019"
}

@article{Delfante:2026qxe,
    author = "Delfante, Arnaud and Pekar, Simon and Vilatte, Matthieu and Wetzstein, Tom",
    title = "{The Holographic Weyl-Carroll Anomaly}",
    eprint = "2612.11897",
    archivePrefix = "arXiv",
    primaryClass = "hep-th",
    month = "12",
    year = "2026"
}

@techreport{Anderson1989,
  author      = {Anderson, Ian M.},
  title       = {The Variational Bicomplex},
  institution = {Department of Mathematics, Utah State University},
  type        = {Technical Report},
  address     = {Logan, UT},
  year        = {1989},
  note        = {Formal Geometry and Mathematical Physics}
}

@article{Colferai:2020rte,
    author = "Colferai, Dimitri and Lionetti, Stefano",
    title = "{Asymptotic symmetries and the subleading soft graviton theorem in higher dimensions}",
    eprint = "2005.03439",
    archivePrefix = "arXiv",
    primaryClass = "hep-th",
    doi = "10.1103/PhysRevD.104.064010",
    journal = "Phys. Rev. D",
    volume = "104",
    number = "6",
    pages = "064010",
    year = "2021"
}

@article{osti_5768010,
  author       = {Winicour, J},
  title        = {Logarithmic asymptotic flatness},
  doi          = {10.1007/BF01882485},
  url          = {https://www.osti.gov/biblio/5768010},
  journal      = {Found. Phys.},
  volume       = {15},
  pages        = {605-616},
  place        = {United States},
  year         = {1985},
  month        = {05}}

@article{Chrusciel:1993hx,
    author = "Chrusciel, Piotr T. and MacCallum, Malcolm A. H. and Singleton, David B.",
    title = "{Gravitational waves in general relativity: 14. Bondi expansions and the polyhomogeneity of Scri}",
    eprint = "gr-qc/9305021",
    archivePrefix = "arXiv",
    reportNumber = "CMA-MR14-92",
    doi = "10.1098/rsta.1995.0004
",
    journal = "Phil. Trans. R. Soc. Lond. A",
    volume = "350",
    pages = "113–141",
    month = "1",
    year = "1995"
}

@article{Valiente-Kroon:2002xys,
    author = "Valiente-Kroon, Juan Antonio",
    title = "{A New class of obstructions to the smoothness of null infinity}",
    eprint = "gr-qc/0211024",
    archivePrefix = "arXiv",
    doi = "10.1007/s00220-003-0967-5",
    journal = "Commun. Math. Phys.",
    volume = "244",
    pages = "133--156",
    year = "2004"
}

@article{Friedrich:2017cjg,
    author = "Friedrich, Helmut",
    title = "{Peeling or not peeling{\textemdash}is that the question?}",
    eprint = "1709.07709",
    archivePrefix = "arXiv",
    primaryClass = "gr-qc",
    doi = "10.1088/1361-6382/aaafdb",
    journal = "Class. Quant. Grav.",
    volume = "35",
    number = "8",
    pages = "083001",
    year = "2018"
}

@article{Geiller:2024ryw,
    author = "Geiller, Marc and Laddha, Alok and Zwikel, C{\'e}line",
    title = "{Symmetries of the gravitational scattering in the absence of peeling}",
    eprint = "2407.07978",
    archivePrefix = "arXiv",
    primaryClass = "gr-qc",
    doi = "10.1007/JHEP12(2024)081",
    journal = "JHEP",
    volume = "12",
    pages = "081",
    year = "2024"
}

@book{Carlip:1998uc,
    author = "Carlip, Steven",
    title = "{Quantum gravity in 2+1 dimensions}",
    doi = "10.1017/CBO9780511564192",
    isbn = "978-0-521-54588-4, 978-0-511-82229-2",
    publisher = "Cambridge University Press",
    series = "Cambridge Monographs on Mathematical Physics",
    month = "12",
    year = "2003"
}

@article{Speziale:2025lkm,
    author = "Speziale, Simone",
    title = "{GGI lectures on boundary and asymptotic symmetries}",
    eprint = "2512.16810",
    archivePrefix = "arXiv",
    primaryClass = "hep-th",
    doi = "10.1088/1361-6382/ae8aa9",
    journal = "Class. Quant. Grav.",
    volume = "43",
    number = "16",
    pages = "163001",
    year = "2026"
}

@article{Ashtekar:2013dza,
    author = "Ashtekar, Abhay",
    title = "{The Last 50 Years of General Relativity and Gravitation: From GR3 to GR20 Warsaw Conferences}",
    eprint = "1312.6425",
    archivePrefix = "arXiv",
    primaryClass = "gr-qc",
    reportNumber = "IGC-13-12-2",
    doi = "10.1007/s10714-014-1706-2",
    journal = "Gen. Rel. Grav.",
    volume = "46",
    pages = "1706",
    year = "2014"
}

@article{Rignon-Bret:2024gcx,
    author = "Rignon-Bret, Antoine and Speziale, Simone",
    title = "{Centerless BMS charge algebra}",
    eprint = "2405.01526",
    archivePrefix = "arXiv",
    primaryClass = "hep-th",
    doi = "10.1103/PhysRevD.110.044050",
    journal = "Phys. Rev. D",
    volume = "110",
    number = "4",
    pages = "044050",
    year = "2024"
}

@article{Rignon-Bret:2024wlu,
    author = "Rignon-Bret, Antoine and Speziale, Simone",
    title = "{General covariance and boundary symmetry algebras}",
    eprint = "2403.00730",
    archivePrefix = "arXiv",
    primaryClass = "hep-th",
    doi = "10.1209/0295-5075/adc2cc",
    journal = "EPL",
    volume = "149",
    number = "6",
    pages = "69002",
    year = "2025"
}

@article{Hollands:2003ie,
    author = "Hollands, Stefan and Ishibashi, Akihiro",
    title = "{Asymptotic flatness and Bondi energy in higher dimensional gravity}",
    eprint = "gr-qc/0304054",
    archivePrefix = "arXiv",
    doi = "10.1063/1.1829152",
    journal = "J. Math. Phys.",
    volume = "46",
    pages = "022503",
    year = "2005"
}

@article{Kapec:2015vwa,
    author = "Kapec, Daniel and Lysov, Vyacheslav and Pasterski, Sabrina and Strominger, Andrew",
    title = "{Higher-dimensional supertranslations and Weinberg{\textquoteright}s soft graviton theorem}",
    eprint = "1502.07644",
    archivePrefix = "arXiv",
    primaryClass = "gr-qc",
    reportNumber = "CALT-TH-2015-006",
    doi = "10.4310/AMSA.2017.v2.n1.a2",
    journal = "Ann. Math. Sci. Appl.",
    volume = "02",
    pages = "69--94",
    year = "2017"
}

@article{Mao:2017wvx,
    author = "Mao, Pujian and Ouyang, Hao",
    title = "{Note on soft theorems and memories in even dimensions}",
    eprint = "1707.07118",
    archivePrefix = "arXiv",
    primaryClass = "hep-th",
    doi = "10.1016/j.physletb.2017.08.064",
    journal = "Phys. Lett. B",
    volume = "774",
    pages = "715--722",
    year = "2017"
}

@article{Pate:2017fgt,
    author = "Pate, Monica and Raclariu, Ana-Maria and Strominger, Andrew",
    title = "{Gravitational Memory in Higher Dimensions}",
    eprint = "1712.01204",
    archivePrefix = "arXiv",
    primaryClass = "hep-th",
    doi = "10.1007/JHEP06(2018)138",
    journal = "JHEP",
    volume = "06",
    pages = "138",
    year = "2018"
}

@article{Campoleoni:2017qot,
    author = "Campoleoni, Andrea and Francia, Dario and Heissenberg, Carlo",
    title = "{Asymptotic Charges at Null Infinity in Any Dimension}",
    eprint = "1712.09591",
    archivePrefix = "arXiv",
    primaryClass = "hep-th",
    doi = "10.3390/universe4030047",
    journal = "Universe",
    volume = "4",
    number = "3",
    pages = "47",
    year = "2018"
}

@article{Aggarwal:2018ilg,
    author = "Aggarwal, Ankit",
    title = "{Supertranslations in Higher Dimensions Revisited}",
    eprint = "1811.00093",
    archivePrefix = "arXiv",
    primaryClass = "hep-th",
    doi = "10.1103/PhysRevD.99.026015",
    journal = "Phys. Rev. D",
    volume = "99",
    number = "2",
    pages = "026015",
    year = "2019"
}

@article{Capone:2023roc,
    author = "Capone, Federico and Mitra, Prahar and Poole, Aaron and Tomova, Bilyana",
    title = "{Phase space renormalization and finite BMS charges in six dimensions}",
    eprint = "2304.09330",
    archivePrefix = "arXiv",
    primaryClass = "hep-th",
    doi = "10.1007/JHEP11(2023)034",
    journal = "JHEP",
    volume = "11",
    pages = "034",
    year = "2023"
}

@article{Barnich:2009se,
    author = "Barnich, Glenn and Troessaert, Cedric",
    title = "{Symmetries of asymptotically flat 4 dimensional spacetimes at null infinity revisited}",
    eprint = "0909.2617",
    archivePrefix = "arXiv",
    primaryClass = "gr-qc",
    reportNumber = "ULB-TH-09-24",
    doi = "10.1103/PhysRevLett.105.111103",
    journal = "Phys. Rev. Lett.",
    volume = "105",
    pages = "111103",
    year = "2010"
}

@article{Campiglia:2015yka,
    author = "Campiglia, Miguel and Laddha, Alok",
    title = "{New symmetries for the Gravitational S-matrix}",
    eprint = "1502.02318",
    archivePrefix = "arXiv",
    primaryClass = "hep-th",
    doi = "10.1007/JHEP04(2015)076",
    journal = "JHEP",
    volume = "04",
    pages = "076",
    year = "2015"
}

@article{Hollands:2016oma,
    author = "Hollands, Stefan and Ishibashi, Akihiro and Wald, Robert M.",
    title = "{BMS Supertranslations and Memory in Four and Higher Dimensions}",
    eprint = "1612.03290",
    archivePrefix = "arXiv",
    primaryClass = "gr-qc",
    doi = "10.1088/1361-6382/aa777a",
    journal = "Class. Quant. Grav.",
    volume = "34",
    number = "15",
    pages = "155005",
    year = "2017"
}

@article{Campoleoni:2020ejn,
    author = "Campoleoni, Andrea and Francia, Dario and Heissenberg, Carlo",
    title = "{On asymptotic symmetries in higher dimensions for any spin}",
    eprint = "2011.04420",
    archivePrefix = "arXiv",
    primaryClass = "hep-th",
    reportNumber = "NORDITA 2020-103",
    doi = "10.1007/JHEP12(2020)129",
    journal = "JHEP",
    volume = "12",
    pages = "129",
    year = "2020"
}

@article{Anninos:2010zf,
    author = "Anninos, Dionysios and Ng, Gim Seng and Strominger, Andrew",
    title = "{Asymptotic Symmetries and Charges in De Sitter Space}",
    eprint = "1009.4730",
    archivePrefix = "arXiv",
    primaryClass = "gr-qc",
    doi = "10.1088/0264-9381/28/17/175019",
    journal = "Class. Quant. Grav.",
    volume = "28",
    pages = "175019",
    year = "2011"
}

@article{Ashtekar:2014zfa,
    author = "Ashtekar, Abhay and Bonga, Beatrice and Kesavan, Aruna",
    title = "{Asymptotics with a positive cosmological constant: I. Basic framework}",
    eprint = "1409.3816",
    archivePrefix = "arXiv",
    primaryClass = "gr-qc",
    reportNumber = "IGC-14-9-2",
    doi = "10.1088/0264-9381/32/2/025004",
    journal = "Class. Quant. Grav.",
    volume = "32",
    number = "2",
    pages = "025004",
    year = "2015"
}

@article{Poole:2018koa,
    author = "Poole, Aaron and Skenderis, Kostas and Taylor, Marika",
    title = "{(A)dS$_4$ in Bondi gauge}",
    eprint = "1812.05369",
    archivePrefix = "arXiv",
    primaryClass = "hep-th",
    doi = "10.1088/1361-6382/ab117c",
    journal = "Class. Quant. Grav.",
    volume = "36",
    number = "9",
    pages = "095005",
    year = "2019"
}

@article{Compere:2019bua,
    author = "Comp\`ere, Geoffrey and Fiorucci, Adrien and Ruzziconi, Romain",
    title = "{The $\Lambda$-BMS$_4$ group of dS$_4$ and new boundary conditions for AdS$_4$}",
    eprint = "1905.00971",
    archivePrefix = "arXiv",
    primaryClass = "gr-qc",
    doi = "10.1088/1361-6382/ab3d4b",
    journal = "Class. Quant. Grav.",
    volume = "36",
    number = "19",
    pages = "195017",
    year = "2019",
    note = "[Erratum: Class.Quant.Grav. 38, 229501 (2021)]"
}

@article{Tolish:2016ggo,
    author = "Tolish, Alexander and Wald, Robert M.",
    title = "{Cosmological memory effect}",
    eprint = "1606.04894",
    archivePrefix = "arXiv",
    primaryClass = "gr-qc",
    doi = "10.1103/PhysRevD.94.044009",
    journal = "Phys. Rev. D",
    volume = "94",
    number = "4",
    pages = "044009",
    year = "2016"
}

@article{Bieri:2017vni,
    author = "Bieri, Lydia and Garfinkle, David and Yunes, Nicol\'as",
    title = "{Gravitational wave memory in $\Lambda$CDM cosmology}",
    eprint = "1706.02009",
    archivePrefix = "arXiv",
    primaryClass = "gr-qc",
    doi = "10.1088/1361-6382/aa8b52",
    journal = "Class. Quant. Grav.",
    volume = "34",
    number = "21",
    pages = "215002",
    year = "2017"
}

@article{Jokela:2022rhk,
    author = "Jokela, Niko and Kajantie, K. and Sarkkinen, Miika",
    title = "{Gravitational wave memory and its tail in cosmology}",
    eprint = "2204.06981",
    archivePrefix = "arXiv",
    primaryClass = "gr-qc",
    reportNumber = "HIP-2022-7/TH",
    doi = "10.1103/PhysRevD.106.064022",
    journal = "Phys. Rev. D",
    volume = "106",
    number = "6",
    pages = "064022",
    year = "2022"
}

@article{Poole:2025cmv,
    author = "Poole, Aaron and Skenderis, Kostas and Taylor, Marika",
    title = "{Gravitational charges and radiation in asymptotically locally de Sitter spacetimes}",
    eprint = "2512.14243",
    archivePrefix = "arXiv",
    primaryClass = "hep-th",
    month = "12",
    year = "2025"
}

@article{Odak:2022ndm,
    author = "Odak, Gloria and Rignon-Bret, Antoine and Speziale, Simone",
    title = "{Wald-Zoupas prescription with soft anomalies}",
    eprint = "2212.07947",
    archivePrefix = "arXiv",
    primaryClass = "hep-th",
    doi = "10.1103/PhysRevD.107.084028",
    journal = "Phys. Rev. D",
    volume = "107",
    number = "8",
    pages = "084028",
    year = "2023"
}

@article{Campoleoni:2026abr,
    author = "Campoleoni, Andrea and Delfante, Arnaud and Geiller, Marc and Maindiaux, Nicolas",
    title = "{Asymptotically-FLRW$_3$ spacetimes}",
    eprint = "2606.02722",
    archivePrefix = "arXiv",
    primaryClass = "gr-qc",
    month = "6",
    year = "2026"
}

@misc{neutelings2024,
    author = "Neutelings, Izaak",
    title = "{Penrose diagrams of Minkowski and Schwarzschild spacetime}",
    howpublished = "\url{https://tikz.net/relativity_penrose_diagram/}",
    year = "2024",
    note = "Accessed: 2026-05-26"
}

@article{Tanabe:2011es,
    author = "Tanabe, Kentaro and Kinoshita, Shunichiro and Shiromizu, Tetsuya",
    title = "{Asymptotic flatness at null infinity in arbitrary dimensions}",
    eprint = "1104.0303",
    archivePrefix = "arXiv",
    primaryClass = "gr-qc",
    reportNumber = "YITP-11-40",
    doi = "10.1103/PhysRevD.84.044055",
    journal = "Phys. Rev. D",
    volume = "84",
    pages = "044055",
    year = "2011"
}

@article{Campoleoni:2025bhn,
    author = "Campoleoni, Andrea and Delfante, Arnaud and Francia, Dario and Heissenberg, Carlo",
    title = "{Finite actions and asymptotic charges at null infinity for any spin}",
    eprint = "2507.19310",
    archivePrefix = "arXiv",
    primaryClass = "hep-th",
    doi = "10.1016/j.physletb.2025.139908",
    journal = "Phys. Lett. B",
    volume = "870",
    pages = "139908",
    year = "2025"
}

@article{Riello:2024uvs,
    author = "Riello, Aldo and Freidel, Laurent",
    title = "{Renormalization of conformal infinity as a stretched horizon}",
    eprint = "2402.03097",
    archivePrefix = "arXiv",
    primaryClass = "gr-qc",
    doi = "10.1088/1361-6382/ad5cbb",
    journal = "Class. Quant. Grav.",
    volume = "41",
    number = "17",
    pages = "175013",
    year = "2024"
}

@phdthesis{Delfante:2024npo,
    author = "Delfante, Arnaud",
    title = "{Of asymptotic charges and renormalizations}",
    school = "U. Mons",
    month = "6",
    year = "2024"
}

@book{landau2013fluid,
    author = "Landau, L. D. and Lifshitz, E. M.",
    title = "{Fluid Mechanics}",
    series = "Course of Theoretical Physics",
    volume = "6",
    edition = "Second",
    publisher = "Pergamon Press",
    address = "Oxford",
    year = "1987",
    note = "Reprinted by Elsevier (2013)"
}

@inproceedings{Geroch:1977big,
    author = "Geroch, Robert",
    title = "{Asymptotic Structure of Space-Time}",
    booktitle = "{Symposium on Asymptotic Structure of Space-Time}",
    editor = "Esposito, F. P. and Witten, L.",
    publisher = "Plenum Press",
    address = "New York",
    pages = "1--105",
    doi = "10.1007/978-1-4684-2343-3_1",
    year = "1977"
}

@article{Madler:2016xju,
    author = {M\"adler, Thomas and Winicour, Jeffrey},
    title = "{Bondi-Sachs Formalism}",
    eprint = "1609.01731",
    archivePrefix = "arXiv",
    primaryClass = "gr-qc",
    doi = "10.4249/scholarpedia.33528",
    journal = "Scholarpedia",
    volume = "11",
    pages = "33528",
    year = "2016"
}

@article{Freidel:2019ohg,
    author = {Freidel, Laurent and Hopfm\"uller, Florian and Riello, Aldo},
    title = "{Asymptotic Renormalization in Flat Space: Symplectic Potential and Charges of Electromagnetism}",
    eprint = "1904.04384",
    archivePrefix = "arXiv",
    primaryClass = "hep-th",
    doi = "10.1007/JHEP10(2019)126",
    journal = "JHEP",
    volume = "10",
    pages = "126",
    year = "2019"
}

@article{Strominger:2001pn,
    author = "Strominger, Andrew",
    title = "{The dS / CFT correspondence}",
    eprint = "hep-th/0106113",
    archivePrefix = "arXiv",
    doi = "10.1088/1126-6708/2001/10/034",
    journal = "JHEP",
    volume = "10",
    pages = "034",
    year = "2001"
}

@article{deHaro:2000vlm,
    author = "de Haro, Sebastian and Solodukhin, Sergey N. and Skenderis, Kostas",
    title = "{Holographic reconstruction of space-time and renormalization in the AdS / CFT correspondence}",
    eprint = "hep-th/0002230",
    archivePrefix = "arXiv",
    reportNumber = "SPIN-2000-05, ITP-UU-00-03, PUTP-1921",
    doi = "10.1007/s002200100381",
    journal = "Commun. Math. Phys.",
    volume = "217",
    pages = "595--622",
    year = "2001"
}

@proceedings{Infeld:1964vmz,
    editor = "Infeld, L.",
    title = "{Proceedings, Relativistic Theories of Gravitation}: {Warsaw and Jablonna, Poland, July 25-31, 1962}",
    publisher = "Pergamon Press",
    address = "Oxford",
    year = "1964",
    url = "https://catalogue.library.cern/literature/8vkk3-3kn03"
}

@article{Barnich:2018gdh,
    author = "Barnich, Glenn and Del Monte, Fabrizio",
    title = "{Introduction to Classical Gauge Field Theory and to Batalin-Vilkovisky Quantization}",
    eprint = "1810.00442",
    archivePrefix = "arXiv",
    primaryClass = "hep-th",
    month = "9",
    year = "2018"
}

@article{Campoleoni:2023eqp,
    author = "Campoleoni, Andrea and Delfante, Arnaud and Francia, Dario and Heissenberg, Carlo",
    title = "{Renormalization of spin-one asymptotic charges in AdS$_{D}$}",
    eprint = "2308.00476",
    archivePrefix = "arXiv",
    primaryClass = "hep-th",
    reportNumber = "UUITP-20/23",
    doi = "10.1007/JHEP12(2023)061",
    journal = "JHEP",
    volume = "12",
    pages = "061",
    year = "2023",
    note = "[Erratum: JHEP 03, 038 (2024)]"
}

@article{Barnich:2000zw,
    author = "Barnich, Glenn and Brandt, Friedemann and Henneaux, Marc",
    title = "{Local BRST cohomology in gauge theories}",
    eprint = "hep-th/0002245",
    archivePrefix = "arXiv",
    reportNumber = "ITP-UH-03-00, ULB-TH-00-05",
    doi = "10.1016/S0370-1573(00)00049-1",
    journal = "Phys. Rept.",
    volume = "338",
    pages = "439--569",
    year = "2000"
}

@phdthesis{EnriquezRojo:2022swn,
    author = "Enr{\'\i}quez Rojo, Mart{\'\i}n",
    title = "{Asymptotic symmetries in FLRW and deformations of gravitational symmetry algebras}",
    doi = "10.5282/edoc.30264",
    school = "Ludwig-Maximilians-Universit{\"a}t M{\"u}nchen",
    year = "2022"
}

@article{Vaidya:1977zza,
    author = "Vaidya, P. C.",
    title = "{The Kerr metric in cosmological background}",
    doi = "10.1007/BF02872099",
    journal = "Pramana",
    volume = "8",
    pages = "151--158",
    year = "1977"
}

@article{McNees:2023tus,
    author = "McNees, Robert and Zwikel, C\'eline",
    title = "{Finite charges from the bulk action}",
    eprint = "2306.16451",
    archivePrefix = "arXiv",
    primaryClass = "hep-th",
    doi = "10.1007/JHEP08(2023)154",
    journal = "JHEP",
    volume = "08",
    pages = "154",
    year = "2023"
}

@article{Harada:2018ikn,
    author = "Harada, Tomohiro and Carr, B. J. and Igata, Takahisa",
    title = "{Complete conformal classification of the Friedmann\textendash{}Lema\^\i{}tre\textendash{}Robertson\textendash{}Walker solutions with a linear equation of state}",
    eprint = "1801.01966",
    archivePrefix = "arXiv",
    primaryClass = "gr-qc",
    reportNumber = "RUP-17-27",
    doi = "10.1088/1361-6382/aab99f",
    journal = "Class. Quant. Grav.",
    volume = "35",
    number = "10",
    pages = "105011",
    year = "2018"
}

@article{Enriquez-Rojo:2021blc,
    author = "Enriquez-Rojo, Martin and Heckelbacher, Till",
    title = "{Holography and black holes in asymptotically flat FLRW spacetimes}",
    eprint = "2102.02234",
    archivePrefix = "arXiv",
    primaryClass = "gr-qc",
    reportNumber = "LMU-ASC 03/21",
    doi = "10.1103/PhysRevD.103.104035",
    journal = "Phys. Rev. D",
    volume = "103",
    number = "10",
    pages = "104035",
    year = "2021"
}

@article{Enriquez-Rojo:2020miw,
    author = "Enriquez-Rojo, Martin and Heckelbacher, Till",
    title = "{Asymptotic symmetries in spatially flat FRW spacetimes}",
    eprint = "2011.01960",
    archivePrefix = "arXiv",
    primaryClass = "hep-th",
    reportNumber = "LMU-ASC 42/20",
    doi = "10.1103/PhysRevD.103.064009",
    journal = "Phys. Rev. D",
    volume = "103",
    number = "6",
    pages = "064009",
    year = "2021"
}

@article{Freidel:2021fxf,
    author = "Freidel, Laurent and Oliveri, Roberto and Pranzetti, Daniele and Speziale, Simone",
    title = "{The Weyl BMS group and Einstein\textquoteright{}s equations}",
    eprint = "2104.05793",
    archivePrefix = "arXiv",
    primaryClass = "hep-th",
    doi = "10.1007/JHEP07(2021)170",
    journal = "JHEP",
    volume = "07",
    pages = "170",
    year = "2021"
}

@article{Enriquez-Rojo:2022onp,
    author = "Enriquez-Rojo, Martin and Heckelbacher, Till and Oliveri, Roberto",
    title = "{Asymptotic dynamics and charges for FLRW spacetimes}",
    eprint = "2201.07600",
    archivePrefix = "arXiv",
    primaryClass = "gr-qc",
    reportNumber = "LMU-ASC 04/22",
    doi = "10.1103/PhysRevD.107.024039",
    journal = "Phys. Rev. D",
    volume = "107",
    number = "2",
    pages = "024039",
    year = "2023"
}

@article{Ruzziconi:2019pzd,
    author = "Ruzziconi, Romain",
    title = "{Asymptotic Symmetries in the Gauge Fixing Approach and the BMS Group}",
    eprint = "1910.08367",
    archivePrefix = "arXiv",
    primaryClass = "hep-th",
    doi = "10.22323/1.384.0003",
    journal = "PoS",
    volume = "Modave2019",
    pages = "003",
    year = "2020"
}

@article{Bonga:2020fhx,
    author = "Bonga, B\'eatrice and Prabhu, Kartik",
    title = "{BMS-like symmetries in cosmology}",
    eprint = "2009.01243",
    archivePrefix = "arXiv",
    primaryClass = "gr-qc",
    doi = "10.1103/PhysRevD.102.104043",
    journal = "Phys. Rev. D",
    volume = "102",
    number = "10",
    pages = "104043",
    year = "2020"
}

@article{Kehagias:2016zry,
    author = "Kehagias, Alex and Riotto, Antonio",
    title = "{BMS in Cosmology}",
    eprint = "1602.02653",
    archivePrefix = "arXiv",
    primaryClass = "hep-th",
    doi = "10.1088/1475-7516/2016/05/059",
    journal = "JCAP",
    volume = "05",
    pages = "059",
    year = "2016"
}

@article{Campoleoni:2022wmf,
    author = "Campoleoni, Andrea and Ciambelli, Luca and Delfante, Arnaud and Marteau, Charles and Petropoulos, P. Marios and Ruzziconi, Romain",
    title = "{Holographic Lorentz and Carroll frames}",
    eprint = "2208.07575",
    archivePrefix = "arXiv",
    primaryClass = "hep-th",
    doi = "10.1007/JHEP12(2022)007",
    journal = "JHEP",
    volume = "12",
    pages = "007",
    year = "2022"
}

@article{Ciambelli:2022vot,
    author = "Ciambelli, Luca",
    title = "{From Asymptotic Symmetries to the Corner Proposal}",
    eprint = "2212.13644",
    archivePrefix = "arXiv",
    primaryClass = "hep-th",
    doi = "10.22323/1.435.0002",
    journal = "PoS",
    volume = "Modave2022",
    pages = "002",
    year = "2023"
}

@article{Speranza:2022lxr,
    author = "Speranza, Antony J.",
    title = "{Ambiguity resolution for integrable gravitational charges}",
    eprint = "2202.00133",
    archivePrefix = "arXiv",
    primaryClass = "hep-th",
    doi = "10.1007/JHEP07(2022)029",
    journal = "JHEP",
    volume = "07",
    pages = "029",
    year = "2022"
}

@article{Geiller:2022vto,
    author = "Geiller, Marc and Zwikel, C{\'e}line",
    title = "{The partial Bondi gauge: Further enlarging the asymptotic structure of gravity}",
    eprint = "2205.11401",
    archivePrefix = "arXiv",
    primaryClass = "hep-th",
    doi = "10.21468/SciPostPhys.13.5.108",
    journal = "SciPost Phys.",
    volume = "13",
    pages = "108",
    year = "2022"
}

@article{Geiller:2021vpg,
    author = "Geiller, Marc and Goeller, Christophe and Zwikel, C\'eline",
    title = "{3d gravity in Bondi-Weyl gauge: charges, corners, and integrability}",
    eprint = "2107.01073",
    archivePrefix = "arXiv",
    primaryClass = "hep-th",
    doi = "10.1007/JHEP09(2021)029",
    journal = "JHEP",
    volume = "09",
    pages = "029",
    year = "2021"
}

@article{Barnich:2011mi,
	archiveprefix = {arXiv},
	author = {Barnich, Glenn and Troessaert, Cedric},
	doi = {10.1007/JHEP12(2011)105},
	eprint = {1106.0213},
	journal = {JHEP},
	pages = {105},
	primaryclass = {hep-th},
	reportnumber = {ULB-TH-11-10},
	title = {{BMS charge algebra}},
	volume = {12},
	year = {2011}}

@article{Barnich:2006av,
    author = "Barnich, Glenn and Compere, Geoffrey",
    title = "{Classical central extension for asymptotic symmetries at null infinity in three spacetime dimensions}",
    eprint = "gr-qc/0610130",
    archivePrefix = "arXiv",
    reportNumber = "ULB-TH-06-08",
    doi = "10.1088/0264-9381/24/5/F01",
    journal = "Class. Quant. Grav.",
    volume = "24",
    pages = "F15--F23",
    year = "2007"
}

@article{Chandrasekaran:2021vyu,
    author = "Chandrasekaran, Venkatesa and Flanagan, Eanna E. and Shehzad, Ibrahim and Speranza, Antony J.",
    title = "{A general framework for gravitational charges and holographic renormalization}",
    eprint = "2111.11974",
    archivePrefix = "arXiv",
    primaryClass = "gr-qc",
    doi = "10.1142/S0217751X22501056",
    journal = "Int. J. Mod. Phys. A",
    volume = "37",
    number = "17",
    pages = "2250105",
    year = "2022"
}

@article{Compere:2016jwb,
    author = "Comp\`ere, Geoffrey and Long, Jiang",
    title = "{Vacua of the gravitational field}",
    eprint = "1601.04958",
    archivePrefix = "arXiv",
    primaryClass = "hep-th",
    doi = "10.1007/JHEP07(2016)137",
    journal = "JHEP",
    volume = "07",
    pages = "137",
    year = "2016"
}

@phdthesis{Fiorucci:2021pha,
    author = "Fiorucci, Adrien",
    title = "{Leaky covariant phase spaces: Theory and application to \ensuremath{\Lambda}-BMS symmetry}",
    eprint = "2112.07666",
    archivePrefix = "arXiv",
    primaryClass = "hep-th",
    school = "Brussels U., Intl. Solvay Inst., Brussels",
    year = "2021"
}

@article{Barnich:2012aw,
    author = "Barnich, Glenn and Gomberoff, Andres and Gonzalez, Hernan A.",
    title = "{The Flat limit of three dimensional asymptotically anti-de Sitter spacetimes}",
    eprint = "1204.3288",
    archivePrefix = "arXiv",
    primaryClass = "gr-qc",
    doi = "10.1103/PhysRevD.86.024020",
    journal = "Phys. Rev. D",
    volume = "86",
    pages = "024020",
    year = "2012"
}

@article{Schwimmer:2008yh,
    author = "Schwimmer, A. and Theisen, S.",
    title = "{Entanglement Entropy, Trace Anomalies and Holography}",
    eprint = "0802.1017",
    archivePrefix = "arXiv",
    primaryClass = "hep-th",
    doi = "10.1016/j.nuclphysb.2008.04.015",
    journal = "Nucl. Phys. B",
    volume = "801",
    pages = "1--24",
    year = "2008"
}

@article{Freidel:2021cjp,
    author = "Freidel, Laurent and Oliveri, Roberto and Pranzetti, Daniele and Speziale, Simone",
    title = "{Extended corner symmetry, charge bracket and Einstein\textquoteright{}s equations}",
    eprint = "2104.12881",
    archivePrefix = "arXiv",
    primaryClass = "hep-th",
    doi = "10.1007/JHEP09(2021)083",
    journal = "JHEP",
    volume = "09",
    pages = "083",
    year = "2021"
}

@article{Donnay:2021wrk,
    author = "Donnay, Laura and Ruzziconi, Romain",
    title = "{BMS flux algebra in celestial holography}",
    eprint = "2108.11969",
    archivePrefix = "arXiv",
    primaryClass = "hep-th",
    doi = "10.1007/JHEP11(2021)040",
    journal = "JHEP",
    volume = "11",
    pages = "040",
    year = "2021"
}

@article{Chandrasekaran:2020wwn,
    author = "Chandrasekaran, Venkatesa and Speranza, Antony J.",
    title = "{Anomalies in gravitational charge algebras of null boundaries and black hole entropy}",
    eprint = "2009.10739",
    archivePrefix = "arXiv",
    primaryClass = "hep-th",
    doi = "10.1007/JHEP01(2021)137",
    journal = "JHEP",
    volume = "01",
    pages = "137",
    year = "2021"
}

@article{Flanagan:2019vbl,
    author = "Flanagan, {\'E}anna {\'E}. and Prabhu, Kartik and Shehzad, Ibrahim",
    title = "{Extensions of the asymptotic symmetry algebra of general relativity}",
    eprint = "1910.04557",
    archivePrefix = "arXiv",
    primaryClass = "gr-qc",
    doi = "10.1007/JHEP01(2020)002",
    journal = "JHEP",
    volume = "01",
    pages = "002",
    year = "2020"
}

@article{Compere:2018aar,
    author = "Comp\`ere, Geoffrey and Fiorucci, Adrien",
    archivePrefix = "arXiv",
    eprint = "1801.07064",
    month = "1",
    primaryClass = "hep-th",
    title = "{Advanced Lectures on General Relativity}",
    year = "2018"
}

@article{Iyer:1994ys,
    author = "Iyer, Vivek and Wald, Robert M.",
    archivePrefix = "arXiv",
    doi = "10.1103/PhysRevD.50.846",
    eprint = "gr-qc/9403028",
    journal = "Phys. Rev. D",
    pages = "846--864",
    title = "{Some properties of Noether charge and a proposal for dynamical black hole entropy}",
    volume = "50",
    year = "1994"
}

@article{Wald:1999wa,
    author = "Wald, Robert M. and Zoupas, Andreas",
    title = "{A General definition of `conserved quantities' in general relativity and other theories of gravity}",
    eprint = "gr-qc/9911095",
    archivePrefix = "arXiv",
    doi = "10.1103/PhysRevD.61.084027",
    journal = "Phys. Rev. D",
    volume = "61",
    pages = "084027",
    year = "2000"
}

@article{Wald:1993nt,
    author = "Wald, Robert M.",
    title = "{Black hole entropy is the Noether charge}",
    eprint = "gr-qc/9307038",
    archivePrefix = "arXiv",
    reportNumber = "EFI-93-42",
    doi = "10.1103/PhysRevD.48.R3427",
    journal = "Phys. Rev. D",
    volume = "48",
    number = "8",
    pages = "R3427--R3431",
    year = "1993"
}

@article{Lee:1990nz,
      author         = "Lee, J. and Wald, Robert M.",
      title          = "{Local symmetries and constraints}",
      journal        = "J. Math. Phys.",
      volume         = "31",
      year           = "1990",
      pages          = "725-743",
      doi            = "10.1063/1.528801",
      SLACcitation   = "%%CITATION = JMAPA,31,725;%%"
}

@article{Weinberg:1965nx,
      author         = "Weinberg, Steven",
      title          = "{Infrared photons and gravitons}",
      journal        = "Phys. Rev.",
      volume         = "140",
      year           = "1965",
      pages          = "B516-B524",
      doi            = "10.1103/PhysRev.140.B516",
      SLACcitation   = "%%CITATION = PHRVA,140,B516;%%"
}

@article{Barnich:2016lyg,
    author = "Barnich, Glenn and Troessaert, C{\'e}dric",
    title = "{Finite BMS transformations}",
    eprint = "1601.04090",
    archivePrefix = "arXiv",
    primaryClass = "gr-qc",
    doi = "10.1007/JHEP03(2016)167",
    journal = "JHEP",
    volume = "03",
    pages = "167",
    year = "2016"
}

@article{Barnich:2010eb,
    author = "Barnich, Glenn and Troessaert, Cedric",
    title = "{Aspects of the BMS/CFT correspondence}",
    eprint = "1001.1541",
    archivePrefix = "arXiv",
    primaryClass = "hep-th",
    reportNumber = "ULB-TH-09-28",
    doi = "10.1007/JHEP05(2010)062",
    journal = "JHEP",
    volume = "05",
    pages = "062",
    year = "2010"
}

@article{Barnich:2001jy,
    author = "Barnich, Glenn and Brandt, Friedemann",
    title = "{Covariant theory of asymptotic symmetries, conservation laws and central charges}",
    eprint = "hep-th/0111246",
    archivePrefix = "arXiv",
    reportNumber = "ULB-TH-01-19, MPI-MIS-94-2001",
    doi = "10.1016/S0550-3213(02)00251-1",
    journal = "Nucl. Phys. B",
    volume = "633",
    pages = "3--82",
    year = "2002"
}

@article{Bondi:1962px,
    author = "Bondi, H. and van der Burg, M. G. J. and Metzner, A. W. K.",
    title = "{Gravitational waves in general relativity. 7. Waves from axisymmetric isolated systems}",
    doi = "10.1098/rspa.1962.0161",
    journal = "Proc. Roy. Soc. Lond. A",
    volume = "269",
    pages = "21--52",
    year = "1962"
}

@article{Sachs:1962wk,
    author = "Sachs, R. K.",
    title = "{Gravitational waves in general relativity. 8. Waves in asymptotically flat space-times}",
    doi = "10.1098/rspa.1962.0206",
    journal = "Proc. Roy. Soc. Lond. A",
    volume = "270",
    pages = "103--126",
    year = "1962"
}

@article{Sachs:1962zza,
    author = "Sachs, R.",
    title = "{Asymptotic symmetries in gravitational theory}",
    doi = "10.1103/PhysRev.128.2851",
    journal = "Phys. Rev.",
    volume = "128",
    pages = "2851--2864",
    year = "1962"
}

@article{Campiglia:2014yka,
    author = "Campiglia, Miguel and Laddha, Alok",
    title = "{Asymptotic symmetries and subleading soft graviton theorem}",
    eprint = "1408.2228",
    archivePrefix = "arXiv",
    primaryClass = "hep-th",
    doi = "10.1103/PhysRevD.90.124028",
    journal = "Phys. Rev. D",
    volume = "90",
    number = "12",
    pages = "124028",
    year = "2014"
}

@book{Strominger:2017zoo,
    author = "Strominger, Andrew",
    title = "{Lectures on the Infrared Structure of Gravity and Gauge Theory}",
    eprint = "1703.05448",
    archivePrefix = "arXiv",
    primaryClass = "hep-th",
    isbn = "978-0-691-17973-5",
    publisher = "Princeton University Press",
    year = "2018"
}

@article{Compere:2018ylh,
    author = "Comp{\`e}re, Geoffrey and Fiorucci, Adrien and Ruzziconi, Romain",
    title = "{Superboost transitions, refraction memory and super-Lorentz charge algebra}",
    eprint = "1810.00377",
    archivePrefix = "arXiv",
    primaryClass = "hep-th",
    doi = "10.1007/JHEP11(2018)200",
    journal = "JHEP",
    volume = "11",
    pages = "200",
    year = "2018",
    note = "[Erratum: JHEP 04, 172 (2020)]"
}

@article{Tamburino:1966zz,
    author = "Tamburino, Louis A. and Winicour, Jeffrey H.",
    title = "{Gravitational Fields in Finite and Conformal Bondi Frames}",
    doi = "10.1103/PhysRev.150.1039",
    journal = "Phys. Rev.",
    volume = "150",
    pages = "1039--1053",
    year = "1966"
}

@article{Skenderis:2002wp,
    author = "Skenderis, Kostas",
    editor = "de Wit, B. and Vandoren, S.",
    title = "{Lecture notes on holographic renormalization}",
    eprint = "hep-th/0209067",
    archivePrefix = "arXiv",
    reportNumber = "PUTP-2047",
    doi = "10.1088/0264-9381/19/22/306",
    journal = "Class. Quant. Grav.",
    volume = "19",
    pages = "5849--5876",
    year = "2002"
}

@article{Campoleoni:2023fug,
    author = "Campoleoni, Andrea and Delfante, Arnaud and Pekar, Simon and Petropoulos, P. Marios and Rivera-Betancour, David and Vilatte, Matthieu",
    title = "{Flat from anti de Sitter}",
    eprint = "2309.15182",
    archivePrefix = "arXiv",
    primaryClass = "hep-th",
    reportNumber = "CPHT-RR054.082023",
    doi = "10.1007/JHEP12(2023)078",
    journal = "JHEP",
    volume = "12",
    pages = "078",
    year = "2023"
}

@article{Delfante:2025lxn,
    author = "Delfante, Arnaud",
    title = "{Boundary freedom in higher spin gravity}",
    eprint = "2509.14398",
    archivePrefix = "arXiv",
    primaryClass = "hep-th",
    doi = "10.1016/j.physletb.2026.140208",
    journal = "Phys. Lett. B",
    volume = "873",
    pages = "140208",
    year = "2026"
}

@article{DArcy:2026hgl,
    author = "D'Arcy, Ethan and Delfante, Arnaud and Fredenhagen, Stefan",
    title = "{Holographic realization of higher-spin Carrollian free fields}",
    eprint = "2604.27068",
    archivePrefix = "arXiv",
    primaryClass = "hep-th",
    doi = "10.1007/JHEP09(2026)026",
    journal = "JHEP",
    volume = "09",
    pages = "026",
    year = "2026"
}

@article{Delfante:2026ads,
    author = "Delfante, Arnaud and Markou, Chrysoula",
    title = "{Carroll-Weyl symmetries in flat holography}",
    eprint = "2609.36026",
    archivePrefix = "arXiv",
    primaryClass = "hep-th",
    month = "9",
    year = "2026"
}

@article{Ciambelli:2023ott,
    author = "Ciambelli, Luca and Delfante, Arnaud and Ruzziconi, Romain and Zwikel, C{\'e}line",
    title = "{Symmetries and charges in Weyl-Fefferman-Graham gauge}",
    eprint = "2308.15480",
    archivePrefix = "arXiv",
    primaryClass = "hep-th",
    doi = "10.1103/PhysRevD.108.126003",
    journal = "Phys. Rev. D",
    volume = "108",
    number = "12",
    pages = "126003",
    year = "2023"
}

@article{Compere:2026xoe,
    author = "Comp{\`e}re, Geoffrey and Hoque, Sk Jahanur",
    title = "{Cosmological perturbation theory of primordial compact sources}",
    eprint = "2601.01967",
    archivePrefix = "arXiv",
    primaryClass = "gr-qc",
    doi = "10.1103/yyk2-syxj",
    journal = "Phys. Rev. D",
    volume = "113",
    number = "8",
    pages = "084038",
    year = "2026"
}

@article{Compere:2026xwy,
    author = "Comp{\`e}re, Geoffrey and Hoque, Sk Jahanur",
    title = "{Cosmological perturbations from localized sources: a gauge-invariant multipolar theory}",
    eprint = "2610.26623",
    archivePrefix = "arXiv",
    primaryClass = "gr-qc",
    month = "10",
    year = "2026"
}

@article{McNees:2024iyu,
    author = "McNees, Robert and Zwikel, C{\'e}line",
    title = "{The symplectic potential for leaky boundaries}",
    eprint = "2408.13203",
    archivePrefix = "arXiv",
    primaryClass = "hep-th",
    doi = "10.1007/JHEP01(2025)049",
    journal = "JHEP",
    volume = "01",
    pages = "049",
    year = "2025"
}

@article{McVittie:1933zz,
    author = "McVittie, G. C.",
    title = "{The mass-particle in an expanding universe}",
    doi = "10.1093/mnras/93.5.325",
    journal = "Mon. Not. Roy. Astron. Soc.",
    volume = "93",
    pages = "325--339",
    year = "1933"
}

@article{Kaloper:2010ec,
    author = "Kaloper, Nemanja and Kleban, Matthew and Martin, Damien",
    title = "{McVittie's Legacy: Black Holes in an Expanding Universe}",
    eprint = "1003.4777",
    archivePrefix = "arXiv",
    primaryClass = "hep-th",
    doi = "10.1103/PhysRevD.81.104044",
    journal = "Phys. Rev. D",
    volume = "81",
    pages = "104044",
    year = "2010"
}

@article{Carrera:2008pi,
    author = "Carrera, Matteo and Giulini, Domenico",
    title = "{On the influence of global cosmological expansion on the dynamics and kinematics of local systems}",
    eprint = "0810.2712",
    archivePrefix = "arXiv",
    primaryClass = "gr-qc",
    doi = "10.1103/RevModPhys.82.169",
    journal = "Rev. Mod. Phys.",
    volume = "82",
    pages = "169",
    year = "2010"
}

@article{Misner:1964je,
    author = "Misner, Charles W. and Sharp, David H.",
    title = "{Relativistic equations for adiabatic, spherically symmetric gravitational collapse}",
    doi = "10.1103/PhysRev.136.B571",
    journal = "Phys. Rev.",
    volume = "136",
    pages = "B571--B576",
    year = "1964"
}

@article{Hayward:1994bu,
    author = "Hayward, Sean A.",
    title = "{Gravitational energy in spherical symmetry}",
    eprint = "gr-qc/9408002",
    archivePrefix = "arXiv",
    doi = "10.1103/PhysRevD.53.1938",
    journal = "Phys. Rev. D",
    volume = "53",
    pages = "1938--1949",
    year = "1996"
}

@article{Grant:2021sxk,
    author = "Grant, Alexander M. and Prabhu, Kartik and Shehzad, Ibrahim",
    title = "{The Wald{\textendash}Zoupas prescription for asymptotic charges at null infinity in general relativity}",
    eprint = "2105.05919",
    archivePrefix = "arXiv",
    primaryClass = "gr-qc",
    doi = "10.1088/1361-6382/ac571a",
    journal = "Class. Quant. Grav.",
    volume = "39",
    number = "8",
    pages = "085002",
    year = "2022"
}

@article{Harlow:2019yfa,
    author = "Harlow, Daniel and Wu, Jie-Qiang",
    title = "{Covariant phase space with boundaries}",
    eprint = "1906.08616",
    archivePrefix = "arXiv",
    primaryClass = "hep-th",
    doi = "10.1007/JHEP10(2020)146",
    journal = "JHEP",
    volume = "10",
    pages = "146",
    year = "2020"
}

@article{Chu:2015yua,
    author = "Chu, Yi-Zen",
    title = "{Transverse traceless gravitational waves in a spatially flat FLRW universe: Causal structure from dimensional reduction}",
    eprint = "1504.06337",
    archivePrefix = "arXiv",
    primaryClass = "gr-qc",
    doi = "10.1103/PhysRevD.92.124038",
    journal = "Phys. Rev. D",
    volume = "92",
    number = "12",
    pages = "124038",
    year = "2015"
}

@article{Brown:1992kc,
    author = "Brown, J. David",
    title = "{Action functionals for relativistic perfect fluids}",
    eprint = "gr-qc/9304026",
    archivePrefix = "arXiv",
    reportNumber = "CTMP-001-NCSU",
    doi = "10.1088/0264-9381/10/8/017",
    journal = "Class. Quant. Grav.",
    volume = "10",
    pages = "1579--1606",
    year = "1993"
}

@article{Schutz:1970my,
    author = "Schutz, Bernard F.",
    title = "{Perfect Fluids in General Relativity: Velocity Potentials and a Variational Principle}",
    doi = "10.1103/PhysRevD.2.2762",
    journal = "Phys. Rev. D",
    volume = "2",
    pages = "2762--2773",
    year = "1970"
}

@article{Kodama:1984ziu,
    author = "Kodama, Hideo and Sasaki, Misao",
    title = "{Cosmological Perturbation Theory}",
    doi = "10.1143/PTPS.78.1",
    journal = "Prog. Theor. Phys. Suppl.",
    volume = "78",
    pages = "1--166",
    year = "1984"
}

@article{Mukhanov:1990me,
    author = "Mukhanov, Viatcheslav F. and Feldman, H. A. and Brandenberger, Robert H.",
    title = "{Theory of cosmological perturbations. Part 1. Classical perturbations. Part 2. Quantum theory of perturbations. Part 3. Extensions}",
    reportNumber = "BROWN-HET-796, BROWN-HET-800, BROWN-HET-780",
    doi = "10.1016/0370-1573(92)90044-Z",
    journal = "Phys. Rept.",
    volume = "215",
    pages = "203--333",
    year = "1992"
}

@article{Malik:2008im,
    author = "Malik, Karim A. and Wands, David",
    title = "{Cosmological perturbations}",
    eprint = "0809.4944",
    archivePrefix = "arXiv",
    primaryClass = "astro-ph",
    doi = "10.1016/j.physrep.2009.03.001",
    journal = "Phys. Rept.",
    volume = "475",
    pages = "1--51",
    year = "2009"
}

@mastersthesis{xxx,
    author = "Maindiaux, Nicolas",
    title = "{Asymptotically FLRW Spacetimes
and their Asymptotic Symmetries}",
    school = "Universit{\'e} de Mons (UMONS)",
    year = "2024",
    note = "Supervised by A.~Campoleoni and A.~Delfante, defended on 26 June 2024"
}

@article{Donnay:2023mrd,
    author = "Donnay, Laura",
    title = "{Celestial holography: An asymptotic symmetry perspective}",
    eprint = "2310.12922",
    archivePrefix = "arXiv",
    primaryClass = "hep-th",
    doi = "10.1016/j.physrep.2024.04.003",
    journal = "Phys. Rept.",
    volume = "1073",
    pages = "1--41",
    year = "2024"
}

@article{Bagchi:2025vri,
    author = "Bagchi, Arjun and Banerjee, Aritra and Dhivakar, Prateksh and Mondal, Saikat and Shukla, Ashish",
    title = "{The Carrollian kaleidoscope}",
    eprint = "2506.16164",
    archivePrefix = "arXiv",
    primaryClass = "hep-th",
    doi = "10.1140/epjc/s10052-026-15437-1",
    journal = "Eur. Phys. J. C",
    volume = "86",
    number = "4",
    pages = "429",
    year = "2026"
}

@article{Ruzziconi:2026bix,
    author = "Ruzziconi, Romain",
    title = "{Carrollian physics and holography}",
    eprint = "2602.02644",
    archivePrefix = "arXiv",
    primaryClass = "hep-th",
    doi = "10.1016/j.physrep.2026.03.005",
    journal = "Phys. Rept.",
    volume = "1182",
    pages = "1--87",
    year = "2026"
}
\bibliographystyle{Biblio}

\end{document}